\documentclass[longauth]{aa}
\usepackage{graphicx}
\usepackage{txfonts}
\usepackage{colortbl}
\usepackage[section,above,below]{placeins}
\usepackage{cuted}
\usepackage{capt-of} 
\usepackage{placeins}
\usepackage{booktabs}

\usepackage[colorlinks=true, linkcolor=blue, citecolor=blue, urlcolor=blue]{hyperref}
\newcommand{\orcit}[1]{\protect\href{https://orcid.org/#1}{\protect\includegraphics[width=8pt]{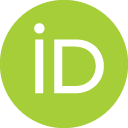}}}

\newcommand{\gmag}{$G$}
\newcommand{\gbp}{$G_{BP}$}
\newcommand{\grp}{$G_{RP}$}
\newcommand{\gaia}{\textit{Gaia~}}

   \date{Received Month day, year; accepted Month day, year}

\begin{document}

   \title{Gaia Data Release 4: Classical pulsating stars, a gold mine for exploring the Milky Way in Space and Time}
   \authorrunning{Gaia Collaboration}

\author{
{\it Gaia} Collaboration
\and G.~Clementini\orcit{0000-0001-9206-9723}\inst{\ref{inst:0001}}
\and A.~Garofalo\orcit{0000-0002-5907-0375}\inst{\ref{inst:0001}}
\and V.~Ripepi\orcit{0000-0003-1801-426X}\inst{\ref{inst:0003}}
\and M.~Trabucchi\orcit{0000-0002-1429-2388}\inst{\ref{inst:0004},\ref{inst:0005},\ref{inst:0006}}
\and J.~De Ridder\orcit{0000-0001-6726-2863}\inst{\ref{inst:0007}}
\and N.~Mowlavi\orcit{0000-0003-1578-6993}\inst{\ref{inst:0006}}
\and T.~Lebzelter\orcit{0000-0002-0702-7551}\inst{\ref{inst:0009}}
\and P.~Re Fiorentin\orcit{0000-0002-4995-0475}\inst{\ref{inst:0010}}
\and A.~Spagna\orcit{0000-0003-1732-2412}\inst{\ref{inst:0010}}
\and A.~Helmi\orcit{0000-0003-3937-7641}\inst{\ref{inst:0012}}
\and P.J.~McMillan\orcit{0000-0002-8861-2620}\inst{\ref{inst:0013}}
\and M.~Semczuk\orcit{0000-0002-8191-8918}\inst{\ref{inst:0014},\ref{inst:0015},\ref{inst:0016}}
\and M.~Cruz Reyes\orcit{0000-0003-2443-173X}\inst{\ref{inst:0017}}
\and M.G.~Lattanzi\orcit{0000-0003-0429-7748}\inst{\ref{inst:0010},\ref{inst:0019}}
\and T.~Muraveva\orcit{0000-0002-0969-1915}\inst{\ref{inst:0001}}
\and M.~Bellazzini\orcit{0000-0001-8200-810X}\inst{\ref{inst:0001}}
\and R.~Molinaro\orcit{0000-0003-3055-6002}\inst{\ref{inst:0003}}
\and P.~Montegriffo\orcit{0000-0001-5013-5948}\inst{\ref{inst:0001}}
\and T.~Antoja\orcit{0000-0003-2595-5148}\inst{\ref{inst:0014},\ref{inst:0015},\ref{inst:0016}}
\and M.~Romero-G\'{o}mez\orcit{0000-0003-3936-1025}\inst{\ref{inst:0014},\ref{inst:0015},\ref{inst:0016}}
\and P.~Sartoretti\orcit{0000-0002-6574-7565}\inst{\ref{inst:0030},\ref{inst:0031}}
\and N.~Chornay\orcit{0000-0002-8767-3907}\inst{\ref{inst:0032}}
\and D.W.~Evans\orcit{0000-0002-6685-5998}\inst{\ref{inst:0033}}
\and O.L.~Creevey\orcit{0000-0003-1853-6631}\inst{\ref{inst:0034}}
\and P.~Huijse\orcit{0000-0003-3541-1697}\inst{\ref{inst:0007},\ref{inst:0036}}
\and L.~Eyer\orcit{0000-0002-0182-8040}\inst{\ref{inst:0006}}
\and R.I.~Anderson\orcit{0000-0001-8089-4419}\inst{\ref{inst:0038}}
\and P.~Kervella\orcit{0000-0003-0626-1749}\inst{\ref{inst:0031},\ref{inst:0040}}
\and \'{O}.~Jim\'{e}nez-Arranz\orcit{0000-0001-7434-5165}\inst{\ref{inst:0041}}
\and R.~Blomme\orcit{0000-0002-2526-346X}\inst{\ref{inst:0042}}
\and L.~Chemin\orcit{0000-0002-3834-7937}\inst{\ref{inst:0043},\ref{inst:0044}}
\and P.~Garc\'{i}a-Lario\orcit{0000-0003-4039-8212}\inst{\ref{inst:0045}}
\and M.~Marconi\orcit{0000-0002-1330-2927}\inst{\ref{inst:0003}}
\and F.~Arenou\orcit{0000-0003-2837-3899}\inst{\ref{inst:0030},\ref{inst:0031}}
\and M.~Audard\orcit{0000-0003-4721-034X}\inst{\ref{inst:0006}}
\and B.~Holl\orcit{0000-0001-6220-3266}\inst{\ref{inst:0006},\ref{inst:0032}}
\and S.~Leccia\orcit{0000-0001-5685-6930}\inst{\ref{inst:0003}}
\and X.~Luri\orcit{0000-0001-5428-9397}\inst{\ref{inst:0014},\ref{inst:0015},\ref{inst:0016}}
\and L.~Monti\orcit{0000-0002-2087-0535}\inst{\ref{inst:0001}}
\and L.~Palaversa\orcit{0000-0003-3710-0331}\inst{\ref{inst:0057}}
\and L.~Rimoldini\orcit{0000-0002-0306-585X}\inst{\ref{inst:0032}}
\and E.~Trentin\orcit{0000-0002-3899-566X}\inst{\ref{inst:0003}}
\and A.G.A.~Brown\orcit{0000-0002-7419-9679}\inst{\ref{inst:0060}}
\and A.~Vallenari\orcit{0000-0003-0014-519X}\inst{\ref{inst:0005}}
\and J.~Sahlmann\orcit{0000-0001-9525-3673}\inst{\ref{inst:0045}}
\and J.H.J.~de Bruijne\orcit{0000-0001-6459-8599}\inst{\ref{inst:0063}}
\and T.~Prusti\orcit{0000-0003-3120-7867}\inst{\ref{inst:0064},\ref{inst:0063}}
\and C.~Babusiaux\orcit{0000-0002-7631-348X}\inst{\ref{inst:0066}}
\and J.~Bakker\inst{\ref{inst:0045}}
\and A.~Barbier\orcit{0009-0004-0983-931X}\inst{\ref{inst:0068}}
\and M.~Biermann\orcit{0000-0002-5791-9056}\inst{\ref{inst:0069}}
\and C.~Ducourant\orcit{0000-0003-4843-8979}\inst{\ref{inst:0070}}
\and C.~Jordi\orcit{0000-0001-5495-9602}\inst{\ref{inst:0014},\ref{inst:0016},\ref{inst:0073}}
\and S.A.~Klioner\orcit{0000-0003-4682-7831}\inst{\ref{inst:0074}}
\and U.~Lammers\orcit{0000-0001-8309-3801}\inst{\ref{inst:0045}}
\and L.~Lindegren\orcit{0000-0002-5443-3026}\inst{\ref{inst:0041}}
\and F.~Mignard\orcit{0000-0002-9525-6505}\inst{\ref{inst:0034}}
\and S.~Randich\orcit{0000-0003-2438-0899}\inst{\ref{inst:0078}}
\and R.~Smiljanic\orcit{0000-0003-0942-7855}\inst{\ref{inst:0079}}
\and P.~Tanga\orcit{0000-0002-2718-997X}\inst{\ref{inst:0034},\ref{inst:0078}}
\and D.~Teyssier\orcit{0000-0002-6261-5292}\inst{\ref{inst:0045},\ref{inst:0083}}
\and N.A.~Walton\orcit{0000-0003-3983-8778}\inst{\ref{inst:0033}}
\and C.~Aerts\orcit{0000-0003-1822-7126}\inst{\ref{inst:0007},\ref{inst:0086},\ref{inst:0087}}
\and C.A.L.~Bailer-Jones\inst{\ref{inst:0087}}
\and U.~Bastian\orcit{0000-0002-8667-1715}\inst{\ref{inst:0069}}
\and M.~Cropper\orcit{0000-0003-4571-9468}\inst{\ref{inst:0090}}
\and R.~Drimmel\orcit{0000-0002-1777-5502}\inst{\ref{inst:0010}}
\and A.~Hutton\inst{\ref{inst:0045}}
\and F.~Jansen\inst{\ref{inst:0093}}
\and D.~Katz\orcit{0000-0001-7986-3164}\inst{\ref{inst:0031}}
\and C.~Nicolas\inst{\ref{inst:0068}}
\and C.~Soubiran\orcit{0000-0003-3304-8134}\inst{\ref{inst:0070}}
\and F.~Th\'{e}venin\orcit{0000-0002-5032-2476}\inst{\ref{inst:0034}}
\and F.~van Leeuwen\orcit{0000-0003-1781-4441}\inst{\ref{inst:0033}}
\and R.~Andrae\orcit{0000-0001-8006-6365}\inst{\ref{inst:0087},\ref{inst:0100}}
\and J.~Casta\~{n}eda\orcit{0000-0001-7820-946X}\inst{\ref{inst:0101},\ref{inst:0014},\ref{inst:0016}}
\and F.~De Angeli\orcit{0000-0003-1879-0488}\inst{\ref{inst:0033}}
\and C.~Fabricius\orcit{0000-0003-2639-1372}\inst{\ref{inst:0016},\ref{inst:0014},\ref{inst:0015}}
\and M.~Fouesneau\orcit{0000-0001-9256-5516}\inst{\ref{inst:0087}}
\and Y.~Fr\'{e}mat\orcit{0000-0002-4645-6017}\inst{\ref{inst:0042}}
\and L.~Galluccio\orcit{0000-0002-8541-0476}\inst{\ref{inst:0034},\ref{inst:0111}}
\and A.~Guerrier\orcit{0009-0009-8218-5670}\inst{\ref{inst:0068}}
\and U.~Heiter\orcit{0000-0001-6825-1066}\inst{\ref{inst:0113}}
\and E.~Masana\orcit{0000-0002-4819-329X}\inst{\ref{inst:0016},\ref{inst:0014},\ref{inst:0015}}
\and R.~Messineo\inst{\ref{inst:0117}}
\and K.~Nienartowicz\orcit{0000-0001-5415-0547}\inst{\ref{inst:0118},\ref{inst:0032}}
\and F.~Pailler\orcit{0000-0002-4834-481X}\inst{\ref{inst:0068}}
\and P.~Panuzzo\orcit{0000-0002-0016-8271}\inst{\ref{inst:0030},\ref{inst:0031}}
\and W.~Roux\orcit{0000-0002-7816-1950}\inst{\ref{inst:0068}}
\and G.M.~Seabroke\orcit{0000-0003-4072-9536}\inst{\ref{inst:0090}}
\and R.~Sordo\orcit{0000-0003-4979-0659}\inst{\ref{inst:0005}}
\and G.~Gracia-Abril\orcit{0009-0002-3537-2982}\inst{\ref{inst:0126},\ref{inst:0069}}
\and A.~Mora\inst{\ref{inst:0083}}
\and J.~Portell\orcit{0000-0002-8886-8925}\inst{\ref{inst:0101},\ref{inst:0014},\ref{inst:0016}}
\and M.~Altmann\orcit{0000-0002-0530-0913}\inst{\ref{inst:0069},\ref{inst:0133}}
\and K.~Benson\inst{\ref{inst:0090}}
\and J.~Berthier\orcit{0000-0003-1846-6485}\inst{\ref{inst:0133}}
\and P.W.~Burgess\orcit{0009-0002-6668-4559}\inst{\ref{inst:0033}}
\and D.~Busonero\orcit{0000-0002-3903-7076}\inst{\ref{inst:0010}}
\and G.~Busso\orcit{0000-0003-0937-9849}\inst{\ref{inst:0033}}
\and C.~Cacciari\orcit{0000-0001-5174-3179}\inst{\ref{inst:0001}}
\and H.~C\'{a}novas\orcit{0000-0001-7668-8022}\inst{\ref{inst:0083}}
\and J.M.~Carrasco\orcit{0000-0002-3029-5853}\inst{\ref{inst:0015},\ref{inst:0014},\ref{inst:0016}}
\and B.~Carry\orcit{0000-0001-5242-3089}\inst{\ref{inst:0034}}
\and A.~Cellino\orcit{0000-0002-6645-334X}\inst{\ref{inst:0010}}
\and N.~Cheek\inst{\ref{inst:0146}}
\and Y.~Damerdji\orcit{0000-0002-3107-4024}\inst{\ref{inst:0147},\ref{inst:0148},\ref{inst:0149}}
\and M.~Davidson\orcit{0000-0001-9271-4411}\inst{\ref{inst:0150}}
\and P.~de Teodoro\inst{\ref{inst:0045}}
\and L.~Delchambre\orcit{0000-0003-2559-408X}\inst{\ref{inst:0148}}
\and A.~Dell'Oro\orcit{0000-0003-1561-9685}\inst{\ref{inst:0078}}
\and E.~Fraile Garcia\orcit{0000-0001-7742-9663}\inst{\ref{inst:0154}}
\and D.~Garabato\orcit{0000-0002-7133-6623}\inst{\ref{inst:0155},\ref{inst:0156}}
\and N.~Garralda Torres\inst{\ref{inst:0157}}
\and P.~Gavras\orcit{0000-0002-4383-4836}\inst{\ref{inst:0154}}
\and R.~Haigron\inst{\ref{inst:0030},\ref{inst:0031}}
\and N.C.~Hambly\orcit{0000-0002-9901-9064}\inst{\ref{inst:0150}}
\and D.L.~Harrison\orcit{0000-0001-8687-6588}\inst{\ref{inst:0033}}
\and D.~Hatzidimitriou\orcit{0000-0002-5415-0464}\inst{\ref{inst:0163}}
\and J.~Hern\'{a}ndez\orcit{0000-0002-0361-4994}\inst{\ref{inst:0045}}
\and S.T.~Hodgkin\orcit{0000-0002-5470-3962}\inst{\ref{inst:0033}}
\and S.~Jamal\orcit{0000-0002-3929-6668}\inst{\ref{inst:0087}}
\and G.~Jevardat de Fombelle\orcit{0000-0001-6166-8221}\inst{\ref{inst:0006}}
\and S.~Jordan\orcit{0000-0001-6316-6831}\inst{\ref{inst:0069}}
\and A.~Krone-Martins\orcit{0000-0002-2308-6623}\inst{\ref{inst:0169},\ref{inst:0170}}
\and A.C.~Lanzafame\orcit{0000-0002-2697-3607}\inst{\ref{inst:0171},\ref{inst:0172}}
\and A.~Lobel\orcit{0000-0001-5030-019X}\inst{\ref{inst:0042}}
\and W.~L\"{o}ffler\orcit{0009-0003-1319-5601}\inst{\ref{inst:0069}}
\and A.~Lorca\orcit{0000-0002-7985-250X}\inst{\ref{inst:0175}}
\and O.~Marchal\orcit{0000-0001-7461-8928}\inst{\ref{inst:0044}}
\and P.M.~Marrese\orcit{0000-0002-8162-3810}\inst{\ref{inst:0111},\ref{inst:0178}}
\and A.~Moitinho\orcit{0000-0003-0822-5995}\inst{\ref{inst:0179},\ref{inst:0180}}
\and K.~Muinonen\orcit{0000-0001-8058-2642}\inst{\ref{inst:0181},\ref{inst:0182}}
\and M.~Nu\~{n}ez Campos\inst{\ref{inst:0175}}
\and I.~Oreshina-Slezak\inst{\ref{inst:0034}}
\and P.~Osborne\orcit{0000-0003-4482-3538}\inst{\ref{inst:0033}}
\and E.~Pancino\orcit{0000-0003-0788-5879}\inst{\ref{inst:0078}}
\and T.~Pauwels\inst{\ref{inst:0042}}
\and A.~Recio-Blanco\orcit{0000-0002-6550-7377}\inst{\ref{inst:0034}}
\and M.~Riello\orcit{0000-0002-3134-0935}\inst{\ref{inst:0033}}
\and A.C.~Robin\orcit{0000-0001-8654-9499}\inst{\ref{inst:0190}}
\and T.~Roegiers\orcit{0000-0002-1231-4440}\inst{\ref{inst:0191}}
\and L.M.~Sarro\orcit{0000-0002-5622-5191}\inst{\ref{inst:0192}}
\and C.~Siopis\orcit{0000-0002-6267-2924}\inst{\ref{inst:0193},\ref{inst:0194}}
\and M.~Smith\inst{\ref{inst:0090}}
\and A.~Sozzetti\orcit{0000-0002-7504-365X}\inst{\ref{inst:0010}}
\and E.~Utrilla\inst{\ref{inst:0197}}
\and K.~Weingrill\orcit{0000-0002-8163-2493}\inst{\ref{inst:0198}}
\and H.~Zhao\orcit{0000-0003-2645-6869}\inst{\ref{inst:0199}}
\and U.~Abbas\orcit{0000-0002-5076-766X}\inst{\ref{inst:0010}}
\and P.~\'{A}brah\'{a}m\orcit{0000-0001-6015-646X}\inst{\ref{inst:0201},\ref{inst:0009}}
\and A.~Abreu Aramburu\orcit{0000-0003-3959-0856}\inst{\ref{inst:0203}}
\and S.~Ahmed\orcit{0000-0001-8304-5586}\inst{\ref{inst:0033}}
\and V.S.~Akhmetov\orcit{0000-0001-8824-9385}\inst{\ref{inst:0010},\ref{inst:0206},\ref{inst:0207}}
\and B.~Alessi\orcit{0000-0003-3900-0254}\inst{\ref{inst:0179}}
\and D.~Almeida\orcit{0009-0007-7230-1434}\inst{\ref{inst:0179},\ref{inst:0180},\ref{inst:0211}}
\and G.~Altavilla\orcit{0000-0002-9934-1352}\inst{\ref{inst:0111},\ref{inst:0178}}
\and M.A.~\'{A}lvarez\orcit{0000-0002-6786-2620}\inst{\ref{inst:0155},\ref{inst:0156}}
\and F.~Anders\orcit{0000-0003-4524-9363}\inst{\ref{inst:0014},\ref{inst:0015},\ref{inst:0016}}
\and E.~Anglada Varela\orcit{0000-0001-7563-0689}\inst{\ref{inst:0175}}
\and S.~Baig\orcit{0009-0004-8992-680X}\inst{\ref{inst:0220}}
\and D.~Baines\orcit{0000-0002-6923-3756}\inst{\ref{inst:0045}}
\and S.G.~Baker\orcit{0000-0002-6436-1257}\inst{\ref{inst:0090}}
\and L.~Balaguer-N\'{u}\~{n}ez\orcit{0000-0001-9789-7069}\inst{\ref{inst:0016},\ref{inst:0014},\ref{inst:0015}}
\and Z.~Balog\orcit{0000-0003-1748-2926}\inst{\ref{inst:0069}}
\and C.~Barache\inst{\ref{inst:0133}}
\and A.~Barbieri\orcit{0009-0004-8303-0076}\inst{\ref{inst:0004},\ref{inst:0005},\ref{inst:0006}}
\and M.A.~Barstow\orcit{0000-0002-7116-3259}\inst{\ref{inst:0013}}
\and S.~Bartolom\'{e}\orcit{0000-0002-6290-6030}\inst{\ref{inst:0101},\ref{inst:0014},\ref{inst:0016}}
\and D.~Bashi\orcit{0000-0002-9035-2645}\inst{\ref{inst:0235},\ref{inst:0236},\ref{inst:0033}}
\and J.-L.~Bassilana\inst{\ref{inst:0238}}
\and N.~Baudeau\orcit{0009-0002-9116-3296}\inst{\ref{inst:0239}}
\and U.~Becciani\orcit{0000-0002-4389-8688}\inst{\ref{inst:0171}}
\and W.~Beordo\orcit{0000-0002-5094-1306}\inst{\ref{inst:0010},\ref{inst:0242}}
\and M.~Bernet\orcit{0000-0001-7503-1010}\inst{\ref{inst:0014},\ref{inst:0015},\ref{inst:0016}}
\and C.~Bertolotto\inst{\ref{inst:0117}}
\and S.~Bertone\orcit{0000-0001-9885-8440}\inst{\ref{inst:0010},\ref{inst:0248}}
\and L.~Bianchi\orcit{0000-0002-7999-4372}\inst{\ref{inst:0249}}
\and A.~Binnenfeld\orcit{0000-0002-9319-3838}\inst{\ref{inst:0250}}
\and J.~Bland-Hawthorn\orcit{0000-0001-7516-4016}\inst{\ref{inst:0251}}
\and T.~Boch\orcit{0000-0001-5818-2781}\inst{\ref{inst:0044}}
\and C.~Boeche\inst{\ref{inst:0005}}
\and F.~Boix Duran\orcit{0009-0000-6092-1256}\inst{\ref{inst:0016},\ref{inst:0014},\ref{inst:0015}}
\and A.~Bombrun\inst{\ref{inst:0257}}
\and D.~Bossini\orcit{0000-0002-9480-8400}\inst{\ref{inst:0004},\ref{inst:0005}}
\and S.~Bouquillon\inst{\ref{inst:0133}}
\and J.~Braine\orcit{0000-0003-1740-1284}\inst{\ref{inst:0070}}
\and L.~Bramante\inst{\ref{inst:0117}}
\and E.~Breedt\orcit{0000-0001-6180-3438}\inst{\ref{inst:0033}}
\and N.~Brouillet\orcit{0000-0002-3274-7024}\inst{\ref{inst:0070}}
\and B.~Bucciarelli\orcit{0000-0002-5303-0268}\inst{\ref{inst:0010},\ref{inst:0242}}
\and A.G.~Butkevich\orcit{0000-0002-4098-3588}\inst{\ref{inst:0010}}
\and R.~Buzzi\orcit{0000-0001-9389-5701}\inst{\ref{inst:0010}}
\and I.~Caballero\orcit{0000-0001-7675-7956}\inst{\ref{inst:0269}}
\and D.~Cabezas\inst{\ref{inst:0146}}
\and E.~Caffau\orcit{0000-0001-6011-6134}\inst{\ref{inst:0031}}
\and R.~Cancelliere\orcit{0000-0002-9120-3799}\inst{\ref{inst:0272}}
\and T.~Cantat-Gaudin\orcit{0000-0001-8726-2588}\inst{\ref{inst:0087}}
\and C.~Cantero Mitjans\orcit{0000-0003-2073-782X}\inst{\ref{inst:0006}}
\and D.~Capilla Guilarte\inst{\ref{inst:0033}}
\and R.~Carballo\orcit{0000-0001-7412-2498}\inst{\ref{inst:0276}}
\and M.I.~Carnerero\orcit{0000-0001-5843-5515}\inst{\ref{inst:0010}}
\and L.~Casamiquela\orcit{0000-0001-5238-8674}\inst{\ref{inst:0031}}
\and A.R.~Casey\orcit{0000-0003-0174-0564}\inst{\ref{inst:0279},\ref{inst:0280}}
\and M.~Castellani\orcit{0000-0002-7650-7428}\inst{\ref{inst:0111}}
\and A.~Castro-Ginard\orcit{0000-0002-9419-3725}\inst{\ref{inst:0015},\ref{inst:0014},\ref{inst:0016}}
\and V.~Cesare\orcit{0000-0003-1119-4237}\inst{\ref{inst:0285}}
\and S.~Chamarthi\inst{\ref{inst:0033}}
\and P.~Charlot\orcit{0000-0002-9142-716X}\inst{\ref{inst:0070}}
\and C.~Chaudet\orcit{0000-0003-2535-0202}\inst{\ref{inst:0032}}
\and A.~Chiavassa\orcit{0000-0003-3891-7554}\inst{\ref{inst:0034}}
\and D.~Chosson\orcit{0009-0009-2092-5514}\inst{\ref{inst:0030},\ref{inst:0031}}
\and M.~Chritin\inst{\ref{inst:0006}}
\and W.J.~Cooper\orcit{0000-0003-3501-8967}\inst{\ref{inst:0220},\ref{inst:0010}}
\and T.~Cornez\inst{\ref{inst:0238}}
\and A.~Couanon\inst{\ref{inst:0238}}
\and S.~Cowell\inst{\ref{inst:0033}}
\and N.~Cristi-Cambiaso\orcit{0009-0005-2053-1671}\inst{\ref{inst:0034},\ref{inst:0299}}
\and M.~Crosta\orcit{0000-0003-4369-3786}\inst{\ref{inst:0010},\ref{inst:0301}}
\and C.~Crowley\orcit{0000-0002-9391-9360}\inst{\ref{inst:0302}}
\and C.~Dafonte\orcit{0000-0003-4693-7555}\inst{\ref{inst:0155},\ref{inst:0156}}
\and M.~Dal Ponte\orcit{0000-0003-1056-2747}\inst{\ref{inst:0005}}
\and M.~David\orcit{0000-0002-4172-3112}\inst{\ref{inst:0306}}
\and P.~de Laverny\orcit{0000-0002-2817-4104}\inst{\ref{inst:0034}}
\and R.~De March\orcit{0000-0003-0567-842X}\inst{\ref{inst:0117}}
\and G.~De Somma\orcit{0000-0002-5819-3461}\inst{\ref{inst:0003},\ref{inst:0310}}
\and R.~de Souza\orcit{0009-0007-7669-0254}\inst{\ref{inst:0311}}
\and A.~de Torres\inst{\ref{inst:0302}}
\and E.F.~del Peloso\inst{\ref{inst:0069}}
\and M.~Delbo\orcit{0000-0002-8963-2404}\inst{\ref{inst:0034}}
\and A.~Delgado\inst{\ref{inst:0154}}
\and J.-B.~Delisle\orcit{0000-0001-5844-9888}\inst{\ref{inst:0006}}
\and L.~Denglos\inst{\ref{inst:0068}}
\and T.E.~Dharmawardena\orcit{0000-0002-9583-5216}\inst{\ref{inst:0087},\ref{inst:0280},\ref{inst:0279}}
\and F.~Di Giacomo\orcit{0000-0002-9180-1019}\inst{\ref{inst:0005}}
\and C.~Diener\inst{\ref{inst:0033},\ref{inst:0323}}
\and E.~Distefano\orcit{0000-0002-2448-2513}\inst{\ref{inst:0171}}
\and C.~Dolding\orcit{0009-0003-7199-6108}\inst{\ref{inst:0090}}
\and I.~Dolgakov\orcit{0009-0009-8144-3789}\inst{\ref{inst:0074}}
\and K.~Dsilva\orcit{0000-0002-1476-9772}\inst{\ref{inst:0193},\ref{inst:0194}}
\and K.~El-Badry\orcit{0000-0002-6871-1752}\inst{\ref{inst:0329},\ref{inst:0087}}
\and H.~Enke\orcit{0000-0002-2366-8316}\inst{\ref{inst:0198}}
\and J.J.~Escribano\inst{\ref{inst:0083}}
\and P.~Esquej\inst{\ref{inst:0154}}
\and M.~Fabrizio\orcit{0000-0001-5829-111X}\inst{\ref{inst:0111},\ref{inst:0178}}
\and S.~Faes\orcit{0009-0005-3013-7774}\inst{\ref{inst:0030}}
\and S.~Faigler\orcit{0000-0002-8368-5724}\inst{\ref{inst:0337}}
\and M.~Fatovi\'{c}\orcit{0000-0003-1911-4326}\inst{\ref{inst:0338},\ref{inst:0057},\ref{inst:0003}}
\and G.~Fedorets\orcit{0000-0002-8418-4809}\inst{\ref{inst:0341}}
\and A.~Fernandez Centeno\inst{\ref{inst:0146}}
\and J.~Fern\'{a}ndez-Hern\'{a}ndez\inst{\ref{inst:0154}}
\and P.~Fernique\orcit{0000-0002-3304-2923}\inst{\ref{inst:0044}}
\and A.~Fienga\orcit{0000-0002-4755-7637}\inst{\ref{inst:0345},\ref{inst:0346}}
\and F.~Figueras\orcit{0000-0002-3393-0007}\inst{\ref{inst:0014},\ref{inst:0015},\ref{inst:0016}}
\and L.~Filipello\orcit{0009-0004-1059-5316}\inst{\ref{inst:0010},\ref{inst:0242}}
\and C.~Fouron\inst{\ref{inst:0239}}
\and M.~Gai\orcit{0000-0001-9008-134X}\inst{\ref{inst:0010}}
\and N.~Gaillard\orcit{0009-0007-9914-4109}\inst{\ref{inst:0045},\ref{inst:0355}}
\and M.~Galinier\orcit{0000-0001-7920-0133}\inst{\ref{inst:0356}}
\and A.~Garcia-Serrano\orcit{0009-0001-7124-2766}\inst{\ref{inst:0016},\ref{inst:0014},\ref{inst:0015}}
\and E.~Gerlach\orcit{0000-0002-9533-2168}\inst{\ref{inst:0074}}
\and R.~Geyer\orcit{0000-0001-6967-8707}\inst{\ref{inst:0074}}
\and P.~Giacobbe\orcit{0000-0001-7034-7024}\inst{\ref{inst:0010}}
\and G.~Gilmore\orcit{0000-0003-4632-0213}\inst{\ref{inst:0033},\ref{inst:0364}}
\and S.~Girona\orcit{0000-0002-1975-1918}\inst{\ref{inst:0365}}
\and G.~Giuffrida\orcit{0000-0002-8979-4614}\inst{\ref{inst:0111}}
\and A.~Gomboc\orcit{0000-0002-0908-914X}\inst{\ref{inst:0367}}
\and A.~Gomez\orcit{0000-0002-3796-3690}\inst{\ref{inst:0155}}
\and J.~Gonz\'{a}lez-N\'{u}\~{n}ez\orcit{0000-0001-5311-5555}\inst{\ref{inst:0146},\ref{inst:0370}}
\and E.~Gosset\inst{\ref{inst:0148}}
\and M.~Granvik\orcit{0000-0002-5624-1888}\inst{\ref{inst:0181},\ref{inst:0373}}
\and V.~Gregori Barrera\inst{\ref{inst:0016},\ref{inst:0014},\ref{inst:0015}}
\and B.~Grieger\orcit{0000-0002-9420-4295}\inst{\ref{inst:0175}}
\and R.~Guerra\orcit{0000-0002-9850-8982}\inst{\ref{inst:0045}}
\and R.~Guti\'{e}rrez-S\'{a}nchez\orcit{0009-0003-1500-4733}\inst{\ref{inst:0379}}
\and S.~Harnqvist\orcit{0000-0002-6315-5531}\inst{\ref{inst:0150}}
\and M.~Haywood\orcit{0000-0003-0434-0400}\inst{\ref{inst:0031}}
\and S.L.~Hidalgo\orcit{0000-0002-0002-9298}\inst{\ref{inst:0382},\ref{inst:0383}}
\and T.~Hilger\orcit{0000-0003-1646-0063}\inst{\ref{inst:0074}}
\and D.~Hobbs\orcit{0000-0002-2696-1366}\inst{\ref{inst:0041}}
\and C.~Hottier\orcit{0000-0002-3498-3944}\inst{\ref{inst:0030}}
\and H.E.~Huckle\inst{\ref{inst:0090}}
\and J.~Hurtado Moreno\inst{\ref{inst:0101},\ref{inst:0014},\ref{inst:0016}}
\and M.~Illingworth\inst{\ref{inst:0150}}
\and A.~Jorissen\orcit{0000-0002-1883-4578}\inst{\ref{inst:0193},\ref{inst:0194}}
\and J.~Juaristi Campillo\inst{\ref{inst:0069}}
\and T.~Juhasz\inst{\ref{inst:0201}}
\and Z.~Kaczmarek\orcit{0009-0007-4089-5012}\inst{\ref{inst:0069}}
\and I.N.~Kallimanis\orcit{0009-0003-9842-7087}\inst{\ref{inst:0005},\ref{inst:0004}}
\and S.~Khanna\orcit{0000-0002-2604-4277}\inst{\ref{inst:0010}}
\and G.~Kordopatis\orcit{0000-0002-9035-3920}\inst{\ref{inst:0034}}
\and A.J.~Korn\orcit{0000-0002-3881-6756}\inst{\ref{inst:0113}}
\and \'{A}.~K\'{o}sp\'{a}l\orcit{0000-0001-7157-6275}\inst{\ref{inst:0201}}
\and Z.~Kostrzewa-Rutkowska\inst{\ref{inst:0060},\ref{inst:0157}}
\and K.~Kruszy\'{n}ska\orcit{0000-0002-2729-5369}\inst{\ref{inst:0405},\ref{inst:0406}}
\and V.~Lainey\orcit{0000-0003-1618-4281}\inst{\ref{inst:0133}}
\and S.~Lambert\orcit{0000-0001-6759-5502}\inst{\ref{inst:0408}}
\and A.F.~Lanza\orcit{0000-0001-5928-7251}\inst{\ref{inst:0171}}
\and C. F. P.~Laporte\inst{\ref{inst:0031},\ref{inst:0411}}
\and A.~Latorre\inst{\ref{inst:0014}}
\and J.-F.~Le Campion\inst{\ref{inst:0070}}
\and Y.~Lebreton\orcit{0000-0002-4834-2144}\inst{\ref{inst:0031},\ref{inst:0415}}
\and N.~Leclerc\orcit{0009-0001-5569-6098}\inst{\ref{inst:0030},\ref{inst:0031}}
\and I.~Lecoeur-Taibi\orcit{0000-0003-0029-8575}\inst{\ref{inst:0032}}
\and G.~Lecoutre\inst{\ref{inst:0190}}
\and S.~Liao\orcit{0000-0002-9346-0211}\inst{\ref{inst:0019},\ref{inst:0010},\ref{inst:0422}}
\and L.~Liberato\orcit{0000-0003-3433-6269}\inst{\ref{inst:0034}}
\and E.~Licata\orcit{0000-0002-5203-0135}\inst{\ref{inst:0010}}
\and T.A.~Lister\orcit{0000-0002-3818-7769}\inst{\ref{inst:0405}}
\and Z.~Liu\orcit{0009-0004-6815-5794}\inst{\ref{inst:0133}}
\and J.~L\'{o}pez-Miralles\orcit{0000-0002-6187-2713}\inst{\ref{inst:0269}}
\and C.~Loup\inst{\ref{inst:0044}}
\and M.~Madar\'{a}sz\orcit{0009-0005-4037-5506}\inst{\ref{inst:0201},\ref{inst:0430}}
\and L.~Mahy\orcit{0000-0003-0688-7987}\inst{\ref{inst:0042}}
\and K.~Makan\orcit{0000-0003-3157-1191}\inst{\ref{inst:0198}}
\and H.~Manche\inst{\ref{inst:0133}}
\and R.~Manick\orcit{0000-0001-7633-7038}\inst{\ref{inst:0030}}
\and R.G.~Mann\orcit{0000-0002-0194-325X}\inst{\ref{inst:0150}}
\and M.~Manteiga\orcit{0000-0002-7711-5581}\inst{\ref{inst:0155},\ref{inst:0156}}
\and C.P.~Marcellino\orcit{0009-0004-1508-1218}\inst{\ref{inst:0171}}
\and J.M.~Marchant\orcit{0000-0002-3678-3145}\inst{\ref{inst:0439}}
\and D.~Mar\'{i}n Pina\orcit{0000-0001-6482-1842}\inst{\ref{inst:0014},\ref{inst:0016},\ref{inst:0442}}
\and S.~Marinoni\orcit{0000-0001-7990-6849}\inst{\ref{inst:0111},\ref{inst:0178}}
\and D.J.~Marshall\orcit{0000-0003-3956-3524}\inst{\ref{inst:0445}}
\and J.~Mart\'{i}n Lozano\orcit{0009-0001-2435-6680}\inst{\ref{inst:0146}}
\and L.~Martin Polo\inst{\ref{inst:0146}}
\and J.M.~Mart\'{i}n-Fleitas\orcit{0000-0002-8594-569X}\inst{\ref{inst:0175}}
\and G.~Marton\orcit{0000-0002-1326-1686}\inst{\ref{inst:0201}}
\and C.~Mas\inst{\ref{inst:0006}}
\and D.~Mascarenhas\orcit{0000-0003-1574-4304}\inst{\ref{inst:0238}}
\and A.~Masip\orcit{0000-0003-1419-0020}\inst{\ref{inst:0101},\ref{inst:0014},\ref{inst:0016}}
\and S.~Massalkhi\orcit{0000-0002-7387-9787}\inst{\ref{inst:0455}}
\and T.~Mazeh\orcit{0000-0002-3569-3391}\inst{\ref{inst:0337}}
\and J.~Meichsner\orcit{0000-0002-9900-7864}\inst{\ref{inst:0074}}
\and J.~Merc\orcit{0000-0001-6355-2468}\inst{\ref{inst:0458},\ref{inst:0382}}
\and S.~Messina\orcit{0000-0002-2851-2468}\inst{\ref{inst:0171}}
\and Sz.~M\'{e}sz\'{a}ros\orcit{0000-0001-8237-5209}\inst{\ref{inst:0201},\ref{inst:0462}}
\and N.R.~Millar\inst{\ref{inst:0033}}
\and A.~Mints\orcit{0000-0002-8440-1455}\inst{\ref{inst:0198}}
\and D.~Mohamed\inst{\ref{inst:0465}}
\and A.~Mohandasan\orcit{0000-0001-5182-0330}\inst{\ref{inst:0190}}
\and D.~Molina\orcit{0000-0003-4814-0275}\inst{\ref{inst:0015},\ref{inst:0014},\ref{inst:0016}}
\and L.~Moln\'{a}r\orcit{0000-0002-8159-1599}\inst{\ref{inst:0201},\ref{inst:0471}}
\and G.~Monari\orcit{0000-0002-6863-0661}\inst{\ref{inst:0044}}
\and M.~Mongui\'{o}\orcit{0000-0002-4519-6700}\inst{\ref{inst:0014},\ref{inst:0474}}
\and A.~Montero\inst{\ref{inst:0146}}
\and S.~Moreira\orcit{0009-0008-5421-9979}\inst{\ref{inst:0179},\ref{inst:0180}}
\and D.~Morris\orcit{0000-0002-1952-6251}\inst{\ref{inst:0150}}
\and R.~Mudimadugula\inst{\ref{inst:0198}}
\and C.~Murphy\inst{\ref{inst:0045}}
\and I.~Musella\orcit{0000-0001-5909-6615}\inst{\ref{inst:0003}}
\and Z.~Nagy\orcit{0000-0002-3632-1194}\inst{\ref{inst:0201}}
\and N.~Nardetto\orcit{0000-0002-7399-0231}\inst{\ref{inst:0034}}
\and C.~Navarrete\orcit{0000-0002-4777-9934}\inst{\ref{inst:0034},\ref{inst:0485}}
\and B.~O'Brien\orcit{0009-0004-2026-9952}\inst{\ref{inst:0150}}
\and A.~Ogden\inst{\ref{inst:0033}}
\and J.~Oliveira\inst{\ref{inst:0269}}
\and C.~Ordenovic\inst{\ref{inst:0034}}
\and O.~Orenstein\orcit{0009-0008-5052-6226}\inst{\ref{inst:0337},\ref{inst:0491}}
\and I.~Ortiz de Landaluce\orcit{0000-0003-4899-1184}\inst{\ref{inst:0083}}
\and C.~Pagani\orcit{0000-0001-5477-4720}\inst{\ref{inst:0013}}
\and I.~Pagano\orcit{0000-0001-9573-4928}\inst{\ref{inst:0171}}
\and J.~Palacios Calatayud\inst{\ref{inst:0146}}
\and P.A.~Palicio\orcit{0000-0002-7432-8709}\inst{\ref{inst:0034},\ref{inst:0382},\ref{inst:0383}}
\and L.~Pallas-Quintela\orcit{0000-0001-9296-3100}\inst{\ref{inst:0155},\ref{inst:0156}}
\and M.~Pawlak\orcit{0000-0002-5632-9433}\inst{\ref{inst:0041}}
\and S.~Payne-Wardenaar\inst{\ref{inst:0069}}
\and S.~Pearson\inst{\ref{inst:0060}}
\and A.~Penttil\"{a}\orcit{0000-0001-7403-1721}\inst{\ref{inst:0181}}
\and X.~P\'{e}rez-Couto\orcit{0000-0001-5797-252X}\inst{\ref{inst:0155},\ref{inst:0156}}
\and S.~Perina\orcit{0000-0001-6189-3883}\inst{\ref{inst:0010}}
\and J.~Phillips\inst{\ref{inst:0033}}
\and M.~Pinamonti\orcit{0000-0002-4445-1845}\inst{\ref{inst:0010}}
\and F.-X.~Pineau\orcit{0000-0002-2335-4499}\inst{\ref{inst:0044}}
\and E.~Plachy\orcit{0000-0002-5481-3352}\inst{\ref{inst:0201}}
\and G.~Plum\inst{\ref{inst:0512}}
\and E.~Poggio\orcit{0000-0003-3793-8505}\inst{\ref{inst:0010}}
\and A.~Polidoro\inst{\ref{inst:0238}}
\and D.~Pourbaix$^\dagger$\orcit{0000-0002-3020-1837}\inst{\ref{inst:0193},\ref{inst:0516}}
\and A.~Pr\v{s}a\orcit{0000-0002-1913-0281}\inst{\ref{inst:0517}}
\and L.~Pulone\orcit{0000-0002-5285-998X}\inst{\ref{inst:0111}}
\and M.~Rainer\orcit{0000-0002-8786-2572}\inst{\ref{inst:0519}}
\and C.M.~Raiteri\orcit{0000-0003-1784-2784}\inst{\ref{inst:0010}}
\and P.~Ramos\orcit{0000-0002-5080-7027}\inst{\ref{inst:0521},\ref{inst:0014},\ref{inst:0016}}
\and M.~Ramos-Lerate\orcit{0009-0005-4677-8031}\inst{\ref{inst:0083}}
\and M.~Ratajczak\orcit{0000-0002-3218-2684}\inst{\ref{inst:0406}}
\and C.~Reyl\'{e}\orcit{0000-0003-2258-2403}\inst{\ref{inst:0190}}
\and C.~Rios Diaz\inst{\ref{inst:0154}}
\and A.~Riva\orcit{0000-0002-6928-8589}\inst{\ref{inst:0010}}
\and H.-W.~Rix\orcit{0000-0003-4996-9069}\inst{\ref{inst:0087}}
\and G.~Rixon\orcit{0000-0003-4399-6568}\inst{\ref{inst:0033}}
\and N.~Robichon\orcit{0000-0003-4545-7517}\inst{\ref{inst:0031}}
\and C.~Robin\inst{\ref{inst:0238}}
\and N.~Rowell\orcit{0000-0003-3809-1895}\inst{\ref{inst:0150}}
\and D.~Ruz Mieres\orcit{0000-0002-9455-157X}\inst{\ref{inst:0033}}
\and K.A.~Rybicki\orcit{0000-0002-9326-9329}\inst{\ref{inst:0406}}
\and G.~Sadowski\orcit{0000-0002-3411-1003}\inst{\ref{inst:0193},\ref{inst:0194}}
\and A.~S\'{a}ez N\'{u}\~{n}ez\orcit{0009-0001-6078-0868}\inst{\ref{inst:0016},\ref{inst:0014},\ref{inst:0015}}
\and A.~Sagrist\`{a} Sell\'{e}s\orcit{0000-0001-6191-2028}\inst{\ref{inst:0069}}
\and L.~Sairam\orcit{0000-0001-8102-3033}\inst{\ref{inst:0033}}
\and J.~Saiz Santos\inst{\ref{inst:0154}}
\and V.~Sanchez Gimenez\orcit{0000-0003-1797-3557}\inst{\ref{inst:0016},\ref{inst:0014},\ref{inst:0015}}
\and N.~Sanna\orcit{0000-0001-9275-9492}\inst{\ref{inst:0078}}
\and T.~Santana-Ros\orcit{0000-0002-0143-9440}\inst{\ref{inst:0548},\ref{inst:0014}}
\and M.~Sarasso\orcit{0000-0001-5121-0727}\inst{\ref{inst:0010}}
\and M.~Sch\"{o}lch\orcit{0009-0001-3227-2145}\inst{\ref{inst:0014},\ref{inst:0015},\ref{inst:0016}}
\and M.~Schultheis\orcit{0000-0002-6590-1657}\inst{\ref{inst:0034}}
\and E.~Sciacca\orcit{0000-0002-5574-2787}\inst{\ref{inst:0171}}
\and D.~S\'{e}gransan\orcit{0000-0003-2355-8034}\inst{\ref{inst:0006}}
\and E.~Serpell\orcit{0009-0005-2537-1793}\inst{\ref{inst:0557}}
\and S.~Shahaf\orcit{0000-0001-9298-8068}\inst{\ref{inst:0558}}
\and A.~Siebert\orcit{0000-0001-8059-2840}\inst{\ref{inst:0044},\ref{inst:0560}}
\and L.~Siltala\orcit{0000-0002-6938-794X}\inst{\ref{inst:0181},\ref{inst:0562}}
\and E.~Slezak\inst{\ref{inst:0034}}
\and R.L.~Smart\orcit{0000-0002-4424-4766}\inst{\ref{inst:0010},\ref{inst:0220}}
\and O.N.~Snaith\orcit{0000-0003-1414-1296}\inst{\ref{inst:0512},\ref{inst:0567},\ref{inst:0568}}
\and E.~Solano\orcit{0000-0003-1885-5130}\inst{\ref{inst:0379}}
\and T.~Soler-Terricabras\orcit{0009-0004-1989-9754}\inst{\ref{inst:0014},\ref{inst:0015},\ref{inst:0016}}
\and F.~Solitro\inst{\ref{inst:0117}}
\and D.~Souami\orcit{0000-0003-4058-0815}\inst{\ref{inst:0031},\ref{inst:0575}}
\and F.~Spoto\orcit{0000-0001-7319-5847}\inst{\ref{inst:0576}}
\and L.A.~Squillante\orcit{0009-0007-6460-9279}\inst{\ref{inst:0117}}
\and I.A.~Steele\orcit{0000-0001-8397-5759}\inst{\ref{inst:0439}}
\and H.~Steidelm\"{u}ller\inst{\ref{inst:0074}}
\and M.~Stuhlinger\inst{\ref{inst:0146}}
\and L.~Szabados\orcit{0000-0002-2046-4131}\inst{\ref{inst:0201}}
\and M.~Szil\'{a}gyi\orcit{0000-0002-3648-433X}\inst{\ref{inst:0201}}
\and F.~Taris\inst{\ref{inst:0133}}
\and M.B.~Taylor\orcit{0000-0002-4209-1479}\inst{\ref{inst:0584}}
\and R.~Teixeira\orcit{0000-0002-6806-6626}\inst{\ref{inst:0311}}
\and T.~Tepper-Garcia\orcit{0000-0002-1081-883X}\inst{\ref{inst:0251}}
\and W.~Thuillot\orcit{0000-0002-5203-6932}\inst{\ref{inst:0133}}
\and L.~Tolomei\orcit{0000-0002-3541-3230}\inst{\ref{inst:0117}}
\and N.~Tonello\orcit{0000-0003-0550-1667}\inst{\ref{inst:0365}}
\and F.~Torra\orcit{0000-0002-8429-299X}\inst{\ref{inst:0154},\ref{inst:0014},\ref{inst:0016}}
\and G.~Torralba Elipe\orcit{0000-0001-8738-194X}\inst{\ref{inst:0155},\ref{inst:0594},\ref{inst:0156}}
\and M.~Tsantaki\orcit{0000-0002-0552-2313}\inst{\ref{inst:0078}}
\and C.~Turon\orcit{0000-0003-1236-5157}\inst{\ref{inst:0031}}
\and A.~Ulla\orcit{0000-0001-6424-5005}\inst{\ref{inst:0598},\ref{inst:0599}}
\and N.~Unger\orcit{0000-0003-3993-7127}\inst{\ref{inst:0006}}
\and M.~van Leeuwen\orcit{0000-0001-9698-2392}\inst{\ref{inst:0033}}
\and O.~Vanel\orcit{0000-0002-7898-0454}\inst{\ref{inst:0030},\ref{inst:0031}}
\and A.~Vecchiato\orcit{0000-0003-1399-5556}\inst{\ref{inst:0010}}
\and M.~Dirk\orcit{0009-0000-5181-7924}\inst{\ref{inst:0605},\ref{inst:0010}}
\and D.~Vicente\orcit{0000-0002-1584-1182}\inst{\ref{inst:0365}}
\and E.~Villar\orcit{0009-0004-9526-4224}\inst{\ref{inst:0157},\ref{inst:0014},\ref{inst:0016}}
\and S.~Voutsinas\inst{\ref{inst:0150}}
\and M.~Weiler\inst{\ref{inst:0016},\ref{inst:0014},\ref{inst:0015}}
\and M.~Wicker\orcit{0009-0006-7642-0943}\inst{\ref{inst:0406}}
\and \L{}.~Wyrzykowski\orcit{0000-0002-9658-6151}\inst{\ref{inst:0406},\ref{inst:0617}}
\and A.~Yoldas\inst{\ref{inst:0033}}
\and J.~Zorec\orcit{0000-0003-1257-6915}\inst{\ref{inst:0619}}
\and S.~Zucker\orcit{0000-0003-3173-3138}\inst{\ref{inst:0620},\ref{inst:0337}}
\and A.~\v{Z}upi\'{c}\orcit{0009-0002-0811-2931}\inst{\ref{inst:0155},\ref{inst:0156}}
}
\institute{ INAF - Osservatorio di Astrofisica e Scienza dello Spazio di Bologna, via Piero Gobetti 93/3, 40129 Bologna, Italy\label{inst:0001}
\and INAF - Osservatorio Astronomico di Capodimonte, Via Moiariello 16, 80131, Napoli, Italy\label{inst:0003}
\and Department of Physics and Astronomy G. Galilei, University of Padova, Vicolo dell'Osservatorio 3, 35122, Padova, Italy\label{inst:0004}
\and INAF - Osservatorio astronomico di Padova, Vicolo Osservatorio 5, 35122 Padova, Italy\label{inst:0005}
\and Department of Astronomy, University of Geneva, Chemin Pegasi 51, 1290 Versoix, Switzerland\label{inst:0006}
\and Institute of Astronomy, KU Leuven, Celestijnenlaan 200D, 3001 Leuven, Belgium\label{inst:0007}
\and University of Vienna, Department of Astrophysics, T\"{u}rkenschanzstra{\ss}e 17, A1180 Vienna, Austria\label{inst:0009}
\and INAF - Osservatorio Astrofisico di Torino, via Osservatorio 20, 10025 Pino Torinese (TO), Italy\label{inst:0010}
\and Kapteyn Astronomical Institute, University of Groningen, Landleven 12, 9747 AD Groningen, The Netherlands\label{inst:0012}
\and School of Physics and Astronomy, University of Leicester, University Road, Leicester LE1 7RH, United Kingdom\label{inst:0013}
\and Institut de Ci\`{e}ncies del Cosmos (ICCUB), Universitat  de  Barcelona  (UB), Mart\'{i} i  Franqu\`{e}s  1, 08028 Barcelona, Spain\label{inst:0014}
\and Departament de F\'{i}sica Qu\`{a}ntica i Astrof\'{i}sica (FQA), Universitat de Barcelona (UB), c. Mart\'{i} i Franqu\`{e}s 1, 08028 Barcelona, Spain\label{inst:0015}
\and Institut d'Estudis Espacials de Catalunya (IEEC), c. Esteve Terradas 1, 08860 Castelldefels (Barcelona), Spain\label{inst:0016}
\and Department of Physics and Astronomy, Johns Hopkins University, Baltimore, MD 21218, USA\label{inst:0017}
\and Shanghai Astronomical Observatory, Chinese Academy of Sciences, 80 Nandan Road, Shanghai 200030, People's Republic of China\label{inst:0019}
\and UNIDIA, Observatoire de Paris, Universit\'{e} PSL, CNRS, 5 Place Jules Janssen, 92190 Meudon, France\label{inst:0030}
\and LIRA, Observatoire de Paris, Universit\'{e} PSL, Sorbonne Universit\'{e}, Universit\'{e} Paris Cit\'{e}, CY Cergy Paris Universit\'{e}, CNRS, 5 Place Jules Janssen, 92190 Meudon, France\label{inst:0031}
\and Department of Astronomy, University of Geneva, Chemin d'Ecogia 16, 1290 Versoix, Switzerland\label{inst:0032}
\and Institute of Astronomy, University of Cambridge, Madingley Road, Cambridge CB3 0HA, United Kingdom\label{inst:0033}
\and Universit\'{e} C\^{o}te d'Azur, Observatoire de la C\^{o}te d'Azur, CNRS, Laboratoire Lagrange, Bd de l'Observatoire, CS 34229, 06304 Nice Cedex 4, France\label{inst:0034}
\and Millennium Institute of Astrophysics, Nuncio Monse\~{n}or Sotero Sanz 100, Of. 104, Providencia, Santiago, Chile\label{inst:0036}
\and Institut f\"ur Astrophysik und Geophysik, Georg-August-Universit\"at G\"ottingen, Friedrich-Hund-Platz 1, 37077 G\"ottingen, Germany\label{inst:0038}
\and French-Chilean Laboratory for Astronomy, IRL 3386, CNRS and U. de Chile, Casilla 36-D, Santiago, Chile\label{inst:0040}
\and Lund Observatory, Division of Astrophysics, Department of Physics, Lund University, Box 118, 22100 Lund, Sweden\label{inst:0041}
\and Royal Observatory of Belgium, Ringlaan 3, 1180 Brussels, Belgium\label{inst:0042}
\and Universidad Andres Bello, Facultad de Ciencias Exactas, Departamento de Ciencias F\'{\i}sicas - Instituto de Astrof\'{\i}sica, Fernandez Concha 700, Las Condes, Santiago, Chile\label{inst:0043}
\and Universit\'{e} de Strasbourg, CNRS, Observatoire astronomique de Strasbourg, UMR 7550,  11 rue de l'Universit\'{e}, 67000 Strasbourg, France\label{inst:0044}
\and European Space Agency (ESA), European Space Astronomy Centre (ESAC), Camino bajo del Castillo, s/n, 28692 Villanueva de la Ca\~{n}ada, 28692 Madrid, Spain\label{inst:0045}
\and Ru{\dj}er Bo\v{s}kovi\'{c} Institute, Bijeni\v{c}ka cesta 54, 10000 Zagreb, Croatia\label{inst:0057}
\and Leiden Observatory, Leiden University, Einsteinweg 55, 2333 CC Leiden, The Netherlands\label{inst:0060}
\and European Space Agency (ESA), European Space Research and Technology Centre (ESTEC), Keplerlaan 1, 2201AZ Noordwijk, The Netherlands\label{inst:0063}
\and Department of Theoretical Physics and Astrophysics, Faculty of Science, Masaryk University, Kotl\'{a}\v{r}sk\'{a} 2, 611 37 Brno, Czechia\label{inst:0064}
\and Univ. Grenoble Alpes, CNRS, IPAG, 38000 Grenoble, France\label{inst:0066}
\and CNES Centre Spatial de Toulouse, 18 avenue Edouard Belin, 31401 Toulouse Cedex 9, France\label{inst:0068}
\and Astronomisches Rechen-Institut, Zentrum f\"{u}r Astronomie der Universit\"{a}t Heidelberg, M\"{o}nchhofstr. 12-14, 69120 Heidelberg, Germany\label{inst:0069}
\and Laboratoire d'astrophysique de Bordeaux, Univ. Bordeaux, CNRS, B18N, all{\'e}e Geoffroy Saint-Hilaire, 33615 Pessac, France\label{inst:0070}
\and Institut d'Estudis Catalans (IEC), c. del Carme 47, 08001 Barcelona, Spain\label{inst:0073}
\and Lohrmann Observatory, Technische Universit\"{a}t Dresden, Mommsenstra{\ss}e 13, 01062 Dresden, Germany\label{inst:0074}
\and INAF - Osservatorio Astrofisico di Arcetri, Largo Enrico Fermi 5, 50125 Firenze, Italy\label{inst:0078}
\and Nicolaus Copernicus Astronomical Center, Polish Academy of Sciences, ul. Bartycka 18, 00-716 Warsaw, Poland\label{inst:0079}
\and Telespazio UK S.L. for European Space Agency (ESA), European Space Astronomy Centre (ESAC), Camino bajo del Castillo, s/n, 28692 Villanueva de la Ca\~{n}ada, 28692 Madrid, Spain\label{inst:0083}
\and Department of Astrophysics/IMAPP, Radboud University, P.O.Box 9010, 6500 GL Nijmegen, The Netherlands\label{inst:0086}
\and Max Planck Institute for Astronomy, K\"{o}nigstuhl 17, 69117 Heidelberg, Germany\label{inst:0087}
\and Mullard Space Science Laboratory, University College London, Holmbury St Mary, Dorking, Surrey RH5 6NT, United Kingdom\label{inst:0090}
\and European Space Agency (ESA, retired), European Space Research and Technology Centre (ESTEC), Keplerlaan 1, 2201AZ Noordwijk, The Netherlands\label{inst:0093}
\and Deutsches Zentrum f\"{u}r Astrophysik, Postplatz 1, 02826 G\"{o}rlitz, Germany\label{inst:0100}
\and DAPCOM Data Services, Vilabella, 5-7, 08500 Vic, Barcelona, Spain\label{inst:0101}
\and INAF - Osservatorio Astronomico di Roma, Via Frascati 33, 00078 Monte Porzio Catone (Roma), Italy\label{inst:0111}
\and Observational Astrophysics, Division of Astronomy and Space Physics, Department of Physics and Astronomy, Uppsala University, Box 524, 751 20 Uppsala, Sweden\label{inst:0113}
\and ALTEC S.p.a, Corso Marche, 79,10146 Torino, Italy\label{inst:0117}
\and Sednai S\`{a}rl, Geneva, Switzerland\label{inst:0118}
\and Gaia DPAC Project Office, ESAC, Camino bajo del Castillo, s/n, Urbanizaci\'{o}n Villafranca del Castillo, Villanueva de la Ca\~{n}ada, 28692 Madrid, Spain\label{inst:0126}
\and LTE, Observatoire de Paris, Universit\'{e} PSL, Sorbonne Universit\'{e}, Universit\'{e} de Lille, LNE, CNRS, 61 avenue de l'Observatoire, Paris, 75014, France\label{inst:0133}
\and Serco Gesti\'{o}n de Negocios for European Space Agency (ESA), European Space Astronomy Centre (ESAC), Camino bajo del Castillo, s/n, 28692 Villanueva de la Ca\~{n}ada, 28692 Madrid, Spain\label{inst:0146}
\and CRAAG - Centre de Recherche en Astronomie, Astrophysique et G\'{e}ophysique, Route de l'Observatoire Bp 63 Bouzareah 16340 Algiers, Algeria\label{inst:0147}
\and Institut d'Astrophysique et de G\'{e}ophysique, Universit\'{e} de Li\`{e}ge, 19c, All\'{e}e du 6 Ao\^{u}t, B-4000 Li\`{e}ge, Belgium\label{inst:0148}
\and Research Center in Applied Mathematics, CRMA. Sidi Abdellah Scientific and Technological Hub, Algeria\label{inst:0149}
\and Institute for Astronomy, University of Edinburgh, Royal Observatory, Blackford Hill, Edinburgh EH9 3HJ, United Kingdom\label{inst:0150}
\and Starion for European Space Agency (ESA), European Space Astronomy Centre (ESAC), Camino bajo del Castillo, s/n, 28692 Villanueva de la Ca\~{n}ada, 28692 Madrid, Spain\label{inst:0154}
\and Universidade da Coru\~{n}a (UDC), Department of Computer Science and Information Technologies, Campus de Elvi\~{n}a s/n, 15071, A Coru\~{n}a, Galicia, Spain\label{inst:0155}
\and CIGUS CITIC, Centre for Information and Communications Technologies Research, Universidade da Coru\~{n}a, Campus de Elvi\~{n}a s/n, 15071 A Coru\~{n}a, Galicia, Spain\label{inst:0156}
\and ATG Europe for European Space Agency (ESA), European Space Astronomy Centre (ESAC), Camino bajo del Castillo, s/n, 28692 Villanueva de la Ca\~{n}ada, 28692 Madrid, Spain\label{inst:0157}
\and Department of Physics, Section of Astrophysics, Astronomy and Mechanics, National and Kapodistrian University of Athens, University Campus Zografos, GR 15784, Athens, Greece\label{inst:0163}
\and Donald Bren School of Information and Computer Sciences, University of California, Irvine, CA 92697, USA\label{inst:0169}
\and Instituto de Astrof\'{i}sica e Ci\^{e}ncias do Espa\c{c}o, Faculdade de Ci\^{e}ncias, Universidade de Lisboa, Campo Grande, 1749-016 Lisboa, Portugal\label{inst:0170}
\and INAF - Osservatorio Astrofisico di Catania, via S. Sofia 78, 95123 Catania, Italy\label{inst:0171}
\and Dipartimento di Fisica e Astronomia "Ettore Majorana", Universit\`{a} di Catania, Via S. Sofia 64, 95123 Catania, Italy\label{inst:0172}
\and Aurora Technology for European Space Agency (ESA), European Space Astronomy Centre (ESAC), Camino bajo del Castillo, s/n, 28692 Villanueva de la Ca\~{n}ada, 28692 Madrid, Spain\label{inst:0175}
\and Space Science Data Center - ASI, Via del Politecnico SNC, 00133 Roma, Italy\label{inst:0178}
\and Universidade de Lisboa - Faculdade de Ci\^{e}ncias, Campo Grande, 1749-016 Lisboa, Portugal\label{inst:0179}
\and LIP, Laboratory for Instrumentation and Experimental Particle Physics, Av. Prof. Gama Pinto 2, Lisbon 1649-003, Portugal\label{inst:0180}
\and Department of Physics, University of Helsinki, P.O. Box 64, 00014 Helsinki, Finland\label{inst:0181}
\and Finnish Geospatial Research Institute FGI, Vuorimiehentie 5, 02150 Espoo, Finland\label{inst:0182}
\and Universit\'{e} Marie et Louis Pasteur, CNRS, Observatoire des Sciences de l’Univers THETA Franche-Comt\'{e} Bourgogne, Institut UTINAM, Observatoire de Besan\c{c}on, BP~1615, 25010 Besan\c{c}on Cedex, France\label{inst:0190}
\and HE Space Operations BV for European Space Agency (ESA), European Space Research and Technology Centre (ESTEC), Keplerlaan 1, 2201AZ Noordwijk, The Netherlands\label{inst:0191}
\and Dpto. de Inteligencia Artificial, UNED, c/ Juan del Rosal 16, 28040 Madrid, Spain\label{inst:0192}
\and Institut d'Astronomie et d'Astrophysique, Universit\'{e} Libre de Bruxelles CP 226, Avenue Franklin Roosevelt 50, 1050 Brussels, Belgium\label{inst:0193}
\and Brussels Laboratory of the Universe (BLU-ULB), Universit\'{e} libre de Bruxelles, Brussels, Belgium\label{inst:0194}
\and Aurora Technology for European Space Agency (ESA), European Space Astronomy Centre (ESAC), Camino bajo del Castillo, s/n, 28692 Villanueva de la Ca\~{n}ada, 28692 Madrid, Spain\label{inst:0197}
\and Leibniz Institute for Astrophysics Potsdam (AIP), An der Sternwarte 16, 14482 Potsdam, Germany\label{inst:0198}
\and Institute of Astronomy and Physics, Inner Mongolia University, Hohhot 010021, People's Republic of China\label{inst:0199}
\and Konkoly Observatory, HUN-REN Research Centre for Astronomy and Earth Sciences, MTA Centre of Excellence, H-1121, Konkoly Thege Mikl\'os \'ut 15-17, Budapest, Hungary\label{inst:0201}
\and Universidad Complutense de Madrid, Av. Complutense, s/n, Moncloa - Aravaca, 28040 Madrid, Spain\label{inst:0203}
\and Main Astronomical Observatory, National  Academy of Sciences of Ukraine, 27 Akademika Zabolotnoho St, 03143 Kyiv, Ukraine\label{inst:0206}
\and Institute of Astronomy, V.N.Karazin Kharkiv National University, Svobody sq. 4, 61022, Kharkiv, Ukraine\label{inst:0207}
\and CENTRA - Centro de Astrof\'{i}sica e Gravita\c{c}\~{a}o, IST, Universidade de Lisboa, 1049-001 Lisboa, Portugal\label{inst:0211}
\and Centre for Astrophysics Research, University of Hertfordshire, College Lane, AL10 9AB, Hatfield, United Kingdom\label{inst:0220}
\and Astrophysics Group, Cavendish Laboratory, University of Cambridge, JJ Thomson Avenue, Cambridge CB3 0HE, United Kingdom\label{inst:0235}
\and Department of Physics, Bar-Ilan University, Ramat Gan 5290002, Israel\label{inst:0236}
\and Thales Services for CNES Centre Spatial de Toulouse, 18 avenue Edouard Belin, 31401 Toulouse Cedex 9, France\label{inst:0238}
\and Telespazio for CNES Centre Spatial de Toulouse, 18 avenue Edouard Belin, 31401 Toulouse Cedex 9, France\label{inst:0239}
\and University of Turin, Department of Physics, Via Pietro Giuria 1, 10125 Torino, Italy\label{inst:0242}
\and University of Maryland, College Park, MD, USA\label{inst:0248}
\and EURIX S.r.l., Corso Vittorio Emanuele II 61, 10128, Torino, Italy\label{inst:0249}
\and Institute of Physics, Ecole Polytechnique F\'ed\'erale de Lausanne (EPFL), Observatoire de Sauverny, 1290 Versoix, Switzerland\label{inst:0250}
\and Sydney Institute for Astronomy, School of Physics, University of Sydney, NSW 2006, Australia\label{inst:0251}
\and bombrunbecker GmbH, Bergstr. 6, 69120 Heidelberg, Germany\label{inst:0257}
\and SSC Space for European Space Agency (ESA), European Space Astronomy Centre (ESAC), Camino bajo del Castillo, s/n, 28692 Villanueva de la Ca\~{n}ada, 28692 Madrid, Spain\label{inst:0269}
\and University of Turin, Department of Computer Sciences, Corso Svizzera 185, 10149 Torino, Italy\label{inst:0272}
\and Dpto. de Matem\'{a}tica Aplicada y Ciencias de la Computaci\'{o}n, Univ. de Cantabria, ETS Ingenieros de Caminos, Canales y Puertos, Avda. de los Castros s/n, 39005 Santander, Spain\label{inst:0276}
\and Monash University, 10 College Walk, Monash University, Clayton, VIC 3800, Australia\label{inst:0279}
\and Center for Computational Astrophysics, Flatiron Institute, 162 Fifth Ave, New York, NY 10010, USA\label{inst:0280}
\and IRA, Medicina Radio Astronomical Station, INAF, Via Fiorentina 3513, 40059, Medicina (BO), Italy\label{inst:0285}
\and Centre d’Etudes et de Recherche de Grasse (CERGA), ACRI-ST, Avenue Nicolas Copernic, Grasse, 06130, Provence-Alpes-C\^{o}te-d’Azur, France\label{inst:0299}
\and University of Turin, Mathematical Department "G.Peano", Via Carlo Alberto 10, 10123 Torino, Italy\label{inst:0301}
\and HE Space Operations BV for European Space Agency (ESA), European Space Astronomy Centre (ESAC), Camino bajo del Castillo, s/n, 28692 Villanueva de la Ca\~{n}ada, 28692 Madrid, Spain\label{inst:0302}
\and University of Antwerp, Onderzoeksgroep Toegepaste Wiskunde, Middelheimlaan 1, 2020 Antwerp, Belgium\label{inst:0306}
\and Istituto Nazionale di Fisica Nucleare (INFN) -- Sezione di Napoli, Complesso Universitario di Monte Sant'Angelo, Edificio G, Via Cinthia, 80126 Napoli, Italy\label{inst:0310}
\and Instituto de Astronomia, Geof\`{i}sica e Ci\^{e}ncias Atmosf\'{e}ricas, Universidade de S\~{a}o Paulo, Rua do Mat\~{a}o, 1226, Cidade Universitaria, 05508-900 S\~{a}o Paulo, SP, Brazil\label{inst:0311}
\and State Secretariat for Education, Research and Innovation (SERI), Switzerland\label{inst:0323}
\and Department of Astronomy, California Institute of Technology, 1200 E. California Blvd., Pasadena, CA 91125, USA\label{inst:0329}
\and School of Physics and Astronomy, Tel Aviv University, Tel Aviv 6997801, Israel\label{inst:0337}
\and Dipartimento di Fisica "Ettore Pancini'', Universit\`{a} di Napoli Federico II, Via Cintia 80126, Naples, Italy\label{inst:0338}
\and Finnish Centre for Astronomy with ESO, University of Turku, FI-20014 Turku, Finland\label{inst:0341}
\and Universit\'{e} C\^{o}te d'Azur, Observatoire de la C\^{o}te d'Azur, CNRS, Laboratoire G\'{e}oazur, Bd de l'Observatoire, CS 34229, 06304 Nice Cedex 4, France\label{inst:0345}
\and IMCCE, Observatoire de Paris, Universit\'{e} PSL, CNRS, Sorbonne Universit{\'e}, Univ. Lille, 77 av. Denfert-Rochereau, 75014 Paris, France\label{inst:0346}
\and Forest, Nature and Landscape Unit, KU Leuven, Celestijnenlaan 200E, 3001 Leuven-Heverlee, Belgium\label{inst:0355}
\and Istituto di Astrofisica e Planetologia Spaziali, Istituto Nazionale di Astrofisica, via del Fosso del Cavaliere, 100, Rome, Italy\label{inst:0356}
\and Institute of Astrophysics, FORTH, Crete, Greece\label{inst:0364}
\and Barcelona Supercomputing Center (BSC), Pla\c{c}a Eusebi G\"{u}ell 1-3, 08034-Barcelona, Spain\label{inst:0365}
\and Center for Astrophysics and Cosmology, University of Nova Gorica, Vipavska 13, 5000 Nova Gorica, Slovenia\label{inst:0367}
\and Escola de Enxe\~{n}ar\'{i}a de Telecomunicaci\'{o}n, Universidade de Vigo, Campus Lagoas-Marcosende, 36310 Vigo, Galicia, Spain\label{inst:0370}
\and Asteroid Engineering Laboratory, Lule\aa{} University of Technology, Box 848, 981 28 Kiruna, Sweden\label{inst:0373}
\and Departamento de Astrof\'{i}sica, Centro de Astrobiolog\'{i}a (CSIC-INTA), ESA-ESAC. Camino Bajo del Castillo s/n. 28692 Villanueva de la Ca\~{n}ada, Madrid, Spain\label{inst:0379}
\and IAC - Instituto de Astrofisica de Canarias, Via L\'{a}ctea s/n, 38200 La Laguna S.C., Tenerife, Spain\label{inst:0382}
\and Department of Astrophysics, University of La Laguna, Via L\'{a}ctea s/n, 38200 La Laguna S.C., Tenerife, Spain\label{inst:0383}
\and Las Cumbres Observatory, 6740 Cortona Drive Suite 102, Goleta, CA 93117, USA\label{inst:0405}
\and Astronomical Observatory, University of Warsaw, Al. Ujazdowskie 4, 00-478 Warszawa, Poland\label{inst:0406}
\and SYRTE, Observatoire de Paris, Universit\'{e} PSL, CNRS, Sorbonne Universit\'{e}, LNE, 61 avenue de l'Observatoire 75014 Paris, France\label{inst:0408}
\and Kavli IPMU (WPI), UTIAS, The University of Tokyo, Kashiwa, Chiba 277-8583, Japan\label{inst:0411}
\and Universit\'{e} Rennes, CNRS, IPR (Institut de Physique de Rennes) - UMR 6251, 35000 Rennes, France\label{inst:0415}
\and University of Chinese Academy of Sciences, No.19(A) Yuquan Road, Shijingshan District, Beijing 100049, People's Republic of China\label{inst:0422}
\and Department of Experimental Physics, Institute of Physics, University of Szeged, D\'{o}m t\'{e}r 9, 6720 Szeged, Hungary\label{inst:0430}
\and Astrophysics Research Institute, Liverpool John Moores University, 146 Brownlow Hill, Liverpool L3 5RF, United Kingdom\label{inst:0439}
\and Institut f\"{u}r Theoretische Astrophysik, Zentrum f\"{u}r Astronomie der Universit\"{a}t Heidelberg, M\"{o}nchhofstr. 12-14, 69120 Heidelberg, Germany\label{inst:0442}
\and Institut de Recherche en Astrophysique et Plan\'{e}tologie (IRAP), CNRS, CNES, Universit\'{e} de Toulouse, France\label{inst:0445}
\and Quasar Science Resources, S.L. for European Space Agency (ESA), European Space Astronomy Centre (ESAC), Camino bajo del Castillo, s/n, 28692 Villanueva de la Ca\~{n}ada, 28692 Madrid, Spain\label{inst:0455}
\and Astronomical Institute, Faculty of Mathematics and Physics, Charles University, V Hole\v{s}ovi\v{c}k{\'a}ch 2, 180 00 Prague, Czech Republic\label{inst:0458}
\and ELTE E\"{o}tv\"{o}s Lor\'and University, Gothard Astrophysical Observatory, 9700, Szombathely, Szent Imre H. st. 112, Hungary\label{inst:0462}
\and SII for CNES Centre Spatial de Toulouse, 18 avenue Edouard Belin, 31401 Toulouse Cedex 9, France\label{inst:0465}
\and Institute of Physics and Astronomy, ELTE E\"{o}tv\"{o}s Lor\'and University, H-1117, P\'azm\'any P\'eter s\'et\'any 1A, Budapest, Hungary\label{inst:0471}
\and Dribia Data Research S.L., Pg. de Gr\`acia, 55, 3r 4a, 08007 Barcelona\label{inst:0474}
\and Departamento de F\'{i}sica, Universidad T\'{e}cnica Federico Santa Mar\'{i}a, Vicu\~{n}a Mackenna 3939, San Joaqu\'{i}n, Santiago de Chile, Chile\label{inst:0485}
\and Department of Computer Science and Applied Mathematics, Weizmann Institute of Science, Rehovot 7610001, Israel\label{inst:0491}
\and GEPI, Observatoire de Paris, Universit\'{e} PSL, CNRS, 5 Place Jules Janssen, 92190 Meudon, France\label{inst:0512}
\and F.R.S.-FNRS, Rue d'Egmont 5, 1000 Brussels, Belgium\label{inst:0516}
\and Villanova University, Department of Astrophysics and Planetary Science, 800 E Lancaster Avenue, Villanova PA 19085, USA\label{inst:0517}
\and INAF - Osservatorio Astronomico di Brera, via E. Bianchi, 46, 23807 Merate (LC), Italy\label{inst:0519}
\and National Astronomical Observatory of Japan, 2-21-1 Osawa, Mitaka, Tokyo 181-8588, Japan\label{inst:0521}
\and Departamento de F\'{\i}sica, Ingenier\'{\i}a de Sistemas y Teor\'{\i}a de la Se\~{n}al, Universidad de Alicante, Carr. San Vicente del Raspeig, s/n, 03690 San Vicente del Raspeig, Alicante, Spain\label{inst:0548}
\and Telespazio Germany for European Space Agency (ESA), European Space Operations Centre (ESOC), Robert-Bosch Strasse 5, 64293 Darmstadt, Germany\label{inst:0557}
\and Department of Particle Physics and Astrophysics, Weizmann Institute of Science, Rehovot 7610001, Israel\label{inst:0558}
\and Centre de Donn\'{e}es Astronomique de Strasbourg, Strasbourg, France\label{inst:0560}
\and Department of Systems Innovation, University of Tokyo, Tokyo, 113-8656, Japan\label{inst:0562}
\and Research Software Engineering, Newcastle University, Newcastle upon Tyne,  NE4 5TG, England, United Kingdom\label{inst:0567}
\and Astrophysics Group, Department of Physics and Astronomy, University of Exeter, Exeter EX4 4QL, United Kingdom\label{inst:0568}
\and naXys, Department of Mathematics, University of Namur, Rue de Bruxelles 61, 5000 Namur, Belgium\label{inst:0575}
\and Harvard-Smithsonian Center for Astrophysics, 60 Garden St., MS 15, Cambridge, MA 02138, USA\label{inst:0576}
\and H H Wills Physics Laboratory, University of Bristol, Tyndall Avenue, Bristol BS8 1TL, United Kingdom\label{inst:0584}
\and Escuela Superior de Ingenier\'{i}a y Tecnolog\'{i}a - Universidad Internacional de la Rioja, Spain\label{inst:0594}
\and Applied Physics Department, Universidade de Vigo, 36310 Vigo, Spain\label{inst:0598}
\and Centro de Investigaci\~{o}n Mari\~{n}a, Universidade de Vigo, CIM/GEOMA, 36310 Vigo, Galicia, Spain\label{inst:0599}
\and University of Hertfordshire, Hertfordshire, United Kingdom\label{inst:0605}
\and Astrophysics Division, National Centre for Nuclear Research, Pasteura 7, 02-093, Warsaw, Poland\label{inst:0617}
\and Sorbonne Universit\'{e}, CNRS, UMR7095, Institut d'Astrophysique de Paris, 98bis bd. Arago, 75014 Paris, France\label{inst:0619}
\and Department of Earth and Planetary Sciences, Tel Aviv University, Tel Aviv 6997801, Israel\label{inst:0620}
}
\vfill
  \abstract
{\gaia Data Release 4 (DR4) provides multi-epoch photometry and astrometry 
for more than 
280 million sources flagged as  'variable'  
in a homogeneous all-sky survey. Among them, classical pulsating stars stand
out as exceptional tools for measuring distances throughout the Milky Way  
and for characterising the Galactic structure and stellar populations.}
{We investigate four classes of classical pulsators released with DR4:
$\delta$~Scuti stars, RR~Lyrae, classical Cepheids  
and Mira variables
to probe the structure, formation and kinematics of our home Galaxy.}
{Individual distances were derived from period--Wesenheit (PW) and 
PW--metallicity (PWZ) 
relations, with zero points
calibrated on DR4 parallaxes for RR~Lyrae stars and Cepheids, and on the Large Magellanic Cloud distance
modulus for Miras. Distances were combined with DR4 proper motions, radial (line-of-sight) velocities and photometric metallicities to reconstruct the 3D and full 6D
distribution of the tracers.}
{We release distances for 221\,013 RR~Lyrae stars, 4154  classical Cepheids
and 5992 Mira-variables, together with Cartesian positions and velocities, RVS
radial-velocity templates, and LSST- and JWST-to-\gaia photometric
transformations. Comparisons of the derived distances with the parallaxes of their host clusters show good agreement. 
The RR Lyrae map the Galactic halo in detail,
revealing a history of mergers and accretion events from the past, ongoing and also in response to those that are still incoming.   
Classical Cepheids trace the spiral arms and the disc warp, and  Miras variables outline the bar and its age-dependent  structure, while an intriguing population of fast-rotating, metal-rich  RR Lyrae stars trace the Galactic disc, and at the same seems to challenge the paradigm that views  RR Lyrae as old horizontal branch stars.}
{\gaia DR4 pulsating stars provide an unprecedented, homogeneous
three-dimensional and fully kinematic view of the Milky Way from the inner disc
to the outer halo. 
}


\titlerunning{Gaia Collaboration: A\&A XXX, AXX (2026)}
   \maketitle



\section{Introduction}\label{sec:intro}

On December 2, 2026, the fourth \gaia Data Release (DR4; \citealt{DR4-DPACP-297}) is published, including over 280 million sources flagged as `variable' in the DR4 \texttt{gaia\_source} table.  
The DR4 variability analysis pipelines classified more than 43 million of these sources\footnote{This figure excludes approximately 3 million sources identified as galaxies.} into 35 different types \citep{DR4-DPACP-255}. 
The main loci of the Hertzsprung-Russell (HR) diagram are populated  by some of these different types, and all 35 categories collectively span a large fraction of the classes in the 'Variability Tree' \citep{2019A&A...623A.110G}. 
Pulsating stars account for approximately 12\% of all DR4 variables classified into types (\citealt{DR4-DPACP-255}).

Pulsating stars are sources whose outer layers regularly expand and contract causing a periodic change in star size and brightness. In this paper we specifically address four different classes of pulsating stars released with \gaia DR4: {\it (i)} the $\delta$ Scuti ($\delta$ Sct) stars, {\it (ii)}  the RR Lyrae stars (RRLs), {\it (iii)} the classical Cepheids (DCEPs), which along with Anomalous Cepheids (ACEPs) and Type~II Cepheids (T2CEPs) populate the classical Instability Strip (IS) of the HR diagram,  and {\it (iv)}  the Miras, a sub-family of the Long Period Variable (LPV) class, that arrange along a parallel sequence to the red of the classical IS.

These different types of pulsating stars have different ages and chemical compositions, ranging from old  (t $\gtrsim$ 9-10 Gyr) and typically metal-poor: RRLs and T2CEPs; to  old-/intermediate-age (t $\sim$ 1-10 Gyr):  Miras\footnote{In this context, we do not consider long-period Miras with periods exceeding 400 days, which could be even younger than 1 Gyr.}; to intermediate ages (t $\sim$ 1-6 Gyr): ACEPs; 
to young-intermediate ages (t $\sim$ 0.5-1.5 Gyr): $\delta$ Sct stars; to young (t $\sim$ 50-500 Myr) and typically metal-rich: DCEPs, thus allowing to trace the different generations of stars hosted by our Galaxy. They are all standard candles that allow us to precisely measure the distance to the different regions of the Milky Way (MW) and the satellite galaxies in which they are located, and construct an accurate three-dimensional map of our Galaxy.

We use the \gaia DR4 results for these classical pulsators, specifically their improved classification and characterisation thanks to the astrometry (positions, parallaxes and proper motions), the time series photometry  (\gmag, \gbp,  \grp\  and $G_{RVS}$ light curves), the spectroscopy (radial velocity curves, mean values and metal abundances from the Radial Velocity Spectrometer $-$RVS; on board \textit{Gaia}), the astrophysical parameters (elemental abundances, temperatures and gravities) and the improved variability analysis, to explore the structure of our Galaxy and its evolution in space and time.

    This demonstrates \gaia DR4 potential in advancing our knowledge of the MW structure and formation process, at the same time providing a validation of several products (e.g. astrometry, time series photometry and radial  velocities, 
    variable star classification and characterisation, etc.) 
   that are being released with \gaia DR4.\\
    The paper is organised as follows: Sect.~\ref{sec:sample-selection} presents the DR4 data products (photometry, astrometry, 
    spectroscopy  
    and astrophysical parameters)  as well as the variability analysis of the pulsating stars selected for analysis in the article,  along with their variability parameters;  in Sect.~\ref{sec:s-candles} we  present the DR4 period-luminosity (PL) relation of $\delta$ Sct stars and derive distances for  RRLs,  DCEPs  and Mira-variables from specifically computed Period-Wesenheit (PW) and PW-Metallicity (PWZ) relations; in Sect.~\ref{sec:mw-structure} we discuss the use of the pulsating stars as probes of the Galactic structure, formation and kinematics; and in Sect.~\ref{sec:legacy} we present legacy products that are made available with this paper. Finally,  Sect.~\ref{sec:summary} presents a summary of the results and the paper conclusions.
        
\section{Adopted DR4 data products and sample selection} 
\label{sec:sample-selection}
In this section, we describe how the samples of $\delta$ Sct stars, RRLs, DCEPs, and Mira-variables analyzed in this paper were selected and derived from the photometry, astrometry, spectroscopy, and characterization parameters published in {\it Gaia} DR4.
\subsection{Photometry}
\label{sec:photometry}

The integrated photometry, both mean and epoch, for all passbands is described in detail in \cite{DR4-DPACP-281}. The mean spectra from the BP/RP spectra is covered in \cite{DR4-DPACP-282}. These are all used in the analysis described in this paper.

A fundamental difference between \gmag\ and \gbp/\grp\ is that the former is derived from PSF/LSF fits to the data obtained from the astrometric field (AF) CCDs and the latter from a background-subtracted integration of the data from the BP and RP CCDs (effectively aperture photometry). This is important to consider for different situations,  namely, \gmag\ is optimized for point-like sources and \gbp/\grp\ will be more affected by crowding due to the larger window size.

Almost all the work here has been done in magnitude space, as is appropriate for variability studies, while the processing to generate the photometry was done in flux space in order to minimize biases involved in the non-linear transformation between flux and magnitude. As part of the calibration process, photometric zeropoints were derived and applied in the conversion. These were 25.6237, 25.3313 and 24.7747 on the Vega scale for \gmag, \gbp\ and \grp\ respectively. These were the zeropoints used for all \gaia processing for DR4. Following the completion of the processing, more accurate zeropoints (and passbands) were derived and are the released values for DR4. These are the values that should be used by users post-release. The differences range from 0 to 6 mmag. This is described fully in \cite{DR4-DPACP-281}.

The performance of the photometry has improved since {\it Gaia} Early Data Release 3 (EDR3) and, at the bright end, uncertainties can be around 1-2 mmag for a single observation. Note that all the epoch \gmag\ photometry 
used in this work are Field of View (FoV)  averages formed from the CCD values in that transit. For the variability studies, a sigma-clipping procedure was carried out to remove the outliers that were not filtered when forming this average. This is described in \cite{DR4-DPACP-255}. Note that the epoch \gmag\ FoV values released in the general photometry tables of DR4 do not have this sigma clipping applied. 

Following the main photometric processing and  
variability processing,
 a renormalization calibration was carried out to improve the uncertainty estimates of the epoch photometry. This was applied to the uncertainties of the epoch photometry used in this paper. This is important for assessing the performance of model fits. Note that the uncertainties released in the general photometry tables of DR4 do not have this adjustment applied. Full details on how to apply this adjustment can be found in \cite{DR4-DPACP-281}.

\subsection{Astrometry}
\label{sec:astrometry}
Our analysis is based on \gaia DR4 classical astrometric parameters, $(\alpha, \delta, \mu_{\alpha^*}, \mu_\delta, \varpi)$, 
computed by the Astrometric Global Iterative Solution (AGIS), which has analysed the observations collected during the first 66 months of 
{\it Gaia}'s operation \citep{DR4-DPACP-208}. 

\begin{figure*}
\centering
\includegraphics[width=0.45\linewidth]{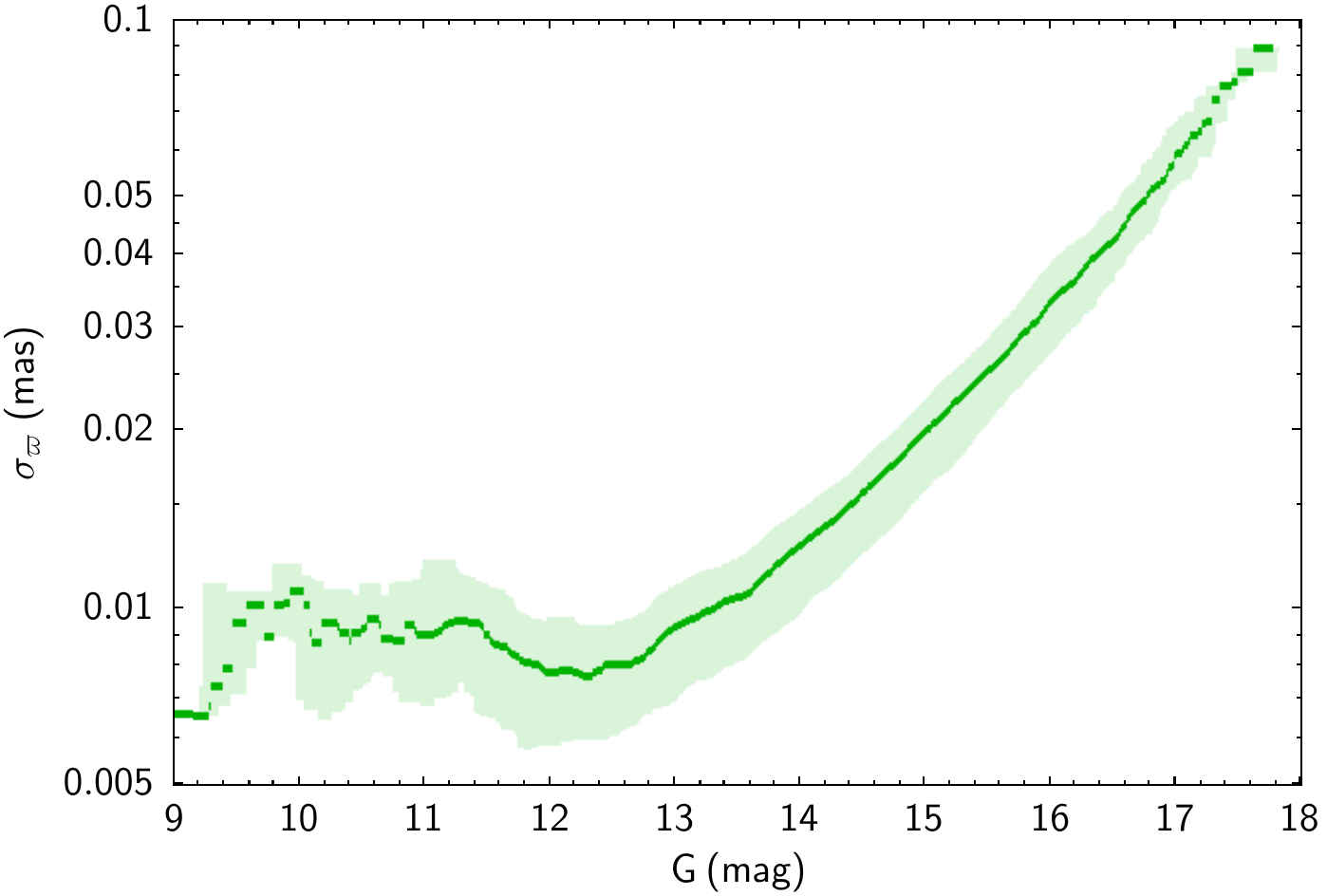}
 \hspace{0.5cm}
\includegraphics[width=0.45\linewidth]{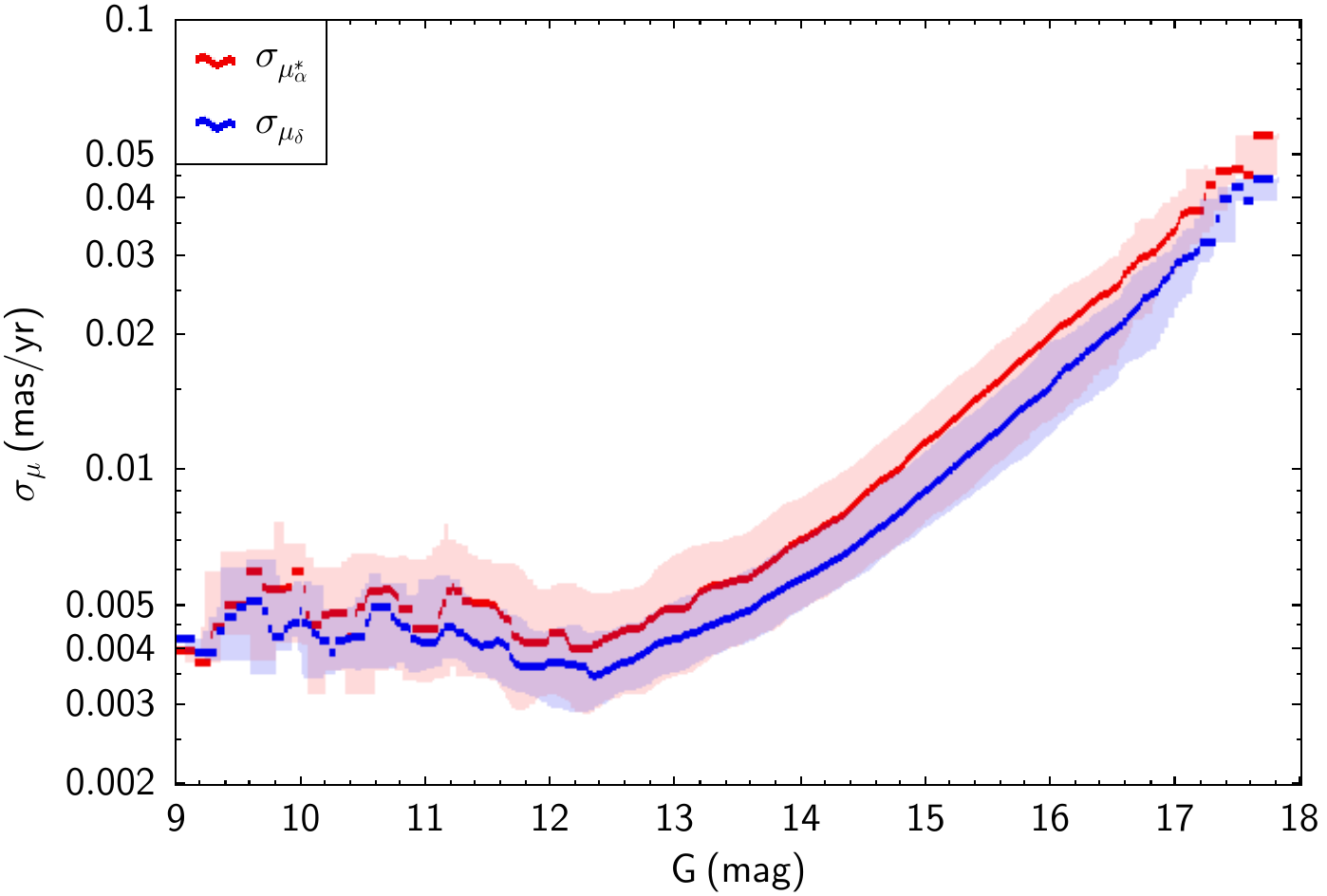}
\caption{Astrometric errors as a function of the magnitude of the sample of RRLs 
analysed in Sect.~\ref{sec:mw-structure}.  The thick solid lines represent the median of the distribution, while the light coloured bands correspond to the range from the 16th to the 84th percentiles. 
\label{fig:RRL_astrometric_errors}}
\end{figure*}

Figure~\ref{fig:RRL_astrometric_errors} shows the formal astrometric errors ($\sigma_\varpi$, $\sigma_{\mu_{\alpha^*}}$, $\sigma_{\mu_\delta}$),  as a function of the \gmag\ magnitude for a subset of 
16\,111 Galactic RRLs with radial velocities available in the DR4 \texttt{gaia\_source} table. 
We note that the astrometric solutions of all of the objects in the sample  have the \texttt{astrometric\_params\_solved} code set to $'95'$, corresponding to the astrometric fits where the pseudocolour ($\nu_{\rm eff}$) is redetermined along with the five astrometric parameters ($\alpha$, $\delta$, $\mu_{\alpha^*}$, $\mu_{\delta}$, $\varpi$). Note also that 30\% of the astrometric solutions has  \texttt{astrometric\_primary\_flag} set to $'.true.'$, i.e., many variables were treated as primary sources within the AGIS pipeline.
    
Expectations are that \gaia DR4 astrometry precision improves over that released with DR3 by factors $\sqrt{2}$ and 2$\sqrt{2}$ on parallax and proper motions, respectively \citep{2025arXiv250301533B}.
The left panel of Fig.\ \ref{fig:RRL_astrometric_errors} evidences a floor of $\sigma_\varpi\simeq 8$-10 $\mu$as at brighter magnitudes, $G<13$ mag, and an increasing error at fainter magnitudes, inversely proportional to the photometric signal-to-noise (S/N), of up to $\sigma_\varpi\simeq 100$ $\mu$as at $G\approx 18$ mag. The right panel of Fig.~\ref{fig:RRL_astrometric_errors} presents a flat error, $\sigma_{\mu_\alpha{^*}} \approx \sigma_{\mu_\delta} \simeq 4$-5 $\mu$as yr$^{-1}$ at $G<13$ mag, increasing to $50$ $\mu$as yr$^{-1}$ at $G\simeq 18$ mag. We also notice that proper motion errors in right ascension are about 10\% larger than those in declination.
    
In addition, AGIS parallaxes $\varpi$ are affected by individual systematic biases $Z(\xi)$  that average at $\approx -50$ $\mu$as, due to limited knowledge of the satellite attitude and  unaccounted for residual instrument calibrations, which needs to be corrected as follows:
\begin{equation}
    \varpi^\mathrm{corr} = \varpi - Z(\xi).
\end{equation}
Here, $\xi=(G, \nu_\mathrm{eff}, \alpha, \delta)$ represents the pseudo vector of the parameters on which the parallax bias is assumed to depend. A detailed description of this bias model as implemented for the correction of the \gaia DR4 parallaxes is discussed in \citet{DR4-DPACP-207}\footnote{In this context,  it is worth reminding 
that the parallaxes of the samples utilised for the calibration of the different period-luminosity relations were first corrected for the individual bias according to the above relation.}.

\subsection{RVS radial velocities and $G_{RVS}$ photometry}
\label{sec:RVS}

The epoch radial velocities (RVs) and epoch $G_{RVS}$ photometry used in this paper are produced by the RVS pipeline and validated as described in \citet{DR4-DPACP-241} and \citet{DR4-DPACP-240}.
Because the RVS disperses the incoming light across the focal plane, it requires a much higher photon flux per star than the photometric instruments: epoch RVs are extracted only for sources with \texttt{external\_apparent\_grvs}~$\leq 14$, a magnitude computed from the {\it Gaia} DR3 $G$ and $G_{RP}$ mean magnitudes through the transformation of \citet[Sect.~5]{DR3-DPACP-155}. For stars with solar-like colours this corresponds to $G \leq 15$, and to fainter $G$  only for red or strongly reddened stars. 
 Epoch RVs are therefore available only for the brightest DCEPs, RRLs and LPVs of our samples. 
Epoch RVs are obtained by cross-correlating each cleaned and calibrated RVS spectrum with a synthetic template selected according to the atmospheric parameters ($T_{\rm eff}$, $\log g$, [Fe/H]) of the star. 
For the brighter RRLs and the Cepheids we used atmospheric parameters provided by \cite{LL:GC-003} and \cite{LL:VR-002}, respectively. For fainter sources, up to \texttt{external\_apparent\_grvs} = 16, no RV time series is produced and a single RV per source is obtained by combining the cross-correlation functions of the individual transits 
\citep{DR4-DPACP-241}. Of the 16\,111 RRLs with a published RV in \texttt{gaia\_source} used in Sect.~\ref{sec:mw-structure}, 8\,848 fall in this second category. Atmospheric parameters for these 8\,848 faint sources are mainly from  DR3 GSP-Phot. 
The quality of the per-source RVs, including those of the faintest sources, is assessed in \citet{DR4-DPACP-249}.

Epoch $G_{RVS}$ magnitudes are derived from the flux integrated over the calibrated CCD spectra of each transit. Both valid and invalid measurements are published, together with boolean flags and bit-masks specifying the reason for invalidation. The invalidation criteria are based on the statistical behaviour of the general stellar sample and are not optimised for variable sources, and the invalidation flags should be used with caution  \citep[cf.][for DR3]{Anderson2024VELOCE}. As an example, for the DCEPs and RRLs analysed in this paper, about 30\% of the epoch $G_{RVS}$ measurements are flagged as invalid, mostly because of spectral contamination from nearby sources, and about 45\% of the epoch RVs, predominantly through a high outlier probability \citep{DR4-DPACP-240}. Furthermore, associating a single static template with a star undergoing large $T_{\rm eff}$ variations along the pulsation cycle can produce significant template mismatches, spurious double-lined detections and incorrect RV estimates.

\subsection{Astrophysical Parameters}
\label{sec:APs}
The 
astrophysical parameters (APs) available in the DR4 archive 
are produced by the Apsis module \citep{Apsis2013,DR2-DPACP-43,DR3-DPACP-157,DR3-DPACP-160,DR3-DPACP-158}, and the DR4 catalogue description and scientific validation are 
provided in \citet{DR4-DPACP-237,DR4-DPACP-245}.  Products related to stars, interstellar medium, and extra-galactic sources are derived, and these are based on the mean astrometric, photometric, and mean RVS and BP/RP spectra.  
In this work, we use some products from the \texttt{ap\_xp} tables for the analysis of the $\delta$ Scuti stars (see Sects.~\ref{D-scuti} and ~\ref{sect:PL_dsct}) -- these are products that have been derived uniquely from the BP/RP spectra in combination with astrometry and photometry.  
In particular, we use the atmospheric properties ($T_{\rm eff}$, $\log g$, and [Fe/H]), extinction in $G$ band, and distance that have been derived by the GSP-Phot module \citep{DR3-DPACP-156} 
and the luminosity from the FLAME module \citep{DR4-DPACP-238}.

\subsection{Variable star identification and initial classifications}
\label{sec:classification}
Candidates for each class were selected by the supervised classification module \citep{DR4-DPACP-258}, which consists of 
 machine-learning models designed to distinguish between different types of variability. Models were trained using a training set derived from a cross match of known instances of each type from literature, including those identified in previous \gaia data releases. In general there was no restriction that these training instances be consistent with known Period-Luminosity (PL)  relations. The feature set used by the models included statistics, period search, and Fourier modelling of photometric time series as well as astrometry and mean photometry. Sky position and membership of known Galactic structures such as the Magellanic Clouds were not used directly.
    
The initial selections of Cepheids, RRLs, and LPVs were taken from their respective One-versus-rest (\texttt{Ovr}) models and a preliminary \texttt{Multiclass} model \citep[see][for details]{DR4-DPACP-258}; the final filtering was performed by the Specific Object Study (SOS) modules associated with those classes (see Sects.~\ref{sec:SOS-RRLyrae},  ~\ref{sec:SOS-Cepheids}, ~\ref{sec:SOS-LPVs}). $\delta$ Sct candidates were taken from the \texttt{Ovr} model as described in Sect. \ref{D-scuti}. Their  classification class also includes SX Phoenicis variables due to the difficulty of distinguishing them, but those are much rarer and thus the class is expected to consist almost entirely of $\delta$ Sct. All models performed well on their training sets but there can be confusions, both between different types of pulsators and between pulsators and eclipsing binaries, due to limitations of the methods and the data \citep[see][for more details]{DR4-DPACP-258}. 
    
\subsection{Validation and characteristic parameters of the pulsating stars addressed in the PVP} 
\label{sec:SOS-processing}
The validation, cleaning and  characterisation of RRLs, Cepheids, and LPVs identified by the supervised classification are performed by processing the epoch data of the candidates with SOS pipelines, which are specifically tailored to handle these classes of variables. The SOS Cep\&RRL pipeline analysed,  validated and derived specific parameters for the RRL and Cepheid candidates  \citep{DR4-DPACP-274,DR4-DPACP-275}, while the SOS LPV pipeline analysed the Mira candidates \citep{DR4-DPACP-254}.  

Properties and characteristic parameters  
published in \gaia DR4 for the confirmed pulsating stars of these three classes include: {\it i)} positions 
$(\alpha, \delta)$ and proper motions, parallaxes and parallax biases from astrometry;  {\it ii)} periods, pulsation  modes, amplitudes, mean magnitudes and mean radial velocities from the variability analysis of the photometric and radial velocity time series; {\it iii)} astrophysical parameters (elemental abundances $-$[Fe/H] and $\alpha$-elements, temperatures and gravities) from the RVS spectra and the BP, RP prism spectra, as well as individual photometric 
[Fe/H] abundances from the Fourier parameters of the $G$-band light curves for RRLs and Cepheids\footnote{ Photometric metallicities are required because the vast majority of our targets are too faint for RVS spectroscopy; moreover, for the brighter pulsators, parameters derived from a combined RVS spectrum average over phases with different T\_eff and are therefore not optimised for these stars (see Sect.~\ref{sec:RVS}).}; {\it iv)}   individual $G$-band absorption values from the Fourier parameters of the \gmag, \gbp\, \grp\ light curves (RRLs and Cepheids); {\it v)} masses for double-mode RRLs; {\it vi)} identification of Cepheids in binary systems from the SOS processing of the RVS radial velocity time series; 
and {\it vii)} identification of Carbon-rich and Oxygen-rich Miras among LPVs using $RP$ prism spectra to guide the usage of PL relationships and the estimation of the ages of LPVs. 
A significant portion of these characteristic parameters is used in Sects.~\ref{sec:SOS-RRLyrae}, ~\ref{sec:SOS-Cepheids} and ~\ref{sec:SOS-LPVs}  to select the samples of these 3 types of pulsating stars, build their PW/PWZ relations (Sect.~\ref{sec:s-candles}) and 
derive their individual distances (absolute magnitudes)  and 3D positions in the MW.

The selection of $\delta$ Sct stars required a different procedure, since no SOS pipeline specifically tailored to validate and characterise the  $\delta$ Sct candidates produced by the supervised classification module 
has been developed yet by the DPAC unit devoted to variability analysis. 
This procedure is described in Sect.~\ref{D-scuti}, 
along with the derivation of 
the PL relation of the DR4 $\delta$ Sct stars  and its comparison with the PL relation in  \citet{2023A&A...674A..36G} who used \gaia DR3 data to do a similar analysis.

\subsubsection{The high-amplitude $\delta$ Scuti star sample}
\label{D-scuti} 
To extract the high-amplitude $\delta$ Sct stars (HADS), we started from the \texttt{vari\_classifier\_result} table in the \gaia DR4 archive, where we selected all sources classified with a probability higher than 90\% by the \texttt{DSCT|SXPHE} 
\texttt{Ovr} supervised classifier \citep{DR4-DPACP-258}. We then implemented
the following multistep filtering procedure:  {\it i)} to remove potential misclassifications, we filtered out all sources that have a classification probability higher than 30\% by any other \texttt{Ovr} classifier (e.g. RRLs,  
$\gamma$ Dor, ...); {\it ii)} to avoid sources that were classified based on a spurious (instrumental) frequency, we only retained sources that have a \texttt{RUWE} $ < 1.4$ and that do not have a \texttt{phot\_g\_scanangle\_sig24} $> 7.28$  \citep{DR4-DPACP-298}. These quantities were taken from the \texttt{gaia\_source} and \texttt{spurious\_signal} tables, respectively; {\it iii)} we removed all sources with a main frequency $\nu_1$ (\texttt{hybrid\_frequency} in the table \texttt{vari\_classifier\_feature}) $< 6.0\ d^{-1}$ or a false alarm probability larger than 1\%, which was derived from \texttt{ls\_frequency\_fap\_log10\_g\_fov} in the table \texttt{vari\_classifier\_feature} \citep{DR4-DPACP-258}; {\it iv)} we focused on sources in or near the $\delta$ Sct instability strip by 
requiring that either the \texttt{GSPPHOT} effective temperature $T_{\rm eff}$, the 16\% lower confidence level $T_{\rm eff}^{(16)}$, or the 84\% upper confidence level $T_{\rm eff}^{(84)}$ are within the range $[6400, 8700]$\ K. These temperatures can be found in the \texttt{ap\_xp} table as \texttt{teff\_gspphot}, \texttt{teff\_gspphot\_lower}, and \texttt{teff\_gspphot\_upper} \citep{DR4-DPACP-237}.

Finally, we focus on the high-amplitude $\delta$ Sct stars by only retaining those sources with a pulsation amplitude $a_1 > 50$ mmag, where $a_1$ was taken from \texttt{vari\_classifier\_feature.model\_a1\_g\_fov} \citep{DR4-DPACP-258}. We found that a small number of RRL variables were misclassified as $\delta$ Sct stars because the main frequency $\nu_1$ is an alias of the true frequency, that lies in the typical $\delta$ Sct frequency range. We therefore further impose that $L/L_{\odot} < 100$ to filter out any giants in our sample, where we took the luminosity from \texttt{ap\_xp.lum\_flame} \citep{DR4-DPACP-237,DR4-DPACP-238} and thus obtaining a final sample of 5998 HADS. 

    \begin{figure*}[!htbp]
    \centering
      \includegraphics[width=0.49\linewidth]{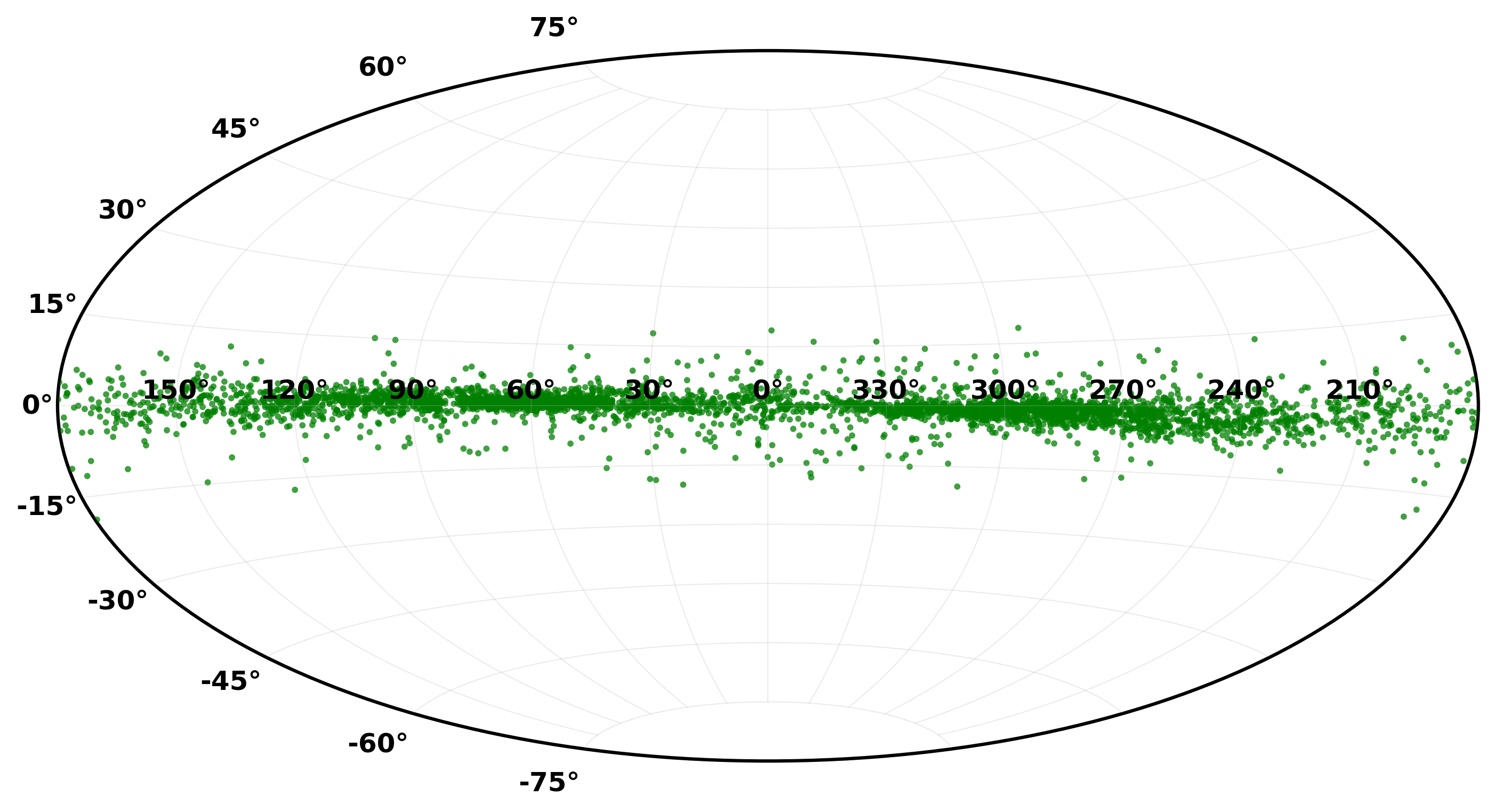}
      \hfill
      \includegraphics[width=0.49\linewidth]{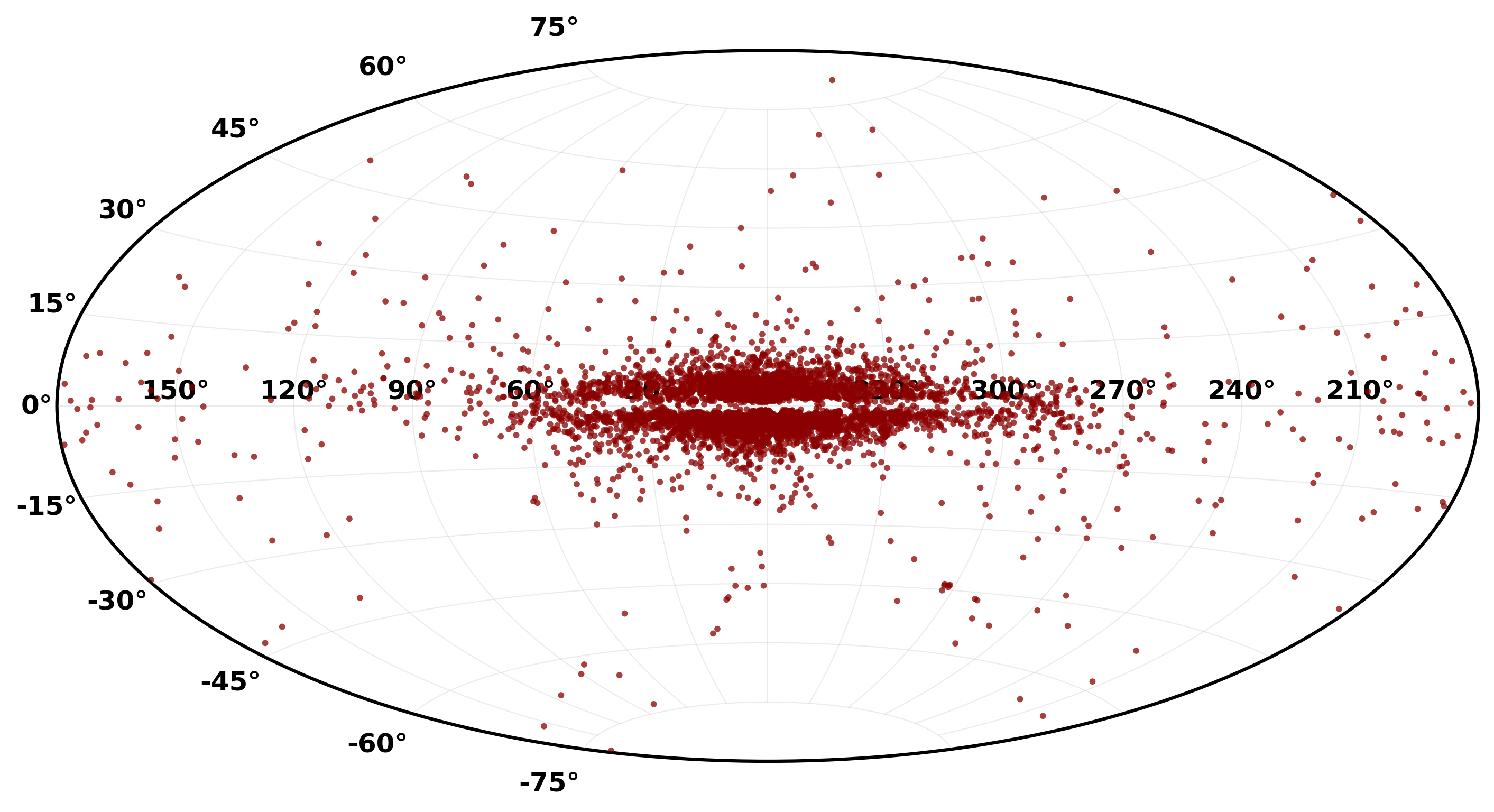}
      \vspace{0.2cm} 
     \includegraphics[width=0.49\linewidth]{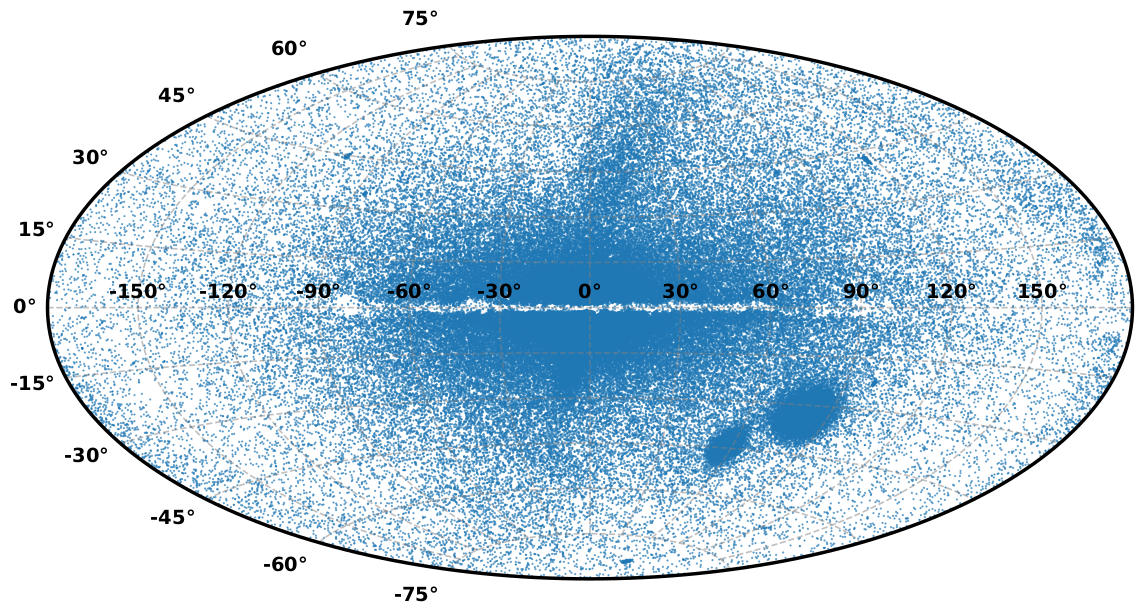}
      \hfill
     \includegraphics[width=0.49\linewidth]{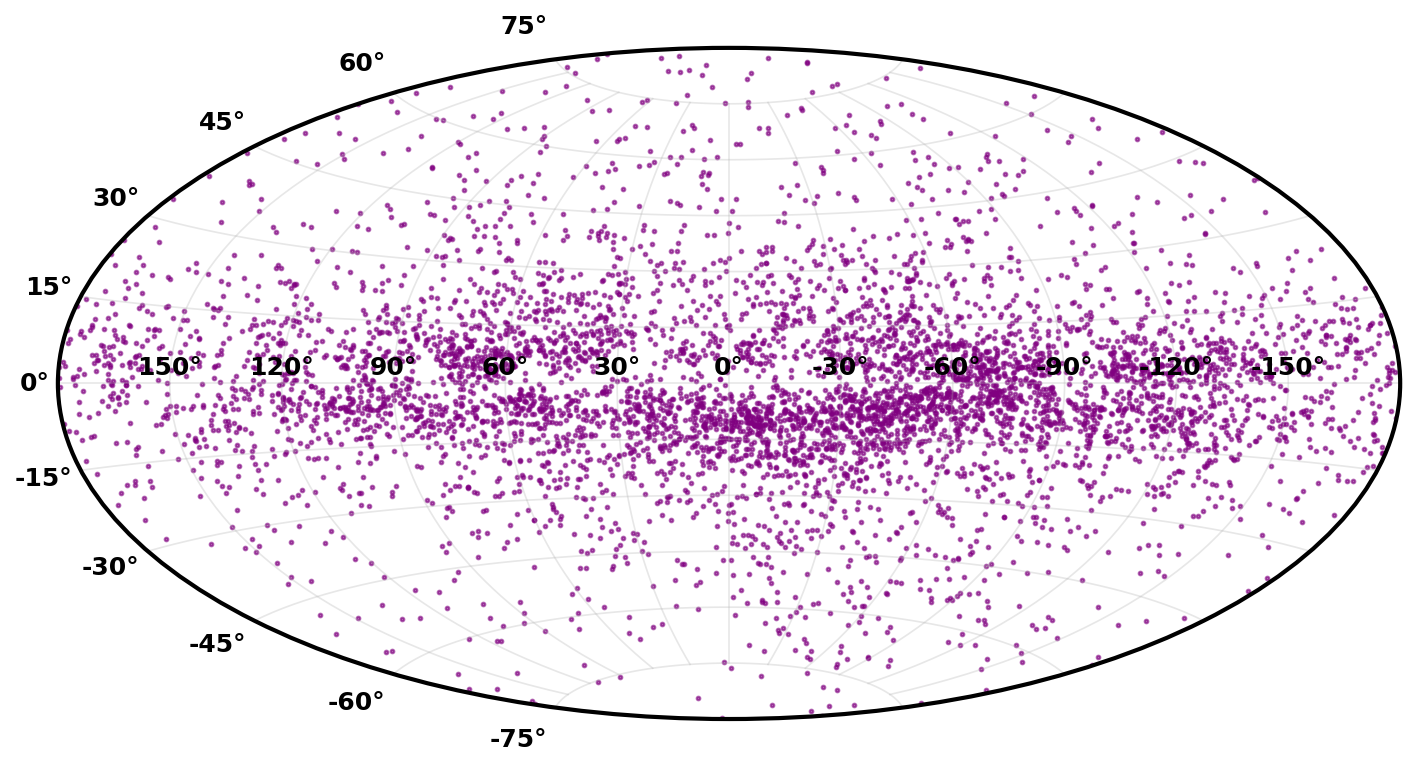}
      \caption{Spatial distribution,
      in Galactic coordinates $(l,b)$, of the different types of pulsating stars:  clockwise from top-left, DCEPs  (green, 4154 sources), Miras (dark-red, 5992 sources), $\delta$ Sct stars (purple, 5998 sources), and RRLs addressed in the paper.}
      \label{fig:4dataset_sp-distr_2x2}
    \end{figure*}
    
    \subsubsection{The RR Lyrae sample}\label{sec:SOS-RRLyrae}
    The sample of RRLs adopted in this work is based on an updated catalogue consisting of more than 240\,000 sources, identified in the DR4 time series data and classified as RRL candidates by the supervised classification module, then validated and fully characterised by the SOS Cep\&RRL pipeline.
    
    A comprehensive description of this sample, including the detailed classification procedures, the derivation of photometric and pulsation properties, and the validation criteria applied to confirm the candidate variables, is presented in \citet{DR4-DPACP-274}. The estimation of 
    individual distances and absolute magnitudes for 221\,013 of the RRLs in the DR4 catalogue is described in Sect.~\ref{subsec:rrl-distance}.
    
    \subsubsection{The classical Cepheid sample}\label{sec:SOS-Cepheids}
    \par\noindent
    The DCEP sample is composed of 4154 sources belonging to the MW disc.  \cite{DR4-DPACP-275} provide a thorough analysis of the sample, outlining the classification methods, the determination of photometric and pulsation characteristics, and the validation protocols used to verify the candidate DCEPs. All the light and radial velocity curves of the stars in the list used in this paper have been visually inspected, and the objects with uncertain classification removed from the sample. 
    Additionally, Sect.s~\ref{sec:distanceMW} and Appendix~\ref{sect:calibrationPWZ_Cepheids} provide information about the calculation of their specific distances and absolute magnitudes.
    
    \subsubsection{Long period variables: selection of Mira candidates}\label{sec:SOS-LPVs}
    We select Mira candidates from the third \gaia catalogue of LPV candidates \citep{DR4-DPACP-254}, where time series have been modelled as a superposition of up to three Fourier series with independent periods, each consisting of a fundamental component and a first harmonic, assuming the same period for all three \gaia bands. Further details on the variability properties and their determination can be found in  \cite{DR4-DPACP-254} and \cite{DR4-DPACP-255}, while we refer the reader to \citet{2018A&A...616L..13L} for the Wesenheit index adopted for LPVs, 
    \begin{equation}\label{eq:wesenheit_lpv}
        w = G_{RP} - 1.3\,\left(G_{BP} - G_{RP}\right).
    \end{equation}
    
    Miras are large-amplitude, monoperiodic, fundamental mode pulsators \citep[e.g][]{2021MNRAS.500.1575T}, and we look specifically for those with O-rich surface chemistry \citep[better suited for distance estimates, see e.g.][]{2024hct..book..191H}. We select two sets of such sources: a sample of calibrating sources to model the PW relation, and a separate sample of targets (mostly Galactic) whose distances we estimate by the calibrated PW relation. For the former, we look for Miras in the Large Magellanic Cloud (LMC), preliminarily selected by their galactic coordinates ($260^\circ<l<295^\circ$, $-45^\circ<b<-20^\circ$), refining the sample as discussed below.
    
    Miras are customarily distinguished from semi-regular variables (SRVs) by having visual amplitude larger than 2.5 mag. Several other thresholds have been adopted in the literature, mainly depending on the photometric system and somewhat arbitrarily \citep[e.g.][]{2021A&A...656A..66T}. \gaia DR4 sources labelled as Miras in the OGLE catalogues typically have trimmed range exceeding 0.8 in the \gmag\ and \grp\ bands, and 1.5 in \gbp, with no one-to-one correspondence. We adopt these thresholds as a first filtering condition. The use of the trimmed ranges instead of the model amplitudes is motivated by the latter being parameters of multi-periodic light curve models with multiple harmonic components, and therefore not necessarily good tracers of the peak-to-peak photometric amplitude.
    
    We further restrict the samples to sources with precisely-determined properties. Qualitatively, we require low fractional uncertainties in the Fourier model frequencies, amplitudes, and mean magnitudes, and low absolute uncertainties in the phases. Quantitatively, we defined the requirements by visual inspection of the pre-filtered samples. In doing so, we cannot ignore the impact that too stringent conditions would have on the final sample size. In particular, the conditions applied on the \gbp\ and \grp\ bands are necessarily more relaxed compared to the $G$ band, and so are the requirements on the harmonic Fourier components compared to the fundamental components of the models. For similar reasons, we do not impose any constraint on secondary and tertiary periods.
    
    We require the fractional uncertainty on the primary frequency to be smaller than 0.02\%, and that the corresponding $G$-band phase uncertainty to be smaller than 0.1\% (0.5\%) for the fundamental component (first harmonic). We require fractional uncertainties smaller than 0.1\% for the amplitude of the fundamental component of the first $G$-band period (0.2\% for \gbp\ and \grp), and smaller than 0.5\% for the first harmonic (1.0\% for \gbp and \grp). We impose that the uncertainty on the mean magnitude is smaller than 0.05 (0.1) times the amplitude of the fundamental component of the primary period in $G$ (\gbp\, \grp), and that {\bf at} least 42 epochs have been observed in each band.
    
    All of the above filters are applied to both the calibration and the target sample. Additional filters, aimed at selecting O-rich, monoperiodic sources, are driven by distinct constraints and thus slightly different. Indeed, we aim for the former sample to be as large as possible for the calibration to be robust, and to minimise contamination in the latter. In other words, we prioritise completeness for the calibration sample and purity for the target sample. The distinction is possible as we can take advantage of the PW diagram (PWD) to refine the selection of the LMC calibration sample, whereas for the target sample we must rely on more stringent requirements.
    
    To discuss the O-rich selection, it is worth recalling that the LPV catalogue published as part of {\it Gaia} DR4 includes
     a `\texttt{chemical\_type}' field based on the low-resolution RP spectra. Unless the overall quality of the spectra prevents it (in which case `\texttt{chemical\_type}' is `NULL'), the classification is based on the pseudo-wavelength of the two highest peaks in the spectrum. More precisely, if the longest-wavelength peak is in the range $[36.5,40.5]$, and the shortest-wavelength peak is in the range $[28.75,31.25]$, the star is identified as C-rich, otherwise as O-rich. We adopted this flag for the target sample, while it is too restrictive for the calibration sample, as several LMC sources that cannot be classified by their spectra can still be identified as O-rich or C-rich in the PWD.
    
    Similar considerations hold when it comes to enforcing monoperiodicity. An obvious choice, that we adopt for the target sample, is to retain only sources for which a single period has been detected by the variability pipeline. Once again, the analysis of the PWD indicates that this condition is rather restrictive for the calibrating sources, for which we proceed as follows:
    \begin{enumerate}
        \item   we drop the condition on spectral quality and use only that on the pseudo-wavelengths to reject C-rich sources;
        \item   we retain sources with a secondary or tertiary period, but
         only if they have a smaller amplitude than the primary period in all photometric bands\footnote{Note that each of the (up to three) periodic signals is described by the sum of two Fourier components: the fundamental one and the first harmonic. The condition that the primary period must have the largest amplitude is applied to the fundamental components.
        };
        \item   we refine the selection in the PWD by retaining only sources such that $23 < W_{\rm BP,RP} + 6\,\log(P) < 26$, where $P$ is the primary period in days (inverse of the primary frequency).
    \end{enumerate}
    The latter condition cleans the LMC sample from residual C-rich Miras as well as long secondary periods \citep[e.g.][]{2017ApJ...847..139T,2024A&A...682A..88P}, that lie similar areas of the PWD. It also rejects shorter primary periods that could be attributed to first-overtone-dominated pulsators, i.e. SRVs \citep[e.g.][and references therein]{2019A&A...631A..24L,2025ApJ...978...30T}.
    
    Finally, we exclude periods longer than $400$ days, a customary practice to avoid Hot-Bottom-Burning Miras that deviate from the standard PW relation \citep[see e.g.][]{2024hct..book..191H}. We prefer this choice, rather than adopting a more complex model for the PW relation, to prioritise the ease of interpretation of the results.
    
    The final calibration sample consists of 497 sources. We note that, had it been selected by means of the more restrictive requirements applied to the target sample, its size would have been more than halved, down to 217 sources. The final target sample, after removing the sources that are also found in the calibration sample, consists of 5992 sources.\\
\par\noindent
Figure~\ref{fig:4dataset_sp-distr_2x2} presents the 
 spatial distribution of the selected samples of $\delta$ Sct stars, RRLs, DCEPs  and Miras, in
 Galactic coordinates $(l,b)$.

  \section{Gaia DR4 pulsating stars as standard candles}\label{sec:s-candles}
    In this section, we derive the individual distances (absolute magnitudes) of the RRLs, DCEPs, and Miras examined in this article, estimated using the respective PW or PWZ relations described in 
Sect.~\ref{subsec:rrl-distance}, \ref{sec:distanceMW}, and \ref{Miras-distances}.
 The zero points of these relations were calibrated against {\it Gaia} DR4 parallaxes and parallax biases 
 \citep{DR4-DPACP-207} for RRLs and DCEPs, and against an assumed distance to the LMC for Miras. 
 
 Despite the necessary approximations and caveats—some inherent to the intrinsic limitations of the PW(Z) framework itself or linked to the specific formulations adopted in this work
 (see Sect.~\ref{subsec:rrl-distance}, 
Appendix~\ref{subsection:rrls_satellites} with Fig. B.3, and Appendix~\ref{distance-to-DCEPs-calculation} for further detailes)
  —the validation tests presented in  
  Sects.~\ref{sec:clusters}, ~\ref{sec:distance_test}, ~\ref{sect:spiralArms} and
  Appendix~\ref{sect:PWZresult} with 
  Fig. A.2 clearly demonstrate the  adequacy of our derived distances. When combined with {\it Gaia} DR4 proper motions, line-of-sight velocities, and photometric metallicities, these distances 
enable the full realisation of this article's primary objective, which is dedicated 
to assessing {\it Gaia} DR4 performance,  namely to reliably investigate the structure, formation, and kinematics of the Milky Way.
    
    In principle, the same method could be used for the high-amplitude $\delta$ Sct stars. However, we found that the PW relation of these stars derived from \gaia DR4 data is not a clean linear relation: the scatter around the mean trend increases significantly with increasing period, and only in one direction: towards lower (brighter) Wesenheit indices. This makes the fitting of a straight line less robust than is needed to reliably probe the 
    MW structure. The same \textit{fanning} of the data was not seen in the Period-$M_G$ relation, and we therefore present in Sect.~\ref{sect:PL_dsct} the latter. Note, however, that as the absolute magnitude $M_G$ used in this relation were derived using the \gaia DR4 parallaxes, we cannot derive independent distances for our sample from this relation.
        
    \subsection{The PL-relation of high-amplitude $\delta$ Sct stars}\label{sect:PL_dsct}
The absolute extinction-corrected magnitude of $\delta$ Sct stars in the \gmag\ band was computed using
\begin{equation}
M_G = G - 5 \log_{10} d + 5 - A_G,
\end{equation}
where the apparent magnitude $G$ and the extinction $A_G$ in the $G$ passband were taken from the \texttt{gaia\_source} columns \texttt{phot\_g\_mean\_mag} and \texttt{ag}. The distance $d$ was obtained from the \texttt{ap\_xp} table, column \texttt{distance\_gspphot}.

We will colour-code our empirical PL relation by the pulsation constant $Q \equiv P \sqrt{\bar{\rho}/\bar{\rho}_{\odot}}$, which involves the pulsation period $P = 1/\nu_1$ and the mean density $\bar{\rho}$ of the star. We computed $Q$ using the following relation from \citet{1990ASPC...11..263B}:

\begin{equation}
\log Q = \log P -0.25 \log\left(\frac{L}{L_{\odot}}\right) + 0.5 \log\left(\frac{g}{g_{\odot}}\right)
                 + \log\left(\frac{T_{\rm eff}}{T_{\rm eff,\odot}}\right),
\end{equation}
where the logarithms are decadal ones. We took the luminosity $L/L_{\odot}$, the surface gravity $\log g$, and the effective temperature $T_{\rm eff}$ from the \texttt{ap\_xp} table, using the columns \texttt{lum\_flame}, \texttt{logg\_gspphot}, and \texttt{teff\_gspphot}. The solar values were set to $T_{\rm eff,\odot}=5\,772$ K and $\log g_{\odot}=4.44$. 

\begin{figure}
\centering
\includegraphics[width=1.0
\linewidth]{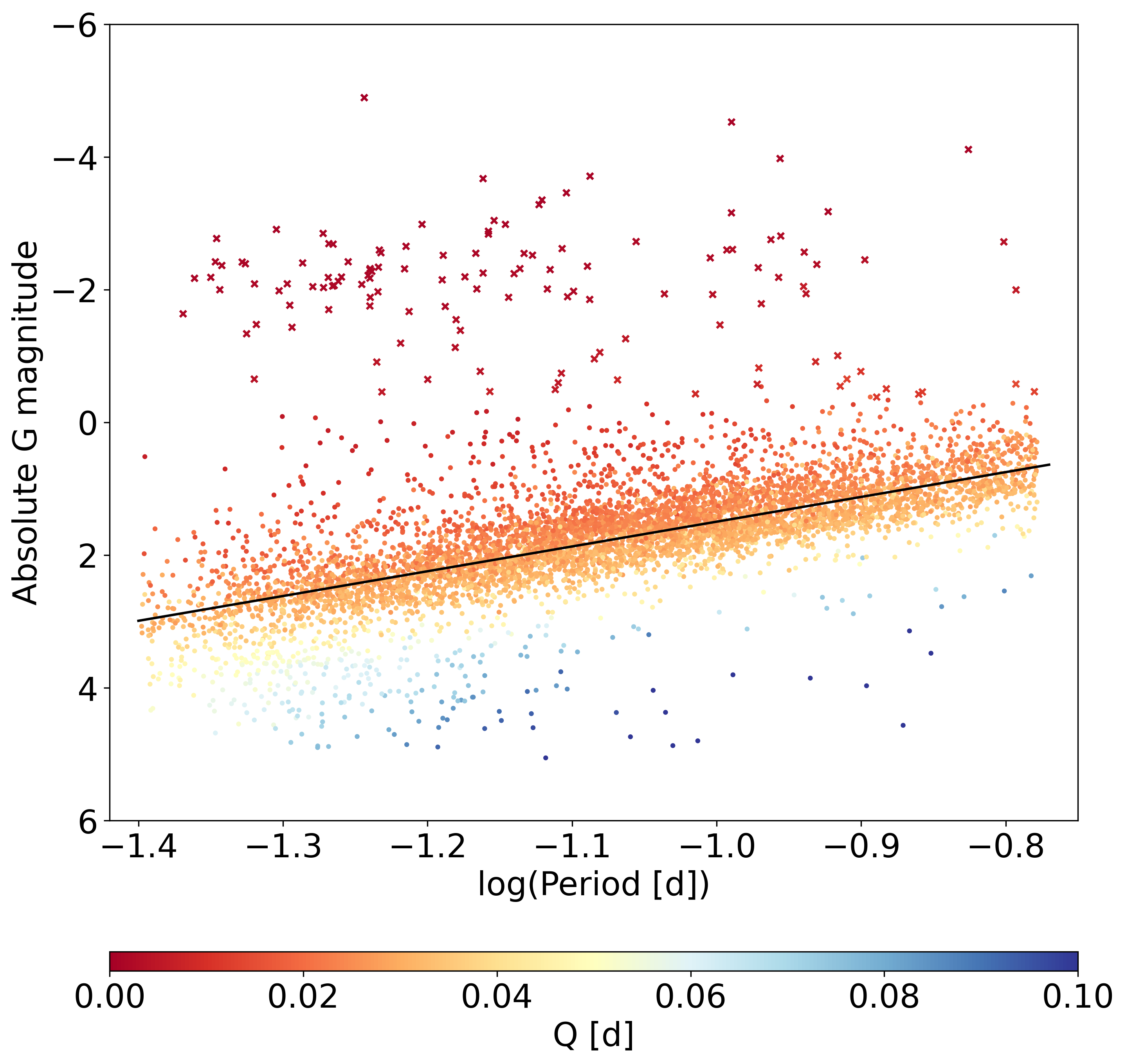}
\caption{The empirical PL relation of high-amplitude $\delta$ Sct stars with a luminosity uncertainty better than 10\%. The points are coloured with the empirical pulsation constant $Q$. Stars shown with a cross $\times$ were not included in the fit, they were excluded by imposing $L/L_{\odot} < 100$ to filter out misclassified RRL giants. \label{fig:dsct_pl_relation} }
\end{figure}

To reduce the scatter in the PL-diagram we focused on those HADS for which the luminosity $L/L_{\odot}$ has an uncertainty better than 10\%. Our final sample is shown in Fig.~\ref{fig:dsct_pl_relation} where we clipped the colour scale to $Q=0.1$ to avoid having the colour gradient dominated by a few sources with an outlying $Q$-value. The straight line in black was obtained by fitting the model
\begin{equation}
    M_G = \theta_0 + \theta_1 (\log P - \overline{\log P}),
\end{equation}
where we used the average value $\overline{\log P} \approx -1.07456$ of our sample. Because most of the outlying points are due to systematics rather than of a stochastic nature, we used a Student-t likelihood with $\nu=1$ instead of a Gaussian one. Its broader wings make the fit much less sensitive to outlying points. This results in an intercept $\theta_0 = 1.775 \pm 0.005$ and a slope $\theta_1 = -3.73 \pm 0.04$. 

\begin{figure}
\centering
\includegraphics[width=1.0
\linewidth]{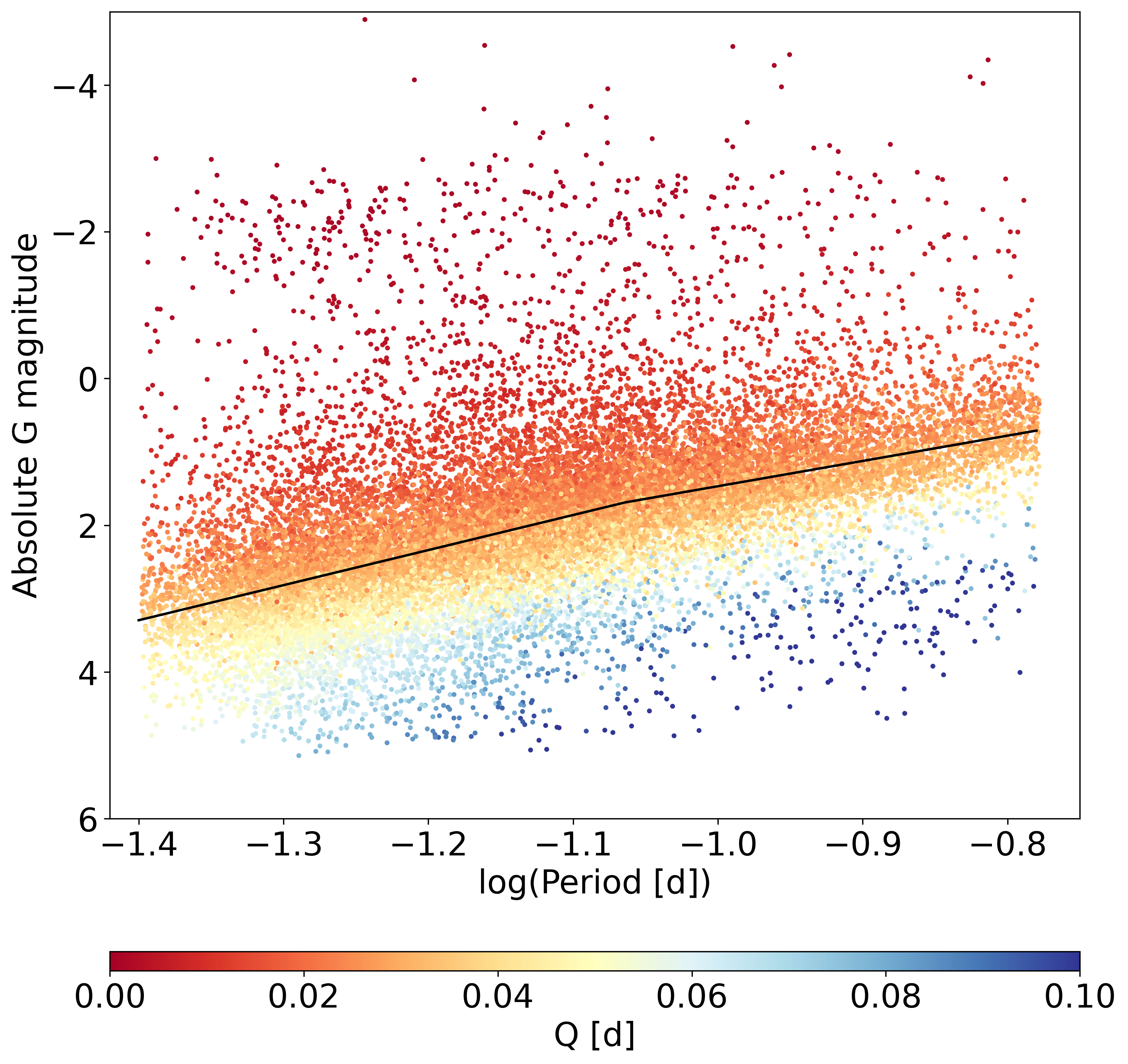} 
\caption{The empirical PL relation of high-amplitude $\delta$ Sct stars with a luminosity uncertainty better than 20\%. No threshold on $L/L_{\odot}$ was imposed. The points are coloured with the empirical pulsation constant $Q$. \label{fig:dsct_pl_relation_two_regimes}}
\end{figure}

The PL relation in Fig.~\ref{fig:dsct_pl_relation} can be compared with the one in Fig.~9 of \citet{2023A&A...674A..36G} who used \gaia DR3 data to fit a PW relation. The authors found evidence that the PL relation of the HADS shows two regimes, one for lower periods with a steeper slope, and one for higher periods with a less steep slope, with a breaking point around $\log P \approx - 1.05$. We find no evidence for such a break in the DR4 sample shown in Fig.~\ref{fig:dsct_pl_relation}. However, as can be seen in Fig.~\ref{fig:dsct_pl_relation_two_regimes} we do observe indications of two regimes in the PL plot when we relax the constraint on the relative luminosity uncertainty from $<10$ to $<20$\%. The underlying reason is twofold. First, fainter stars appear at lower frequencies, causing an increase in the slope of the fitted line in the low-period regime. Secondly, the scatter of the luminosity around the median curve decreases towards higher pulsation periods, but appears to do so more at the bright end than at the faint end, which causes a decrease in slope.

We fitted the following continuous but piece-wise linear model to this dataset:

\begin{equation}
M_G = 
\begin{cases} 
    \beta_0 + \beta_1 (\log P - \overline{\log P}) , & \log P < \alpha, \\[2mm]
    \beta_0 + \beta_1 (\alpha - \overline{\log P}) + \beta_2 (\log P - \alpha), & \log P \ge \alpha, 
\end{cases}
\end{equation}
where $\overline{\log P} = -1.1172$ is now the average log-period of this extended sample. As before, we used a Student-t likelihood with $\nu=1$. This resulted in a switching point dividing to two regimes of $\alpha = -1.06 \pm 0.01$, an intercept $\beta_0 = 1.943 \pm 0.008$, a slope $\beta_1 = -4.78 \pm 0.06$ for the low-period regime, and a gentler slope $\beta_2 = -3.45 \pm 0.08$ for the high-period regime. The slopes of the two regimes are thus significantly different. It is currently unclear, however, whether the observed two regimes are the result of a selection effect, or if there is an underlying astrophysical reason.

    \subsection{RR Lyrae stars: Wesenheit relation and ABL calibration}\label{subsec:rrl-distance} 
    To anchor the distance scale of our entire RRL dataset, especially for the fainter stars where individual geometric parallaxes suffered from large relative errors or truncation, we adopted the Astrometric Based Luminosity (ABL) method to calibrate our PW relation. 
    First proposed by \citet{Feast-1997} and \citet{Arenou-1999} and now widely used in the \gaia era \citep[e.g.,][]{DR1-DPACP-23,Zgirski-2023}, the ABL approach avoids the non-linear $d = 1/\varpi$ transformation. 
    \begin{figure}[htbp]
        \centering
    \includegraphics[width=0.95
    \linewidth]{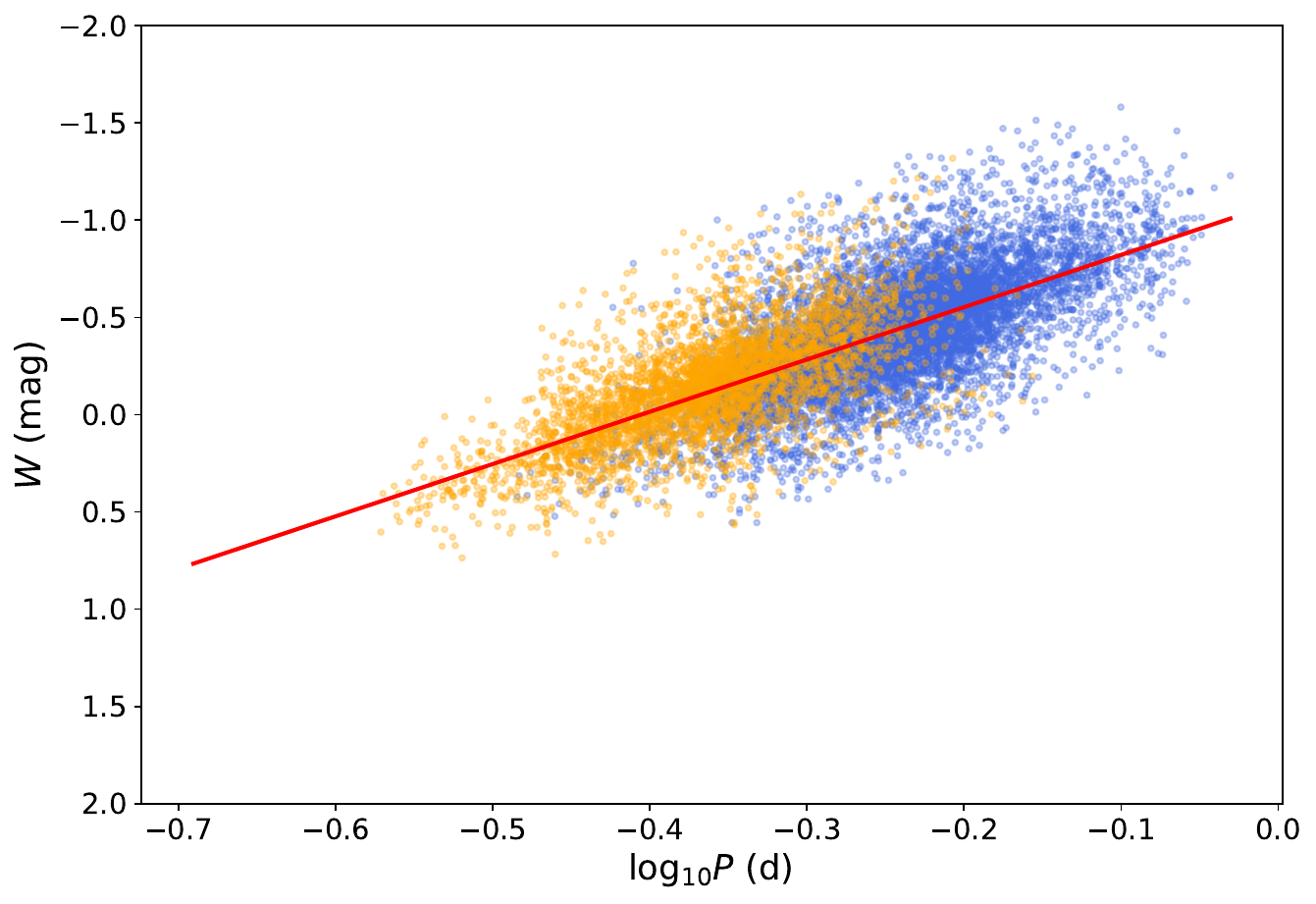}
        \caption{Absolute PW relation for the calibrating sample of 11\,602 RRLs 
        (blue for RRab stars, and orange for fundamentalised RRc sources). The solid red line represents the best-fit model derived via the ABL calibration (Sect.~\ref{subsec:rrl-distance}).}
        \label{fig:pw_rr_lyrae}
    \end{figure} 
    
    By fitting the astrometric data directly in the parallax space rather than dealing with distance moduli, we can handle individual uncertainties in a rigorous way, easily accommodating both negative and poorly constrained parallaxes. The ABL is defined as:
    \begin{equation}\label{eq:rrls_abl}
    a = \varpi \cdot 10^{0.2(w - 10)} = 10^{0.2(\alpha \log_{10} P_{F} + \beta)},
    \end{equation}
    where $\varpi$ is the \gaia DR4 parallax in mas (corrected for the parallax bias), $w$ is the reddening-free Wesenheit magnitude \citep[][]{Madore1982}, $\alpha$ is the slope, and $\beta$ is the zero-point intercept of the relation. The Wesenheit magnitude is defined in the \gaia passbands as:
    \begin{equation}
    w = G - 1.9 \cdot (G_{BP} - G_{RP}).
    \end{equation}
    We model the absolute Wesenheit magnitude $W$ as a linear function of the pulsation period:
    \begin{equation}
    W = \alpha \log_{10} P_{F} + \beta,
    \end{equation}
    where $\alpha$ and $\beta$ are the coefficients we want to solve for.
    
    To maximise our statistics and map out a more robust calibrating sequence, we combined both fundamental-mode (RRab) and first-overtone (RRc) variables into a single global fit. To do this, we fundamentalised the periods of the RRc stars ($P_{1O}$; after removing from the sample the short-period RRab stars erroneously classified as long-period RRc variables, as discussed in \citealt{DR4-DPACP-274}) according to the standard shift from \citet{1974ARA&A..12..215I}:
    \begin{equation}
    \log_{10} P_{F} = \log_{10} P_{1O} + 0.127.
    \end{equation}
    We built our anchor sample using an  astrometric and a photometric pre-selection, keeping only bright sources with $G \le 15$ mag and a Renormalized Unit Weight Error: 
    ${\rm RUWE} < 1.4$  
    \citep[][]{Lindegren2018, Lindegren2021}. Twelve problematic outliers 
    identified via visual inspection were also discarded. The calibration was carried out through a non-linear optimisation using a two-step fitting routine. After a preliminary run, we performed a thorough outlier rejection on the positive parallax sample ($\varpi > 0$). This involved an asymmetric sigma-clipping based on the Median Absolute Deviation (MAD) of the residuals, setting the clipping thresholds at $-4.5\,\sigma_{\rm MAD}$ and $+4.0\,\sigma_{\rm MAD}$ around the median residual.  Our final, clean dataset ended up with 11\,602 stars (including 3\,889 fundamentalised RRc sources). 
    This calibrating sample features high astrometric precision, with a mean relative parallax uncertainty of $\langle \sigma_{\varpi}/\varpi \rangle \lesssim$ 0.07. The final fit yielded a slope $\alpha = -2.6872 \pm 0.0063$ and an intercept $\beta = -1.0898 \pm 0.0020$. As shown in Fig.~\ref{fig:pw_rr_lyrae}, this relation provides a final residual scatter of ${\rm RMS} = 0.227$ mag.\\
    We applied this calibrated relation to the entire sample of RRLs in the catalogue for which intensity-average magnitudes \gbp\ and \grp\ (\texttt{int\_average\_bp} and \texttt{int\_average\_rp}) are available in the \texttt{vari\_rrlyrae} table. By rewriting Eq.~\ref{eq:rrls_abl}, we calculated individual distance moduli as:
    \begin{equation}
    \mu = w - W = 5 \log_{10} \left( \frac{100}{\varpi_{\rm ABL}} \right),
    \end{equation}
    where $\varpi_{\rm ABL} = 10^{0.2(\alpha \log_{10} P_{F} + \beta)} \cdot 10^{-0.2(w - 10)}$ represents the parallax predicted by our calibrated model. This allowed us to derive individual physical distances for the entire sample consisting of 221\,013 RRLs, whose distances are provided in Table~\ref{table:distances-RRLs}. 
    
     Several factors must be considered when applying our Galactic-anchored PW calibration to different stellar environments.  First, our relation is calibrated on a large sample of predominantly Galactic sources, which have an average metallicity of $[{\rm Fe/H}] \approx -1.5$ dex, and \citet{Lengen2026calibration} advocate for calibrating RRLs near sample average metallicity to avoid issues related to covariant uncertainties. For the LMC and SMC, our derived distances remain highly consistent within the errors. Even though these stars are relatively faint, their metallicity environments are close enough to our Galactic baseline to minimise systematic offsets. 
    
    However, the situation changes when targeting ultra-faint dwarf (UFD) galaxies or other metal-poor dwarf spheroidals as shown in Fig.~\ref{fig:distance-bias} of Appendix~\ref{subsection:rrls_satellites}. RRLs 
    in these systems are not only extremely faint but also reside in much more metal-poor environments ($[{\rm Fe/H}] \lesssim -2$ dex). In turn
    , their distance measurements are susceptible to a combination of both faintness-related observational issues and biases 
    (see discussion in Sect.~\ref{subsection:rrls_satellites} for details), and metallicity effects. 
    
    This metallicity effect can be easily quantified. Assuming a metallicity coefficient of $\gamma \approx +0.14$ \citep[as in][]{2022MNRAS.513..788G}, omitting the metallicity term for metal-poor objects in the range of $[{\rm Fe/H}] \approx -2.0$ to $-2.3$ dex leads to a systematic underestimate of their absolute brightness by about $0.07$ to $0.11$ mag. Consequently, the distances calculated using our pure PW relation are systematically shorter by approximately $3.3\%$ to $5.2\%$ compared to a metallicity-dependent PWZ alternative. For an object at the distance of the Magellanic Clouds ($\sim 50$ kpc), this offset translates to a shift of roughly $1.7$ to $2.6$ kpc, and it increases to about $3.3$ to $5.2$ kpc for outer-halo targets located at $100$ kpc.
    On top of these differences, observational constraints also play a critical role. Very faint sources in our sample often suffer from non-optimal colour determinations. 
    While switching from the intensity-average magnitudes provided in the specific variability tables to the standard mean magnitudes (\texttt{phot\_g\_mean\_mag}, \texttt{phot\_bp\_mean\_mag}, \texttt{phot\_rp\_mean\_mag}) could partially mitigate these colour issues, adopting a fully calibrated PWZ relation remains the ideal solution to simultaneously address both the chemical and photometric systematics in the low-luminosity, metal-poor regime.
    
    \subsection{Distance derivation for the Classical Cepheids in the Milky Way}\label{sec:distanceMW}
\begin{figure}[htbp]
   \centering
   \includegraphics[width=9cm]{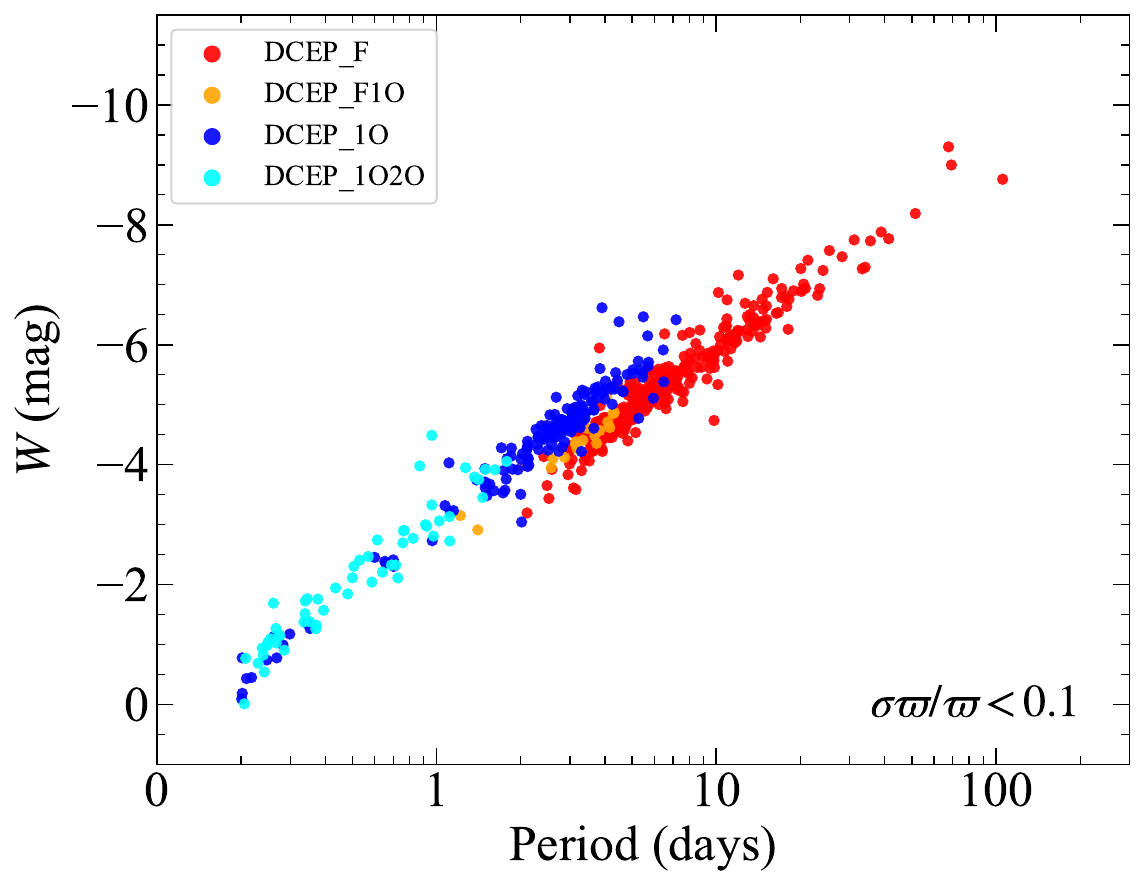}
   \caption{Absolute period--Wesenheit relation for the sample of MW DCEPs with high-precision astrometry 
   ($\sigma_\varpi / \varpi< 0.1$).
   The different modes of pulsation are labelled in the figure.}
   \label{fig:mw_pw_dcep}
\end{figure}

    The methodology adopted to estimate the distances to the 4154 MW DCEPs treated in this paper from the PWZ  relation calibrated on the {\it Gaia} DR4 parallaxes and parallax biases is presented in detail in Appendix~\ref{sect:calibrationPWZ_Cepheids}. 
To illustrate the data quality, Fig.~\ref{fig:mw_pw_dcep} shows the position in the  
PW diagram of a subsample of DCEPs with a relative parallax error of less than 10\%.

    \subsection{Distances to Miras}\label{Miras-distances}
    We parameterized the PW relation by a linear model,
    \begin{equation}
         w(P) = a + b \log\left(P/P_0\right),
        \end{equation}
    where the apparent Wesenheit index $w$ is defined in Eq.~\ref{eq:wesenheit_lpv}, and the pivot period was fixed at $P_0=200$ d. We propagated period uncertainties $\sigma_P$ from the frequency uncertainty $\sigma_\nu$:
    \begin{equation}
        \sigma_P = \frac{\sigma_\nu}{\nu^2}\,,\quad
        \sigma_{\log P} = \frac{\sigma_P}{P\ln10}\,.
    \end{equation}
    We assume the relation to be independent of metallicity.
    
\begin{figure}
    \includegraphics[width=9cm]{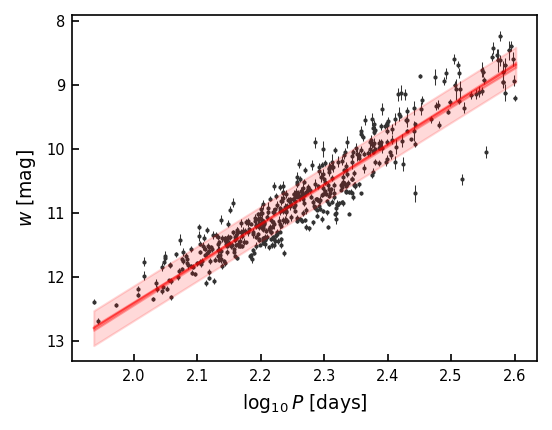}
    \caption{
    PW diagram of the O-rich Miras from the LMC calibration sample, with uncertainties propagated from the frequency and from the \gbp, \grp\ uncertainties. The best-fit linear relation, limited to periods shorter than 400 days, is displayed in red. Shaded areas show the uncertainties associated with the best-fit parameters (darker) and with the intrinsic scatter of the relation (lighter).}
    \label{fig:Miras_calib_plr}
    \end{figure}

    We determined the model coefficients and the intrinsic scatter $\sigma_{\rm int}$ simultaneously by maximising a heteroscedastic Gaussian likelihood, with the variance entering the likelihood being
    \begin{equation}
s_i^2=\sigma_{w,i}^2+b^2\sigma_{\log P,i}^2+\sigma_{\rm int}^2 \,.
    \end{equation}
    The intrinsic-scatter term accounts for the combined source-to-source dispersion around the adopted   
    PW relation that is not explained by the quoted observational uncertainties, including unresolved astrophysical, population-dependent, and geometric effects. Equivalently, we minimised the negative log-likelihood
    \begin{equation}
    -\ln\mathcal{L}
    =
    \frac12
    \sum_i
    \left[
    \frac{\left(w_i-w_{{\rm model},i}\right)^2}{s_i^2}
    +
    \ln s_i^2
    \right].
    \end{equation}
    We parameterized the intrinsic scatter through $\ln\sigma_{\rm int}$ to enforce positivity. We did not apply sigma clipping. We estimated the parameter uncertainties from 2000 non-parametric bootstrap resamplings of the LMC calibration sample defined in Sect.~\ref{sec:SOS-LPVs}, refitting the relation in each realisation. 
    The results are summarised in Table~\ref{tab:lpv_plr_fit}, and the best-fit relation is illustrated in Fig.~\ref{fig:Miras_calib_plr}.
    
    Based on this calibration, we inferred distances through Monte Carlo propagation using 20\,000 realisations per target. In each realisation, we drew the observed period and Wesenheit index from Gaussian distributions defined by their measured values and uncertainties, while we drew the calibration coefficients jointly from the corresponding bootstrap realisations. We fixed the intrinsic scatter to its maximum-likelihood estimate and therefore did not sample it from its bootstrap distribution during the Monte Carlo propagation. We converted the apparent LMC relation into an absolute relation by drawing the LMC distance modulus from $\mu_{\rm LMC}=18.477\pm0.026$ mag \citep{2019Natur.567..200P}, and included an additional Gaussian offset with dispersion $\sigma_{\rm int}$ to represent the intrinsic width of the relation. We then computed the target distance modulus as $\mu=w_{\rm obs}-w(P)$ and converted it to distance, $\log_{10}(d\,[{\rm kpc}]) = (\mu-10)/5$.
    
    We adopted the median of the resulting Monte Carlo distribution as the final distance and the 16th and 84th percentiles as its asymmetric uncertainties. The distances obtained with this procedure for the 5\,992 target Mira variables are listed in Table~\ref{table:distances-miras}.
    
    \begin{table}
    \centering
    \caption{Best-fitting parameters of the short-period O-rich Miras PW relation calibrated in the LMC, and associated uncertainties.}
    \label{tab:lpv_plr_fit}
    \begin{tabular}{lc}
    \hline
    \hline 
    Model                     & Linear ($P<400$ d)          \\ 
    \hline
    $a$                       & $ 10.550\pm0.014$           \\
    $b$                       & $ -6.186\pm0.107$           \\
     $\sigma_{\rm int}$        & $  0.271^{+0.010}_{-0.011}$ \\ 
    \hline
    \end{tabular}
    \end{table}
 
\subsection{Testing parallax-based distances using RR Lyrae and Cepheids in star clusters}\label{sec:test-parallaxes}
Trigonometric parallaxes provide a direct geometric route to stellar distances, forming the foundation of the extragalactic distance scale \citep{2013IAUS..289...52L}. In particular, parallaxes of RRLs  and DCEPs anchor the PL relations that propagate distances to the Local Group and beyond. Since \gaia DR1, the precision and sample size of available parallaxes have increased dramatically, establishing \gaia as the dominant source for this calibration \citep{DR1-DPACP-23}. Here, we assess the quality of \gaia DR4 parallaxes for both individual stars and the clusters that host them.  All parallaxes used in this section are corrected for the zero-point bias following \citet{DR4-DPACP-207}.

\subsubsection{Comparing cluster parallaxes in DR3 and DR4}

Cluster parallaxes are particularly valuable because averaging over many member stars reduces uncertainties well below those of individual stars, with the covariance of parallaxes on small angular scales being the principal remaining limitation on how precisely the cluster parallax can be determined \citep{2021A&A...649A...2L,DR4-DPACP-207}. We assess the new DR4 cluster parallaxes measured by \citet{DR4-DPACP-207} by comparing them with DR3-based measurements for both globular clusters and open clusters.

\begin{figure}[htbp]
    \centering
    \includegraphics[width=0.95\linewidth]{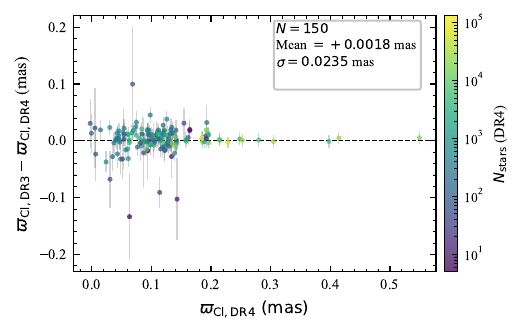}
    \caption{Cluster parallax comparison between \gaia DR3 and DR4. The colour bar represents the number of stars used by \citet{DR4-DPACP-207} to compute the parallax. The error bars for $\Delta \varpi$ were computed by adding the uncertainties of both releases in quadrature and therefore are overestimated, since both parallaxes were derived from similar datasets.
    }
    \label{fig:parallax_residuals_gc}
\end{figure}

For the globular clusters, we first compared the DR4 parallaxes with those of \citet{2021MNRAS.505.5978V}. In total, the two samples have 151 globular clusters in common. Both incorporate the corresponding parallax bias corrections and angular covariance. The mean parallax difference is $\Delta\varpi\equiv\varpi_{\mathrm{Cl,DR3}}-\varpi_{\mathrm{Cl,DR4}}=4\pm24~\mu\mathrm{as}$, consistent with no offset. The typical per-cluster uncertainty decreased from $15~\mu\mathrm{as}$ in DR3 to $9~\mu\mathrm{as}$ in DR4, corresponding to a factor of $\sim1.7$ improvement in precision. A similar comparison with the DR3-based parallaxes of \citet{2024A&A...684A.173C}, for 150 globular clusters in common, yields $\Delta\varpi=1.8\pm23.5~\mu\mathrm{as}$, again with no evidence of an offset. The results are shown in Fig.~\ref{fig:parallax_residuals_gc}.

For the open clusters, we compared the DR4 parallaxes with the DR3-based measurements of clusters hosting DCEPs from \citet{2022ApJ...938...36R}. The nine clusters in common yield $\Delta\varpi=3\pm10~\mu\mathrm{as}$. Therefore, our results show that the new DR4 parallaxes of both globular and open clusters are consistent with the corresponding DR3-based measurements, while providing higher precision.

\subsubsection{Individual RR Lyrae and Cepheid parallaxes}\label{sec:individual_parallaxes}
To assess the quality of individual stellar parallaxes, we crossmatched the RRL and DCEP samples in clusters detected with \gaia DR3 with their respective \gaia DR4 SOS catalogues using a 2 arcsec matching radius. Cluster memberships were taken from \citet{2024A&A...684A.173C} for RRLs  
and from \citet{2023A&A...672A..85C} for DCEPs. For both samples, we selected sources whose astrometric and photometric parameters fell within the range where the parallax bias corrections were valid, and for RRLs we additionally required a membership probability greater than zero. The samples contain 18 unique DCEPs in 13 clusters and 1970 RRLs in 98 clusters. For each star, we computed the parallax residual $\Delta\varpi = \varpi_{\mathrm{\star}} - \varpi_{\mathrm{Cl}}$, where $\varpi_{\mathrm{\star}}$ is the individual parallax and $\varpi_{\mathrm{Cl}}$ is the corresponding cluster parallax, and examined this residual as a function of \gmag\ magnitude. 

\begin{figure}
    \centering
\includegraphics[width=0.95\linewidth]{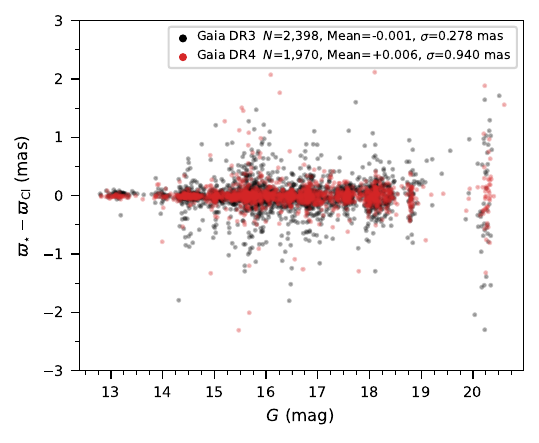}
    \caption{Residuals $\Delta\varpi = \varpi_{\star} - \varpi_{\mathrm{Cl}}$ for individual RRLs  as a function of $G$ magnitude for \gaia DR3 (black) and DR4 (red), where both $\varpi_{\star}$ and $\varpi_{\mathrm{Cl}}$ are taken from the respective data release. Dashed lines mark the corresponding mean offsets. The vertical axis is shown within $|\Delta\varpi| < 3$ mas for clarity; three stars from the DR4 sample lie outside this range but are included in the computation of the statistics.}
    \label{fig:individual_rr_lyrae}
\end{figure}

For the RRLs shown in Fig.~\ref{fig:individual_rr_lyrae}, the mean DR4 residual is $\Delta\varpi = 0.006 \pm 0.940$ mas, compared with $\Delta\varpi = -0.001 \pm 0.278$ mas in DR3. Although the mean offsets are consistent with zero in both releases, the larger DR4 dispersion is primarily driven by two significant outliers. Excluding these outliers reduces the DR4 scatter to $\Delta\varpi = 0.008 \pm 0.203$ mas. The smaller number of RRLs near $G\approx20$ in DR4 arises because some of the sources present in the DR3 sample were not confirmed by the DR4 SOS pipeline \citep[see][for details]{DR4-DPACP-274}.

\begin{figure}[ht]
    \centering \includegraphics[width=0.95\linewidth]{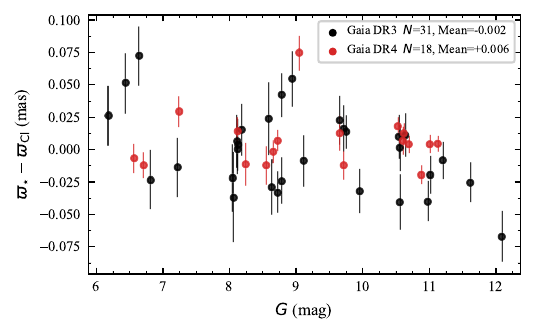}
    \caption{Same as Fig.~\ref{fig:individual_rr_lyrae} but now for DCEPs.}
    \label{fig:individual_cepheids}
\end{figure}

The DCEPs shown in Fig.~\ref{fig:individual_cepheids} exhibit considerably less scatter than the RRLs, with a mean residual of $\Delta\varpi = 0.006 \pm 0.021$ mas in DR4, compared with $\Delta\varpi = -0.002 \pm 0.032$ mas in DR3. This difference is consistent with the much higher mean parallax signal-to-noise ratio of the DCEPs relative to the RRLs (57 versus 5). The lower signal-to-noise ratio of the RRLs primarily reflects their fainter apparent magnitudes and consequently larger parallax uncertainties.

\subsubsection{Distance test: DR4 cluster parallaxes vs DR4 distances}\label{sec:clusters}
    
\begin{figure}[ht]
        \centering
        \includegraphics[width=0.95\linewidth]{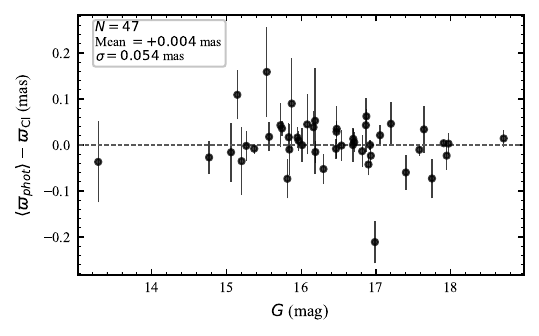}
        \caption{Difference between the mean RRL photometric parallax, and the \gaia DR4 cluster parallax as a function of the mean RRL $G$-band magnitude per cluster. Only clusters with more than 10 
        RRL members are shown.  The error bars represent the total uncertainty, computed as the quadrature sum of the cluster parallax uncertainty, and the standard deviation of the residuals $\varpi_{phot} - \varpi_{\mathrm{Cl}}$, within each cluster. }
        \label{fig:rr_lyrae_distances}
    \end{figure}

\begin{figure}[ht]
        \centering
        \includegraphics[width=0.95\linewidth]{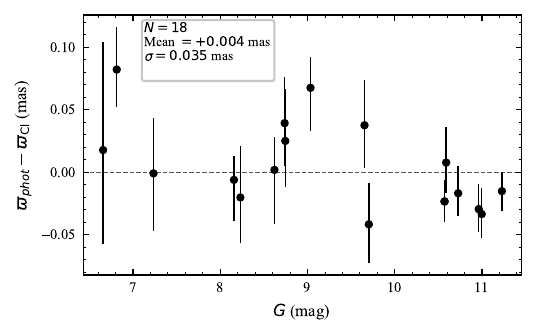}
        \caption{Difference between the DCEP photometric parallaxes and the corresponding cluster parallaxes as a function of \gmag\ magnitude.}
        \label{fig:cepheid_distances}
    \end{figure}

To validate the RRL and DCEP distances derived in
Sects.~\ref{subsec:rrl-distance} and~\ref{sec:distanceMW}, we compared
the mean parallax of each cluster, as inferred from the PW/PWZ
relations, with its \gaia DR4 cluster parallax (the cluster parallaxes
were not used in the calibration). For each cluster, we computed the residual $\Delta\varpi = \langle \varpi_\textrm{phot} \rangle - \varpi_{\mathrm{Cl}}$, where $\langle \varpi_\textrm{phot}  \rangle$ is the mean parallax inferred using the photometric parallaxes. As shown in Fig.~\ref{fig:rr_lyrae_distances}, clusters with more than 10 RRLs show good overall agreement with the \gaia DR4 parallaxes. For clusters with fewer than 10 RRLs, the agreement degrades, likely due to a combination of catalogue contamination, astrometric limitations of individual stars, or blending.  Applying quality cuts could mitigate some of these issues, but in some cases would leave too few stars for a meaningful analysis.    
       Figure~\ref{fig:cepheid_distances} compares the 18 DCEPs in common with the catalogue of \citet{2023A&A...672A..85C} and the \gaia DR4 cluster parallaxes. The mean residual is $\Delta \varpi = 0.004 \pm 0.035$ mas, and the largest deviation is observed for SV Vul, which lies at $\sim 2.7\sigma$ from zero.
    
    \subsubsection{Distance test:  Astrometric vs Photometric DR4 individual parallaxes}\label{sec:distance_test}
    In this section, we analyse the RRL  and DCEP catalogues used in this study, in order to compare and verify the consistency of photometric and trigonometric parallaxes.
    We select sources that have not been used as photometric calibrators, having good solutions and accurate photometric parallaxes, by applying the following selection criteria for the RRLs:\\
    \\
    $\verb+unreliable_astrometry+ = 0$ AND\\
    $\verb+ruwe+ < 1.4$ AND\\
    $\verb+uniformity_index_g+ > 0.95$ AND\\
    $\verb+lc_quality_flag_g+> 10$ AND\\
    $\verb+int_average_g+ < 20$ AND \\
    $\verb+err_distance_kpc/distance_kpc+ < 0.11$ AND\\
    $|z| < 5$\\

Most of these parameters are derived from the list of calibrated RRLs (Table~\ref{table:distances-RRLs}), while $z$ is the normalised difference between photometric and astrometric parallax as corrected for the parallax bias $Z(\xi)$ introduced earlier (and defined in \citealt{DR4-DPACP-207}):
    \begin{equation}
    z=\frac{1/d_{\rm phot}-\left[\varpi - Z(\xi)\right]}{\sqrt{(\sigma_{d_{\rm phot}}/d_{\rm phot}^2)^2+\sigma_\varpi^2+\sigma^2_{Z(\xi)}}}.   
    \label{eq:normalizedresiduals}
    \end{equation}
    In this expression, the \gaia  formal parallax uncertainty, $\sigma_\varpi$,  was inflated by $10\%$ to account for its known underestimation \citep{DR4-DPACP-208}, and the value of 5~$\mu\mathrm{as}$ was adopted for  the uncertainty $\sigma_Z $ on the parallax zero-point \citep{DR4-DPACP-207}.
        
    As for the Cepheids sample, we select sources that satisfy the following  criteria:\\
    \par\noindent
    $\verb+unreliable_astrometry+ = 0$ AND\\
($\verb+Distance_Reliability_flag+= $ "High" OR \\ 
$\verb+Distance_Reliability_flag+= $ "Medium" )\\
    $\verb+ruwe+ < 1.4$ AND\\
    $\verb+uniformity_index_g+ > 0.95$ AND\\
    $\verb+lc_quality_flag_g+> 10$ AND\\
    $\verb+int_average_g+ < 20$ AND\\
    $\verb+(d_err_up_kpc+ + \verb+d_err_low_kpc)/(2*d_kpc)+$ < 0.1 AND\\
    $|z| < 10.0$.\\
    
 The above photometric parameters that are not included in the \gaia\ DR4  archive are derived from the list of calibrated DCEPs (Table D.2).
We also note that in this case $z$ (Eq.~\ref{eq:normalizedresiduals}) includes also the additional, constant, zero-point correction of $\epsilon = -14~\mu\text{as}$ as estimated by the calibration procedure of the DCEPs (see Appendix~\ref{sect:PWZresult}). In addition, the photometric distance uncertainties, $\sigma_{d,\rm phot}$, were inflated by $30\%$ to take into account the excess of variance in the reduced chi-square of the calibration fit, the origin of which deserves further investigation. 
    
    We found  a total of 61\,231 RRLs  and 2449 DCEPs  that were not used as calibrators of the PW relations.  Table~\ref{Tab:astrometry} lists  main statistics (mean and standard deviation) of the straight differences between photometric and bias-corrected astrometric parallaxes.  
    The last two columns of the table also list mean and standard deviation of the normalised residuals, $z$, defined by Eq.\ \ref{eq:normalizedresiduals}, which should be $\langle z \rangle=0$ and $\sigma_z = 1$, if no systematic errors are present and the random uncertainties are correctly estimated.
    
 The mean values $\langle \Delta \varpi \rangle$ do not evidence a significant systematic bias between photometric and astrometric parallaxes of both RRL and DCEP samples. 
However, the dispersion  of the normalised differences of the DCEPs, $\sigma_z=1.38$, shows a residual excess of variance that requires further investigation.

\begin{figure}[htbp]
       \centering
       \includegraphics[width=\hsize]{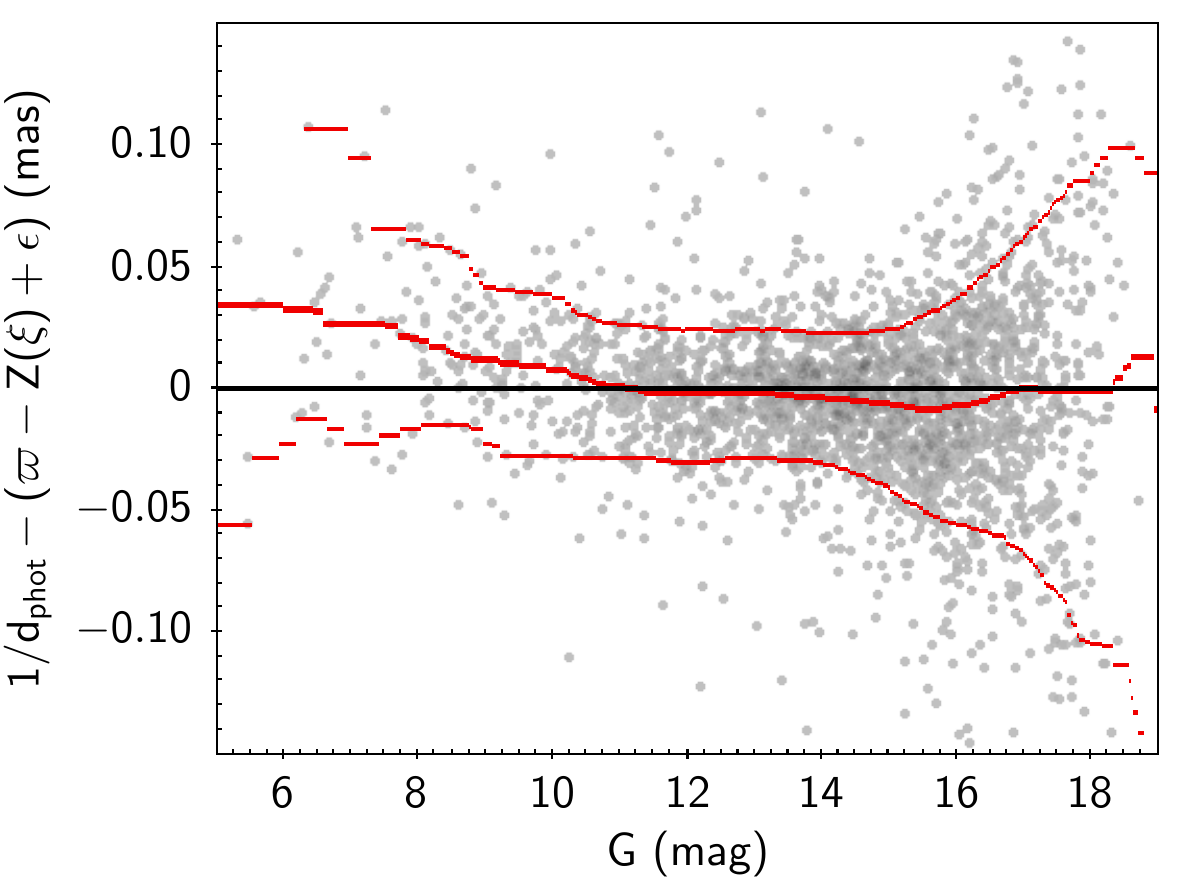}
          \caption{DCEP sample. Distribution of the residuals between the photometric and astrometric parallaxes as a function of $G$ magnitude. 
          Solid lines represent the median and the 10th and 90th percentiles of the distribution.
          Note that the astrometric parallaxes are corrected for the additional bias $\epsilon=-14$ $\mu$as applied to  the calibration of the PWZ relation  (see Appendix~\ref{sect:PWZresult}).
          }
             \label{fig:CEP}
       \end{figure}

    Finally, Fig.~\ref{fig:CEP} shows the distribution of the residuals $\Delta\varpi$ as a function of the \gmag\ magnitude ($\verb+int_average_g+$). Here, the median line evidences a magnitude-dependent trend of about $-7$ $\mu$as mag$^{-1}$ for DCEPs brighter than $G\simeq 10$. As before, if confirmed, this trend requires further investigation.

    \begin{table}
    \caption{Statistics of the residuals $\Delta \varpi = 1/d_{\rm phot} - (\varpi - Z(\xi))$  and the normalized residuals $z$, between the photometric parallax $\varpi_\mathrm{phot}= 1/d_\mathrm{phot}$ and the trigonometric  parallax $\varpi$ corrected for the parallax bias $Z(\xi)$ on the high quality samples of variable stars. Note that the parallaxes of the DCEP sample have been corrected also for the photometric additional term, $\epsilon=-14$ $\mu$as, discussed in Appendix~\ref{sect:PWZresult}. 
        }
    
    \label{Tab:astrometry}
    \centering
    \begin{tabular}{l c c c c c}
    \hline\hline
    Sample & N & $\langle \Delta \varpi \rangle$ & $\sigma_{\Delta \varpi}$ & $\langle z \rangle$ & $\sigma_z$ \\
    & & ($\mu$as) &   ($\mu$as)  & & \\
    \hline
    RRL & 61\,231 & $-1\pm 9$  & $73\pm 12$ & $-0.04$ & 1.10 \\
    DCEP & 2449 & $-2 \pm 7$  & $45\pm 9$ & $-0.12 $  & 1.38 \\
    \hline
    \end{tabular}
    \end{table}

    \section{Gaia pulsating stars as a probe of the Galactic structure, formation and kinematics }
    \label{sec:mw-structure}
    As reliable distance indicators, variable stars have long been vital for mapping the MW \citep[e.g.,][]{kinman_1966, feast_1967}. With proper motions from \gaia astrometry, our ability to map the structure and movement of the MW using these stars has increased in leaps and bounds. In this section, we provide a taste of what is possible with the new catalogues of variable stars described in this paper.
    
    The RRLs are used to trace the Galactic halo, and we use their proper motions, metallicities, and, where available, radial velocities to build a clearer picture of all its substructure and complexity, including the properties of the Sagittarius stream (Sect.~\ref{sec:RRL_substructure}). We trace the different Galactic components in which we find RRLs, and see perhaps the cleanest ever separation of the last major merger's stars from the rest of the halo in terms of their dynamics (Sect.~\ref{sec:RRL_6D}).
    We also use RRLs, DCEPs, and Miras to study the MW's disc, tracing its spiral arms, bar, warp and its chemo-kinematics (Sect.~\ref{sec:disc}). 
    
    Throughout this section, we use a right-handed Cartesian coordinate system, centred on the Galactic centre, where the Sun lies on the X-axis, which points toward the Galactic centre, the Y-axis points in the direction toward l = 90$^\circ$ and the Z-axis toward the North Galactic Pole (b = 90$^\circ$). Following the \texttt{astropy} \citep{astropy:2022}  default `v4.0' assumptions, we adopt a solar distance to the Galactic centre $R_\odot = 8.122$ kpc \citep{2018A&A...615L..15G}, and $z_0 = 20.8$ pc above the Galactic plane \citep{2019MNRAS.482.1417B} 
    with velocity $v_\odot = (v_{X,\odot}, v_{Y,\odot}, v_{Z,\odot}) = (12.9, 245.6, 7.78)$ km s$^{-1}$ \citep{2018RNAAS...2..210D,2004ApJ...616..872R}. When considering rotation around the centre of the Galaxy we treat $\phi$ as increasing clockwise, so that the Sun and other stars on disc-like orbits have positive $v_\phi$ and angular momentum $L_z$. We refer to the Galactocentric cylindrical radius ($R_{GC}$ above) as $R$, in the interests of brevity.  
    
    \subsection{Substructures as traced by RR Lyrae stars in 3D or 5D} \label{sec:RRL_substructure}
    Being excellent distance indicators and metallicity tracers, RRLs serve as a perfect tool to study structures associated with past accretion events, such as the Sagittarius (Sgr) stream \citep{Ibata1994}.
       \begin{figure}
       \centering
       \includegraphics[width=8cm]{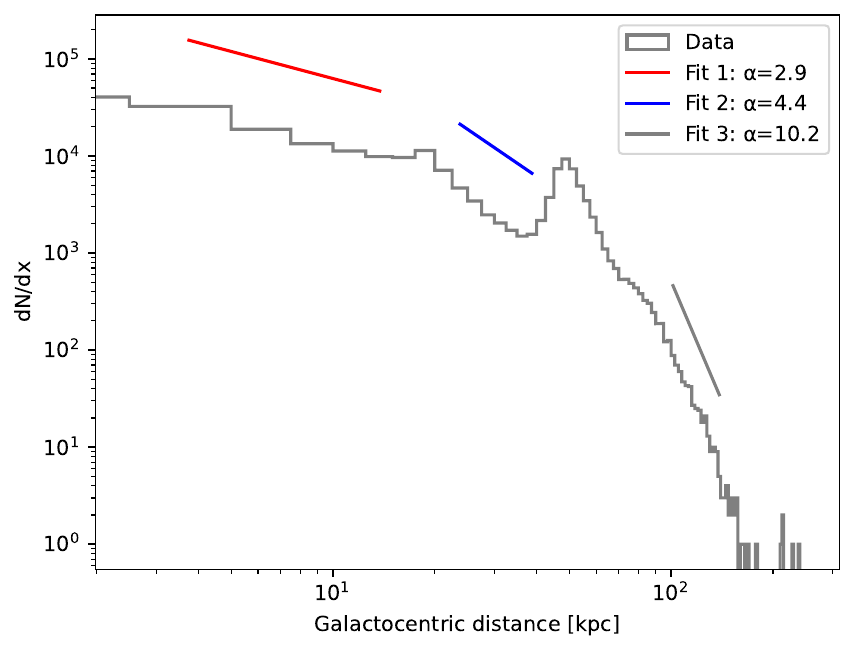}
          \caption{Galactocentric distance distribution of the RRLs. The lines indicate power law fits to the density in 3 different regimes, [2, 15] kpc in red,  [22, 40] kpc in blue and [100, 140] kpc in grey, where the slopes clearly indicate a strong steepening of the density profile from the inner to the outer halo.}
             \label{fig:Distances}
       \end{figure}
  Figure~\ref{fig:Distances} shows the Galactocentric distance distribution of RRLs in our sample. It reveals an overdensity at $\sim$20 kpc, that corresponds to the so-called ``apocentre-pile up" of the \textit{Gaia}-Sausage-Enceladus \citep[GSE,][]{Helmi+2018,Belokurov+2018} debris which corresponds to the Virgo overdensity \citep{Deason2018}. The second noticeable overdensity is at $\sim$50 kpc corresponding to the LMC. The slope of the density profile in between these regions changes from $-2.93 \pm 0.05$ between 2 and 15 kpc, becomes somewhat steeper $-4.4 \pm 0.3$, then shallower, perhaps due to the contribution of the SMC, after which it steepens again to $-10.2 \pm 0.4$ between 100 and 140 kpc, and beyond.  
    
    \begin{figure*}
       \centering
    \includegraphics[width=16cm]{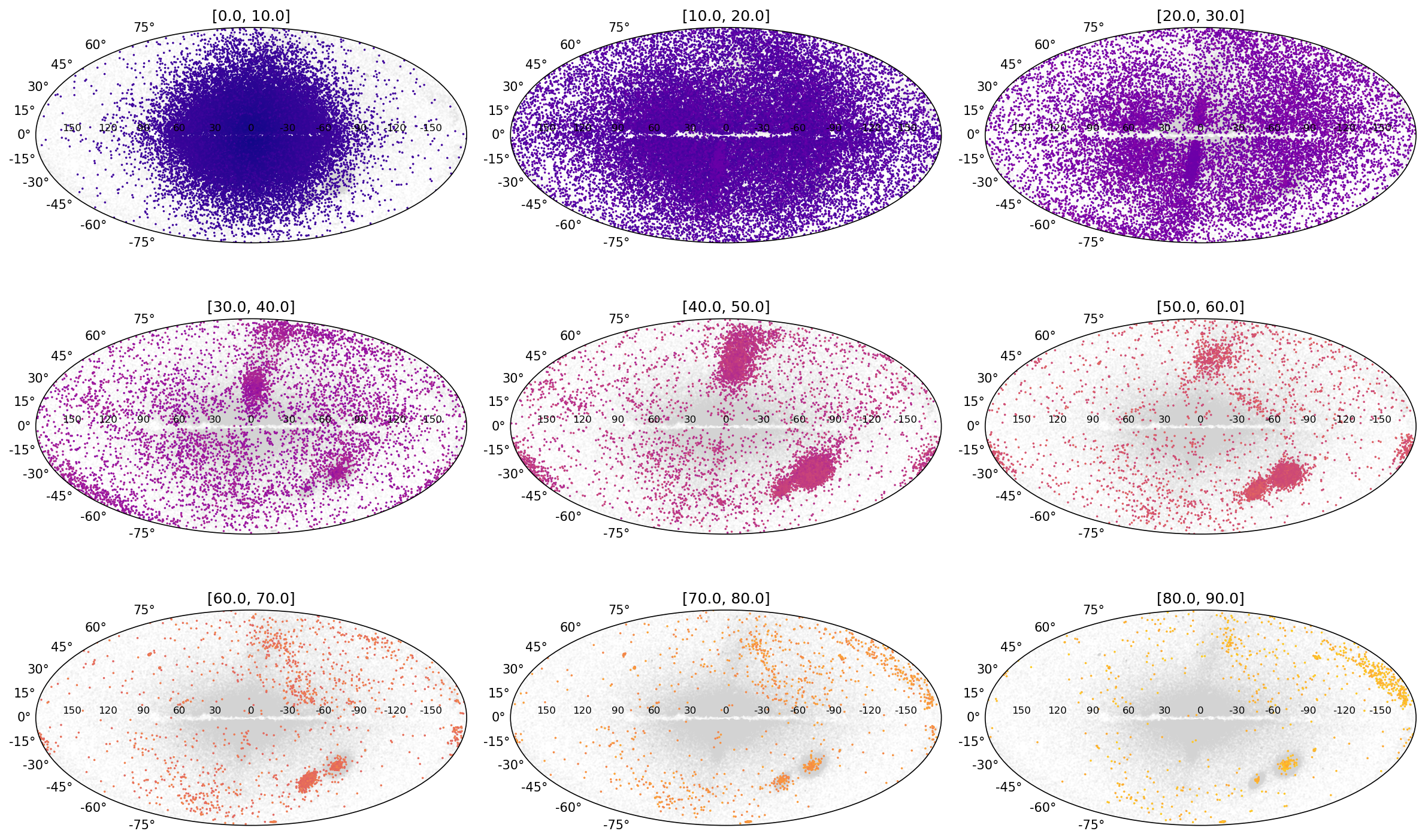}
          \caption{Sky distribution of RRLs in several Galactocentric distance slices. The grey background in all panels show the distribution for all distances. An animation of the sky distribution through different distance slices is available online. 
          }
             \label{fig:sky-distance}
    \end{figure*}
    
    \subsubsection{A global view of halo substructures} 
    Figure~\ref{fig:sky-distance} shows the sky distribution of RRLs in Galactic latitude and longitude for different Galactocentric distance slices. It reveals how beyond 10 kpc from the Galactic centre, substructures are already apparent, revealing a history of mergers and accretion events from the past, ongoing and also in response to those that are still incoming. For example, the distance slice  $[10,20]$~kpc shows the Virgo overdensity at high $b$, which can also be seen between 20-30 kpc, where also the Sagittarius dwarf and its streams (especially the trailing) are clearly apparent. Between 30 and 50 kpc, 
    the leading stream, the LMC and SMC become clear, as well as some other localized overdensities. 
    The 40-50 kpc slice reveals a small northern extension of the LMC, perhaps associated with the leading arm, while a southern extension perhaps tracing the Magellanic stream starts to be apparent between 30-40 kpc. Both galaxies are visible over a relatively large range of distances, which primarily reflects the distance uncertainties, but may have a contribution from crowding in dense fields (see Appendix~\ref{app:more_mapping} for other similar examples). 
     For distances beyond 60 kpc, the Sagittarius streams are prominent, as well as an overdensity for  $l = -30^\circ$ to $0^\circ$ and positive latitude  
    (and an overdensity mirrored in $l$ and $b$ towards the southern hemisphere). It has been suggested that these are associated with the response of the Galactic halo to the infall of the Magellanic Clouds \citep[e.g.][]{Conroy2021}. 
    \begin{figure*}
       \centering
    \includegraphics[width=16cm]{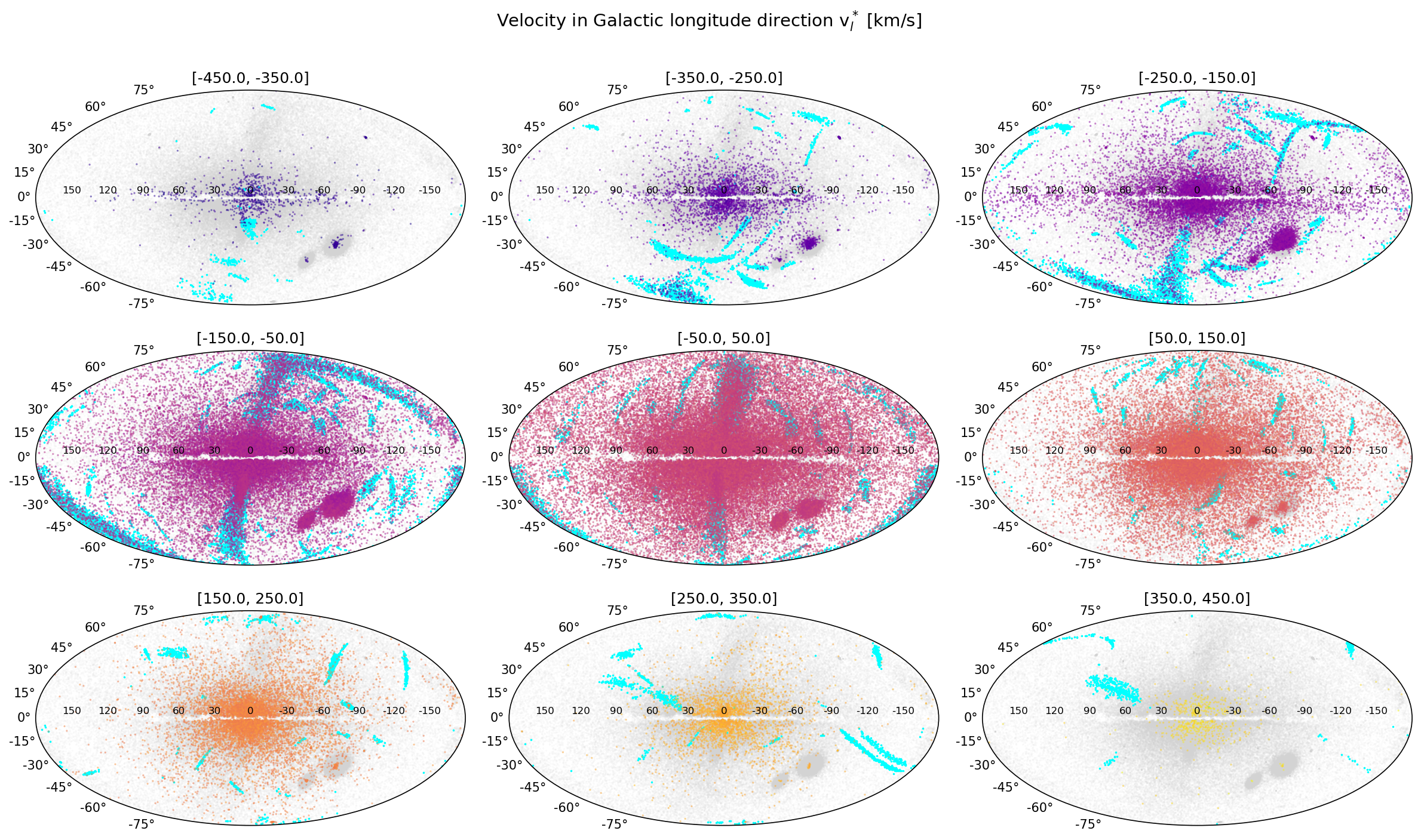}
    \caption{Sky distribution of RRLs sliced according to the $v_l^*$ (online animation). The cyan coloured points correspond to streams from the compilation of \citet{bonaca2025}. Many streams are traced well by RRLs, a particularly nice example being the Orphan-Chenab stream in the top right panel (see also Fig.~\ref{fig:vlat}).}
    \label{fig:vlon}
    \end{figure*}
    
    Figure~\ref{fig:vlon} shows the distribution of RRLs on the sky, but now sliced according to their projected kinematics, namely velocity in longitude $v_l^*$. In Appendix~\ref{app:more_mapping} we also show the equivalent plot for velocity in latitude $v_b^*$. These velocities are defined as $v_{l}^* = v_l - v_{l\odot}$ and $v_{b}^* = v_b - v_{b\odot}$, where $v_l = 4.74 \, d \, \mu_{l} \cos{b}$ and $v_{b} = 4.74 \, d \, \mu_{b}$, and have been corrected for the reflex motion of the Sun ($v_{l\odot}, v_{b\odot}$). Figure~\ref{fig:vlon} (and less so Fig.~\ref{fig:vlat} in Appendix~\ref{app:more_mapping}) reveals numerous substructures, many of which are known. They are interestingly  prominent for $v_l^* \sim -250,-150\ \rm km\ s^{-1}$, where the extent of the Orphan-Chenab stream is very noticeable. To aid the identification of substructures we have added the streams from the compilation of \citet{bonaca2025} in cyan, and in Fig.~\ref{fig:vlat} the streams are labelled with their names. For these, the member stars are not necessarily RRLs, and their distances and proper motions (and hence projected velocities) are those reported in the catalogue, i.e. not from DR4 data. Note that in these figures, the extension of the LMC towards the leading direction suggested in Fig.~\ref{fig:sky-distance} appears to be less conspicuous, and this is even less clear towards the trailing direction. 
    
    \subsubsection{Sagittarius streams} \label{sec:Sgr_stream}
\begin{figure}
       \centering
       \includegraphics[width=\linewidth]{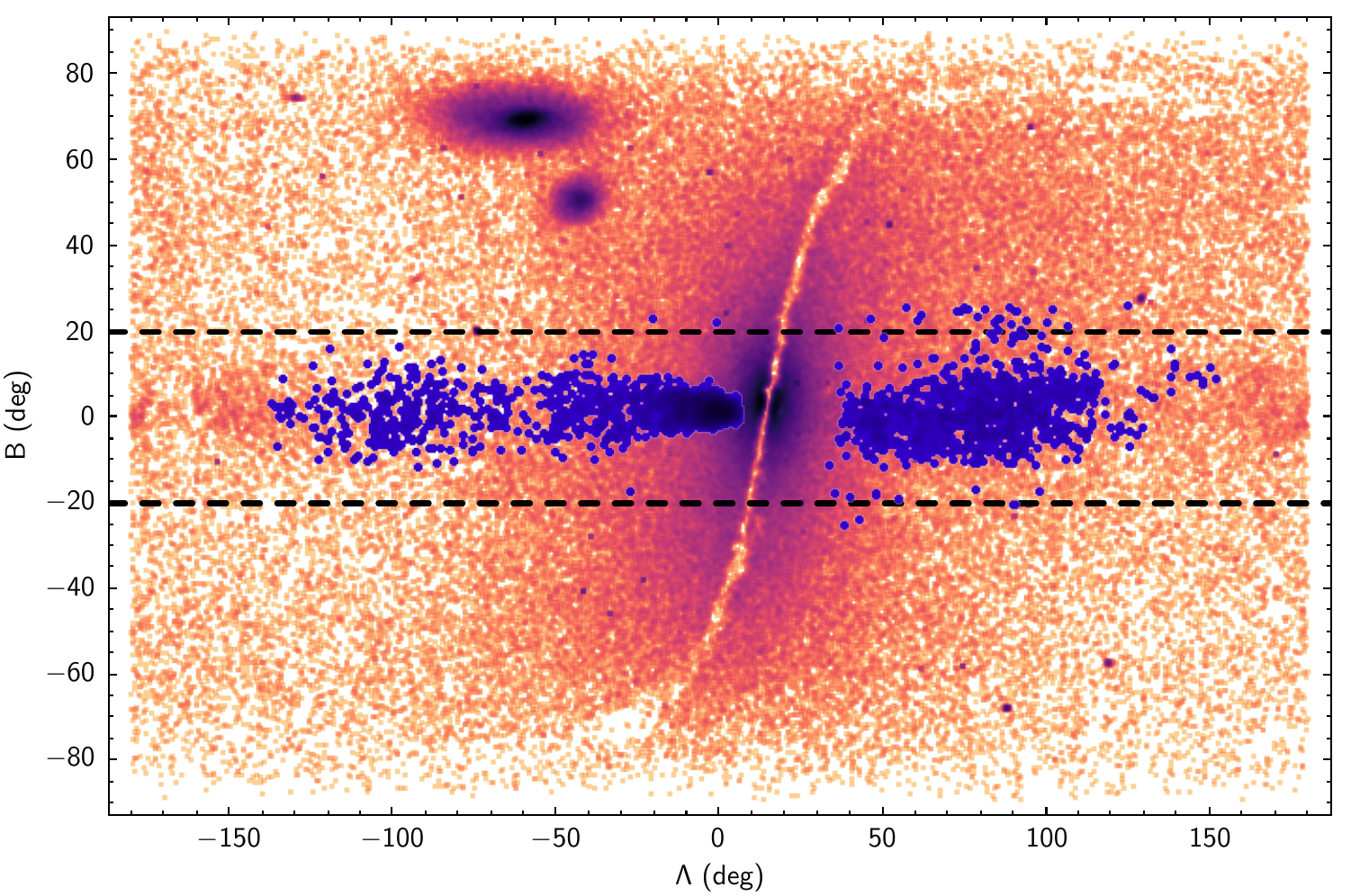}
          \caption{Density map of RRLs from our sample in the Sgr coordinate system ($B$ versus $\Lambda$), as defined by \citet{Vasiliev2021}. The dashed black lines correspond to $B=20^\circ$ and $B=-20^\circ$. Highlighted in blue are RRLs from {\it Gaia} DR3 that have  counterparts in \cite{Ramos2022} catalogue of Sagittarius members (the RRLS-SGR-R22 sample from \citealt{Muraveva2025}). The DR4 RRL  data appear to probe a longer stream.}
             \label{fig:sgr_lambda_beta}
       \end{figure}

    We employed the \texttt{gala} Python package \citep{gala} to  transform the coordinates and proper motions of the RRLs in our sample into the $(\Lambda, B)$ coordinates and proper motions ($\mu_{\Lambda}$ and $\mu_{B}$) defined by the orbit of the Sgr dwarf spheroidal (dSph) galaxy as presented by \citet{Vasiliev2021}. Within this frame, $\Lambda$ increases toward the leading arm and equals zero at the centre of the Sgr remnant.  The orbital pole of the Sgr plane is at $B = 90^\circ$ ($l = 273^\circ.75$, $b = -13^\circ.46$ in Galactic coordinates). The distribution of RRLs in our sample across the $\Lambda$--$B$ plane is shown in Fig.~\ref{fig:sgr_lambda_beta}. The Sgr main body and its stream, which spans the entire sky, are prominently visible within the range $B = [-20^\circ, 20^\circ]$. 
    
    We isolated Sgr stream member candidates from our sample by applying a modified version of the selection procedure introduced by \citet{Ibata2020} and optimised by \citet{Muraveva2025}. This identifies stars as being part of the main body, or leading and trailing arms of the Sgr stream, and we add a ``far-arm'' selection to capture trailing-arm  stars near the apocentre in the vicinity of the globular cluster NGC~2419 \citep[e.g.,][]{belok14, Sesar2017, bellaz20, davies24}. Our final sample of Sgr stream RRLs 
    contains 12\,719 stars. The details of these selections, and figures illustrating the stars selected in each component are given in  Appendix~\ref{subsec:appendix_sgr}.

    Photometric metallicities are available for 10\,669 RRLs 
    in this sample. The mean of the metallicity distribution of these stars is $-1.62 \pm 0.25$~dex. 
    Table~\ref{tab:structures} summarises the total number of RRLs identified within each substructure along with their respective mean metallicities. 
     A metallicity trend is present across the system. 
    The main body is the most metal-rich component of the Sgr system, followed by the slightly more metal-poor trailing arm, the leading arm, and finally the far arm, which is significantly more metal-poor. 
    This trend aligns well with  previous studies \citep{Ramos2022, Sun2025, Muraveva2025}. The lower metallicities of the leading and far arms, which contain stars stripped during earlier epochs according to the \citet{Vasiliev2021} model, suggest  that a metallicity gradient was already established in the Sgr  progenitor at the time of RRL  formation ($\sim$10~Gyr ago), with metal-rich stars  concentrated in the core and metal-poor stars in the outer halo. However, it is worth noting that the lower mean metallicity observed in the far arm could potentially be influenced by contamination from MW halo RRLs. 
    There is a small-to-negligible metallicity gradient along the leading and trailing arms of $(-0.8 \pm 0.3) \times 10^{-3}$~dex~deg$^{-1}$ and $(0.3 \pm 0.3) \times 10^{-3}$~dex~deg$^{-1}$, respectively. Within the main body, there is a tentative gradient of $-0.010 \pm 0.005$~dex~kpc$^{-1}$ amplitude in the sense that the more metal-rich RRLs are concentrated closer to the centre of the Sgr progenitor (see Appendix~\ref{subsec:appendix_sgr} for figures illustrating these trends).
    
    \begin{table}
    \caption{Weighted mean metallicities and corresponding weighted standard deviations for RRLs across different substructures of the Sgr stream.}\label{tab:structures}
    \centering
    \begin{tabular}{lccc}
    \hline \hline
     Name & N & Mean [Fe/H] & $\sigma_{\rm [Fe/H]}$\\
       &   &  (dex) & (dex) \\
     \hline
    Main body & 5794 &  $-1.58$ & 0.22 \\
    Trailing arm & 1299 &  $-1.63$ & 0.23 \\
    Leading arm & 3121 &  $-1.70$ & 0.25 \\
    Far arm & 60 & $-1.87$ & 0.32  \\
    \hline
    \end{tabular}
    \end{table}

    \subsection{RR Lyraes' 6D perspective} \label{sec:RRL_6D}
       \begin{figure*}[]
       \centering
       \includegraphics[width=\hsize]{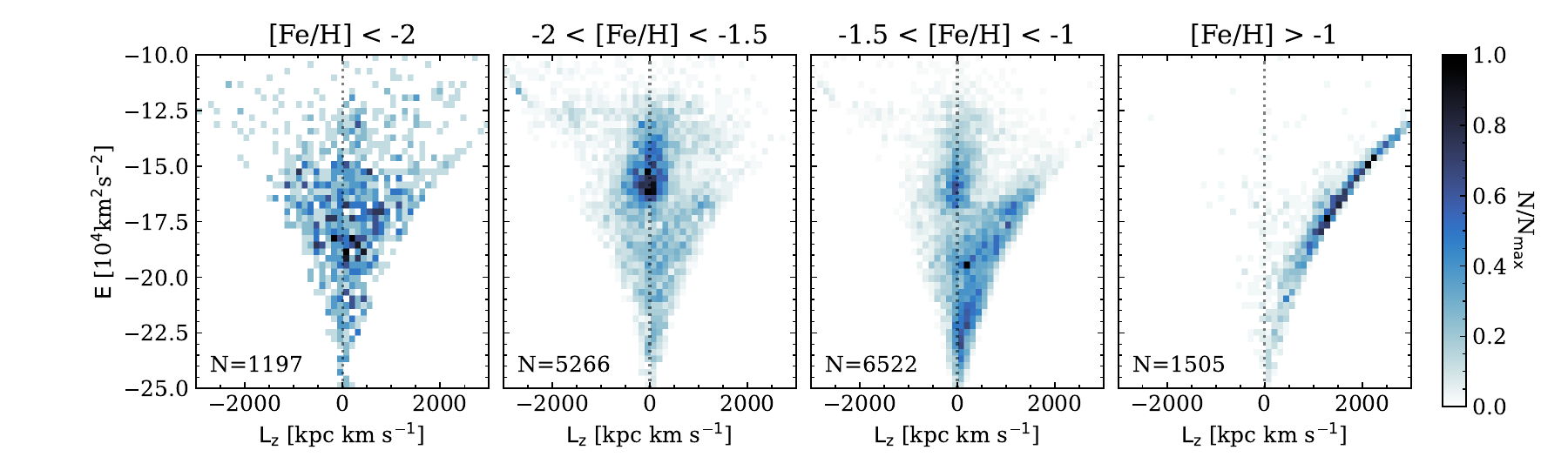}
       \includegraphics[width=\hsize]{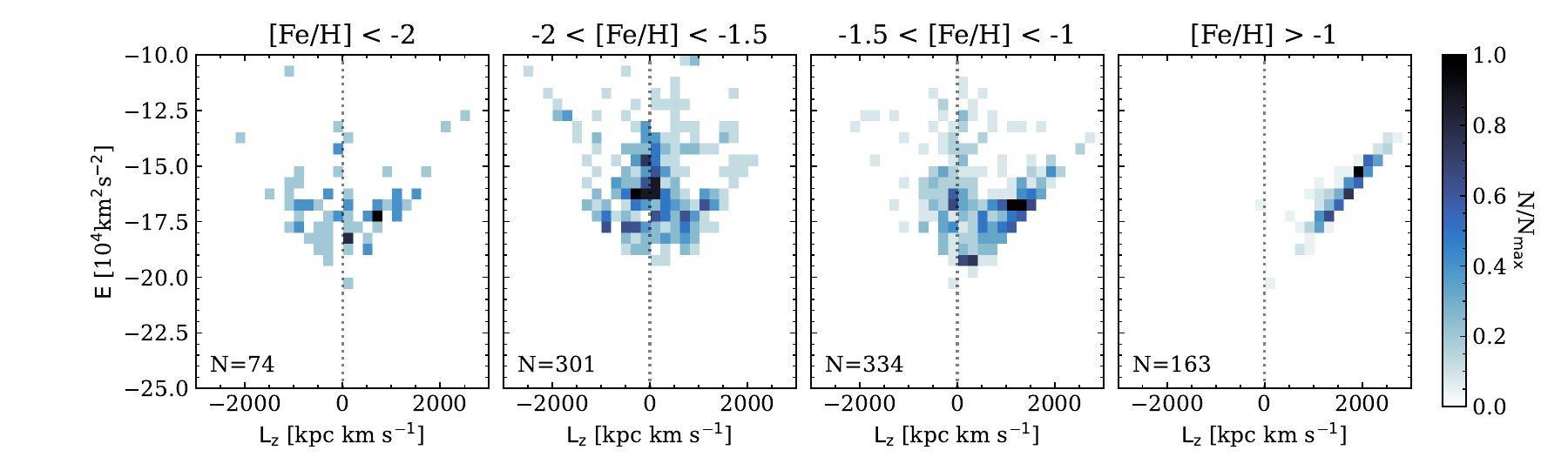}
          \caption{Orbital distribution of the RRLs in energy and angular momentum, divided into separate plots by metallicity. The upper panels show the full sample of RR Lyrae with \texttt{gaia\_source} radial velocities, while the lower panels show only those from a curated subsample. A thin dotted line marks the dividing line between prograde and retrograde orbits, $L_z=0$. The GSE shows up clearly in the middle two panels, especially in the upper row, separated from the lower energy, low angular momentum stars.}
             \label{fig:JE}
       \end{figure*}
 
To investigate the dynamics of the RRL sample, we calculate orbital integrals for all {\bf $16\,111$} of those that have measured radial velocities in the DR4 \texttt{gaia\_source} table\footnote{Of the $16 \,111$ sources, 209 have |RV| > 500 km/s; such velocities are most likely spurious, and 174 of them belong to the fainter group without epoch RVs (Sect. 2.3). Given their small number, they do not affect the results presented below.}. We use the \cite{mcmillan17} gravitational potential, rescaled to be consistent with our assumed solar position and velocity, for the calculations. 
    
In Figure~\ref{fig:JE} we show the distribution in energy $E$ and angular momentum $L_z$ divided into different panels by metallicity. For stars with ${\rm [Fe/H]}<-2$, there is a broad distribution of angular momenta at any given energy, while for ${\rm [Fe/H]}>-1$ the stars are strongly concentrated in disc-like orbits with almost all of their kinetic energy in rotation within the disc of the MW. The central panels, with metallicities between $-2$ and $-1$, show the remnants of the MW's last major merger (GSE) standing out remarkably distinctly as a clump of stars at low angular momentum with $E\gtrsim-1.7\times10^5\,{\rm km}^2\,{\rm s}^{-2}$. There is a slight tilt to the GSE in these plots, in the sense that stars with higher energies tend to have slightly more prograde orbits, while those more bound appear to be slightly more retrograde. The appearance of the GSE is consistent with that seen in \citet{2023MNRAS.518.6200B} and \citet{2024ApJ...964..104M}, but it stands out more clearly in this sample than in either of these studies. 

To ensure that this result is robust to errors or biases in the determination of radial velocities for RRLs, we show in the bottom panels of Fig.~\ref{fig:JE} the same distribution for a highly curated subsample with radial velocities determined in the RRL analysis (see section \ref{sec:radialvelocity-analysis}). These 935 objects have been further selected based on strict quality flags applied to their {\it Gaia} DR4 derived parameters, ensuring reliable distances, line-of-sight velocity ($\verb+average_rv+$) and metallicities (see Sect.~\ref{Sect:selection_consolidated_RRLs} for details). With a much reduced sample, the bottom panels of Fig.~\ref{fig:JE} inevitably reveal much noisier distributions, leading to a somewhat less sharp separation of GSE stars compared to the top panels.
    
   \begin{figure*}[]
   \centering
   \includegraphics[width=\hsize]{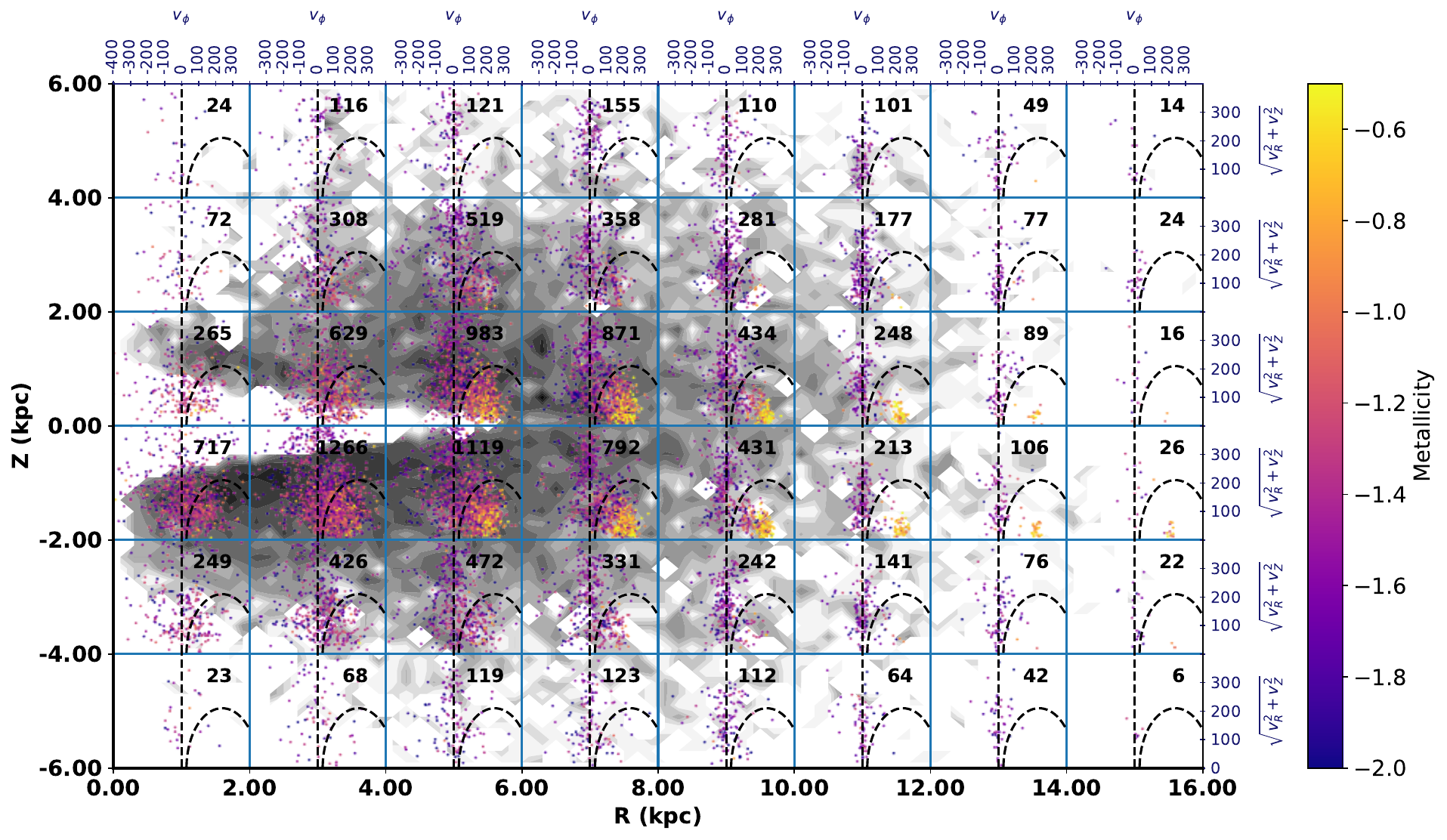}
      \caption{Galactic map of the Toomre diagrams 
      colour-coded by metallicity. The circular dashed line delimits the regions where the thin- and thick-disc stars are dominant. The vertical dashed line, $v_\phi=0$, separates prograde and retrograde rotating stars. Halo stars are preferentially located at positive $v_\phi$ in many panels. 
      The global ($R$, $Z$) distribution is shown in the background with grey levels. In each subpanel the number of stars is indicated.}
         \label{fig:toomre_met}
   \end{figure*}

       \begin{figure*}[]
       \centering
       \includegraphics[width=\hsize]{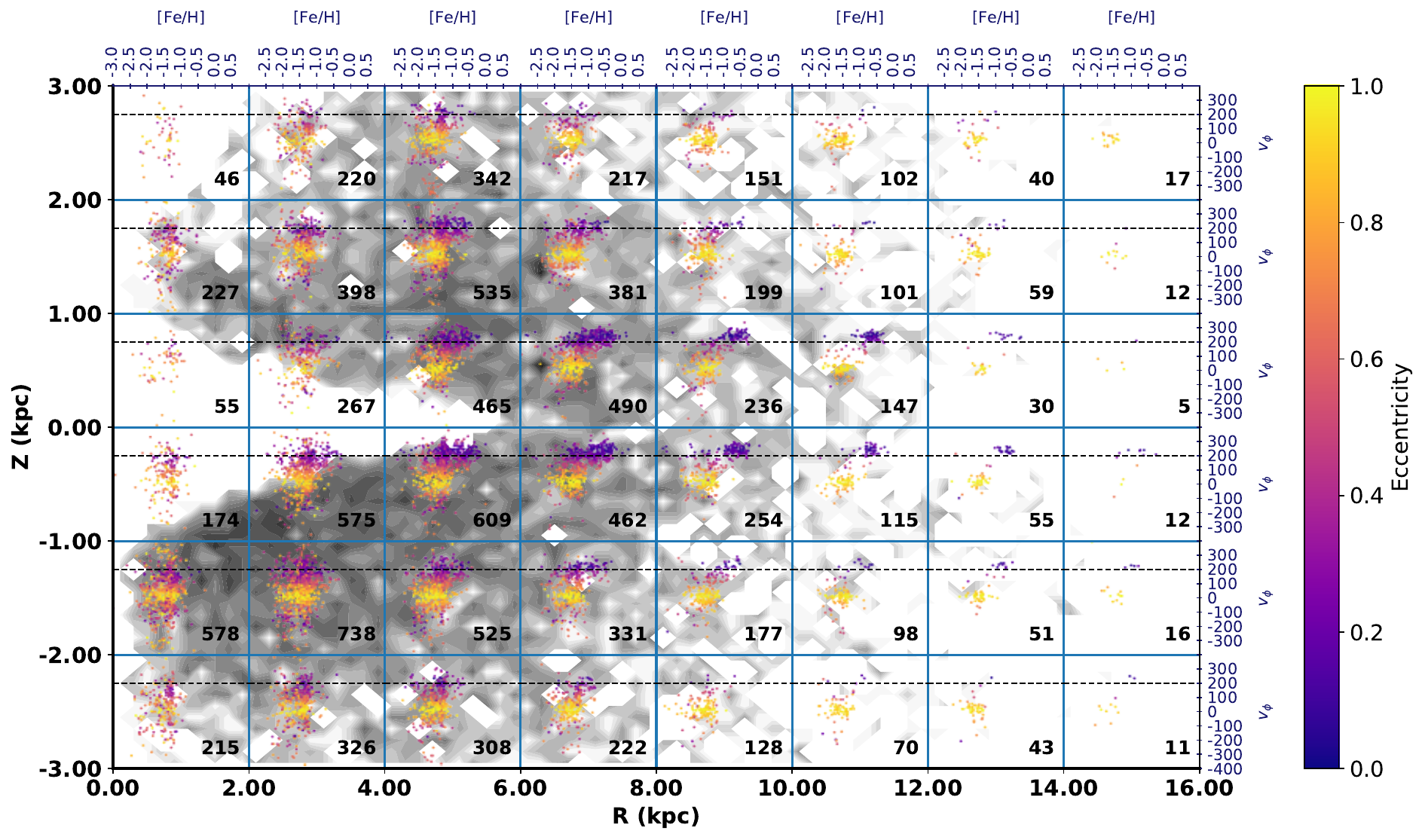}
          \caption{Galactic maps of the RRLs in azimuthal velocity $v_\phi$ vs.[Fe/H], colour-coded by eccentricity. The horizontal dashed line, $v_\phi=200\ \rm km\ s^{-1}$, evidences the fast rotating disc population.}
             \label{fig:Vphi_vs_FeH}
       \end{figure*}

To investigate the chemo-dynamical properties of our RRL sample as a function of Galactic spatial location,  we focus on the $15\,639$ objects with reliable classification, photometric distance, $\verb+ruwe+<1.4$ and on the subset of $14\,105$ sources with no problems in the metallicity estimates\footnote{In addition, members of NGC 3201 and NGC 5139 are removed.}. For a comprehensive Galactic map of substructures, in Fig.~\ref{fig:toomre_met}, we project a grid of Toomre diagrams over the physical $R-Z$ plane (where $R$ represents the cylindrical Galactic radius and $Z$ is the height above/below the midplane). This spatial distribution is displayed in the background of the mosaic, while the individual subplots present the corresponding Toomre diagrams ($\sqrt{v_R^2 + v_Z^2}$ versus $v_{\phi}$), colour-coded according to metallicity $\rm [Fe/H]$. The eccentricity of orbits is a very strong function of $v_{\phi}$, in the sense that stars near $v_{\phi}=0$ are on the most eccentric orbits, which we illustrate in Appendix~\ref{app:more_mapping}, with a grid of Toomre diagrams coloured by eccentricity (Fig.~\ref{fig:toomre_ecc}).

    Looking at the spatial grid in Fig.~\ref{fig:toomre_met}, we can trace the transition between different Galactic components: \\
    1. \textit{Gaia}-Sausage-Enceladus. The GSE, so clearly seen in the $E$-$L_Z$ plane (Fig.~\ref{fig:JE}), is prominent across a wide spatial range. For instance, examining the panels corresponding to the inner disc and Solar Neighbourhood ($6.0<R<8.0\ \rm kpc$, $|Z|<2.0\ \rm kpc$), the GSE is clearly recognisable in the intermediate metallicity ($\rm [Fe/H] \sim -1.6$) stars near $v_{\phi}=0$, (i.e., on high-eccentric orbits $e \gtrsim 0.7$). This is very clearly not confined to the Solar Neighbourhood; it can be traced consistently up to high vertical distances ($|Z|> 4\ \rm kpc$) and across both the inner and outer Galactic regions, proving the extensive spatial distribution of this major merger remnant.\\
    2. {\it Retrograde Substructures.} 
    In the retrograde region ($v_{\phi} < 0\ \rm km\ s^{-1}$), we can identify known accreted substructures, such as Sequoia \citep{Myeong+2019} and Thamnos \citep{Koppelman+2019}. These objects are visible in several panels at low-to-intermediate $v_{\phi}$ and are distinctly metal-poor (Fig.~\ref{fig:toomre_met}) with high eccentricities. \\
    3. {\it The Outer Halo.}
    At extreme heights and radii (for instance, in the outer-disc panels where $12.0<R<14.0\ \rm kpc$ and $4.0<|Z|<6.0\ \rm kpc$), the data becomes sparser, but the transition to a halo-dominated regime is clear. Interestingly, in many of these halo-dominated panels, the stars seem preferentially located at positive prograde velocities ($v_{\phi} > 0\ \rm km\ s^{-1}$). These metal-poor, high-eccentricity stars likely represent a combination of an outer prograde halo and the wings of the thick disc stretching to high altitudes.\\
    4. {\it The Inner Galaxy} ($R< 4\ \rm kpc$). The inner regions have a complex chemical structure. While there is a concentration of relatively metal-rich stars ($\rm [Fe/H] > -0.8$) typical of the inner disc and the metal-rich component of the bulge, we also observe a non-negligible fraction of highly metal-poor stars ($\rm [Fe/H] < -1.5$) extending to high vertical distances $|Z|$. This points to the coexistence of the young/intermediate-age metal-rich bar/disc populations with an ancient, metal-poor spheroidal component (the classical inner halo or ancient bulge).\\
5. {\it The disc population}. Close to the Galactic plane ($|Z|< 2\ \rm kpc$ and $R>4$ kpc), the stellar distribution is dominated by metal-rich stars ($\rm [Fe/H] > -1$) on low-eccentricity ($e \lesssim 0.3$) orbits and disc prograde rotation ($150 < v_{\phi} < 250\ \rm km\ s^{-1}$). 
    
    \begin{figure*}
       \centering
        \includegraphics[width=0.49\linewidth, height=5cm]{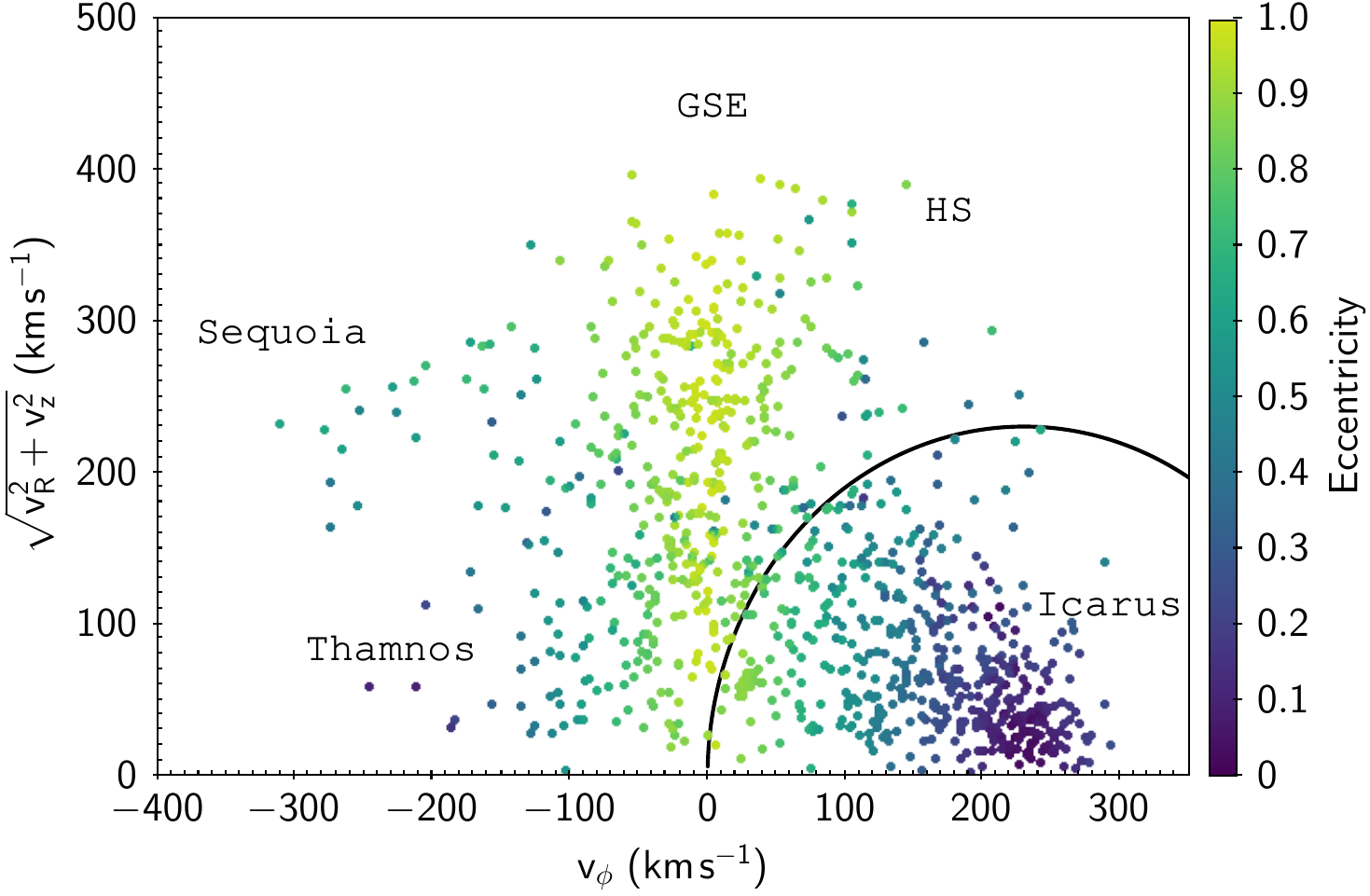}  
        \hspace{0.1cm}
    \includegraphics[width=0.49\linewidth, height=5cm]{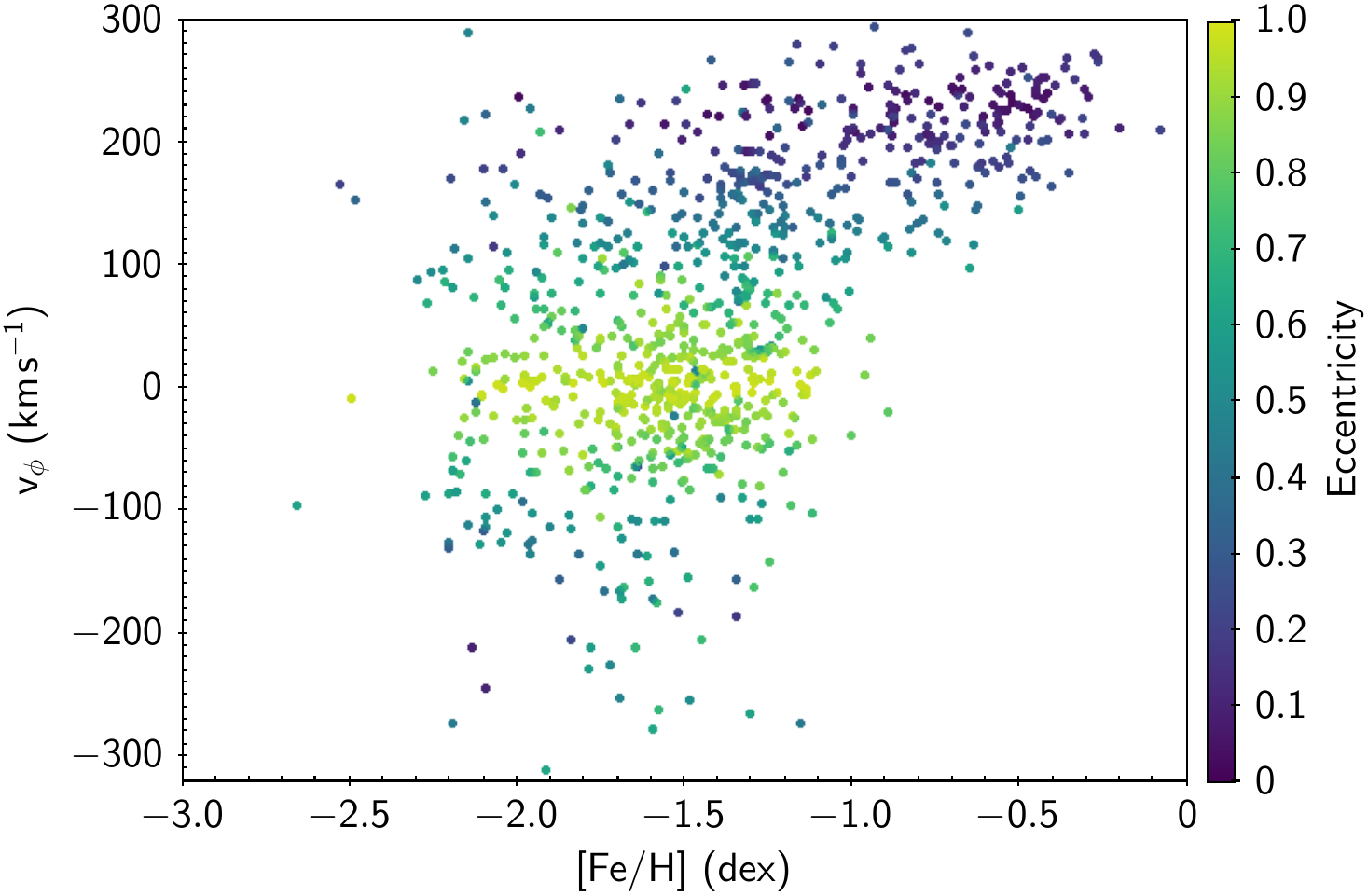} 
        \caption{Chemo-dynamical distribution of 935  RRLs from the high-quality subsample. 
        The Toomre diagram (left panel) and the $v_\phi$-Metallicity distribution (right panel). 
         }
        \label{fig:sample_best}
    \end{figure*}
    
   Figure~\ref{fig:Vphi_vs_FeH} shows a detailed view of the chemo-kinematics  of the disc population with $R <16$ kpc and $-3 < Z < 3$  kpc. The panels present the distribution $v_\phi$ vs. [Fe/H] of the RRLs colour-coded by orbital eccentricity and selected within the different $(\Delta R, \Delta Z)$ volumes. 

   Due to the strong interstellar extinction and crowding, the inner disc ($R \la 4$ kpc) is dominated by bulge and halo stars described in the previous paragraph.
    
    For $4 < R < 8$ kpc the presence of an RRL population of thick disc stars between $-2<Z<+2$ kpc  with eccentricity $e \approx 0.3$ and low metallicity, $-1<$[Fe/H]$ <-0.5$, becomes evident.  In the Solar annulus ($8<R<10$ kpc) the number of thick disc stars with $v_\phi \approx 180$ $\rm{km~s^{-1}}$  declines and disappears in the outer disc ($10<R<16$ kpc), as expected by the short radial scale-length, $h_R\simeq 2$ kpc, of the $\alpha$-enhanced thick disc population \citep{Bovy2012}.  
    
     Conversely, the fraction of fast rotating disc population with $v_\phi \simeq 200$ km~s$^{-1}$ and  [Fe/H] $\ga -1$ is increasing for $R>8$ kpc. We suppose that some of these objects correspond to low-$\alpha$ thin disc stars younger than 9 Gyr and belonging to binary systems. 
     Such stars had an initial mass greater than that of classical RRL progenitors, but have been affected by mass loss during their red giant phase \citep[see e.g.][]{Bobrick2024, Zhang2025}.  
    However, it is unlikely that the binary scenario can explain the origin of all the metal-rich RRLs    with thin disc kinematics shown in Fig.~\ref{fig:Vphi_vs_FeH}.  An alternative model that can explain the presence of a significant fraction of thin disc RRLs 
    with age greater than 10 Gyr is the co-formation of both the MW high- and low-$\alpha$ disc populations, as suggested by \citet{Beraldo2020} and \citet{Grisoni2026}. Further considerations on this issue are reported in Sect.\ \ref{sec:disc-RRLs}.
 
    To complement the global large-scale mapping presented above, we focus our analysis on our highly curated subsample. 
    While the full sample (discussed above) allows us to model the broad transitions from the inner Galaxy to the outer halo globally, this high-quality subsample offers a statistically robust look at local structures with unprecedented clarity. 
    Figure~\ref{fig:sample_best} displays the Toomre diagram (left) and the $v_\phi$-Metallicity distribution (right) of this subsample, colour-coded by eccentricity. Several prominent accreted and substructured features are clearly distinguishable: 
    Dominating the centre of the diagram, the GSE is characterized by high eccentricities ($e \gtrsim 0.7$), a net rotational velocity centred near zero ($v_\phi \sim 0\ \rm km\ s^{-1}$), and a broad vertical extension reflecting its highly radial orbits. 
    In the strongly retrograde region, we clearly isolate Sequoia at high energies ($v_\phi \sim -300\ \rm km\ s^{-1}$, $\sqrt{v_R^2 + v_Z^2} \sim 250\ \rm km\ s^{-1}$), flanked by Thamnos at lower kinematic energies. 
    On the prograde side, at high vertical energy, we trace the Helmi Stream \citep{Helmi+1999}. Conversely, below the solid black curve, the velocity space is dominated by canonical disc stars. In addition, this region is also the locus of Icarus, a population of metal-poor stars suggested to be (at least in part) the debris of an ancient coplanar merger of a dwarf galaxy accreted on a low-inclination orbit \citep[][]{ReFiorentin+2024, ReFiorentin+2021}. 
    
    To shed light on their nature, we again inspect the chemo-dynamical plane defined by azimuthal velocity against metallicity ($v_\phi$ vs. $\rm [Fe/H]$) colour coded by eccentricity, shown in the right panel of Fig.~\ref{fig:sample_best}. Here, we see evidence of  a metal-poor disc population with $-2.5 < \rm [Fe/H] < -1.0$ dex.
    
    The origin of these stars is still a matter of debate. Currently, the two main scenarios are:
    (1) debris of ancient accreted systems \citep[][]{ReFiorentin+2024, Mardini+2022};
    (2) primordial in-situ disc stars: a metal-weak disc population that formed in situ during the very early stages of the MW's assembly, prior to the rapid chemical enrichment of the Galactic plane \citep[][]{Feltzing2023, Nepal+2024}.
    
    Distinguishing between an accreted or in-situ origin for these prograde, metal-poor disc stars requires more than 3D kinematics and overall metallicity. Detailed chemical abundance patterns (e.g., $[\alpha/\rm Fe]$, odd-Z, and iron-peak elements) act as diagnostic chemical fingerprints. In this regard, the synergy between upcoming \gaia data releases (which will further refine the kinematics) and ongoing high-resolution, ground-based spectroscopic surveys (such as APOGEE, GALAH, WEAVE, and 4MOST) will be essential to definitively reconstruct the history of this transitional population.
     
    \subsection{Milky Way disc seen through variable stars} \label{sec:disc}
    In this section we discuss the structure of the Galactic disc as traced by the samples of DCEPs, Miras and RRLs analysed in this work.  
    
    \subsubsection{Spiral arms, disc warp and phase space traced by classical Cepheids}
\label{sect:spiralArms}
    
    DCEPs are known tracers of the young and kinematically cold MW disc, with ages on the order of a few hundred Myr. 
They have been used to trace the MW spiral structure (e.g., \citealt{DR3_Drimmel2023,Lemasle2022,Semczuk2023,Drimmel2025}) and the warped disc (e.g., \citealt{Chen2019,Skowron2019a,Skowron2019}). To assess the spatial distribution of  DCEPs 
within the context of known Galactic morphology, we overlaid 
various spiral arm models from the literature onto a selected sample, comprising $3588$ DCEPs with high distance reliability (\texttt{Distance\_Reliability = 'High'}), extracted from our updated catalogue. 

To highlight the main coherent non-axisymmetric structures against the background disc, we generated a two-dimensional Difference-of-Gaussians (DoG) wavelet density map in the Galactocentric plane $(X, Y)$ using a $400 \times 400$ grid over a range of $\pm 22~\text{kpc}$. A fine scale filter ($\sigma_1 = 0.5~\text{kpc}$) was subtracted from a broad background filter ($\sigma_2 = 3.0~\text{kpc}$). The resulting Cartesian density field was interpolated onto a smooth polar grid $(R, \theta)$ via bivariate regular-grid interpolation using \texttt{SciPy} \citep{Virtanen2020}. 

\begin{figure*}[t!]
    \centering
    \includegraphics[width=\textwidth]{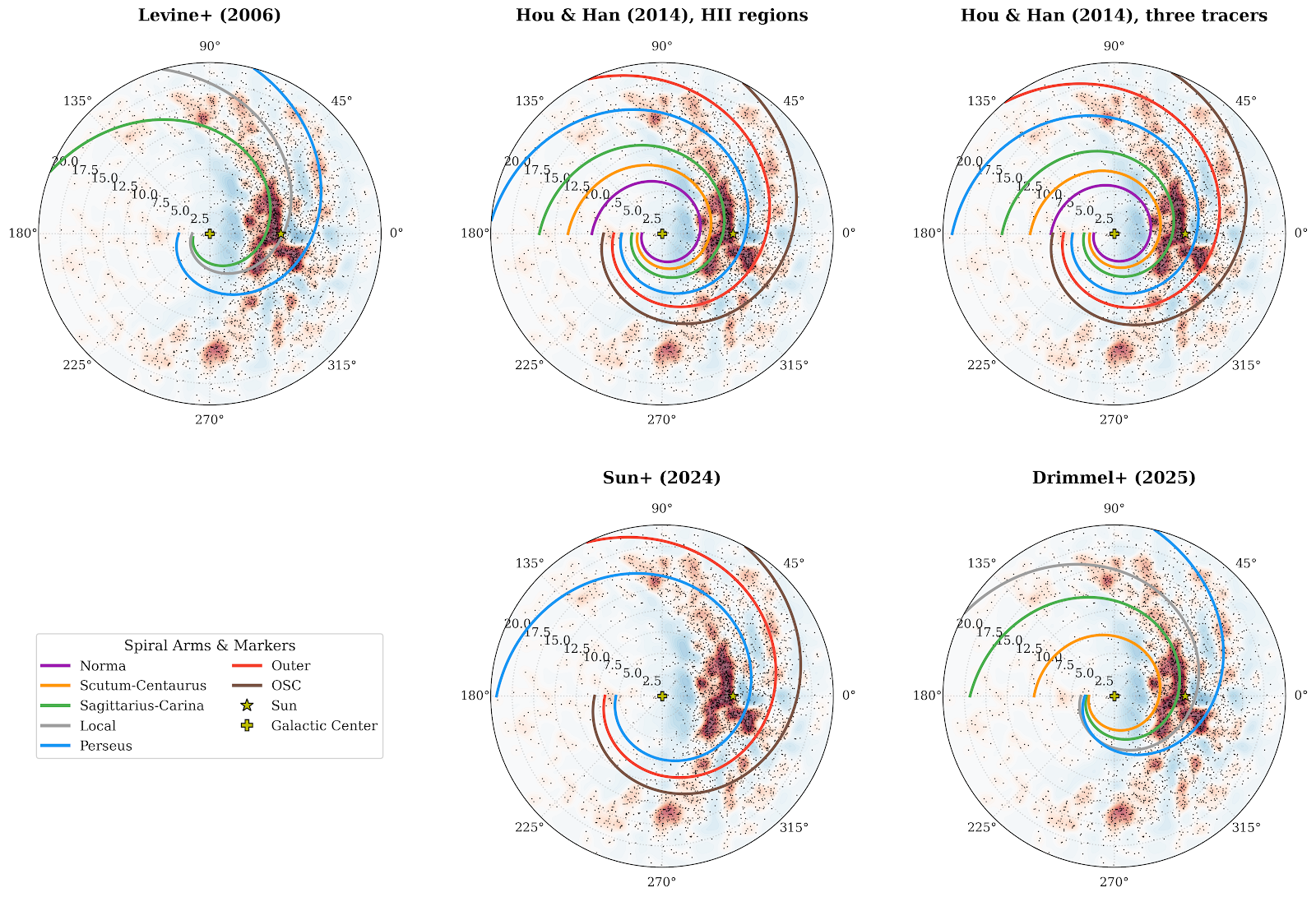}
    \caption{Spatial polar distribution of the $3588$ high-reliability 
    DCEPs in the Galactic plane ($R_{\mathrm{GC}} \le 20~\text{kpc}$) overlaid on different literature spiral arm prescriptions. The background colour map represents the wavelet density field of the DCEP distribution. In each panel, the Sun is marked by a yellow star and the Galactic Centre is indicated by a yellow plus sign. Radial distance contours are labelled. 
    \textit{Top left:} Four-armed logarithmic model based on 21-cm \ion{H}{I} surface density maps by \citet{Levine2006}. 
    \textit{Top middle:} Polynomial-logarithmic multi-arm model derived exclusively from \ion{H}{II} regions by \citet{HouHan2014}. 
    \textit{Top right:} Multi-arm model by \citet{HouHan2014} combining \ion{H}{II} regions, Giant Molecular Clouds (GMCs), and 6.7-GHz methanol masers. 
    \textit{Bottom middle:} Kinked spiral arm model based on $^{12}\text{CO}$ emission lines from molecular clouds by \citet{Sun2024}. 
    \textit{Bottom right:} Four-armed logarithmic model fitted directly to young 
    DCEPs by \citet{Drimmel2025}.}
    \label{fig:spiral_models}
\end{figure*}

Inspired by the discussion 
in \citet{Trentin2026},
we compared our DCEP distribution against five spiral arm prescriptions using the logarithmic spiral parameterisation 
in the \texttt{SpiralArm} package \citep{Prusty2025}: $r(\theta) = r_0 \exp\left( (\theta - \phi_0) \tan\psi \right)$, where $r_0$ is the Galactocentric radius at $\phi = 0$, $\psi$ is the arm pitch angle, and $\phi_0$ is an optional phase offset. The models evaluated, as depicted in Fig.~\ref{fig:spiral_models}, include:
\begin{enumerate}
    \item  {\citet{Levine2006}:} A four-armed logarithmic model derived from 21-cm \ion{H}{I} surface density maps, characterized by relatively open pitch angles ($\psi \sim 20^\circ\text{--}25^\circ$).
    \item  {\citet{HouHan2014} (\ion{H}{II} regions):} A multi-arm model derived exclusively from \ion{H}{II} region distributions.
    \item  {\citet{HouHan2014} (Three tracers):} A comprehensive multi-arm fit incorporating \ion{H}{II} regions, Giant Molecular Clouds (GMCs), and 6.7-GHz methanol masers.
    \item  {\citet{Sun2024}:} A model fitted to $^{12}\text{CO}$ molecular cloud emissions.
    \item  {\citet{Drimmel2025}:} A four-arm logarithmic spiral model derived specifically from dynamically young DCEPs %
    using mid-IR WISE photometry.
\end{enumerate}

As shown in Fig.~\ref{fig:spiral_models}, the DCEPs trace the inner Galactic disc ($R_{\mathrm{GC}} < 8~\text{kpc}$) with high density, showing tight agreement across all five models along the Sagittarius-Carina arm segment. In the outer disc ($R_{\mathrm{GC}} = 10\text{--}20~\text{kpc}$), model behaviours diverge significantly:
\begin{itemize}
    \item The open-arm prescriptions of \citet{Levine2006} ($\psi \sim 21^\circ$) and \citet{Drimmel2025} ($\psi \approx 21.5^\circ$) naturally follow the outermost DCEP density features in the third Galactic quadrant, assigning them to the extension of the Perseus arm.
    \item Conversely, tighter models such as \citet{HouHan2014} and \citet{Sun2024} ($\psi \sim 11^\circ\text{--}13^\circ$) trace these outer stars as separate structural features, namely the Norma-Outer arm and the Outer-Scutum-Centaurus (OSC) association.
\end{itemize}

The distribution of our DCEP sample agrees best with the model of \citet{Drimmel2025}, which is unsurprising, since their model was built on a DCEP population as well. This agreement, however, was not a given, since the samples differ in size and distance ranges. Crucially, the distances used in \citet{Drimmel2025} are totally independent from those used in this work. Therefore, the agreement provides an implicit validation of our own distance determinations.
\color{black}

\begin{figure}
    \centering
        \includegraphics[width=.99\columnwidth]{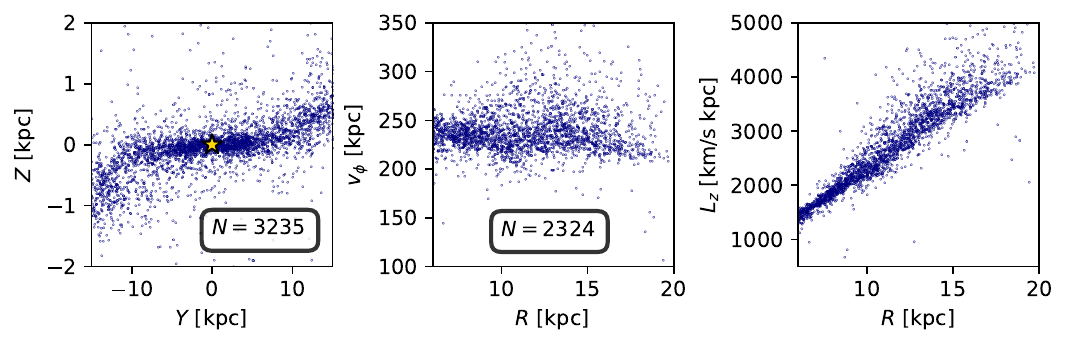}
        \caption{Left: Edge-on (Galactocentric $Y$ and $Z$) spatial distribution of DCEPs. The golden
star marks the position of the Sun.  Middle: Phase-space distribution of DCEPs in Galactocentric cylindrical radius $R$ vs. azimuthal velocity $v_\phi$. Right: Phase-space distribution of DCEPs in Galactocentric $R$ vs. the $Z$-component of the angular momentum $L_z$ (right).}
        \label{CCs_disc}
    \end{figure}

Besides the planar distribution of DCEPs, Figure~\ref{CCs_disc} presents their distribution in Galactocentric $Y$–$Z$ and phase space, namely their Galactocentric radius $R_{GC}$ vs. cylindrical azimuthal velocity $v_\phi$ and $Z$-component of the angular momentum $L_z$. The edge-on view shows clearly the Galactic warp, which DCEPs are known to trace very well (e.g., \citealt{Chen2019,Skowron2019a,Skowron2019}).
The phase-space distributions roughly resemble those presented in \gaia DR3 \citep{DR3_Drimmel2023,Drimmel2023}; however, there is a significantly greater number of stars with high azimuthal velocities ($v_\phi>260$–$270\ \rm km\ s^{-1}$). These are also visible in the right panel of Fig.~\ref{CCs_disc} as thickening of the $R$-$L_z$ line at larger radii. Most of these fast DCEPs lie far from the Sun (distances $>7$–$8$\,kpc) and have larger uncertainties in radial velocities, as well as in the propagated $v_\phi$ (on the order of $10$–$20\ \rm km\ s^{-1}$), than the rest of the sample.
    
    \subsubsection{Signature of the Galactic bar traced by Mira variables}
\begin{figure*}
    \centering
        \includegraphics[width=18.4cm]{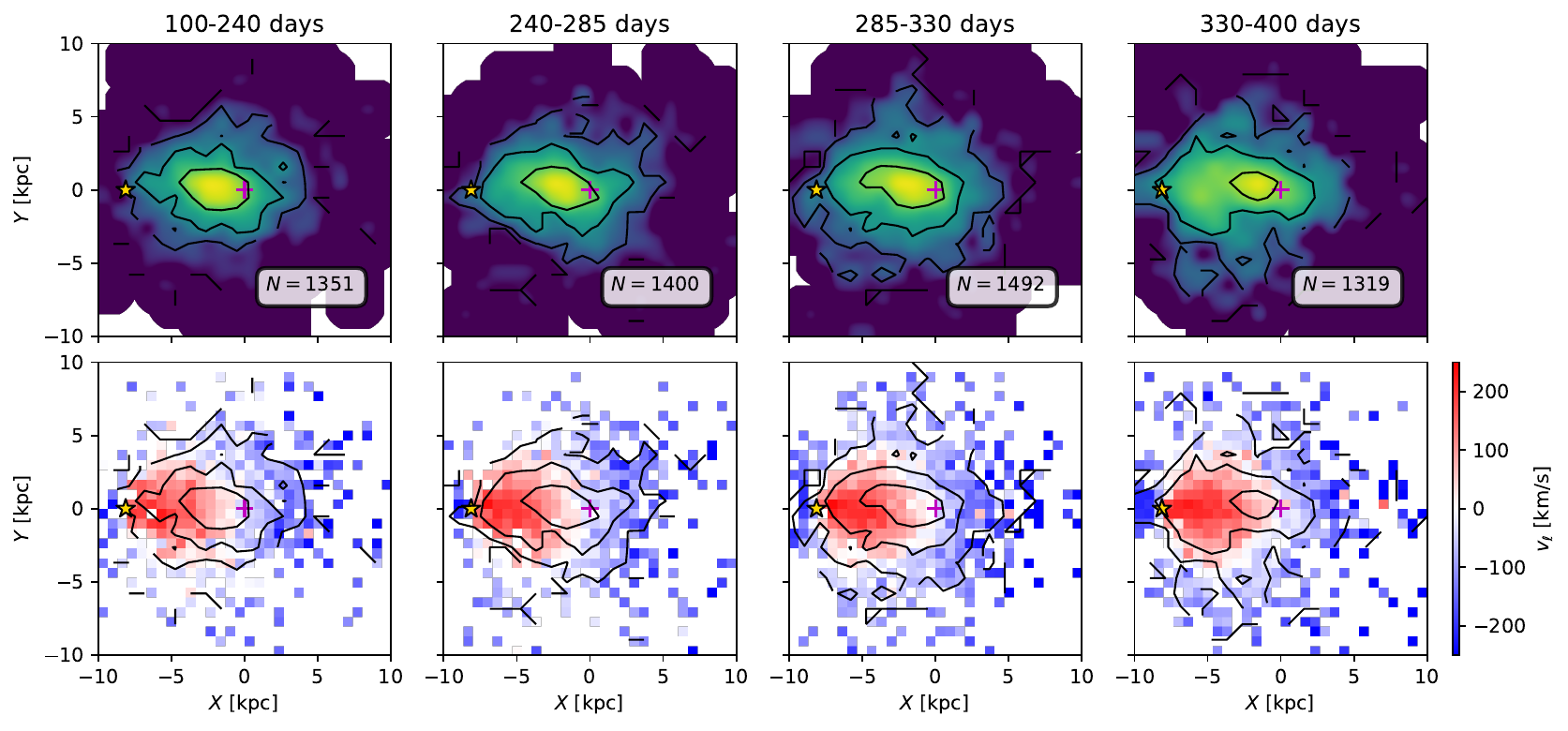}
        \caption{Top: Face-on spatial distributions of disc ($|Z| < 2.5$\,kpc) Mira variables across different period bins corresponding to distinct age intervals. Following the age-period relation for Miras, shorter periods represent older populations (left), whereas longer periods represent younger populations (right). Bottom: Velocity maps showing the Galactocentric longitudinal velocity $v_\ell$ for the same period bins as in the top panels. A star marks the location of the Sun and a red cross marks the Galactic Center.}
        \label{Miras_maps}
    \end{figure*}

    Mira variables have been used in the past to study the Galactic bar and its age structure (e.g., \citealt{Grady2020,Semczuk2022,Iwanek2023,Zhang2024}). In Fig.~\ref{Miras_maps}, we show the face-on spatial distributions of Miras from our sample along with their corresponding Galactocentric longitudinal velocity $v_\ell$ maps, split into period bins, which are indicative of their age (e.g. \citealt{Trabucchi2022}), of comparable sample size. All populations across the range of pulsation periods exhibit elongated spatial distributions that are inclined in the same manner as the Galactic bar. The $v_\ell$ maps confirm that all of these populations follow standard Galactic disc rotation. The stellar overdensity appears to be most compact for the Miras representing the oldest population (shorter periods, left, ages $\sim5-10$\,Gyr).  The youngest Miras (longer periods, right, ages $\sim0.5-2$\,Gyr), on the other hand, display a known, spiral-like overdensity extending from the bar toward the Sun and stretching toward positive and negative $Y$. The density is higher toward negative $Y$, which is against the direction of Galactic rotation, as trailing spiral arms would do. We note that this specific overdensity was previously discussed by \cite{Grady2020}.    
    
    \subsubsection{The Galactic disc traced by RR Lyrae variables}\label{sec:disc-RRLs}
\begin{figure}
    \centering
        \includegraphics[width=.99\columnwidth]{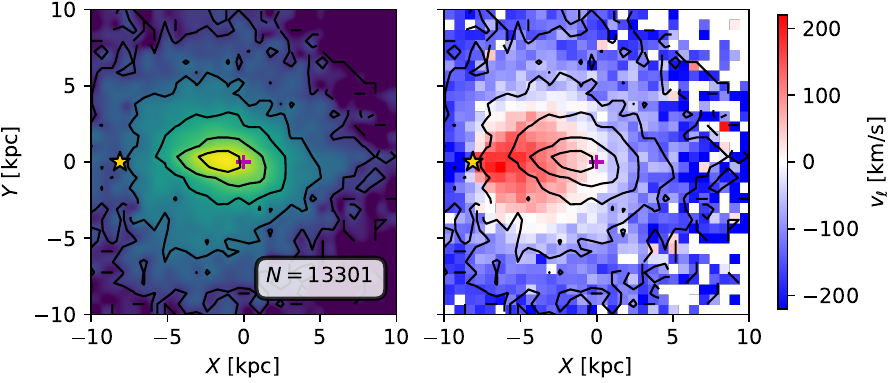}
        \caption{Left: Face-on spatial distribution of the metal-rich disc RRL sample ($[\text{Fe/H}] > -1$ and $|Z| < 2.5$ kpc). Right: Velocity map showing the Galactocentric longitudinal velocity $v_\ell$ for the same sample. The transition from positive to negative $v_\ell$ corresponds to the expected projection of Galactic disc rotation.}
        \label{RRLs_map}
    \end{figure}

\begin{figure}
    \centering
        \includegraphics[width=.99\columnwidth]{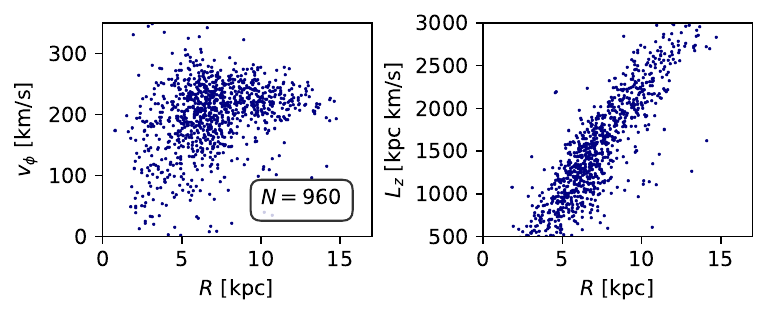}
        \caption{Left: Cylindrical azimuthal velocities $v_\phi$ versus cylindrical radius $R$ for the metal-rich disc RRL sample located close to the Galactic plane ($[\text{Fe/H}] > -1$ and $|Z| < 1$ kpc). Right: The $z$-component of angular momentum $L_z$ versus cylindrical radius $R$ for the same sample.}
        \label{RRLs_phase_space}
    \end{figure}

    To study the structure of the Galactic disc of RRLs, we first select those with metallicities $[\text{Fe/H}]>-1$, as Fig.~\ref{fig:sample_best} shows that this value differentiates well between rotating and non-rotating components. We also apply a geometric cut of $\vert{}Z\vert{} < 2.5$\,kpc and remove globular cluster members from the sample using the membership lists from \cite{DR4-DPACP-212}. We display the face-on spatial distribution and the corresponding map of Galactocentric longitudinal velocity $v_\ell$ of this metal-rich RRL disc in Fig.~\ref{RRLs_map}. The spatial distribution outlines an elongated feature that qualitatively matches the orientation of the Galactic bar, which agrees with studies by \cite{Pietrukowicz2015} and \cite{Du2020}. We note, however, that for RRLs in the Galactic bulge, this elongation can be artificially induced by on-sky variations in the extinction law. \cite{Prudil2025} demonstrated that, since reddening heavily contributes to distance uncertainties, adopting different extinction laws can alter the observed morphology from a barred structure to a more symmetrical spheroid. The longitudinal velocity map in the right panel of Fig.~\ref{RRLs_map} confirms the disc-like kinematic identity of this sample, displaying the expected projection of Galactic disc rotation with high positive values between the Sun and the Galactic Centre, followed by a sign reversal behind it. In Fig.~\ref{RRLs_phase_space}, we restrict the metal-rich sample closer to the Galactic plane ($\vert{}Z\vert{} < 1$\,kpc) to study its rotation by examining how $v_\phi$ and the $Z$-component of the angular momentum $L_z$ depend on the cylindrical radius $R$. In the left panel of Fig.~\ref{RRLs_phase_space}, we find that beyond $R \sim 8$\,kpc, the rotation of these metal-rich RRLs flattens at values between $200$–$250\ \rm km\ s^{-1}$. In the right panel of Fig.~\ref{RRLs_phase_space}, $L_z$ follows a tight, linear trend with a finite dispersion that is sufficiently narrow to indicate that this population constitutes a kinematically cold component.

    \begin{figure*}[!htbp]
       \centering       \includegraphics[width=\hsize]{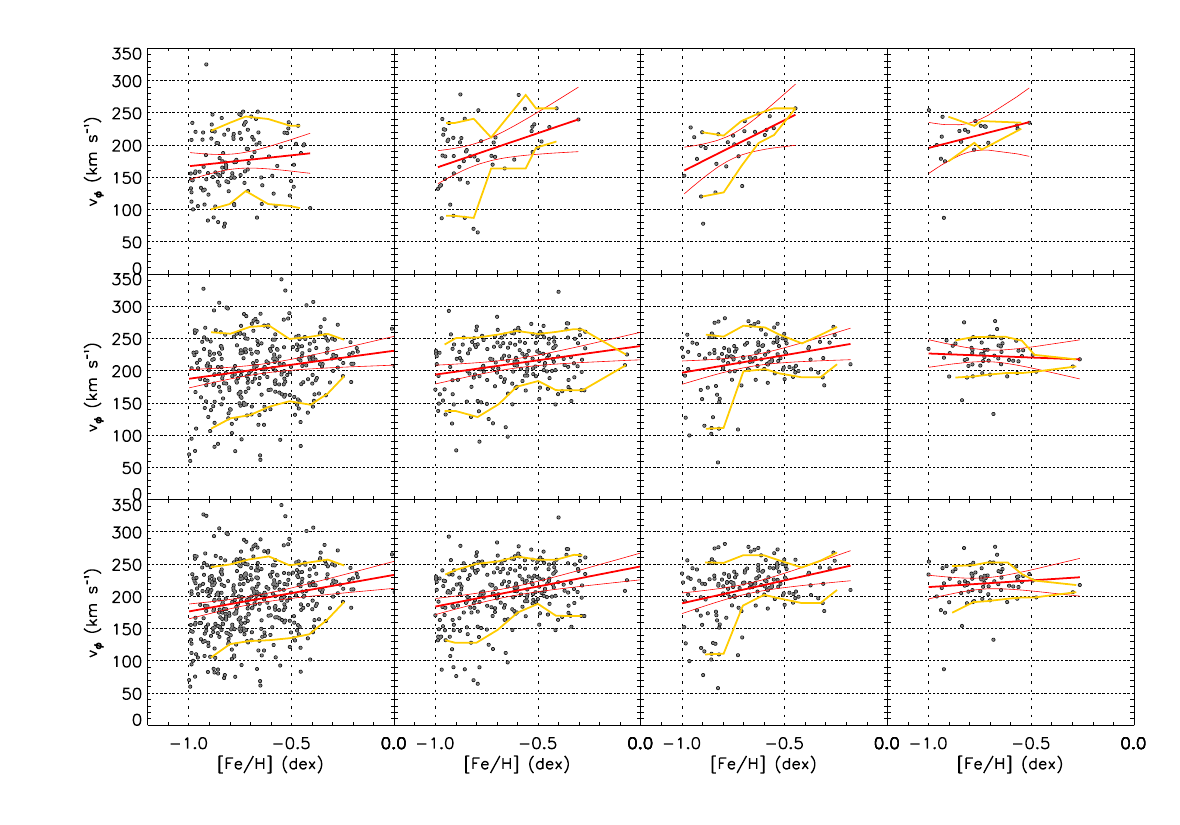}
          \caption{$v_\phi$ vs.\ [Fe/H] distribution of disc RRLs with [Fe/H] $>-1$ dex and $v_\phi > +50$ $\rm{km~s^{-1}}$. The sample is shown, from left to right, in four 2 kpc wide rings at the central radii R = 6, 8, 10, 12 kpc. In the vertical direction, the bottom panels show stars with $|Z| < 3$ kpc, the middle panels stars with $|Z| < 1$ kpc, while the parts of the sample with $1 < |Z| < 3$ kpc are given in the top panels. The red lines represent the linear fits to the data and the corresponding 99 per cent confidence level curves. The solid yellow lines are the 10th and 90th percentiles of the distributions.     
          }
             \label{fig:Vphi_vs_FeH_fit}
    \end{figure*}
    \begin{table*}[!htbp]
    \centering
    \caption{Parameters of the rotational-metallicity correlation of the regions shown in Fig.\ \ref{fig:Vphi_vs_FeH_fit}.  
    Here, $N$ is the number of stars, $a=v_{\phi,\mathrm{[Fe/H]=}0}$ is the fitted intercept (km~s$^{-1}$), and $b = \partial v_\phi / \partial \mathrm{[Fe/H]}$ is the fitted slope (km~s$^{-1}$~dex$^{-1}$). }
    \label{table:2}
        \begin{tabular}{r|cccc|cccc|cccc}
        \hline\hline
    $\Delta R$ (kpc) &  \multicolumn{4}{c|}{$|Z|< 3$ kpc}   & \multicolumn{4}{c|}{$|Z|< 1$ kpc} &  \multicolumn{4}{c}{$1<|Z|< 3$ kpc} \\
    &   $N$ & $a$ & $b$ & $\rho_s$ &$N$ &  $a$ & $b$ & $\rho_s$ & $N$& $a$ & $b$ & $\rho_s$ \\
    		\hline	                          
    $5<R<7$  & 435& 233$\pm$8  & 57$\pm$11& 0.23 &
               310& 231$\pm$9& 44$\pm$13  & 0.17& 
               125& 201$\pm$24& 34$\pm$30& 0.17\\
    $7<R<9$  & 256& 246$\pm$8& 62$\pm$12& 0.30& 
               201& 238$\pm$8& 44$\pm$13& 0.20& 
                55& 272$\pm$29& 108$\pm$36& 0.32\\
    $9<R<11$ & 163& 260$\pm$12& 71$\pm$17& 0.26& 
               135& 251$\pm$12& 54$\pm$18& 0.15& 
                28& 318$\pm$38& 160$\pm$49& 0.58\\
    $11<R<13$ & 77& 235$\pm$17& 21$\pm$23& 0.08& 
                57& 214$\pm$18& $-12\pm$22& $-$0.06& 
                20& 277$\pm$46& 82$\pm$57& 0.30\\
    \hline
    
        \end{tabular}
    \end{table*}

    Figure~\ref{fig:Vphi_vs_FeH_fit} gives a detailed view of the rotation-metallicity relationship for these more metal-rich RRL. The different panels are similar to those plotted by \citet[][see their Figs. 5-6]{ReFiorentin2019} and show the distribution $v_\phi$ vs.\ $[\text{Fe/H}]$ for $[\text{Fe/H}]>-1$ within four Galactocentric rings, $5<R<7$ kpc, $7<R<9$ kpc, $9<R<11$ kpc, $11<R<13$ kpc, and three height ranges: $|Z| < 3$ kpc, $|Z| < 1$ kpc, and $1 < |Z| < 3$ kpc.
    
    For each region, we estimate the Spearman's rank correlation coefficient $\rho_s$ and the rotation-metallicity gradient by means of the linear fit, 
    \begin{equation}
    v_\phi  = a + b \, \mathrm{[Fe/H]},
    \end{equation}
    where $a=v_{\phi,\mathrm{[Fe/H]=0}}$ and $b=\partial v_\phi / \partial$[Fe/H]. The results are listed in Table \ref{table:2}.  
    
    The second panel at the bottom of Fig.~\ref{fig:Vphi_vs_FeH_fit} shows the distribution of the RRLs in the Solar annulus, with $7<R<9$ kpc and $|Z| < 3$ kpc. For this sample we estimate a gradient $\partial v_\phi / \partial$[Fe/H]$\simeq +62 \pm 12$ $\rm{km~s^{-1}~dex^{-1}}$, which is consistent with the typical positive value for thick disc stars  \citep[][]{Spagna2010, Lee2011}.  However, the mean rotation velocity appears higher than that expected for typical thick disc stars, $v_\phi \simeq 180$ $\rm{km~s^{-1}}$.  The same effect is also present in all the bottom and middle panels that show the RRL subsets with $|Z|<3$ kpc and $|Z|<1$ kpc, respectively. This result confirms that our sample includes RRLs belonging to both the thick and thin disc. This interpretation is also supported by the flattening of the rotation-metallicity correlation in the outer disc ($R> 9$ kpc), due to the increasing contribution of thin disc stars. In fact, thin disc stars are affected by an intrinsic negative gradient, opposite to that of the thick disc, that flattens the mean distribution. 
    
    Furthermore, other authors have also confirmed the presence of RRLs with thin disc kinematics in the outer disc, up to $R\simeq$ 20-30 kpc \citep[][]{2021MNRAS.502.5686I, Cabrera-Gadea2025}. However, the nature of these objects is still not clear. In addition to the formation model in a binary system mentioned above, other studies have suggested that the RRLs with thin disc kinematics may be migrated from the inner Galaxy or are formed from the debris of accreted systems \citep[see review by][]{Zhang2025}. 
    
    We conclude that future investigations, based on accurate chemical abundances of diagnostic elements, are necessary to better define the properties and origin of such intriguing populations of disc RRLs. 
    
    \section{Legacy products made available with the article}
    \label{sec:legacy}
    \par\noindent
    \subsection{Distances from the PW/PWZ  relations}\label{legacy-distances}
  Distances for the pulsating stars addressed in the paper were estimated from their respective  PW/PWZ
 relations as discussed in  Sect.~\ref{subsec:rrl-distance} and ~\ref{sec:distanceMW} for  RRLs and DCEPs, respectively; and on an assumed distance to the LMC for Miras (Sect.~\ref{Miras-distances}).   The inferred distances are provided in Tables~\ref{table:distances-RRLs}, ~\ref{table:distances-ceps} and ~\ref{table:distances-miras} for  RRLs, DCEPs and Mira-variables, respectively.
    
    \subsection{X, Y and Z Cartesian position components, and U, V and W heliocentric velocity components}\label{legacy-coordinates}
    \par\noindent
    The catalogues of X, Y and Z Cartesian components of position, and V\_X, V\_Y and V\_Z heliocentric velocity components for the RRLs, 
    DCEPs, and Miras addressed in the article are provided in Tables~\ref{table:coordinates-RRLs}, ~\ref{table:coordinates-ceps} and ~\ref{table:coordinates-miras}, and plotted in Fig.~\ref{fig:cartesian}.  The X-axis points towards the Galactic centre at Galactic coordinates $(\ell,b) = (0, 0)$, the Y-axis in the direction of Galactic disc rotation at $(\ell,b) = (90^\circ,0)$ and the Z-axis toward the North Galactic Pole at
    $b = 90^\circ$. The distances are taken from Tables~\ref{table:distances-RRLs}, \ref{table:distances-ceps} and \ref{table:distances-miras} in this paper. Velocities are only given where there is a radial velocity given in the \gaia DR4 \texttt{gaia\_source} table. 
    
    \subsection{Templates from the RVS radial velocity curves of RR Lyrae stars and Cepheids}
    \label{sec:radialvelocity-analysis} 
In this section we assess the quality of the DR4 epoch RV data for pulsating stars, by  constructing radial velocity templates, in the form of Fourier series, from the DR4 radial-velocity curves of RRLs and DCEPs. By fitting those  templates to RRLs and DCEPs with sparse sampling of the RV curves 
or single-epoch RV  
in the {\it Gaia} DR4 catalogue  
(see Sect.~\ref{sec:RVS}), or from other spectroscopic surveys such as those ongoing with 4MOST and WEAVE, it is possible to increase dramatically 
the number of sources with accurate
 systemic RVs suitable for studying the MW structure and dynamics \citep[e.g.][]{2024A&A...685A.153P, VivianiVELOCEIII2025}.

    \par
    For the construction of the templates, each RV time series was initially fitted using a truncated Fourier series composed of cosine terms. This preliminary model served to identify potential outliers. Data points were flagged as outliers if their residual deviated by more than $3\sigma$ from the median of the residuals. To account for potential asymmetries in the residual distribution, the scatter $\sigma$ was estimated using an asymmetric MAD ($2\text{MAD}$, hereafter). 
    
    After discarding the outliers, a revised Fourier model was constructed, again employing a truncated series. The optimal number of harmonics was determined via an $F$-test with a significance threshold of $0.01$. Furthermore, to constrain the fit in poorly sampled phase regions, phase gaps larger than $0.1$ were populated with synthetic points generated via linear interpolation between the observational data points bounding each gap. 
    From the final Fourier models of all processed RV time series, a subset of the highest-quality RV models for RRLs and DCEPs was selected by applying strict filtering criteria ensuring uniform phase coverage across the entire pulsation cycle, minimal noise, and optimal distribution across the period and, for RRLs, also across the metallicity parameter space.  
    
    \subsubsection{Selection of RR Lyrae stars}\label{Sect:selection_consolidated_RRLs} 
    RRLs with RV curves suitable for building templates were selected from a pool of 960 DR4 sources with average RV values computed by the SOS Cep\&RRL pipeline consolidated and published in \texttt{gaia\_source}. 
    The following general quality criteria were then applied to select the RV curves:
    \begin{itemize}
        \item 
        RV uniformity index (\texttt{uniformity\_index\_rv}) $>$0.96 for both RRc and RRab stars, to ensure uniformly sampled RV curves that allow for reliable model fitting;
        \item 
        RV quality flag 
        (\texttt{rv\_quality\_flag}) $>$4 (with 2 exceptions having \texttt{rv\_quality\_flag}=3.9) for RRab stars, and 
        $>$2 (with 1 exception having \texttt{rv\_quality\_flag}=1.8) for RRc stars, to avoid noisy RV curves;
        \item 
        RV average error (\texttt{average\_rv\_error}) $<$ 2.0 km/s.
    \end{itemize}
    \par\noindent
    We selected 15 RRc stars (out of a total sample of 67) satisfying the above criteria. They span the period range from  0.22 to 0.41 d in steps of 0.02-0.03 d, and cover the metallicity interval: $-2.19 <$ [Fe/H] $<-$0.42 dex. We then selected 31  RRab stars (out of a total sample of 683) satisfying the general quality criteria. They span the period range from 0.39 to 0.80 d in steps of 0.01-0.02 d, and cover the metallicity interval: $-2.21 <$ [Fe/H] $<-$0.35 dex.

For the 6D sample of RR Lyrae analysed in Section~\ref{sec:RRL_6D}, we performed a cross-match of the 960 consolidated sources with the full RRL sample, requiring that \texttt{average\_rv} is not null. A cross-match with \texttt{gaia\_source} and a non-null \texttt{radial\_velocity} reduces the sample to 942 stars. From these, 7 stars were further removed as their classication was problematic, and hence their (very low) metallicities deemed unreliable. 

    \subsubsection{Selection of DCEPs}
    For a DCEP to be considered for the high-quality sample, it was required to pass the following baseline criteria:
    \begin{itemize}
        \item 
        RV quality flag 
        (\texttt{rv\_quality\_flag}) $> 5$, ensuring a highly reliable model fitting; 
        \item Number of epochs (\texttt{num\_clean\_epochs\_rv}) $\geq 40$ clean RV epochs 
        to guarantee robust and dense phase coverage;  
        \item RV uniformity index (\texttt{uniformity\_index\_rv})  $> 0.97$, confirming that the observations are well-distributed across the pulsation phase; 
        \item RV average error (\texttt{average\_rv\_error}): $< 1.0$ km/s, limiting the sample to measurements with high precision.
    \end{itemize}
    \par\noindent  
    We selected a total of 17 fundamental mode DCEPs (DCEP\_F). To adequately sample the Hertzsprung progression, the period space was divided into three distinct regimes to over-sample critical transition regions:
    \begin{itemize}
        \item {Short periods ($P < 7$ d):} 7 targets selected.
        \item {Hertzsprung progression ($7 \le P \le 13$ d):} 8 targets selected.
        \item {Long periods ($P > 13$ d):} 2 targets selected. 
    \end{itemize}
    Within each of these sub-intervals, the candidates were binned uniformly in logarithmic period space, $\log_{10}(P)$. The highest-ranked star in each bin was selected based on the uniformity index and quality flag. This ensured a smooth and representative sampling of light and velocity curve morphologies as a function of period.
    \par
    For first-overtone DCEPs (DCEP\_1O), a total of 11 objects 
     were selected. To ensure representation of the ultra-short period tail of the distribution, one target with a period $P < 0.5$ d ($P \approx 0.377$d) was explicitly forced into the sample, bypassing the strict clean epoch constraints. The remaining 10 targets were drawn exclusively from the pool of stars that successfully passed all general quality constraints. As with the fundamental mode variables, these candidates were binned uniformly in $\log_{10}(P)$ to ensure diversity in period coverage, and the top-ranked star in each bin was selected based on the uniformity index and quality flag. 
     
\begin{figure}[!htbp]
    \includegraphics[width=.49\linewidth]{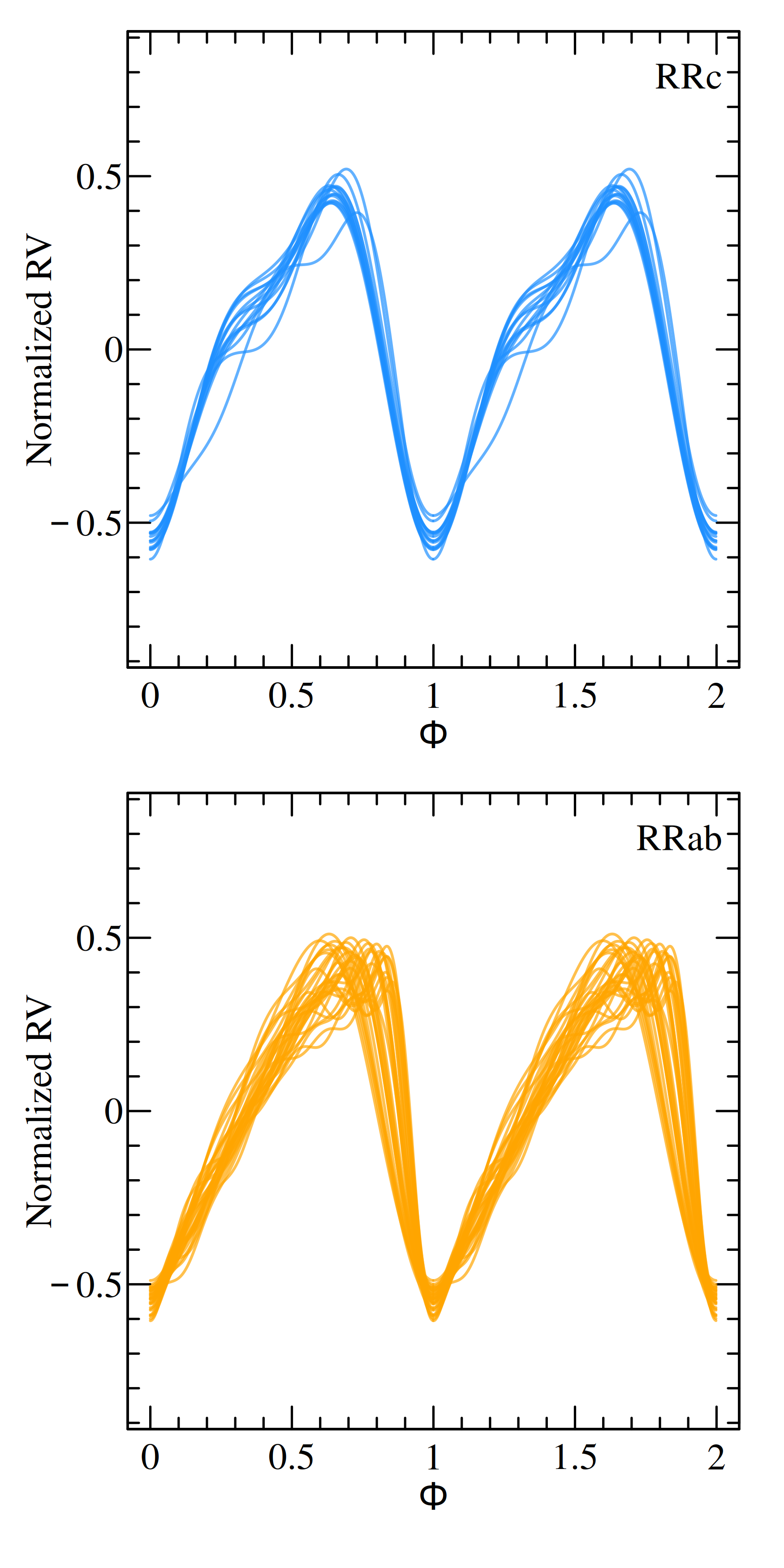}
      \includegraphics[width=0.49\linewidth]{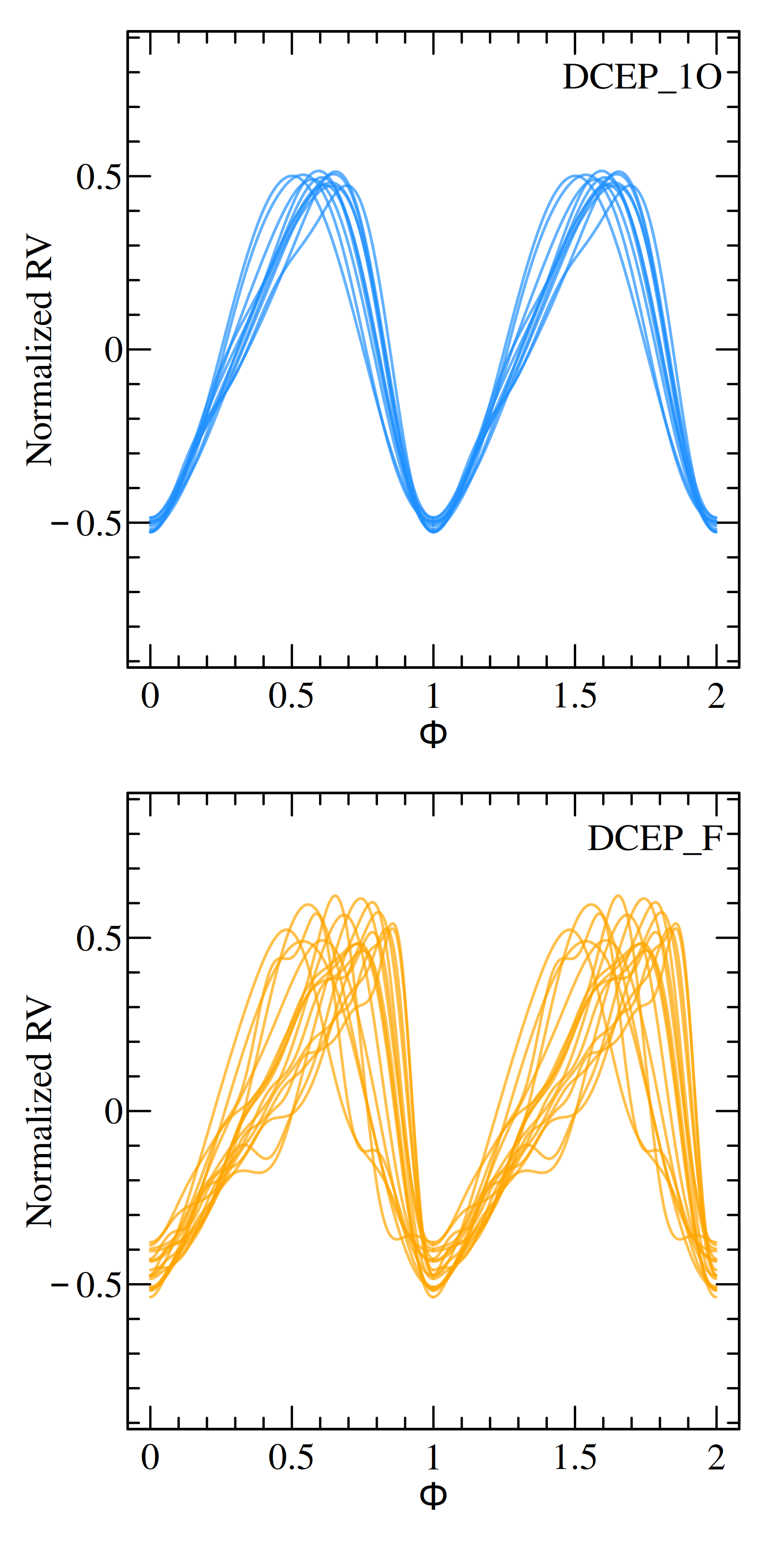}
         
       \caption{Radial velocity templates for first-overtone (RRc;  upper-left panel) and fundamental mode (RRab; lower-left panel) RRLs,  and 
       for first-overtone (upper-right panel) and fundamental mode (lower-right panel) DCEPs.}              \label{fig:RV-templates-Ceps-RRLs}
       \end{figure}

    Using the Fourier models of the  selected RV time series, we derived the template curves by subtracting the mean value and dividing by the peak-to-peak amplitude of each individual model. This procedure yields normalised models with zero mean and unit amplitude. Finally, a new Fourier fit was performed directly on the normalised models thus obtaining the templates for RRLs and DCEPs shown in Fig.~\ref{fig:RV-templates-Ceps-RRLs}.  
    This step also provided the final  Fourier parameters (amplitudes and phases) listed in Tables
    ~\ref{tab:fourier_templates-rrls} and ~\ref{tab:fourier_templates-Ceps} for RRLs and DCEPs, respectively, which allow the user to analytically reconstruct the template curves. Note that the zero-point term $A_0$ is omitted from the tables as the normalised templates have zero mean by definition. 

    \begin{table*}
    \caption{Fourier template parameters of the selected RRL  sample.}
    \label{tab:fourier_templates-rrls}
    \centering
    \footnotesize
    \setlength{\tabcolsep}{2pt}
    \begin{tabular}{r c c c *{7}{c} *{7}{c}}
    \hline\hline
    \noalign{\smallskip}
    {\it Gaia} DR4 source\_id~~~ & Period & Class & $n_{\rm Harm}$ & $A_1$ & $A_2$ & $A_3$ & $A_4$ & $A_5$ & $A_6$ & $A_7$ & $\phi_1$ & $\phi_2$ & $\phi_3$ & $\phi_4$ & $\phi_5$ & $\phi_6$ & $\phi_7$ \\
    \noalign{\smallskip}
    \hline
    \noalign{\smallskip}
    273264893325541120 & 0.6222 & RRab & 3 & 0.4038 & 0.1646 & 0.0589 & -- & -- & -- & -- & 2.3527 & 2.9498 & 4.0478 & -- & -- & -- & -- \\
    413542064271808128 & 0.4116 & RRab & 5 & 0.3383 & 0.1784 & 0.1082 & 0.0558 & 0.0358 & -- & -- & 2.0791 & 2.0735 & 2.4069 & 2.8296 & 3.3765 & -- & -- \\ 
    538832101445230720 & 0.6496 & RRab & 3 & 0.4714 & 0.1110 & 0.0476 & -- & -- & -- & -- & 2.7069 & 3.4156 & 4.8209 & -- & -- & -- & -- \\
    34113623857898880 & 0.6424 & RRab & 3 & 0.4294 & 0.1415 & 0.0657 & -- & -- & -- & -- & 2.4968 & 3.1816 & 3.8063 & -- & -- & -- & -- \\
    856816808430505856 & 0.6273 & RRab & 6 & 0.4208 & 0.1314 & 0.1012 & 0.0667 & 0.0429 & 0.0282 & -- & 2.4041 & 2.8553 & 3.3997 & 4.2095 & 5.0172 & 5.5007 & -- \\
 \noalign{\smallskip} \hline
 \end{tabular}
\tablefoot{Only the first five lines are shown to guide the reader about the table content. The entire version of the table will be published at CDS (Centre de Données astronomiques de Strasbourg, https://cds.unistra.fr/).}
    \end{table*}
    
    \begin{table*}[htbp]
    \centering
    \caption{Fourier template parameters of the selected DCEP sample.}
    \label{tab:fourier_templates-Ceps}
    \tiny
    \setlength{\tabcolsep}{2pt}
    \begin{tabular}{rrccccccccccccccccccccc}
    \hline\hline
    \noalign{\smallskip}
    {\it Gaia} DR4 source\_id~~ & Period & Class & $n_{\rm Harm}$ & $A_1$ & $A_2$ & $A_3$ & $A_4$ & $A_5$ & $A_6$ & $A_7$ & $A_8$ & $A_9$ & $\phi_1$ & $\phi_2$ & $\phi_3$ & $\phi_4$ & $\phi_5$ & $\phi_6$ & $\phi_7$ & $\phi_8$ & $\phi_9$ \\
        \noalign{\smallskip}
    \hline
        \noalign{\smallskip}
    5613411827982576768 & 2.1480 & DCEP\_F & 4 & 0.445 & 0.142 & 0.064 & 0.047 & -- & -- & -- & -- & -- & 2.124 & 2.444 & 2.917 & 3.260 & -- & -- & -- & -- & -- \\
    447874379264574848 & 3.2204 & DCEP\_F & 4 & 0.461 & 0.136 & 0.050 & 0.036 & -- & -- & -- & -- & -- & 2.374 & 3.058 & 3.786 & 4.528 & -- & -- & -- & -- & -- \\
    5540796987700558464 & 3.5789 & DCEP\_F & 4 & 0.448 & 0.145 & 0.054 & 0.039 & -- & -- & -- & -- & -- & 2.386 & 3.084 & 3.894 & 4.580 & -- & -- & -- & -- & -- \\
    462252662762965120 & 4.1568 & DCEP\_F & 5 & 0.423 & 0.163 & 0.070 & 0.047 & 0.036 & -- & -- & -- & -- & 2.300 & 3.008 & 3.660 & 4.501 & 5.721 & -- & -- & -- & -- \\
    5698636279917579520 & 5.2510 & DCEP\_F & 7 & 0.379 & 0.166 & 0.103 & 0.061 & 0.037 & 0.022 & 0.014 & -- & -- & 2.228 & 2.783 & 3.534 & 4.271 & 4.989 & 5.768 & 0.283 & -- & -- \\
 \noalign{\smallskip} \hline
 \end{tabular}
\tablefoot{Only the first five lines are shown to guide the reader about the table content. The entire version of the table will be published at CDS (Centre de Données astronomiques de Strasbourg, https://cds.unistra.fr/).}
    \end{table*}

    \subsection{Transformations 
    from the LSST and JWST 
    to the {\it Gaia} DR4 photometric system}
    To better reconstruct the light curves of variable stars and improve their potential for studying the MW structure, it can be useful to combine {\it Gaia} time series photometry with data from different surveys. To correctly combine photometric measurements obtained at different times and from different sources, it is necessary to convert the magnitudes into a common photometric system. 
    
    In principle, high-quality synthetic photometry in any passband included in the spectral range of the \gaia BP and RP spectrophotometers can be obtained from \gaia  BP and RP spectra \citep[XP spectra hereafter; by analogy we will abbreviate \gaia XP synthetic photometry as XPSP, ][]{DR3-DPACP-93}. However, XPSP is undefined for \gaia epoch spectra and ill-defined for mean XP spectra of variable stars \citep{DR3-DPACP-93}, hence this approach is not viable. On the other hand it is possible to get XPSP in a suitable photometric system for any desired sample of stars having XP spectra and using this set to derive polynomial transformations to the \gaia system. The advantage here is that a sample best suited for a given purpose can be selected. 
    
    To illustrate this possibility, we consider the case of the Legacy Survey of Space and Time \citep[LSST,][]{lsst}\footnote{\url{https://rubinobservatory.org/explore/how-rubin-works/lsst}}, which 
    could prove particularly useful for supplementing \gaia light curves of faint sources, given that it is acquiring rich multi-band photometric time series of the southern sky down to faint magnitudes ($r\lesssim$ 24.5, hence, about 3 magnitudes fainter than {\it Gaia} limiting magnitude).
    In particular, we derive the transformations converting $g$,$r$ and $i$ LSST magnitudes into \gaia DR4 \gmag, \gbp, and \grp\ magnitudes optimally suited for RRLs. 
    
    As a first step,  we obtained 
    a sample of well-measured stars from the \gaia Archive,  with parallax uncertainties  of less than 10\%, to facilitate the 
    selection of horizontal branch (HB) stars, including RRLs, from the distance-corrected CMD. In particular, we selected stars having $|b|>40\degr$, parallax/parallax\_error>10.0, \texttt{bp\_n\_transits} $\geq$ 30 and \texttt{rp\_n\_transits} $\geq$ 30, photometric error in each of the three \gaia bands $<0.033$ mag, and $|C^*|<0.2$, where $C^*$ is the corrected BP and RP flux excess factor (\texttt{bprp\_flux\_excess}, \citealt{DR4-DPACP-281}). For these stars we get XPSP in all the LSST passbands, hence we have both \gmag, \gbp\ and \grp\ magnitudes from the \texttt{gaia\_source} table and $u_{LSST}$, $g_{LSST}$, $r_{LSST}$, $i_{LSST}$, $z_{LSST}$, $y_{LSST}$, from \gaia DR4 XPSP. From this large sample we selected candidate HB stars from their distance-corrected G magnitudes ($M_G$ hereafter, for simplicity) vs. \gbp-\grp\,\,CMD,
    keeping only the stars enclosed in the polygon whose vertices are ($M_G$, $G_{BP}$-$G_{RP}$) = (0.95,0.60; 0.95,$-$0.5; 0.15,$-$0.45; $-$0.1,0.6; $-$0.25,1.9; $-$0.250,2.9; $-$0.02,1.5; 0.25,0.6). The only significant source of contamination in the sample is 
    young main-sequence stars from the thin disc that overlap the blue HB around $M_G\simeq 0.5$ mag in the range $0.0\lesssim$ \gbp-\grp\ $\lesssim 0.5$. The large majority of them are  removed from the sample by 
    a selection in tangential velocity $v_T = (4.74/\varpi)\sqrt{\rm 
    \mu_{\alpha^*}^{2} +\mu_\delta^{2}}>250$~km~s$^{-1}$, that efficiently removes disc stars \citep[see][]{DR2-HR}.
    
     \begin{figure*}[!htbp]
       \centering
    \includegraphics[width=\textwidth]{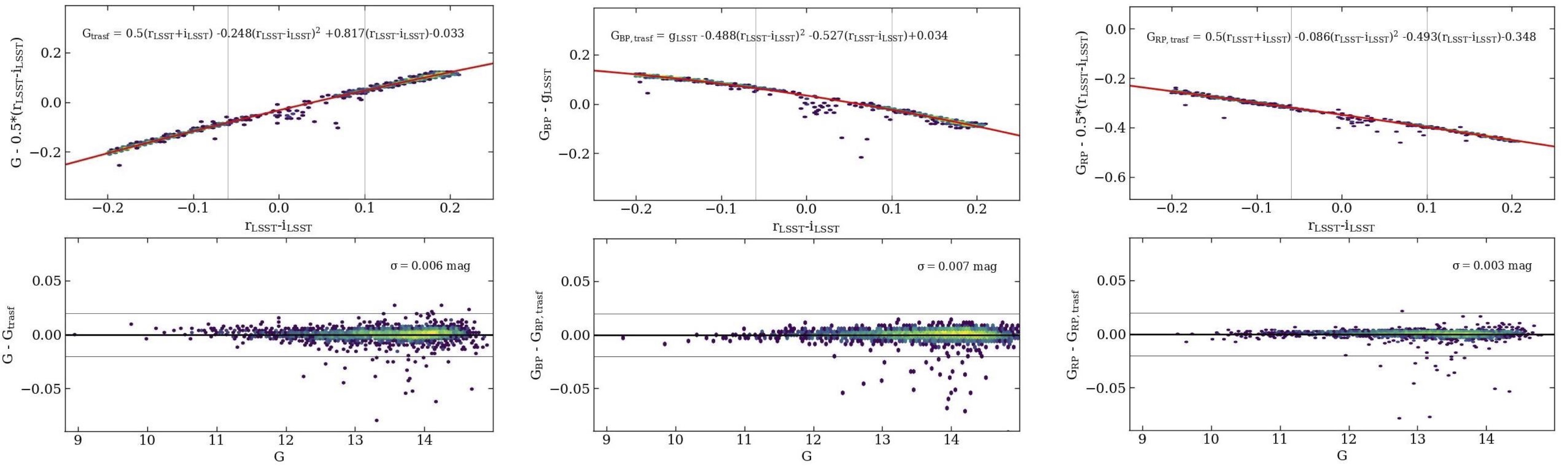}
       \caption{Transformations from the $r_{LSST}$ and $i_{LSST}$ magnitudes to the \gaia DR4 \gmag\  and \grp\ (leftmost and rightmost couple of panels, respectively) magnitudes, and from $g_{LSST}$, $r_{LSST}$ and $i_{LSST}$
       to the \gaia DR4 \gbp\ magnitude  (middle couple of panels), best suited for RRLs. In each couple of panels the upper panel displays the transformation. The polynomial as a function of the $r_{LSST}$-$i_{LSST}$ colour that best fits the distribution is plotted as a red curve and its equation is reported. The vertical grey lines approximately enclose the colour range spanned by RRLs. The lower panel shows the residuals of the transformation as a function of \gmag\ magnitude. The standard deviation of the residual is also reported. All the distributions are shown as 2-D histograms with hexagonal bins, colour-coded after the log of the local density. }
             \label{Fig_lsst}
       \end{figure*}

    \begin{figure*}[!htbp]
       \centering
    \includegraphics[width=0.9\columnwidth]{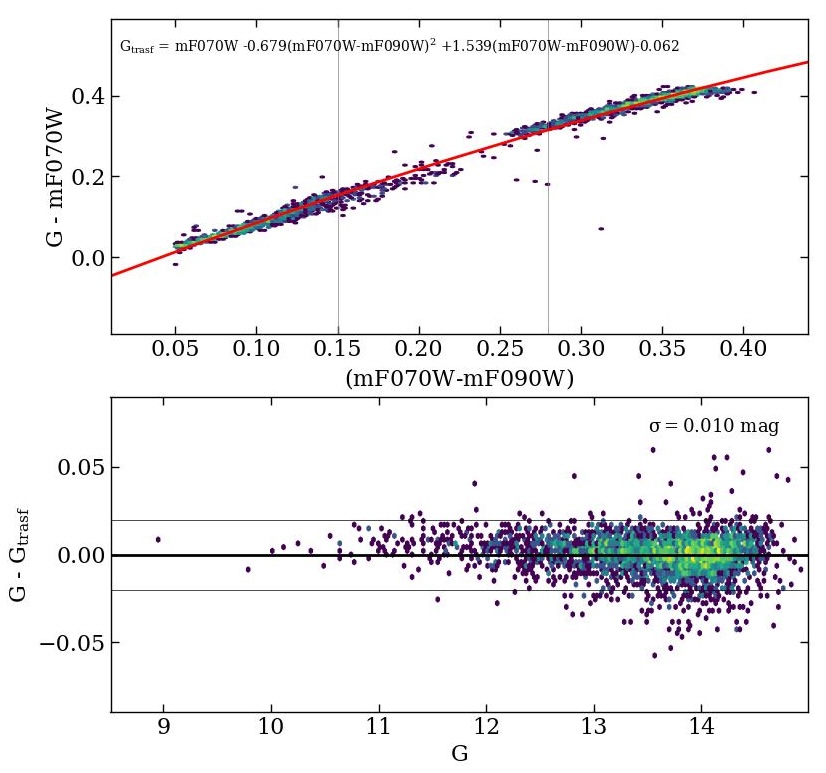}
    \includegraphics[width=0.9\columnwidth]{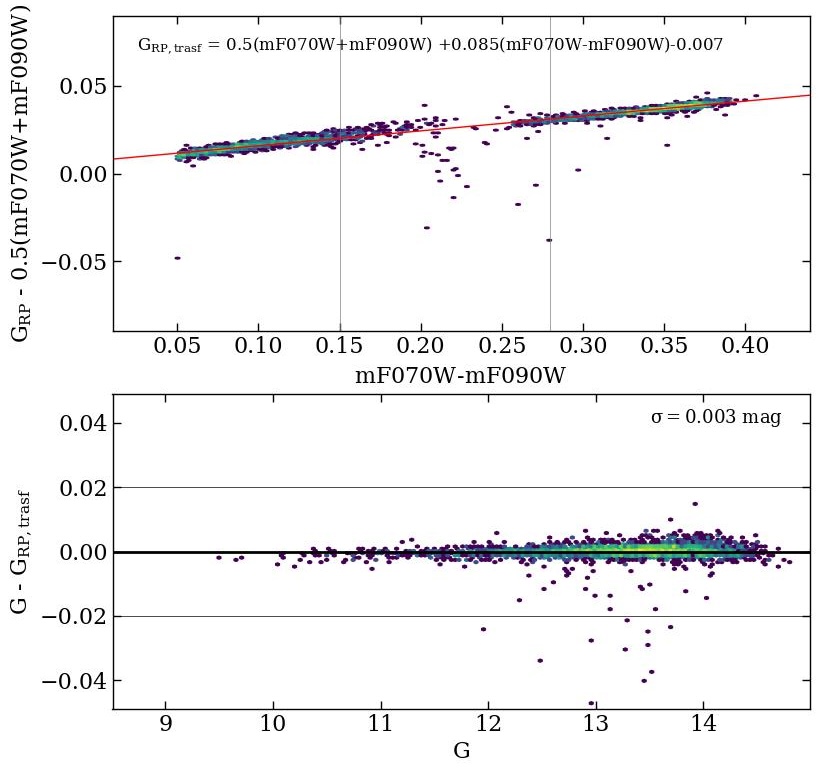}
       \caption{Transformations from the JWST-NIRCAM $mF070W$ and $mF090W$ magnitudes to the \gaia DR4 \gmag\  (
       couple of panels on the left) and \grp\ (couple of panels on the right) magnitudes, best suited for RRLs. Arrangement and  symbols are the same as in Fig.~\ref{Fig_lsst}.}
    \label{Fig_jwst}
    \end{figure*}
           
    A robust reference sample of LSST photometry to be compared with \gaia XPSP is not yet available. However, from the comparison with reference samples of photometric systems having similar passbands, like, e.g. the Sloan Digital Sky Survey \citep[SDSS,][]{sdss}, PanSTARRS-1 \citep[PS1,][]{ps1}, and the DECAM Extended Survey \citep[DES, the Y6 sample, in particular][]{des}, performed in \citet{DR3-DPACP-93}, \citet{DR4-DPACP-286} and \citet{DR4-DPACP-287}, we know that, in the colour range spanned by RRLs, XPSP reproduces $r$ and $i$ magnitudes better than $\lesssim 0.02$~mag, and $g$ magnitudes better than $\lesssim 0.05$~mag. For this reason we choose $r_{LSST}$ and $i_{LSST}$ as the basis for deriving our transformations, using $g_{LSST}$ only for \gbp, since g$_{LSST}$ has a spectral coverage more akin to \gbp\ than the $r_{LSST}$ and $i_{LSST}$ passbands. Finally, we realised that further limiting to stars with  $ r_{LSST}-i_{LSST}>-0.2$ allowed us to reduce the degree of the polynomials adopted for the transformation to $2$ without any loss in accuracy and/or precision. 
    
    The final sample used to compute the transformations is displayed in Fig.~\ref{Fig_lsst} and  includes 3684 stars. All of them have $G<15.0$ mag, hence are safe from the non-linearity issues affecting XP spectrophotometry for $G\gtrsim 18.0$ \citep{DR4-DPACP-287,DR4-DPACP-286}. It can be appreciated that in all cases the standard deviation of the residuals, tracing the precision of the transformation is $<0.01$~mag. The handful of stars with anomalous deviation from the mean locus typically lie in the colour range spanned by RRLs. They are likely unrecognised variables that, consequently, have flawed XPSP magnitudes.
    The typical accuracy can be gauged by propagating through the transformation the $\lesssim 0.02$~mag systematic uncertainty from the XPSP $r_{LSST}$ and $i_{LSST}$ magnitudes and  $\lesssim 0.05$~mag from XPSP g$_{LSST}$ magnitudes. 
    The equations of the transformations are:
    \begin{equation}
        G_{trasf}=0.5(r_{}+i_{}) -0.248col^2+0.817col +0.033,
    \end{equation}
    \begin{equation}
        G_{RP,trasf}=0.5(r_{}+i_{}) -0.086col^2+0.493col +0.348,
    \end{equation}
    \begin{equation}
        G_{BP,trasf}=g_{} -0.488col^2-0.527col +0.034,
    \end{equation}
    where $col= r-i$, and the $LSST$ subscript has been dropped, for brevity.
    
    Following the examples illustrated above, it is easy to derive transformations optimally suited for other types of variable or
    constant stars, connecting the preferred set of sources and target magnitudes, once these can be obtained from XPSP, subject to the caveats and following the indications provided in \citet{DR4-DPACP-286} and \citet{DR4-DPACP-287}.     
    
    To give another example, in Fig.~\ref{Fig_jwst} we use the same sample of HB stars and applying the same procedure as above, 
    we derive transformations from the James Webb Space Telescope (JWST) NIRCAM\footnote{\url{https://science.nasa.gov/mission/webb/nircam/}} magnitudes $mF070W$ and $mF090W$, the only two NIRCAM passbands for which XPSP can be obtained, to \gaia DR4 $G$ and $G_{RP}$ magnitudes. In particular, we used the subsample of 3704 stars with $ mF070W-mF090W\ge 0.05$.
    
    The equations of the transformations are:
    \begin{equation}
        G_{trasf}=mF070W -0.679col^2+1.539col +0.062,
    \end{equation}
    \begin{equation}
        G_{RP,trasf}=0.5(mF070W+mF090W) +0.085col -0.007,
    \end{equation}
    where $col = mF070W-mF090W$. We stress again that all the transformations provided in this section must be applied only to RRLs or to HB stars falling in the colour range spanned by the sample from which the transformations have been obtained. 

\section{Summary and conclusions}
\label{sec:summary}
In this paper we have considered 
four classes of classical pulsators released with
\gaia DR4, namely $\delta$~Sct stars, RRLs, DCEPs and Mira variables, and have used the later three to trace the structure, formation and kinematics of the 
MW. To this end we have combined the DR4 astrometry, time-series photometry and radial velocities with the classification and characterisation of the variable stars provided by the variability analysis.
 
Individual distances have been derived from PW relations for the RRLs and the Miras, and from a PWZ relation for the DCEPs (Sect.~\ref{sec:s-candles}. For the RRLs, we have calibrated a PW relation in the \gaia passbands by applying the ABL method to 11\,602 calibrators. The resulting relation, has a residual scatter of 0.23~mag (Fig.~\ref{fig:pw_rr_lyrae}) and was used to infer homogeneous individual distances for 221\,013 RRLs. The mean distances recovered for the LMC and SMC agree with the accepted literature values, whereas for significantly more metal-poor systems, such as ultra-faint dwarf galaxies, neglecting the metallicity term biases the inferred distances by $\sim$3--5\%, showing that a fully calibrated PWZ relation is the natural 
step forward in this regime. 

For the DCEPs we have adopted a Wesenheit function together with an iterative, MCMC-based calibration of the PWZ relation (Fig.~\ref{fig:mw_pw_dcep} and Appendix~\ref{sect:calibrationPWZ_Cepheids}). 
The resulting metallicity coefficient, $\gamma \approx -0.27$~mag~dex$^{-1}$, is substantially smaller in absolute value than the DR3-based estimate of around $-0.53$~mag~dex$^{-1}$. 
If confirmed, this reduction would help resolve a long-standing discrepancy between the metallicity dependence inferred from \gaia parallaxes and that obtained by independent methods. 

For the Miras, we assumed a linear 
$\log(P)$-$w$ relation limited to $P<400$ days and independent of metallicity, and calibrated it on a sample of 497 O-rich Miras in the LMC, assuming a distance modulus $\mu_{\rm LMC}=18.477$ after \cite{2019Natur.567..200P}. We accounted for an intrinsic scatter of the PW relation, that was constrained to $\sigma_{\rm int}=0.271$ mag (see Fig.~\ref{fig:Miras_calib_plr}). We used the results to infer the distances for a sample of 5992 O-rich Galactic Miras by Monte Carlo propagation.

We also derived an empirical PL relation for the HADS (Sec.~\ref{sect:PL_dsct}), and found, in contrast to earlier DR3 work \citep{2023A&A...674A..36G}, no evidence for a break in the relation for our cleanest sample (luminosity uncertainties better than 10\%; Fig.~\ref{fig:dsct_pl_relation}). Indications of two regimes, with a break at $\log P\simeq-1.05$, reappear when the luminosity-quality cut is relaxed to 20\% (Fig.~\ref{fig:dsct_pl_relation_two_regimes}). Whether this behaviour has an astrophysical origin or results from selection effects remains to be clarified. 

We assessed the quality of the DR4 parallaxes in several complementary ways (Sects.~\ref{sec:test-parallaxes} and \ref{sec:distance_test}). The DR4 parallaxes of star clusters hosting RRLs and DCEPs are consistent with the corresponding DR3-based determinations (e.g. $\Delta\varpi = 4\pm24~\mu$as for 151 globular clusters), while the typical per-cluster precision improved by a factor of $\sim$1.7. The parallaxes of individual RRLs and DCEPs in clusters agree, on average, with those of their host clusters; this agreement holds in the mean, but individual objects require a more detailed analysis. In the case of the RRLs, the largest outliers tend to show signs of blending in their photometry. The direct comparison of photometric and trigonometric parallaxes for 61\,231 RRLs and 2449 DCEPs not used as calibrators of the PW/PWZ relations yields mean differences of $\langle \Delta\varpi\rangle=-1\pm 9~\mu$as and $-2\pm7~\mu$as, respectively, while a mild magnitude-dependent residual ($-7~\mu$as~mag$^{-1}$) is seen for the brighter DCEPs, with $G< 10$. In addition, the dispersion of the
normalized differences of the DCEPs, $\sigma_z = 1.38$, evidences a residual excess of variance, which will
require further investigation. 

Turning to the Galaxy itself, the RRL sample maps the halo in unprecedented detail tracing its spatial complexity through distinct overdensities, like the apocentre pile-up of the Gaia-Sausage-Enceladus 
and the LMC/SMC interactions out to distant radii. In addition, our high-quality $5\mathrm{D}$ and $6\mathrm{D}$ kinematics reveal a remarkably clear separation of accreted substructures across the sky, highlighting the extensive reach of the Sagittarius stream and its underlying progenitor metallicity gradient. 

Chemo-dynamical projections ($E-L_z$, spatial Toomre grids, and $v_\phi$ vs. [Fe/H]) provide the cleanest separation to date of GSE stars from the halo background, alongside known retrograde features like Sequoia and Thamnos.
Actually, RRLs prove invaluable for probing the transition between the inner halo, the bulge, and the Galactic disc. In particular, they uncover both a metal-rich disc population and a metal-poor prograde disc component, paving the way for future high-resolution spectroscopic surveys to untangle their origins. 

The suggested scenarios for formation of the metal-poor disc population include:    (1) debris of ancient accreted systems \citep[][]{ReFiorentin+2024, Mardini+2022};    (2) primordial in-situ disc stars: a metal-weak disc population that formed in situ during the very early stages of the MW's assembly, prior to the rapid chemical enrichment of the Galactic plane \citep[][]{Feltzing2023, Nepal+2024}.
As for the metal-rich disc population, we confirm the presence of RRLs belonging to both the thick and thin disc that is consistent with co-formation of both 
MW high- and low-$\alpha$ disc populations, as suggested by \citet{Beraldo2020} and \citet{Grisoni2026}.  
Alternative scenarios include the migration from the inner Galaxy or debris of accreted systems, as well as formation in binary systems \citep[see review by][]{Zhang2025}. \par
Classical Cepheids trace  the young and kinematically cold
MW disc. Their spatial distribution in face-on shows arched overdensities, some of which have been previously associated with spiral arms. 
The edge-on view shows the Galactic warp, which classical Cepheids are known to trace very well.
Overall, the phase-space distributions roughly resemble those presented in \gaia DR3; however, there is a significantly greater number of stars with high azimuthal velocities.  

The analysis of the distribution of Miras projected on the Galactic plane is consistent with the expectations for intermediate-/old-age stellar populations, as they appear to be distributed consistently with a known spiral-like structure extending from the Galactic bar towards the Sun. Our work confirms that Miras are promising distance indicators and tracers of the Galactic structure, and suggests that a better understanding of their PW relation, and in particular of its intrinsic scatter, is desirable in order to fully exploit their potential.

We provide a set of legacy products for the community (Sect.~\ref{sec:legacy}). These include the individual distances of the selected samples of RRLs, DCEPs, and Miras adopted in the paper, together with their Cartesian positions and, where DR4 radial velocities are available, their heliocentric velocity components. We also provide radial-velocity templates, in the form of Fourier series, built from the DR4 RVS curves of fundamental-mode and first-overtone RRLs and DCEPs, as well as transformations converting LSST ($g$, $r$, $i$) and JWST-NIRCAM (F070W, F090W) magnitudes into the \gaia DR4 photometric system, optimised for RRLs and horizontal-branch stars. 

The results presented in this article offer only an initial glimpse on the scientific content of the \gaia DR4 catalogues of classical pulsators.
Ultimately, the true potential of these catalogues will be unlocked through the synergy with current-  and next-generation facilities. By combining the impending  {\it Gaia} DR4 and DR5 releases with deep time-domain surveys like the just started LSST@VRO, massive spectroscopic campaigns with  4MOST and WEAVE, and the unparallel infrared precision of JWST, will make it possible to 
unravel the complex structure, formation and evolution of our home Galaxy. 

\begin{acknowledgements} 
This work presents results from the European Space Agency (ESA) space mission {\it Gaia}. {\it Gaia} data are being processed by the {\it Gaia} Data Processing and Analysis Consortium (DPAC). Funding for the DPAC is provided by national institutions, in particular the institutions participating in the {\it Gaia} Multilateral Agreement (MLA). In particular, the Italian participation in DPAC has been supported by Istituto Nazionale di
Astrofisica (INAF) and the Agenzia Spaziale Italiana (ASI) through grants I/037/08/0,  I/058/10/0,  2014-025-R.0, 2014-025-R.1.2015, 2018-24-HH.0 and 2025-10-HH.0 (PI M.G. Lattanzi), and grant 2025-10-HH.0 (PI M.G. Lattanzi to June 2026; PI R. Drimmel from June 2026 on) to INAF. The {\it Gaia} mission website is \url{https://www.cosmos.esa.int/gaia}. The {\it Gaia} archive website is \url{https://archives.esac.esa.int/gaia}. The detailed list of acknowledgements for the {\it Gaia} mission and data processing can be found in \citet{DR4-DPACP-297} and at \url{https://gea.esac.esa.int/archive/documentation/GDR4/Miscellaneous/sec_acknowl}. Instructions for how to acknowledge the use of {\it Gaia} data are given at \url{https://www.cosmos.esa.int/web/gaia-users/credits}. 
In this study we have largely made use of TOPCAT,  Taylor, M. B. (2005), ``TOPCAT \& STIL: Starlink Table/VOTable Processing Software", in Astronomical Data Analysis Software and Systems XIV, eds. P. Shopbell et al., ASP Conf. Ser. 347, p. 29. 
\end{acknowledgements}

\bibliographystyle{aa} 
\bibliography{p}

@INPROCEEDINGS{1990ASPC...11..263B,
       author = {{Breger}, Michel},
        title = "{Delta Scuti stars and stellar evolution.}",
    booktitle = {Confrontation Between Stellar Pulsation and Evolution},
         year = 1990,
       editor = {{Cacciari}, Carla and {Clementini}, Gisella},
       series = {Astronomical Society of the Pacific Conference Series},
       volume = {11},
        month = jan,
        pages = {263-273},
       adsurl = {https://ui.adsabs.harvard.edu/abs/1990ASPC...11..263B}
}

@ARTICLE{2025arXiv250301533B,
       author = {{Brown}, Anthony G.~A.},
        title = "{Gaia: Ten Years of Surveying the Milky Way and Beyond}",
      journal = {arXiv e-prints},
         year = 2025,
        month = mar,
          eid = {arXiv:2503.01533},
        pages = {arXiv:2503.01533},
          doi = {10.48550/arXiv.2503.01533},
archivePrefix = {arXiv},
       eprint = {2503.01533},
 primaryClass = {astro-ph.GA},
       adsurl = {https://ui.adsabs.harvard.edu/abs/2025arXiv250301533B}
}

@article{DR4-DPACP-208,
	author = {{Hernandez}, J. and others},
	title = "{Gaia Data Release 4: The astrometric solution}",
	year = 2026,
	journal = {in prep.}
}

@ARTICLE{DR2-HR,
       author = {{Gaia Collaboration} and {Babusiaux}, C. and {van Leeuwen}, F. and {Barstow}, M.~A. and {Jordi}, C. and {Vallenari}, A. and {Bossini}, D. and {Bressan}, A. and {Cantat-Gaudin}, T. and {van Leeuwen}, M. and {Brown}, A.~G.~A. and {Prusti}, T. and {de Bruijne}, J.~H.~J. and {Bailer-Jones}, C.~A.~L. and {Biermann}, M. and {Evans}, D.~W. and {Eyer}, L. and {Jansen}, F. and {Klioner}, S.~A. and {Lammers}, U. and {Lindegren}, L. and {Luri}, X. and {Mignard}, F. and {Panem}, C. and {Pourbaix}, D. and {Randich}, S. and {Sartoretti}, P. and {Siddiqui}, H.~I. and {Soubiran}, C. and {Walton}, N.~A. and {Arenou}, F. and {Bastian}, U. and {Cropper}, M. and {Drimmel}, R. and {Katz}, D. and {Lattanzi}, M.~G. and {Bakker}, J. and {Cacciari}, C. and {Casta{\~n}eda}, J. and {Chaoul}, L. and {Cheek}, N. and {De Angeli}, F. and {Fabricius}, C. and {Guerra}, R. and {Holl}, B. and {Masana}, E. and {Messineo}, R. and {Mowlavi}, N. and {Nienartowicz}, K. and {Panuzzo}, P. and {Portell}, J. and {Riello}, M. and {Seabroke}, G.~M. and {Tanga}, P. and {Th{\'e}venin}, F. and {Gracia-Abril}, G. and {Comoretto}, G. and {Garcia-Reinaldos}, M. and {Teyssier}, D. and {Altmann}, M. and {Andrae}, R. and {Audard}, M. and {Bellas-Velidis}, I. and {Benson}, K. and {Berthier}, J. and {Blomme}, R. and {Burgess}, P. and {Busso}, G. and {Carry}, B. and {Cellino}, A. and {Clementini}, G. and {Clotet}, M. and {Creevey}, O. and {Davidson}, M. and {De Ridder}, J. and {Delchambre}, L. and {Dell'Oro}, A. and {Ducourant}, C. and {Fern{\'a}ndez-Hern{\'a}ndez}, J. and {Fouesneau}, M. and {Fr{\'e}mat}, Y. and {Galluccio}, L. and {Garc{\'\i}a-Torres}, M. and {Gonz{\'a}lez-N{\'u}{\~n}ez}, J. and {Gonz{\'a}lez-Vidal}, J.~J. and {Gosset}, E. and {Guy}, L.~P. and {Halbwachs}, J.-L. and {Hambly}, N.~C. and {Harrison}, D.~L. and {Hern{\'a}ndez}, J. and {Hestroffer}, D. and {Hodgkin}, S.~T. and {Hutton}, A. and {Jasniewicz}, G. and {Jean-Antoine-Piccolo}, A. and {Jordan}, S. and {Korn}, A.~J. and {Krone-Martins}, A. and {Lanzafame}, A.~C. and {Lebzelter}, T. and {L{\"o}ffler}, W. and {Manteiga}, M. and {Marrese}, P.~M. and {Mart{\'\i}n-Fleitas}, J.~M. and {Moitinho}, A. and {Mora}, A. and {Muinonen}, K. and {Osinde}, J. and {Pancino}, E. and {Pauwels}, T. and {Petit}, J.-M. and {Recio-Blanco}, A. and {Richards}, P.~J. and {Rimoldini}, L. and {Robin}, A.~C. and {Sarro}, L.~M. and {Siopis}, C. and {Smith}, M. and {Sozzetti}, A. and {S{\"u}veges}, M. and {Torra}, J. and {van Reeven}, W. and {Abbas}, U. and {Abreu Aramburu}, A. and {Accart}, S. and {Aerts}, C. and {Altavilla}, G. and {{\'A}lvarez}, M.~A. and {Alvarez}, R. and {Alves}, J. and {Anderson}, R.~I. and {Andrei}, A.~H. and {Anglada Varela}, E. and {Antiche}, E. and {Antoja}, T. and {Arcay}, B. and {Astraatmadja}, T.~L. and {Bach}, N. and {Baker}, S.~G. and {Balaguer-N{\'u}{\~n}ez}, L. and {Balm}, P. and {Barache}, C. and {Barata}, C. and {Barbato}, D. and {Barblan}, F. and {Barklem}, P.~S. and {Barrado}, D. and {Barros}, M. and {Bartholom{\'e} Mu{\~n}oz}, L. and {Bassilana}, J.-L. and {Becciani}, U. and {Bellazzini}, M. and {Berihuete}, A. and {Bertone}, S. and {Bianchi}, L. and {Bienaym{\'e}}, O. and {Blanco-Cuaresma}, S. and {Boch}, T. and {Boeche}, C. and {Bombrun}, A. and {Borrachero}, R. and {Bouquillon}, S. and {Bourda}, G. and {Bragaglia}, A. and {Bramante}, L. and {Breddels}, M.~A. and {Brouillet}, N. and {Br{\"u}semeister}, T. and {Brugaletta}, E. and {Bucciarelli}, B. and {Burlacu}, A. and {Busonero}, D. and {Butkevich}, A.~G. and {Buzzi}, R. and {Caffau}, E. and {Cancelliere}, R. and {Cannizzaro}, G. and {Carballo}, R. and {Carlucci}, T. and {Carrasco}, J.~M. and {Casamiquela}, L. and {Castellani}, M. and {Castro-Ginard}, A. and {Charlot}, P. and {Chemin}, L. and {Chiavassa}, A. and {Cocozza}, G. and {Costigan}, G. and {Cowell}, S. and {Crifo}, F. and {Crosta}, M. and {Crowley}, C. and {Cuypers}, J. and {Dafonte}, C. and {Damerdji}, Y. and {Dapergolas}, A. and {David}, P. and {David}, M. and {de Laverny}, P.},
        title = "{Gaia Data Release 2. Observational Hertzsprung-Russell diagrams}",
      journal = {\aap},
         year = 2018,
        month = aug,
       volume = {616},
          eid = {A10},
        pages = {A10},
          doi = {10.1051/0004-6361/201832843},
archivePrefix = {arXiv},
       eprint = {1804.09378},
 primaryClass = {astro-ph.SR},
       adsurl = {https://ui.adsabs.harvard.edu/abs/2018A&A...616A..10G}
}

@ARTICLE{des,
       author = {{Rykoff}, E.~S. and {Tucker}, D.~L. and {Burke}, D.~L. and {Allam}, S.~S. and {Bechtol}, K. and {Bernstein}, G.~M. and {Brout}, D. and {Gruendl}, R.~A. and {Lasker}, J. and {Smith}, J.~A. and {Wester}, W.~C. and {Yanny}, B. and {Abbott}, T.~M.~C. and {Aguena}, M. and {Alves}, O. and {Andrade-Oliveira}, F. and {Annis}, J. and {Bacon}, D. and {Bertin}, E. and {Brooks}, D. and {Carnero Rosell}, A. and {Carretero}, J. and {Castander}, F.~J. and {Choi}, A. and {da Costa}, L.~N. and {Pereira}, M.~E.~S. and {Davis}, T.~M. and {De Vicente}, J. and {Diehl}, H.~T. and {Doel}, P. and {Drlica-Wagner}, A. and {Everett}, S. and {Ferrero}, I. and {Frieman}, J. and {Garc{\'\i}a-Bellido}, J. and {Giannini}, G. and {Gruen}, D. and {Gutierrez}, G. and {Hinton}, S.~R. and {Hollowood}, D.~L. and {James}, D.~J. and {Kuehn}, K. and {Lahav}, O. and {Marshall}, J.~L. and {Mena-Fern{\'a}ndez}, J. and {Menanteau}, F. and {Myles}, J. and {Nord}, B.~D. and {Ogando}, R.~L.~C. and {Palmese}, A. and {Pieres}, A. and {Plazas Malag{\'o}n}, A.~A. and {Raveri}, M. and {Rodgr{\'\i}guez-Monroy}, M. and {Sanchez}, E. and {Santiago}, B. and {Schubnell}, M. and {Sevilla-Noarbe}, I. and {Smith}, M. and {Soares-Santos}, M. and {Suchyta}, E. and {Swanson}, M.~E.~C. and {Varga}, T.~N. and {Vincenzi}, M. and {Walker}, A.~R. and {Weaverdyck}, N. and {Wiseman}, P.},
        title = "{The Dark Energy Survey Six-Year Calibration Star Catalog}",
      journal = {arXiv e-prints},
         year = 2023,
        month = may,
          eid = {arXiv:2305.01695},
        pages = {arXiv:2305.01695},
          doi = {10.48550/arXiv.2305.01695},
archivePrefix = {arXiv},
       eprint = {2305.01695},
 primaryClass = {astro-ph.IM},
       adsurl = {https://ui.adsabs.harvard.edu/abs/2023arXiv230501695R}
}

@ARTICLE{ps1,
       author = {{Magnier}, Eugene. A. and {Schlafly}, Edward. F. and {Finkbeiner}, Douglas P. and {Tonry}, J.~L. and {Goldman}, B. and {R{\"o}ser}, S. and {Schilbach}, E. and {Casertano}, S. and {Chambers}, K.~C. and {Flewelling}, H.~A. and {Huber}, M.~E. and {Price}, P.~A. and {Sweeney}, W.~E. and {Waters}, C.~Z. and {Denneau}, L. and {Draper}, P.~W. and {Hodapp}, K.~W. and {Jedicke}, R. and {Kaiser}, N. and {Kudritzki}, R.-P. and {Metcalfe}, N. and {Stubbs}, C.~W. and {Wainscoat}, R.~J.},
        title = "{Pan-STARRS Photometric and Astrometric Calibration}",
      journal = {\apjs},
         year = 2020,
        month = nov,
       volume = {251},
       number = {1},
          eid = {6},
        pages = {6},
          doi = {10.3847/1538-4365/abb82a},
archivePrefix = {arXiv},
       eprint = {1612.05242},
 primaryClass = {astro-ph.IM},
       adsurl = {https://ui.adsabs.harvard.edu/abs/2020ApJS..251....6M}
}

@ARTICLE{sdss,
       author = {{Thanjavur}, Karun and {Ivezi{\'c}}, {\v{Z}}eljko and {Allam}, Sahar S. and {Tucker}, Douglas L. and {Smith}, J. Allyn and {Gwyn}, Stephen},
        title = "{Photometric cross-calibration of the SDSS Stripe 82 Standard Stars catalogue with Gaia EDR3, and comparison with Pan-STARRS1, DES, CFIS, and GALEX catalogues}",
      journal = {\mnras},
         year = 2021,
        month = aug,
       volume = {505},
       number = {4},
        pages = {5941-5956},
          doi = {10.1093/mnras/stab1452},
archivePrefix = {arXiv},
       eprint = {2105.08200},
 primaryClass = {astro-ph.IM},
       adsurl = {https://ui.adsabs.harvard.edu/abs/2021MNRAS.505.5941T}
}

@ARTICLE{lsst,
       author = {{Ivezi{\'c}}, {\v{Z}}eljko and {Kahn}, Steven M. and {Tyson}, J. Anthony and {Abel}, Bob and {Acosta}, Emily and {Allsman}, Robyn and {Alonso}, David and {AlSayyad}, Yusra and {Anderson}, Scott F. and {Andrew}, John and {Angel}, James Roger P. and {Angeli}, George Z. and {Ansari}, Reza and {Antilogus}, Pierre and {Araujo}, Constanza and {Armstrong}, Robert and {Arndt}, Kirk T. and {Astier}, Pierre and {Aubourg}, {\'E}ric and {Auza}, Nicole and {Axelrod}, Tim S. and {Bard}, Deborah J. and {Barr}, Jeff D. and {Barrau}, Aurelian and {Bartlett}, James G. and {Bauer}, Amanda E. and {Bauman}, Brian J. and {Baumont}, Sylvain and {Bechtol}, Ellen and {Bechtol}, Keith and {Becker}, Andrew C. and {Becla}, Jacek and {Beldica}, Cristina and {Bellavia}, Steve and {Bianco}, Federica B. and {Biswas}, Rahul and {Blanc}, Guillaume and {Blazek}, Jonathan and {Blandford}, Roger D. and {Bloom}, Josh S. and {Bogart}, Joanne and {Bond}, Tim W. and {Booth}, Michael T. and {Borgland}, Anders W. and {Borne}, Kirk and {Bosch}, James F. and {Boutigny}, Dominique and {Brackett}, Craig A. and {Bradshaw}, Andrew and {Brandt}, William Nielsen and {Brown}, Michael E. and {Bullock}, James S. and {Burchat}, Patricia and {Burke}, David L. and {Cagnoli}, Gianpietro and {Calabrese}, Daniel and {Callahan}, Shawn and {Callen}, Alice L. and {Carlin}, Jeffrey L. and {Carlson}, Erin L. and {Chandrasekharan}, Srinivasan and {Charles-Emerson}, Glenaver and {Chesley}, Steve and {Cheu}, Elliott C. and {Chiang}, Hsin-Fang and {Chiang}, James and {Chirino}, Carol and {Chow}, Derek and {Ciardi}, David R. and {Claver}, Charles F. and {Cohen-Tanugi}, Johann and {Cockrum}, Joseph J. and {Coles}, Rebecca and {Connolly}, Andrew J. and {Cook}, Kem H. and {Cooray}, Asantha and {Covey}, Kevin R. and {Cribbs}, Chris and {Cui}, Wei and {Cutri}, Roc and {Daly}, Philip N. and {Daniel}, Scott F. and {Daruich}, Felipe and {Daubard}, Guillaume and {Daues}, Greg and {Dawson}, William and {Delgado}, Francisco and {Dellapenna}, Alfred and {de Peyster}, Robert and {de Val-Borro}, Miguel and {Digel}, Seth W. and {Doherty}, Peter and {Dubois}, Richard and {Dubois-Felsmann}, Gregory P. and {Durech}, Josef and {Economou}, Frossie and {Eifler}, Tim and {Eracleous}, Michael and {Emmons}, Benjamin L. and {Fausti Neto}, Angelo and {Ferguson}, Henry and {Figueroa}, Enrique and {Fisher-Levine}, Merlin and {Focke}, Warren and {Foss}, Michael D. and {Frank}, James and {Freemon}, Michael D. and {Gangler}, Emmanuel and {Gawiser}, Eric and {Geary}, John C. and {Gee}, Perry and {Geha}, Marla and {Gessner}, Charles J.~B. and {Gibson}, Robert R. and {Gilmore}, D. Kirk and {Glanzman}, Thomas and {Glick}, William and {Goldina}, Tatiana and {Goldstein}, Daniel A. and {Goodenow}, Iain and {Graham}, Melissa L. and {Gressler}, William J. and {Gris}, Philippe and {Guy}, Leanne P. and {Guyonnet}, Augustin and {Haller}, Gunther and {Harris}, Ron and {Hascall}, Patrick A. and {Haupt}, Justine and {Hernandez}, Fabio and {Herrmann}, Sven and {Hileman}, Edward and {Hoblitt}, Joshua and {Hodgson}, John A. and {Hogan}, Craig and {Howard}, James D. and {Huang}, Dajun and {Huffer}, Michael E. and {Ingraham}, Patrick and {Innes}, Walter R. and {Jacoby}, Suzanne H. and {Jain}, Bhuvnesh and {Jammes}, Fabrice and {Jee}, M. James and {Jenness}, Tim and {Jernigan}, Garrett and {Jevremovi{\'c}}, Darko and {Johns}, Kenneth and {Johnson}, Anthony S. and {Johnson}, Margaret W.~G. and {Jones}, R. Lynne and {Juramy-Gilles}, Claire and {Juri{\'c}}, Mario and {Kalirai}, Jason S. and {Kallivayalil}, Nitya J. and {Kalmbach}, Bryce and {Kantor}, Jeffrey P. and {Karst}, Pierre and {Kasliwal}, Mansi M. and {Kelly}, Heather and {Kessler}, Richard and {Kinnison}, Veronica and {Kirkby}, David and {Knox}, Lloyd and {Kotov}, Ivan V. and {Krabbendam}, Victor L. and {Krughoff}, K. Simon and {Kub{\'a}nek}, Petr and {Kuczewski}, John and {Kulkarni}, Shri and {Ku}, John and {Kurita}, Nadine R. and {Lage}, Craig S. and {Lambert}, Ron and {Lange}, Travis and {Langton}, J. Brian and {Le Guillou}, Laurent and {Levine}, Deborah and {Liang}, Ming and {Lim}, Kian-Tat and {Lintott}, Chris J. and {Long}, Kevin E. and {Lopez}, Margaux and {Lotz}, Paul J. and {Lupton}, Robert H. and {Lust}, Nate B. and {MacArthur}, Lauren A. and {Mahabal}, Ashish and {Mandelbaum}, Rachel and {Markiewicz}, Thomas W. and {Marsh}, Darren S. and {Marshall}, Philip J. and {Marshall}, Stuart and {May}, Morgan and {McKercher}, Robert and {McQueen}, Michelle and {Meyers}, Joshua and {Migliore}, Myriam and {Miller}, Michelle and {Mills}, David J.},
        title = "{LSST: From Science Drivers to Reference Design and Anticipated Data Products}",
      journal = {\apj},
         year = 2019,
        month = mar,
       volume = {873},
       number = {2},
          eid = {111},
        pages = {111},
          doi = {10.3847/1538-4357/ab042c},
archivePrefix = {arXiv},
       eprint = {0805.2366},
 primaryClass = {astro-ph},
       adsurl = {https://ui.adsabs.harvard.edu/abs/2019ApJ...873..111I}
}

@ARTICLE{DR3-DPACP-93,
       author = {{Gaia Collaboration} and {Montegriffo}, P. and {Bellazzini}, M. and {De Angeli}, F. and {Andrae}, R. and {Barstow}, M.~A. and {Bossini}, D. and {Bragaglia}, A. and {Burgess}, P.~W. and {Cacciari}, C. and {Carrasco}, J.~M. and {Chornay}, N. and {Delchambre}, L. and {Evans}, D.~W. and {Fouesneau}, M. and {Fr{\'e}mat}, Y. and {Garabato}, D. and {Jordi}, C. and {Manteiga}, M. and {Massari}, D. and {Palaversa}, L. and {Pancino}, E. and {Riello}, M. and {Ruz Mieres}, D. and {Sanna}, N. and {Santove{\~n}a}, R. and {Sordo}, R. and {Vallenari}, A. and {Walton}, N.~A. and {Brown}, A.~G.~A. and {Prusti}, T. and {de Bruijne}, J.~H.~J. and {Arenou}, F. and {Babusiaux}, C. and {Biermann}, M. and {Creevey}, O.~L. and {Ducourant}, C. and {Eyer}, L. and {Guerra}, R. and {Hutton}, A. and {Klioner}, S.~A. and {Lammers}, U.~L. and {Lindegren}, L. and {Luri}, X. and {Mignard}, F. and {Panem}, C. and {Pourbaix}, D. and {Randich}, S. and {Sartoretti}, P. and {Soubiran}, C. and {Tanga}, P. and {Bailer-Jones}, C.~A.~L. and {Bastian}, U. and {Drimmel}, R. and {Jansen}, F. and {Katz}, D. and {Lattanzi}, M.~G. and {van Leeuwen}, F. and {Bakker}, J. and {Casta{\~n}eda}, J. and {Fabricius}, C. and {Galluccio}, L. and {Guerrier}, A. and {Heiter}, U. and {Masana}, E. and {Messineo}, R. and {Mowlavi}, N. and {Nicolas}, C. and {Nienartowicz}, K. and {Pailler}, F. and {Panuzzo}, P. and {Riclet}, F. and {Roux}, W. and {Seabroke}, G.~M. and {Th{\'e}venin}, F. and {Gracia-Abril}, G. and {Portell}, J. and {Teyssier}, D. and {Altmann}, M. and {Audard}, M. and {Bellas-Velidis}, I. and {Benson}, K. and {Berthier}, J. and {Blomme}, R. and {Busonero}, D. and {Busso}, G. and {C{\'a}novas}, H. and {Carry}, B. and {Cellino}, A. and {Cheek}, N. and {Clementini}, G. and {Damerdji}, Y. and {Davidson}, M. and {de Teodoro}, P. and {Nu{\~n}ez Campos}, M. and {Dell'Oro}, A. and {Esquej}, P. and {Fern{\'a}ndez-Hern{\'a}ndez}, J. and {Fraile}, E. and {Garc{\'\i}a-Lario}, P. and {Gosset}, E. and {Haigron}, R. and {Halbwachs}, J.-L. and {Hambly}, N.~C. and {Harrison}, D.~L. and {Hern{\'a}ndez}, J. and {Hestroffer}, D. and {Hodgkin}, S.~T. and {Holl}, B. and {Jan{\ss}en}, K. and {Jevardat de Fombelle}, G. and {Jordan}, S. and {Krone-Martins}, A. and {Lanzafame}, A.~C. and {L{\"o}ffler}, W. and {Marchal}, O. and {Marrese}, P.~M. and {Moitinho}, A. and {Muinonen}, K. and {Osborne}, P. and {Pauwels}, T. and {Recio-Blanco}, A. and {Reyl{\'e}}, C. and {Rimoldini}, L. and {Roegiers}, T. and {Rybizki}, J. and {Sarro}, L.~M. and {Siopis}, C. and {Smith}, M. and {Sozzetti}, A. and {Utrilla}, E. and {van Leeuwen}, M. and {Abbas}, U. and {{\'A}brah{\'a}m}, P. and {Abreu Aramburu}, A. and {Aerts}, C. and {Aguado}, J.~J. and {Ajaj}, M. and {Aldea-Montero}, F. and {Altavilla}, G. and {{\'A}lvarez}, M.~A. and {Alves}, J. and {Anderson}, R.~I. and {Anglada Varela}, E. and {Antoja}, T. and {Baines}, D. and {Baker}, S.~G. and {Balaguer-N{\'u}{\~n}ez}, L. and {Balbinot}, E. and {Balog}, Z. and {Barache}, C. and {Barbato}, D. and {Barros}, M. and {Bartolom{\'e}}, S. and {Bassilana}, J.-L. and {Bauchet}, N. and {Becciani}, U. and {Berihuete}, A. and {Bernet}, M. and {Bertone}, S. and {Bianchi}, L. and {Binnenfeld}, A. and {Blanco-Cuaresma}, S. and {Boch}, T. and {Bombrun}, A. and {Bouquillon}, S. and {Bramante}, L. and {Breedt}, E. and {Bressan}, A. and {Brouillet}, N. and {Brugaletta}, E. and {Bucciarelli}, B. and {Burlacu}, A. and {Butkevich}, A.~G. and {Buzzi}, R. and {Caffau}, E. and {Cancelliere}, R. and {Cantat-Gaudin}, T. and {Carballo}, R. and {Carlucci}, T. and {Carnerero}, M.~I. and {Casamiquela}, L. and {Castellani}, M. and {Castro-Ginard}, A. and {Chaoul}, L. and {Charlot}, P. and {Chemin}, L. and {Chiaramida}, V. and {Chiavassa}, A. and {Comoretto}, G. and {Contursi}, G. and {Cooper}, W.~J. and {Cornez}, T. and {Cowell}, S. and {Crifo}, F. and {Cropper}, M. and {Crosta}, M. and {Crowley}, C. and {Dafonte}, C. and {Dapergolas}, A.},
        title = "{Gaia Data Release 3. The Galaxy in your preferred colours: Synthetic photometry from Gaia low-resolution spectra}",
      journal = {\aap},
         year = 2023,
        month = jun,
       volume = {674},
          eid = {A33},
        pages = {A33},
          doi = {10.1051/0004-6361/202243709},
archivePrefix = {arXiv},
       eprint = {2206.06215},
 primaryClass = {astro-ph.SR},
       adsurl = {https://ui.adsabs.harvard.edu/abs/2023A&A...674A..33G}
}

@article{DR4-DPACP-286,
	author = {{Bellazzini}, M. and others},
	title = "{Gaia Data Release 4: Synthetic photometry from Gaia BP/RP spectra and the Gaia-DR4 Synthetic Photometry Catalogue}",
	year = 2026,
	journal = {in prep.}
}

@article{DR4-DPACP-287,
	author = {{Montegriffo}, P. and others},
	title = "{Gaia Data Release 4: External calibration of BP/RP low-resolution spectroscopic data}",
	year = 2026,
	journal = {in prep.}
}

@ARTICLE{DR3-DPACP-158,
	author = {{Delchambre}, L. and {Bailer-Jones}, C.~A.~L. and {Bellas-Velidis}, I. and {Drimmel}, R. and {Garabato}, D. and {Carballo}, R. and {et al.}},
	title = "{Gaia Data Release 3. Apsis. III. Non-stellar content and source classification}",
	journal = {\aap},
	year = 2023,
	month = jun,
	volume = {674},
	eid = {A31},
	pages = {A31},
	doi = {10.1051/0004-6361/202243423},
	archivePrefix = {arXiv},
	eprint = {2206.06710},
	primaryClass = {astro-ph.GA},
	adsurl = {https://ui.adsabs.harvard.edu/abs/2023A&A...674A..31D}
}

@ARTICLE{DR3-DPACP-160,
	author = {{Fouesneau}, M. and {Fr{\'e}mat}, Y. and {Andrae}, R. and {Korn}, A.~J. and {Soubiran}, C. and {et al.}},
	title = "{Gaia Data Release 3. Apsis. II. Stellar parameters}",
	journal = {\aap},
	year = 2023,
	month = jun,
	volume = {674},
	eid = {A28},
	pages = {A28},
	doi = {10.1051/0004-6361/202243919},
	archivePrefix = {arXiv},
	eprint = {2206.05992},
	primaryClass = {astro-ph.SR},
	adsurl = {https://ui.adsabs.harvard.edu/abs/2023A&A...674A..28F}
}

@ARTICLE{DR3-DPACP-157,
	author = {{Creevey}, O.~L. and {Sordo}, R. and {Pailler}, F. and {Fr{\'e}mat}, Y. and {Heiter}, U. and {et al.}},
	title = "{Gaia Data Release 3. Astrophysical parameters inference system (Apsis). I. Methods and content overview}",
	journal = {\aap},
	year = 2023,
	month = jun,
	volume = {674},
	eid = {A26},
	pages = {A26},
	doi = {10.1051/0004-6361/202243688},
	archivePrefix = {arXiv},
	eprint = {2206.05864},
	primaryClass = {astro-ph.GA},
	adsurl = {https://ui.adsabs.harvard.edu/abs/2023A&A...674A..26C}
}

@article{DR2-DPACP-43,
	Adsurl = {https://ui.adsabs.harvard.edu/abs/2018A&A...616A...8A},
	Archiveprefix = {arXiv},
	Author = {{Andrae}, Ren{\'e} and {Fouesneau}, Morgan and {Creevey}, Orlagh and {Ordenovic}, Christophe and {Mary}, Nicolas and {Burlacu}, Alexandru and {Chaoul}, Laurence and {Jean-Antoine-Piccolo}, Anne and {Kordopatis}, Georges and {Korn}, Andreas and {Lebreton}, Yveline and {Panem}, Chantal and {Pichon}, Bernard and {Th{\'e}venin}, Fr{\'e}d{\'e}ric and {Walmsley}, Gavin and {Bailer-Jones}, Coryn A.~L.},
	Doi = {10.1051/0004-6361/201732516},
	Eid = {A8},
	Eprint = {1804.09374},
	Journal = {\aap},
	Month = aug,
	Pages = {A8},
	Primaryclass = {astro-ph.SR},
	Title = {{Gaia Data Release 2. First stellar parameters from Apsis}},
	Volume = {616},
	Year = 2018}

@article{Apsis2013,
	Author = {{Bailer-Jones}, C.A.L. and {Andrae}, R. and {Arcay}, B. and {Astraatmadja}, T. and {Bellas-Velidis}, I. and {Berihuete, A.} and {Bijaoui, A.} and {Carri\'{o}n, C.} and {Dafonte, C.} and {Damerdji, Y.} and {Dapergolas, A.} and {de Laverny, P.} and {Delchambre, L.} and {Drazinos, P.} and {Drimmel, R.} and {Fr\`{e}mat, Y.} and {Fustes, D.} and {Garc\`{i}a-Torres, M.} and {Gu\`{e}d\`{e}, C.} and {Heiter, U.} and {Janotto, A.-M.} and {Karampelas, A.} and {Kim, D.-W.} and {Knude, J.} and {Kolka, I.} and {Kontizas, E.} and {Kontizas, M.} and {Korn, A. J.} and {Lanzafame, A. C.} and {Lebreton, Y.} and {Lindstr\"{o}m, H.} and {Liu, C.} and {Livanou, E.} and {Lobel, A.} and {Manteiga, M.} and {Martayan, C.} and {Ordenovic, Ch.} and {Pichon, B.} and {Recio-Blanco, A.} and {Rocca-Volmerange, B.} and {Sarro, L. M.} and {Smith, K.} and {Sordo, R.} and {Soubiran, C.} and {Surdej, J.} and {Th\`{e}venin, F.} and {Tsalmantza, P.} and {Vallenari, A.} and {Zorec, J.}},
	Doi = {10.1051/0004-6361/201322344},
	Journal = {A\&A},
	Pages = {A74},
	Title = {{The Gaia astrophysical parameters inference system (Apsis)}},
	Url = {http://dx.doi.org/10.1051/0004-6361/201322344},
	Volume = 559,
	Year = 2013}

@article{DR4-DPACP-281,
	author = {{Evans}, D.W. and others},
	title = "{Gaia Data Release 4: Photometric calibrations and catalogue}",
	year = 2026,
	journal = {in prep.}
}

@article{DR4-DPACP-282,
	author = {{De Angeli}, F. and others},
	title = "{Gaia Data Release 4: BP/RP spectra calibration and catalogue}",
	year = 2026,
	journal = {in prep.}
}

@ARTICLE{2022MNRAS.513..788G,
       author = {{Garofalo}, A. and {Delgado}, H.~E. and {Sarro}, L.~M. and {Clementini}, G. and {Muraveva}, T. and {Marconi}, M. and {Ripepi}, V.},
        title = "{New LZ and PW(Z) relations of RR Lyrae stars calibrated with Gaia EDR3 parallaxes}",
      journal = {\mnras},
         year = 2022,
        month = jun,
       volume = {513},
       number = {1},
        pages = {788-806},
          doi = {10.1093/mnras/stac735},
archivePrefix = {arXiv},
       eprint = {2203.07435},
 primaryClass = {astro-ph.SR},
       adsurl = {https://ui.adsabs.harvard.edu/abs/2022MNRAS.513..788G}
}

@article{DR4-DPACP-297,
	author = {{Gaia Collaboration} and others},
	title = "{Gaia Data Release 4: content and properties}",
	year = 2026,
	journal = {in prep.}
}

@ARTICLE{1974ARA&A..12..215I,
       author = {{Iben}, Jr., I.},
        title = "{Post main sequence evolution of single stars.}",
      journal = {\araa},
         year = 1974,
        month = jan,
       volume = {12},
        pages = {215-256},
          doi = {10.1146/annurev.aa.12.090174.001243},
       adsurl = {https://ui.adsabs.harvard.edu/abs/1974ARA&A..12..215I}
}

@article{DR4-DPACP-237,
	author = {{Creevey}, O. and others},
	title = "{Gaia Data Release 4: The astrophysical parameters}",
	year = 2026,
	journal = {in prep.}
}

@ARTICLE{Trentin2024a,
       author = {{Trentin}, E. and {Catanzaro}, G. and {Ripepi}, V. and {Alonso-Santiago}, J. and {Molinaro}, R. and {Storm}, J. and {De Somma}, G. and {Marconi}, M. and {Bhardwaj}, A. and {Gatto}, M. and {Musella}, I. and {Testa}, V.},
        title = "{Cepheid Metallicity in the Leavitt Law (C-MetaLL) survey: VI. Radial abundance gradients of 29 chemical species in the Milky Way disc}",
      journal = {\aap},
         year = 2024,
        month = oct,
       volume = {690},
          eid = {A246},
        pages = {A246},
          doi = {10.1051/0004-6361/202450376},
archivePrefix = {arXiv},
       eprint = {2404.17299},
 primaryClass = {astro-ph.GA},
       adsurl = {https://ui.adsabs.harvard.edu/abs/2024A&A...690A.246T}
}

@ARTICLE{Pilecki2024b,
       author = {{Pilecki}, Bogumi{\l} and {Thompson}, Ian B. and {Espinoza-Arancibia}, Felipe and {Hajdu}, Gergely and {Gieren}, Wolfgang and {Taormina}, M{\'o}nica and {Pietrzy{\'n}ski}, Grzegorz and {Narloch}, Weronika and {Bono}, Giuseppe and {Gallenne}, Alexandre and {Kervella}, Pierre and {Wielg{\'o}rski}, Piotr and {Zgirski}, Bart{\l}omiej and {Graczyk}, Dariusz and {Karczmarek}, Paulina and {Evans}, Nancy R.},
        title = "{Cepheids with giant companions. II. Spectroscopic confirmation of nine new double-lined binary systems composed of two Cepheids}",
      journal = {\aap},
         year = 2024,
        month = jun,
       volume = {686},
          eid = {A263},
        pages = {A263},
          doi = {10.1051/0004-6361/202349138},
archivePrefix = {arXiv},
       eprint = {2403.12390},
 primaryClass = {astro-ph.SR},
       adsurl = {https://ui.adsabs.harvard.edu/abs/2024A&A...686A.263P}
}

@ARTICLE{Desomma2020b,
       author = {{De Somma}, Giulia and {Marconi}, Marcella and {Cassisi}, Santi and {Ripepi}, Vincenzo and {Leccia}, Silvio and {Molinaro}, Roberto and {Musella}, Ilaria},
        title = "{Updated theoretical period-age and period-age-colour relations for Galactic Classical Cepheids: an application to the Gaia DR2 sample}",
      journal = {\mnras},
         year = 2020,
        month = aug,
       volume = {496},
       number = {4},
        pages = {5039-5051},
          doi = {10.1093/mnras/staa1834},
archivePrefix = {arXiv},
       eprint = {2006.12861},
 primaryClass = {astro-ph.SR},
       adsurl = {https://ui.adsabs.harvard.edu/abs/2020MNRAS.496.5039D}
}

@ARTICLE{Skowron2019,
       author = {{Skowron}, D.~M. and {Skowron}, J. and {Mr{\'o}z}, P. and {Udalski}, A. and {Pietrukowicz}, P. and {Soszy{\'n}ski}, I. and {Szyma{\'n}ski}, M.~K. and {Poleski}, R. and {Koz{\l}owski}, S. and {Ulaczyk}, K. and {Rybicki}, K. and {Iwanek}, P. and {. Wrona}, M. and {Gromadzki}, M.},
        title = "{Mapping the Northern Galactic Disk Warp with Classical Cepheids}",
      journal = {\actaa},
         year = 2019,
        month = dec,
       volume = {69},
       number = {4},
        pages = {305-320},
          doi = {10.32023/0001-5237/69.4.1},
archivePrefix = {arXiv},
       eprint = {1912.11142},
 primaryClass = {astro-ph.GA},
       adsurl = {https://ui.adsabs.harvard.edu/abs/2019AcA....69..305S}
}

@ARTICLE{daSilva2023,
       author = {{da Silva}, R. and {D'Orazi}, V. and {Palla}, M. and {Bono}, G. and {Braga}, V.~F. and {Fabrizio}, M. and {Lemasle}, B. and {Spitoni}, E. and {Matteucci}, F. and {J{\"o}nsson}, H. and {Kovtyukh}, V. and {Magrini}, L. and {Bergemann}, M. and {Dall'Ora}, M. and {Ferraro}, I. and {Fiorentino}, G. and {Fran{\c{c}}ois}, P. and {Iannicola}, G. and {Inno}, L. and {Kudritzki}, R. -P. and {Matsunaga}, N. and {Monelli}, M. and {Nonino}, M. and {Sneden}, C. and {Storm}, J. and {Th{\'e}v{\'e}nin}, F. and {Tsujimoto}, T. and {Zocchi}, A.},
        title = "{Oxygen, sulfur, and iron radial abundance gradients of classical Cepheids across the Galactic thin diskâââ}",
      journal = {\aap},
         year = 2023,
        month = oct,
       volume = {678},
          eid = {A195},
        pages = {A195},
          doi = {10.1051/0004-6361/202346982},
archivePrefix = {arXiv},
       eprint = {2308.01928},
 primaryClass = {astro-ph.GA},
       adsurl = {https://ui.adsabs.harvard.edu/abs/2023A&A...678A.195D}
}

@ARTICLE{Luck2018,
       author = {{Luck}, R. Earle},
        title = "{Cepheid Abundances: Multiphase Results and Spatial Gradients}",
      journal = {\aj},
         year = 2018,
        month = oct,
       volume = {156},
       number = {4},
          eid = {171},
        pages = {171},
          doi = {10.3847/1538-3881/aadcac},
archivePrefix = {arXiv},
       eprint = {1808.05863},
 primaryClass = {astro-ph.SR},
       adsurl = {https://ui.adsabs.harvard.edu/abs/2018AJ....156..171L}
}

@ARTICLE{Romaniello2022,
       author = {{Romaniello}, Martino and {Riess}, Adam and {Mancino}, Sara and {Anderson}, Richard I. and {Freudling}, Wolfram and {Kudritzki}, Rolf-Peter and {Macr{\`\i}}, Lucas and {Mucciarelli}, Alessio and {Yuan}, Wenlong},
        title = "{The iron and oxygen content of LMC Classical Cepheids and its implications for the extragalactic distance scale and Hubble constant. Equivalent width analysis with Kurucz stellar atmosphere models}",
      journal = {\aap},
         year = 2022,
        month = feb,
       volume = {658},
          eid = {A29},
        pages = {A29},
          doi = {10.1051/0004-6361/202142441},
archivePrefix = {arXiv},
       eprint = {2110.08860},
 primaryClass = {astro-ph.CO},
       adsurl = {https://ui.adsabs.harvard.edu/abs/2022A&A...658A..29R}
}

@ARTICLE{Ripepi2022b,
       author = {{Ripepi}, Vincenzo and {Chemin}, Laurent and {Molinaro}, Roberto and {Cioni}, Maria-Rosa L. and {Bekki}, Kenji and {Clementini}, Gisella and {de Grijs}, Richard and {De Somma}, Giulia and {El Youssoufi}, Dalal and {Girardi}, L{\'e}o and {Groenewegen}, Martin A.~T. and {Ivanov}, Valentin and {Marconi}, Marcella and {McMillan}, Paul J. and {van Loon}, Jacco Th},
        title = "{The VMC survey - XLVIII. Classical cepheids unveil the 3D geometry of the LMC}",
      journal = {\mnras},
         year = 2022,
        month = may,
       volume = {512},
       number = {1},
        pages = {563-582},
          doi = {10.1093/mnras/stac595},
archivePrefix = {arXiv},
       eprint = {2203.01780},
 primaryClass = {astro-ph.GA},
       adsurl = {https://ui.adsabs.harvard.edu/abs/2022MNRAS.512..563R}
}

@ARTICLE{Ripepi2022a,
       author = {{Ripepi}, V. and {Catanzaro}, G. and {Clementini}, G. and {De Somma}, G. and {Drimmel}, R. and {Leccia}, S. and {Marconi}, M. and {Molinaro}, R. and {Musella}, I. and {Poggio}, E.},
        title = "{Classical Cepheid period-Wesenheit-metallicity relation in the Gaia bands}",
      journal = {\aap},
         year = 2022,
        month = mar,
       volume = {659},
          eid = {A167},
        pages = {A167},
          doi = {10.1051/0004-6361/202142649},
archivePrefix = {arXiv},
       eprint = {2201.01126},
 primaryClass = {astro-ph.SR},
       adsurl = {https://ui.adsabs.harvard.edu/abs/2022A&A...659A.167R}
}

@ARTICLE{Ripepi2023,
       author = {{Ripepi}, V. and {Clementini}, G. and {Molinaro}, R. and {Leccia}, S. and {Plachy}, E. and {Moln{\'a}r}, L. and {Rimoldini}, L. and {Musella}, I. and {Marconi}, M. and {Garofalo}, A. and {Audard}, M. and {Holl}, B. and {Evans}, D.~W. and {Jevardat de Fombelle}, G. and {Lecoeur-Taibi}, I. and {Marchal}, O. and {Mowlavi}, N. and {Muraveva}, T. and {Nienartowicz}, K. and {Sartoretti}, P. and {Szabados}, L. and {Eyer}, L.},
        title = "{Gaia Data Release 3. Specific processing and validation of all sky RR Lyrae and Cepheid stars: The Cepheid sample}",
      journal = {\aap},
         year = 2023,
        month = jun,
       volume = {674},
          eid = {A17},
        pages = {A17},
          doi = {10.1051/0004-6361/202243990},
archivePrefix = {arXiv},
       eprint = {2206.06212},
 primaryClass = {astro-ph.SR},
       adsurl = {https://ui.adsabs.harvard.edu/abs/2023A&A...674A..17R}
}

@ARTICLE{Riess2021,
       author = {{Riess}, Adam G. and {Casertano}, Stefano and {Yuan}, Wenlong and {Bowers}, J. Bradley and {Macri}, Lucas and {Zinn}, Joel C. and {Scolnic}, Dan},
        title = "{Cosmic Distances Calibrated to 1\% Precision with Gaia EDR3 Parallaxes and Hubble Space Telescope Photometry of 75 Milky Way Cepheids Confirm Tension with {\ensuremath{\Lambda}}CDM}",
      journal = {\apjl},
         year = 2021,
        month = feb,
       volume = {908},
       number = {1},
          eid = {L6},
        pages = {L6},
          doi = {10.3847/2041-8213/abdbaf},
archivePrefix = {arXiv},
       eprint = {2012.08534},
 primaryClass = {astro-ph.CO},
       adsurl = {https://ui.adsabs.harvard.edu/abs/2021ApJ...908L...6R}
}

@ARTICLE{Lindegren2021,
       author = {{Lindegren}, L. and {Bastian}, U. and {Biermann}, M. and {Bombrun}, A. and {de Torres}, A. and {Gerlach}, E. and {Geyer}, R. and {Hern{\'a}ndez}, J. and {Hilger}, T. and {Hobbs}, D. and {Klioner}, S.~A. and {Lammers}, U. and {McMillan}, P.~J. and {Ramos-Lerate}, M. and {Steidelm{\"u}ller}, H. and {Stephenson}, C.~A. and {van Leeuwen}, F.},
        title = "{Gaia Early Data Release 3. Parallax bias versus magnitude, colour, and position}",
      journal = {\aap},
         year = 2021,
        month = may,
       volume = {649},
          eid = {A4},
        pages = {A4},
          doi = {10.1051/0004-6361/202039653},
archivePrefix = {arXiv},
       eprint = {2012.01742},
 primaryClass = {astro-ph.IM},
       adsurl = {https://ui.adsabs.harvard.edu/abs/2021A&A...649A...4L}
}

@ARTICLE{Lindegren2018,
       author = {{Lindegren}, L. and {Hern{\'a}ndez}, J. and {Bombrun}, A. and {Klioner}, S. and {Bastian}, U. and {Ramos-Lerate}, M. and {de Torres}, A. and {Steidelm{\"u}ller}, H. and {Stephenson}, C. and {Hobbs}, D. and {Lammers}, U. and {Biermann}, M. and {Geyer}, R. and {Hilger}, T. and {Michalik}, D. and {Stampa}, U. and {McMillan}, P.~J. and {Casta{\~n}eda}, J. and {Clotet}, M. and {Comoretto}, G. and {Davidson}, M. and {Fabricius}, C. and {Gracia}, G. and {Hambly}, N.~C. and {Hutton}, A. and {Mora}, A. and {Portell}, J. and {van Leeuwen}, F. and {Abbas}, U. and {Abreu}, A. and {Altmann}, M. and {Andrei}, A. and {Anglada}, E. and {Balaguer-N{\'u}{\~n}ez}, L. and {Barache}, C. and {Becciani}, U. and {Bertone}, S. and {Bianchi}, L. and {Bouquillon}, S. and {Bourda}, G. and {Br{\"u}semeister}, T. and {Bucciarelli}, B. and {Busonero}, D. and {Buzzi}, R. and {Cancelliere}, R. and {Carlucci}, T. and {Charlot}, P. and {Cheek}, N. and {Crosta}, M. and {Crowley}, C. and {de Bruijne}, J. and {de Felice}, F. and {Drimmel}, R. and {Esquej}, P. and {Fienga}, A. and {Fraile}, E. and {Gai}, M. and {Garralda}, N. and {Gonz{\'a}lez-Vidal}, J.~J. and {Guerra}, R. and {Hauser}, M. and {Hofmann}, W. and {Holl}, B. and {Jordan}, S. and {Lattanzi}, M.~G. and {Lenhardt}, H. and {Liao}, S. and {Licata}, E. and {Lister}, T. and {L{\"o}ffler}, W. and {Marchant}, J. and {Martin-Fleitas}, J. -M. and {Messineo}, R. and {Mignard}, F. and {Morbidelli}, R. and {Poggio}, E. and {Riva}, A. and {Rowell}, N. and {Salguero}, E. and {Sarasso}, M. and {Sciacca}, E. and {Siddiqui}, H. and {Smart}, R.~L. and {Spagna}, A. and {Steele}, I. and {Taris}, F. and {Torra}, J. and {van Elteren}, A. and {van Reeven}, W. and {Vecchiato}, A.},
        title = "{Gaia Data Release 2. The astrometric solution}",
      journal = {\aap},
         year = 2018,
        month = aug,
       volume = {616},
          eid = {A2},
        pages = {A2},
          doi = {10.1051/0004-6361/201832727},
archivePrefix = {arXiv},
       eprint = {1804.09366},
 primaryClass = {astro-ph.IM},
       adsurl = {https://ui.adsabs.harvard.edu/abs/2018A&A...616A...2L}
}

@ARTICLE{Riess2022a,
       author = {{Riess}, Adam G. and {Yuan}, Wenlong and {Macri}, Lucas M. and {Scolnic}, Dan and {Brout}, Dillon and {Casertano}, Stefano and {Jones}, David O. and {Murakami}, Yukei and {Anand}, Gagandeep S. and {Breuval}, Louise and {Brink}, Thomas G. and {Filippenko}, Alexei V. and {Hoffmann}, Samantha and {Jha}, Saurabh W. and {D'arcy Kenworthy}, W. and {Mackenty}, John and {Stahl}, Benjamin E. and {Zheng}, WeiKang},
        title = "{A Comprehensive Measurement of the Local Value of the Hubble Constant with 1 km s$^{-1}$ Mpc$^{-1}$ Uncertainty from the Hubble Space Telescope and the SH0ES Team}",
      journal = {\apjl},
         year = 2022,
        month = jul,
       volume = {934},
       number = {1},
          eid = {L7},
        pages = {L7},
          doi = {10.3847/2041-8213/ac5c5b},
archivePrefix = {arXiv},
       eprint = {2112.04510},
 primaryClass = {astro-ph.CO},
       adsurl = {https://ui.adsabs.harvard.edu/abs/2022ApJ...934L...7R}
}

@ARTICLE{Levine2006,
       author = {{Levine}, E.~S. and {Blitz}, L. and {Heiles}, C.},
        title = "{The Spiral Structure of the Outer Milky Way in Hydrogen}",
      journal = {Science},
         year = 2006,
        month = may,
       volume = {312},
       number = {5781},
        pages = {1773-1777},
          doi = {10.1126/science.1128455}
}

@ARTICLE{HouHan2014,
       author = {{Hou}, L.~G. and {Han}, J.~L.},
        title = "{The spiral structure of the Milky Way Galaxy}",
      journal = {\aap},
         year = 2014,
        month = sep,
       volume = {569},
        pages = {A125},
          doi = {10.1051/0004-6361/201424039}
}

@ARTICLE{Sun2024,
       author = {{Sun}, Y. and {Yang}, J. and {Zhang}, S. and {Yan}, Q. and {Su}, Y. and {Zhou}, X. and {Sun}, J. and {Chen}, X.},
        title = "{The Spiral Structure of the Milky Way Revealed by CO Emission Lines}",
      journal = {\apjl},
         year = 2024,
        month = dec,
       volume = {977},
       number = {2},
        pages = {L35},
          doi = {10.3847/2041-8213/ad98de}
}

@ARTICLE{Virtanen2020,
       author = {{Virtanen}, P. and {Gommers}, R. and {Oliphant}, T.~E. and {Haberland}, M. and {Reddy}, T. and {Cournapeau}, D. and {Burovski}, E. and et al.},
        title = "{SciPy 1.0: Fundamental Algorithms for Scientific Computing in Python}",
      journal = {Nature Methods},
         year = 2020,
        month = feb,
       volume = {17},
        pages = {261-272},
          doi = {10.1038/s41592-019-0686-2}
}

@ARTICLE{Prusty2025,
       author = {{Prusty}, Abhay Kumar and {Khanna}, Shourya},
        title = "{SpiralMap: A Python library of the Milky Way's spiral arms}",
      journal = {arXiv e-prints},
         year = 2025,
        month = jun,
          eid = {arXiv:2506.11383},
        pages = {arXiv:2506.11383},
          doi = {10.48550/arXiv.2506.11383},
archivePrefix = {arXiv},
       eprint = {2506.11383},
 primaryClass = {astro-ph.IM},
       adsurl = {https://ui.adsabs.harvard.edu/abs/2025arXiv250611383P}
}

@ARTICLE{Riess2016,
       author = {{Riess}, Adam G. and {Macri}, Lucas M. and {Hoffmann}, Samantha L. and {Scolnic}, Dan and {Casertano}, Stefano and {Filippenko}, Alexei V. and {Tucker}, Brad E. and {Reid}, Mark J. and {Jones}, David O. and {Silverman}, Jeffrey M. and {Chornock}, Ryan and {Challis}, Peter and {Yuan}, Wenlong and {Brown}, Peter J. and {Foley}, Ryan J.},
        title = "{A 2.4\% Determination of the Local Value of the Hubble Constant}",
      journal = {\apj},
         year = 2016,
        month = jul,
       volume = {826},
       number = {1},
          eid = {56},
        pages = {56},
          doi = {10.3847/0004-637X/826/1/56},
archivePrefix = {arXiv},
       eprint = {1604.01424},
 primaryClass = {astro-ph.CO},
       adsurl = {https://ui.adsabs.harvard.edu/abs/2016ApJ...826...56R}
}

@ARTICLE{Wang2026,
       author = {{Wang}, Huajian and {Chen}, Xiaodian and {Wang}, Shu},
        title = "{The Dependence of the Extinction Coefficient on Reddening for Galactic Cepheids}",
      journal = {\apj},
         year = 2026,
        month = apr,
       volume = {1001},
       number = {1},
          eid = {114},
        pages = {114},
          doi = {10.3847/1538-4357/ae552d},
archivePrefix = {arXiv},
       eprint = {2512.23311},
 primaryClass = {astro-ph.GA},
       adsurl = {https://ui.adsabs.harvard.edu/abs/2026ApJ..1001..114W}
}

@ARTICLE{Trentin2026,
       author = {{Trentin}, E. and {Catanzaro}, G. and {Ripepi}, V. and {Luongo}, E. and {Marconi}, M. and {Musella}, I. and {Cusano}, F. and {Storm}, J. and {Bhardwaj}, A. and {De Somma}, G. and {Leccia}, S. and {Sicignano}, T. and {Molinaro}, R. and {Testa}, V.},
        title = "{Cepheid Metallicity in the Leavitt Law (C- MetaLL) survey: VIII. Spectroscopic detection of rare earth dysprosium, erbium, lutetium, and thorium in classical Cepheids}",
      journal = {\aap},
         year = 2026,
        month = mar,
       volume = {707},
          eid = {A142},
        pages = {A142},
          doi = {10.1051/0004-6361/202557996},
archivePrefix = {arXiv},
       eprint = {2511.04269},
 primaryClass = {astro-ph.GA},
       adsurl = {https://ui.adsabs.harvard.edu/abs/2026A&A...707A.142T}
}

@ARTICLE{Madore1982,
       author = {{Madore}, B.~F.},
        title = "{The period-luminosity relation. IV. Intrinsic relations and reddenings for the Large Magellanic Cloud Cepheids.}",
      journal = {\apj},
         year = 1982,
        month = feb,
       volume = {253},
        pages = {575-579},
          doi = {10.1086/159659},
       adsurl = {https://ui.adsabs.harvard.edu/abs/1982ApJ...253..575M}
}

@ARTICLE{Ripepi2021a,
       author = {{Ripepi}, V. and {Catanzaro}, G. and {Molinaro}, R. and {Gatto}, M. and {De Somma}, G. and {Marconi}, M. and {Romaniello}, M. and {Leccia}, S. and {Musella}, I. and {Trentin}, E. and {Clementini}, G. and {Testa}, V. and {Cusano}, F. and {Storm}, J.},
        title = "{Cepheid metallicity in the Leavitt law (C-metall) survey - I. HARPS-N@TNG spectroscopy of 47 classical Cepheids and 1 BL Her variables}",
      journal = {\mnras},
         year = 2021,
        month = dec,
       volume = {508},
       number = {3},
        pages = {4047-4071},
          doi = {10.1093/mnras/stab2460},
archivePrefix = {arXiv},
       eprint = {2108.11391},
 primaryClass = {astro-ph.GA},
       adsurl = {https://ui.adsabs.harvard.edu/abs/2021MNRAS.508.4047R}
}

@INCOLLECTION{2024hct..book..191H,
       author = {{Huang}, Caroline D.},
        title = "{The Mira Distance Ladder}",
    booktitle = {The Hubble Constant Tension},
         year = 2024,
       editor = {{Di Valentino}, Eleonora and {Brout Dillon}},
    publisher = "Springer Nature Singapore Pte Ltd",
        pages = {191-218},
          doi = {10.1007/978-981-99-0177-7_11},
       adsurl = {https://ui.adsabs.harvard.edu/abs/2024hct..book..191H}
}

@ARTICLE{2021MNRAS.500.1575T,
       author = {{Trabucchi}, Michele and {Wood}, Peter R. and {Mowlavi}, Nami and {Pastorelli}, Giada and {Marigo}, Paola and {Girardi}, L{\'e}o and {Lebzelter}, Thomas},
        title = "{Modelling long-period variables - II. Fundamental mode pulsation in the non-linear regime}",
      journal = {\mnras},
         year = 2021,
        month = nov,
       volume = {500},
       number = {2},
        pages = {1575-1591},
          doi = {10.1093/mnras/staa3356},
archivePrefix = {arXiv},
       eprint = {2010.13654},
 primaryClass = {astro-ph.SR},
       adsurl = {https://ui.adsabs.harvard.edu/abs/2021MNRAS.500.1575T}
}

@ARTICLE{2021A&A...656A..66T,
       author = {{Trabucchi}, M. and {Mowlavi}, N. and {Lebzelter}, T.},
        title = "{Semi-regular red giants as distance indicators. I. The period-luminosity relations of semi-regular variables revisited}",
      journal = {\aap},
         year = 2021,
        month = dec,
       volume = {656},
          eid = {A66},
        pages = {A66},
          doi = {10.1051/0004-6361/202142022},
archivePrefix = {arXiv},
       eprint = {2109.04293},
 primaryClass = {astro-ph.SR},
       adsurl = {https://ui.adsabs.harvard.edu/abs/2021A&A...656A..66T}
}

@ARTICLE{2025ApJ...978...30T,
       author = {{Trabucchi}, Michele and {Pastorelli}, Giada},
        title = "{Self-excited Pulsations and the Instability Strip of Long-period Variables: The Transition from Small-amplitude Red Giants to Semi-regular Variables}",
      journal = {\apj},
         year = 2025,
        month = jan,
       volume = {978},
       number = {1},
          eid = {30},
        pages = {30},
          doi = {10.3847/1538-4357/ad9475},
archivePrefix = {arXiv},
       eprint = {2411.10341},
 primaryClass = {astro-ph.SR},
       adsurl = {https://ui.adsabs.harvard.edu/abs/2025ApJ...978...30T}
}

@ARTICLE{2019A&A...631A..24L,
       author = {{Lebzelter}, T. and {Trabucchi}, M. and {Mowlavi}, N. and {Wood}, P.~R. and {Marigo}, P. and {Pastorelli}, G. and {Lecoeur-Ta{\"\i}bi}, I.},
        title = "{Period-luminosity diagram of long period variables in the Magellanic Clouds. New aspects revealed from Gaia Data Release 2}",
      journal = {\aap},
         year = 2019,
        month = nov,
       volume = {631},
          eid = {A24},
        pages = {A24},
          doi = {10.1051/0004-6361/201936395},
archivePrefix = {arXiv},
       eprint = {1909.07924},
 primaryClass = {astro-ph.SR},
       adsurl = {https://ui.adsabs.harvard.edu/abs/2019A&A...631A..24L}
}

@ARTICLE{2017ApJ...847..139T,
       author = {{Trabucchi}, Michele and {Wood}, Peter R. and {Montalb{\'a}n}, Josefina and {Marigo}, Paola and {Pastorelli}, Giada and {Girardi}, L{\'e}o},
        title = "{A New Interpretation of the Period-Luminosity Sequences of Long-period Variables}",
      journal = {\apj},
         year = 2017,
        month = oct,
       volume = {847},
       number = {2},
          eid = {139},
        pages = {139},
          doi = {10.3847/1538-4357/aa8998},
archivePrefix = {arXiv},
       eprint = {1708.09350},
 primaryClass = {astro-ph.SR},
       adsurl = {https://ui.adsabs.harvard.edu/abs/2017ApJ...847..139T}
}

@ARTICLE{2024A&A...682A..88P,
       author = {{Pawlak}, Micha{\l} and {Trabucchi}, Michele and {Eyer}, Laurent and {Mowlavi}, Nami},
        title = "{Investigating the long secondary period phenomenon with the ASAS-SN and Gaia data}",
      journal = {\aap},
         year = 2024,
        month = feb,
       volume = {682},
          eid = {A88},
        pages = {A88},
          doi = {10.1051/0004-6361/202346163},
archivePrefix = {arXiv},
       eprint = {2311.04314},
 primaryClass = {astro-ph.SR},
       adsurl = {https://ui.adsabs.harvard.edu/abs/2024A&A...682A..88P}
}

@article{DR4-DPACP-255,
	author = {{Eyer}, L. and {Audard}, M. and {Chaudet}, C. and {Chornay}, N.},
	title = "{Gaia Data Release 4: Summary of the variability processing and analysis}",
	year = 2026,
	  journal = {\aap},
    volume = {in prep}
}

@article{DR4-DPACP-275,
	author = {{Ripepi}, V. and {Clementini}, G. and {Molinaro}, S.},
	title = "{Gaia Data Release 4: Specific processing and validation of all-sky RR Lyrae and Cepheid stars - The Cepheid sample}",
	year = 2026,
	journal = {submitted}
}

@article{DR4-DPACP-254,
	author = {{Mowlavi}, N. and {Trabucchi}, M. and {Lebzelter}, T.},
	title = "{Gaia Data Release 4: Long Period Variables}",
	year = 2026,
	journal = {in prep.}
}

@ARTICLE{2018A&A...616L..13L,
       author = {{Lebzelter}, T. and {Mowlavi}, N. and {Marigo}, P. and {Pastorelli}, G. and {Trabucchi}, M. and {Wood}, P.~R. and {Lecoeur-Ta{\"\i}bi}, I.},
        title = "{A new method to identify subclasses among AGB stars using Gaia and 2MASS photometry}",
      journal = {\aap},
         year = 2018,
        month = aug,
       volume = {616},
          eid = {L13},
        pages = {L13},
          doi = {10.1051/0004-6361/201833615},
archivePrefix = {arXiv},
       eprint = {1808.03659},
 primaryClass = {astro-ph.SR},
       adsurl = {https://ui.adsabs.harvard.edu/abs/2018A&A...616L..13L}
}

@ARTICLE{2019Natur.567..200P,
       author = {{Pietrzy{\'n}ski}, G. and {Graczyk}, D. and {Gallenne}, A. and {Gieren}, W. and {Thompson}, I.~B. and {Pilecki}, B. and {Karczmarek}, P. and {G{\'o}rski}, M. and {Suchomska}, K. and {Taormina}, M. and {Zgirski}, B. and {Wielg{\'o}rski}, P. and {Ko{\l}aczkowski}, Z. and {Konorski}, P. and {Villanova}, S. and {Nardetto}, N. and {Kervella}, P. and {Bresolin}, F. and {Kudritzki}, R.~P. and {Storm}, J. and {Smolec}, R. and {Narloch}, W.},
        title = "{A distance to the Large Magellanic Cloud that is precise to one per cent}",
      journal = {\nat},
         year = 2019,
        month = mar,
       volume = {567},
       number = {7747},
        pages = {200-203},
          doi = {10.1038/s41586-019-0999-4},
archivePrefix = {arXiv},
       eprint = {1903.08096},
 primaryClass = {astro-ph.GA},
       adsurl = {https://ui.adsabs.harvard.edu/abs/2019Natur.567..200P}
}

@ARTICLE{Belokurov+2018,
       author = {{Belokurov}, V. and {Erkal}, D. and {Evans}, N.~W. and {Koposov}, S.~E. and {Deason}, A.~J.},
        title = "{Co-formation of the disc and the stellar halo}",
      journal = {\mnras},
         year = 2018,
        month = jul,
       volume = {478},
       number = {1},
        pages = {611-619},
          doi = {10.1093/mnras/sty982},
archivePrefix = {arXiv},
       eprint = {1802.03414},
 primaryClass = {astro-ph.GA},
       adsurl = {https://ui.adsabs.harvard.edu/abs/2018MNRAS.478..611B}
}

@ARTICLE{Bobrick2024,
       author = {{Bobrick}, Alexey and {Iorio}, Giuliano and {Belokurov}, Vasily and {Vos}, Joris and {Vu{\v{c}}kovi{\'c}}, Maja and {Giacobbo}, Nicola},
        title = "{RR Lyrae from binary evolution: abundant, young, and metal-rich}",
      journal = {\mnras},
         year = 2024,
        month = feb,
       volume = {527},
       number = {4},
        pages = {12196-12218},
          doi = {10.1093/mnras/stad3996},
archivePrefix = {arXiv},
       eprint = {2208.04332},
 primaryClass = {astro-ph.SR},
       adsurl = {https://ui.adsabs.harvard.edu/abs/2024MNRAS.52712196B}
}

@ARTICLE{Bovy2012,
       author = {{Bovy}, Jo and {Rix}, Hans-Walter and {Liu}, Chao and {Hogg}, David W. and {Beers}, Timothy C. and {Lee}, Young Sun},
        title = "{The Spatial Structure of Mono-abundance Sub-populations of the Milky Way Disk}",
      journal = {\apj},
         year = 2012,
        month = jul,
       volume = {753},
       number = {2},
          eid = {148},
        pages = {148},
          doi = {10.1088/0004-637X/753/2/148},
archivePrefix = {arXiv},
       eprint = {1111.1724},
 primaryClass = {astro-ph.GA},
       adsurl = {https://ui.adsabs.harvard.edu/abs/2012ApJ...753..148B}
}

@ARTICLE{Cabrera-Gadea2025,
       author = {{Cabrera-Gadea}, Mauro and {Mateu}, Cecilia and {Ramos}, Pau},
        title = "{RR Lyrae stars trace the Milky Way warp}",
      journal = {\aap},
         year = 2025,
        month = sep,
       volume = {701},
          eid = {A136},
        pages = {A136},
          doi = {10.1051/0004-6361/202452736},
archivePrefix = {arXiv},
       eprint = {2410.22427},
 primaryClass = {astro-ph.GA},
       adsurl = {https://ui.adsabs.harvard.edu/abs/2025A&A...701A.136C}
}

@ARTICLE{Feltzing2023,
       author = {{Feltzing}, Sofia and {Feuillet}, Diane},
        title = "{The Metal-weak Milky Way Stellar Disk Hidden in the Gaia-Sausage-Enceladus Debris: The APOGEE DR17 View}",
      journal = {\apj},
         year = 2023,
        month = aug,
       volume = {953},
       number = {2},
          eid = {143},
        pages = {143},
          doi = {10.3847/1538-4357/ace185},
archivePrefix = {arXiv},
       eprint = {2303.00016},
 primaryClass = {astro-ph.GA},
       adsurl = {https://ui.adsabs.harvard.edu/abs/2023ApJ...953..143F}
}

@ARTICLE{Helmi+2018,
       author = {{Helmi}, Amina and {Babusiaux}, Carine and {Koppelman}, Helmer H. and {Massari}, Davide and {Veljanoski}, Jovan and {Brown}, Anthony G.~A.},
        title = "{The merger that led to the formation of the Milky Way's inner stellar halo and thick disk}",
      journal = {\nat},
         year = 2018,
        month = oct,
       volume = {563},
       number = {7729},
        pages = {85-88},
          doi = {10.1038/s41586-018-0625-x},
archivePrefix = {arXiv},
       eprint = {1806.06038},
 primaryClass = {astro-ph.GA},
       adsurl = {https://ui.adsabs.harvard.edu/abs/2018Natur.563...85H}
}

@ARTICLE{Helmi+1999,
       author = {{Helmi}, Amina and {White}, Simon D.~M. and {de Zeeuw}, P. Tim and {Zhao}, Hongsheng},
        title = "{Debris streams in the solar neighbourhood as relicts from the formation of the Milky Way}",
      journal = {\nat},
         year = 1999,
        month = nov,
       volume = {402},
       number = {6757},
        pages = {53-55},
          doi = {10.1038/46980},
archivePrefix = {arXiv},
       eprint = {astro-ph/9911041},
 primaryClass = {astro-ph},
       adsurl = {https://ui.adsabs.harvard.edu/abs/1999Natur.402...53H}
}

@ARTICLE{Koppelman+2019,
       author = {{Koppelman}, Helmer H. and {Helmi}, Amina and {Massari}, Davide and {Price-Whelan}, Adrian M. and {Starkenburg}, Tjitske K.},
        title = "{Multiple retrograde substructures in the Galactic halo: A shattered view of Galactic history}",
      journal = {\aap},
         year = 2019,
        month = nov,
       volume = {631},
          eid = {L9},
        pages = {L9},
          doi = {10.1051/0004-6361/201936738},
archivePrefix = {arXiv},
       eprint = {1909.08924},
 primaryClass = {astro-ph.GA},
       adsurl = {https://ui.adsabs.harvard.edu/abs/2019A&A...631L...9K}
}

@ARTICLE{Lee2011,
       author = {{Lee}, Young Sun and {Beers}, Timothy C. and {An}, Deokkeun and {Ivezi{\'c}}, {\v{Z}}eljko and {Just}, Andreas and {Rockosi}, Constance M. and {Morrison}, Heather L. and {Johnson}, Jennifer A. and {Sch{\"o}nrich}, Ralph and {Bird}, Jonathan and {Yanny}, Brian and {Harding}, Paul and {Rocha-Pinto}, Helio J.},
        title = "{Formation and Evolution of the Disk System of the Milky Way: [{\ensuremath{\alpha}}/Fe] Ratios and Kinematics of the SEGUE G-dwarf Sample}",
      journal = {\apj},
         year = 2011,
        month = sep,
       volume = {738},
       number = {2},
          eid = {187},
        pages = {187},
          doi = {10.1088/0004-637X/738/2/187},
archivePrefix = {arXiv},
       eprint = {1104.3114},
 primaryClass = {astro-ph.GA},
       adsurl = {https://ui.adsabs.harvard.edu/abs/2011ApJ...738..187L}
}

@ARTICLE{Mardini+2022,
       author = {{Mardini}, Mohammad K. and {Frebel}, Anna and {Chiti}, Anirudh and {Meiron}, Yohai and {Brauer}, Kaley V. and {Ou}, Xiaowei},
        title = "{The Atari Disk, a Metal-poor Stellar Population in the Disk System of the Milky Way}",
      journal = {\apj},
         year = 2022,
        month = sep,
       volume = {936},
       number = {1},
          eid = {78},
        pages = {78},
          doi = {10.3847/1538-4357/ac8102},
archivePrefix = {arXiv},
       eprint = {2206.08459},
 primaryClass = {astro-ph.GA},
       adsurl = {https://ui.adsabs.harvard.edu/abs/2022ApJ...936...78M}
}

@ARTICLE{Myeong+2019,
       author = {{Myeong}, G.~C. and {Vasiliev}, E. and {Iorio}, G. and {Evans}, N.~W. and {Belokurov}, V.},
        title = "{Evidence for two early accretion events that built the Milky Way stellar halo}",
      journal = {\mnras},
         year = 2019,
        month = sep,
       volume = {488},
       number = {1},
        pages = {1235-1247},
          doi = {10.1093/mnras/stz1770},
archivePrefix = {arXiv},
       eprint = {1904.03185},
 primaryClass = {astro-ph.GA},
       adsurl = {https://ui.adsabs.harvard.edu/abs/2019MNRAS.488.1235M}
}

@ARTICLE{Nepal+2024,
       author = {{Nepal}, S. and {Chiappini}, C. and {Queiroz}, A.~B. and {Guiglion}, G. and {Montalb{\'a}n}, J. and {Steinmetz}, M. and {Miglio}, A. and {Khalatyan}, A.},
        title = "{Discovery of the local counterpart of disc galaxies at z > 4: The oldest thin disc of the Milky Way using Gaia-RVS}",
      journal = {\aap},
         year = 2024,
        month = aug,
       volume = {688},
          eid = {A167},
        pages = {A167},
          doi = {10.1051/0004-6361/202449445},
archivePrefix = {arXiv},
       eprint = {2402.00561},
 primaryClass = {astro-ph.GA},
       adsurl = {https://ui.adsabs.harvard.edu/abs/2024A&A...688A.167N}
}

@ARTICLE{ReFiorentin+2024,
       author = {{Re Fiorentin}, Paola and {Spagna}, Alessandro and {Lattanzi}, Mario G. and {Cignoni}, Michele and {Vitali}, Sara},
        title = "{Icarus Revisited: An Ancient, Metal-poor Accreted Stellar Stream in the Disk of the Milky Way}",
      journal = {\apj},
         year = 2024,
        month = dec,
       volume = {977},
       number = {2},
          eid = {278},
        pages = {278},
          doi = {10.3847/1538-4357/ad8887},
archivePrefix = {arXiv},
       eprint = {2410.12581},
 primaryClass = {astro-ph.GA},
       adsurl = {https://ui.adsabs.harvard.edu/abs/2024ApJ...977..278R}
}

@ARTICLE{ReFiorentin+2021,
       author = {{Re Fiorentin}, Paola and {Spagna}, Alessandro and {Lattanzi}, Mario G. and {Cignoni}, Michele},
        title = "{Icarus: A Flat and Fast Prograde Stellar Stream in the Milky Way Disk}",
      journal = {\apjl},
         year = 2021,
        month = jan,
       volume = {907},
       number = {1},
          eid = {L16},
        pages = {L16},
          doi = {10.3847/2041-8213/abd53d},
archivePrefix = {arXiv},
       eprint = {2012.10957},
 primaryClass = {astro-ph.GA},
       adsurl = {https://ui.adsabs.harvard.edu/abs/2021ApJ...907L..16R}
}

@ARTICLE{ReFiorentin2019,
       author = {{Re Fiorentin}, Paola and {Lattanzi}, Mario G. and {Spagna}, Alessandro},
        title = "{Evidence of a large-scale positive rotation-metallicity correlation in the Galactic thick disc}",
      journal = {\mnras},
         year = 2019,
        month = mar,
       volume = {484},
       number = {1},
        pages = {L69-L74},
          doi = {10.1093/mnrasl/sly198},
archivePrefix = {arXiv},
       eprint = {1810.07643},
 primaryClass = {astro-ph.GA},
       adsurl = {https://ui.adsabs.harvard.edu/abs/2019MNRAS.484L..69R}
}

@ARTICLE{Spagna2010,
       author = {{Spagna}, A. and {Lattanzi}, M.~G. and {Re Fiorentin}, P. and {Smart}, R.~L.},
        title = "{Evidence of a thick disk rotation-metallicity correlation}",
      journal = {\aap},
         year = 2010,
        month = feb,
       volume = {510},
          eid = {L4},
        pages = {L4},
          doi = {10.1051/0004-6361/200913538},
archivePrefix = {arXiv},
       eprint = {1002.0074},
 primaryClass = {astro-ph.GA},
       adsurl = {https://ui.adsabs.harvard.edu/abs/2010A&A...510L...4S}
}

@ARTICLE{Zhang2025,
       author = {{Zh{\={a}}ng}, HanYuan and {Iorio}, Giuliano and {Belokurov}, Vasily and {Evans}, N. Wyn and {Bobrick}, Alexey and {D'Orazi}, Valentina},
        title = "{Revealing the ages of metal-rich RR Lyrae via kinematic label transfer}",
      journal = {\mnras},
         year = 2025,
        month = dec,
       volume = {544},
       number = {2},
        pages = {2493-2512},
          doi = {10.1093/mnras/staf1789},
archivePrefix = {arXiv},
       eprint = {2504.06720},
 primaryClass = {astro-ph.SR},
       adsurl = {https://ui.adsabs.harvard.edu/abs/2025MNRAS.544.2493Z}
}

@ARTICLE{Prudil2025,
       author = {{Prudil}, Z. and {Kunder}, A. and {Beraldo e Silva}, L. and {Gough-Kelly}, S. and {Rejkuba}, M. and {Anderson}, S.~R. and {Debattista}, V.~P. and {Gerhard}, O. and {Rich}, R.~M. and {Nataf}, D.~M. and {Koch-Hansen}, A.~J. and {Savino}, A. and {D{\'e}k{\'a}ny}, I.},
        title = "{The Galactic bulge exploration: IV. RR Lyrae stars as tracers of the Galactic bar: 3D and 5D analysis and extinction variation}",
      journal = {\aap},
         year = 2025,
        month = mar,
       volume = {695},
          eid = {A211},
        pages = {A211},
          doi = {10.1051/0004-6361/202450620},
archivePrefix = {arXiv},
       eprint = {2501.03497},
 primaryClass = {astro-ph.GA},
       adsurl = {https://ui.adsabs.harvard.edu/abs/2025A&A...695A.211P}
}

@ARTICLE{Pietrukowicz2015,
       author = {{Pietrukowicz}, P. and {Koz{\l}owski}, S. and {Skowron}, J. and {Soszy{\'n}ski}, I. and {Udalski}, A. and {Poleski}, R. and {Wyrzykowski}, {\L}. and {Szyma{\'n}ski}, M.~K. and {Pietrzy{\'n}ski}, G. and {Ulaczyk}, K. and {Mr{\'o}z}, P. and {Skowron}, D.~M. and {Kubiak}, M.},
        title = "{Deciphering the 3D Structure of the Old Galactic Bulge from the OGLE RR Lyrae Stars}",
      journal = {\apj},
         year = 2015,
        month = oct,
       volume = {811},
       number = {2},
          eid = {113},
        pages = {113},
          doi = {10.1088/0004-637X/811/2/113},
archivePrefix = {arXiv},
       eprint = {1412.4121},
 primaryClass = {astro-ph.GA},
       adsurl = {https://ui.adsabs.harvard.edu/abs/2015ApJ...811..113P}
}

@ARTICLE{Du2020,
       author = {{Du}, Hangci and {Mao}, Shude and {Athanassoula}, E. and {Shen}, Juntai and {Pietrukowicz}, Pawel},
        title = "{Kinematics of RR Lyrae stars in the Galactic bulge with OGLE-IV and Gaia DR2}",
      journal = {\mnras},
         year = 2020,
        month = nov,
       volume = {498},
       number = {4},
        pages = {5629-5642},
          doi = {10.1093/mnras/staa2601},
archivePrefix = {arXiv},
       eprint = {2007.01102},
 primaryClass = {astro-ph.GA},
       adsurl = {https://ui.adsabs.harvard.edu/abs/2020MNRAS.498.5629D}
}

@ARTICLE{Grady2020,
       author = {{Grady}, J. and {Belokurov}, V. and {Evans}, N.~W.},
        title = "{Age demographics of the Milky Way disc and bulge}",
      journal = {\mnras},
         year = 2020,
        month = feb,
       volume = {492},
       number = {3},
        pages = {3128-3142},
          doi = {10.1093/mnras/stz3617},
archivePrefix = {arXiv},
       eprint = {1912.02816},
 primaryClass = {astro-ph.GA},
       adsurl = {https://ui.adsabs.harvard.edu/abs/2020MNRAS.492.3128G}
}

@ARTICLE{Semczuk2022,
       author = {{Semczuk}, Marcin and {Dehnen}, Walter and {Sch{\"o}nrich}, Ralph and {Athanassoula}, E.},
        title = "{Age-morphology dependence of the Milky Way boxy/peanut bulge seen in Mira variables}",
      journal = {\mnras},
         year = 2022,
        month = dec,
       volume = {517},
       number = {4},
        pages = {6060-6063},
          doi = {10.1093/mnras/stac3085},
archivePrefix = {arXiv},
       eprint = {2206.04535},
 primaryClass = {astro-ph.GA},
       adsurl = {https://ui.adsabs.harvard.edu/abs/2022MNRAS.517.6060S}
}

@ARTICLE{Iwanek2023,
       author = {{Iwanek}, Patryk and {Poleski}, Rados{\l}aw and {Koz{\l}owski}, Szymon and {Soszy{\'n}ski}, Igor and {Pietrukowicz}, Pawe{\l} and {Ban}, Makiko and {Skowron}, Jan and {Mr{\'o}z}, Przemys{\l}aw and {Wrona}, Marcin and {Udalski}, Andrzej and {Szyma{\'n}ski}, Micha{\l} K. and {Skowron}, Dorota M. and {Ulaczyk}, Krzysztof and {Gromadzki}, Mariusz and {Rybicki}, Krzysztof and {Ratajczak}, Milena},
        title = "{A Three-dimensional Map of the Milky Way Using 66,000 Mira Variable Stars}",
      journal = {\apjs},
         year = 2023,
        month = jan,
       volume = {264},
       number = {1},
          eid = {20},
        pages = {20},
          doi = {10.3847/1538-4365/acad7a},
archivePrefix = {arXiv},
       eprint = {2212.00035},
 primaryClass = {astro-ph.GA},
       adsurl = {https://ui.adsabs.harvard.edu/abs/2023ApJS..264...20I}
}

@ARTICLE{Zhang2024,
       author = {{Zhang}, Hanyuan and {Belokurov}, Vasily and {Evans}, N. Wyn and {Li}, Zhao-Yu and {Sanders}, Jason L. and {Ardern-Arentsen}, Anke},
        title = "{Deciphering the Milky Way disc formation time encrypted in the bar chrono-kinematics}",
      journal = {\mnras},
         year = 2024,
        month = dec,
       volume = {535},
       number = {3},
        pages = {2873-2888},
          doi = {10.1093/mnras/stae2546},
archivePrefix = {arXiv},
       eprint = {2408.16815},
 primaryClass = {astro-ph.GA},
       adsurl = {https://ui.adsabs.harvard.edu/abs/2024MNRAS.535.2873Z}
}

@article{DR4-DPACP-212,
	author = {{Castro-Ginard}, A. and others},
	title = "{Gaia Data Release 4: Star Clusters: dynamics, variability, and evolutionary signatures}",
	year = 2026,
	journal = {in prep.}
}

@ARTICLE{Semczuk2023,
       author = {{Semczuk}, Marcin and {Dehnen}, Walter and {Sch{\"o}nrich}, Ralph and {Athanassoula}, E.},
        title = "{Spiral arms and the angular momentum gap in Milky Way Cepheids}",
      journal = {\mnras},
         year = 2023,
        month = feb,
       volume = {519},
       number = {1},
        pages = {902-908},
          doi = {10.1093/mnras/stac3528},
archivePrefix = {arXiv},
       eprint = {2210.11964},
 primaryClass = {astro-ph.GA},
       adsurl = {https://ui.adsabs.harvard.edu/abs/2023MNRAS.519..902S}
}

@ARTICLE{Drimmel2023,
       author = {{Drimmel}, R. and {Khanna}, S. and {D'Onghia}, E. and {Tepper-Garc{\'\i}a}, T. and {Bland-Hawthorn}, J. and {Chemin}, L. and {Ripepi}, V. and {Romero-G{\'o}mez}, M. and {Ramos}, P. and {Poggio}, E. and {Andrae}, R. and {Blomme}, R. and {Cantat-Gaudin}, T. and {Castro-Ginard}, A. and {Clementini}, G. and {Figueras}, F. and {Fouesneau}, M. and {Fr{\'e}mat}, Y. and {Lobel}, A. and {Marshall}, D. and {Muraveva}, T.},
        title = "{A new resonance-like feature in the outer disc of the Milky Way}",
      journal = {\aap},
         year = 2023,
        month = feb,
       volume = {670},
          eid = {A10},
        pages = {A10},
          doi = {10.1051/0004-6361/202244605},
archivePrefix = {arXiv},
       eprint = {2207.12977},
 primaryClass = {astro-ph.GA},
       adsurl = {https://ui.adsabs.harvard.edu/abs/2023A&A...670A..10D}
}

@ARTICLE{DR3_Drimmel2023,
       author = {{Gaia Collaboration} and {Drimmel}, R. and {Romero-G{\'o}mez}, M. and {Chemin}, L. and {Ramos}, P. and {Poggio}, E. and {Ripepi}, V. and {Andrae}, R. and {Blomme}, R. and {Cantat-Gaudin}, T. and {Castro-Ginard}, A. and {Clementini}, G. and {Figueras}, F. and {Fouesneau}, M. and {Fr{\'e}mat}, Y. and {Jardine}, K. and {Khanna}, S. and {Lobel}, A. and {Marshall}, D.~J. and {Muraveva}, T. and {Brown}, A.~G.~A. and {Vallenari}, A. and {Prusti}, T. and {de Bruijne}, J.~H.~J. and {Arenou}, F. and {Babusiaux}, C. and {Biermann}, M. and {Creevey}, O.~L. and {Ducourant}, C. and {Evans}, D.~W. and {Eyer}, L. and {Guerra}, R. and {Hutton}, A. and {Jordi}, C. and {Klioner}, S.~A. and {Lammers}, U.~L. and {Lindegren}, L. and {Luri}, X. and {Mignard}, F. and {Panem}, C. and {Pourbaix}, D. and {Randich}, S. and {Sartoretti}, P. and {Soubiran}, C. and {Tanga}, P. and {Walton}, N.~A. and {Bailer-Jones}, C.~A.~L. and {Bastian}, U. and {Jansen}, F. and {Katz}, D. and {Lattanzi}, M.~G. and {van Leeuwen}, F. and {Bakker}, J. and {Cacciari}, C. and {Casta{\~n}eda}, J. and {De Angeli}, F. and {Fabricius}, C. and {Galluccio}, L. and {Guerrier}, A. and {Heiter}, U. and {Masana}, E. and {Messineo}, R. and {Mowlavi}, N. and {Nicolas}, C. and {Nienartowicz}, K. and {Pailler}, F. and {Panuzzo}, P. and {Riclet}, F. and {Roux}, W. and {Seabroke}, G.~M. and {Sordo}, R. and {Th{\'e}venin}, F. and {Gracia-Abril}, G. and {Portell}, J. and {Teyssier}, D. and {Altmann}, M. and {Audard}, M. and {Bellas-Velidis}, I. and {Benson}, K. and {Berthier}, J. and {Burgess}, P.~W. and {Busonero}, D. and {Busso}, G. and {C{\'a}novas}, H. and {Carry}, B. and {Cellino}, A. and {Cheek}, N. and {Damerdji}, Y. and {Davidson}, M. and {de Teodoro}, P. and {Nu{\~n}ez Campos}, M. and {Delchambre}, L. and {Dell'Oro}, A. and {Esquej}, P. and {Fern{\'a}ndez-Hern{\'a}ndez}, J. and {Fraile}, E. and {Garabato}, D. and {Garc{\'\i}a-Lario}, P. and {Gosset}, E. and {Haigron}, R. and {Halbwachs}, J.-L. and {Hambly}, N.~C. and {Harrison}, D.~L. and {Hern{\'a}ndez}, J. and {Hestroffer}, D. and {Hodgkin}, S.~T. and {Holl}, B. and {Jan{\ss}en}, K. and {Jevardat de Fombelle}, G. and {Jordan}, S. and {Krone-Martins}, A. and {Lanzafame}, A.~C. and {L{\"o}ffler}, W. and {Marchal}, O. and {Marrese}, P.~M. and {Moitinho}, A. and {Muinonen}, K. and {Osborne}, P. and {Pancino}, E. and {Pauwels}, T. and {Recio-Blanco}, A. and {Reyl{\'e}}, C. and {Riello}, M. and {Rimoldini}, L. and {Roegiers}, T. and {Rybizki}, J. and {Sarro}, L.~M. and {Siopis}, C. and {Smith}, M. and {Sozzetti}, A. and {Utrilla}, E. and {van Leeuwen}, M. and {Abbas}, U. and {{\'A}brah{\'a}m}, P. and {Abreu Aramburu}, A. and {Aerts}, C. and {Aguado}, J.~J. and {Ajaj}, M. and {Aldea-Montero}, F. and {Altavilla}, G. and {{\'A}lvarez}, M.~A. and {Alves}, J. and {Anders}, F. and {Anderson}, R.~I. and {Anglada Varela}, E. and {Antoja}, T. and {Baines}, D. and {Baker}, S.~G. and {Balaguer-N{\'u}{\~n}ez}, L. and {Balbinot}, E. and {Balog}, Z. and {Barache}, C. and {Barbato}, D. and {Barros}, M. and {Barstow}, M.~A. and {Bartolom{\'e}}, S. and {Bassilana}, J.-L. and {Bauchet}, N. and {Becciani}, U. and {Bellazzini}, M. and {Berihuete}, A. and {Bernet}, M. and {Bertone}, S. and {Bianchi}, L. and {Binnenfeld}, A. and {Blanco-Cuaresma}, S. and {Boch}, T. and {Bombrun}, A. and {Bossini}, D. and {Bouquillon}, S. and {Bragaglia}, A. and {Bramante}, L. and {Breedt}, E. and {Bressan}, A. and {Brouillet}, N. and {Brugaletta}, E. and {Bucciarelli}, B. and {Burlacu}, A. and {Butkevich}, A.~G. and {Buzzi}, R. and {Caffau}, E. and {Cancelliere}, R. and {Carballo}, R. and {Carlucci}, T. and {Carnerero}, M.~I. and {Carrasco}, J.~M. and {Casamiquela}, L. and {Castellani}, M. and {Chaoul}, L. and {Charlot}, P. and {Chiaramida}, V. and {Chiavassa}, A. and {Chornay}, N. and {Comoretto}, G. and {Contursi}, G. and {Cooper}, W.~J. and {Cornez}, T. and {Cowell}, S. and {Crifo}, F. and {Cropper}, M.},
        title = "{Gaia Data Release 3. Mapping the asymmetric disc of the Milky Way}",
      journal = {\aap},
         year = 2023,
        month = jun,
       volume = {674},
          eid = {A37},
        pages = {A37},
          doi = {10.1051/0004-6361/202243797},
archivePrefix = {arXiv},
       eprint = {2206.06207},
 primaryClass = {astro-ph.GA},
       adsurl = {https://ui.adsabs.harvard.edu/abs/2023A&A...674A..37G}
}

@ARTICLE{Chen2019,
       author = {{Chen}, Xiaodian and {Wang}, Shu and {Deng}, Licai and {de Grijs}, Richard and {Liu}, Chao and {Tian}, Hao},
        title = "{An intuitive 3D map of the Galactic warp's precession traced by classical Cepheids}",
      journal = {Nature Astronomy},
         year = 2019,
        month = feb,
       volume = {3},
        pages = {320-325},
          doi = {10.1038/s41550-018-0686-7},
archivePrefix = {arXiv},
       eprint = {1902.00998},
 primaryClass = {astro-ph.GA},
       adsurl = {https://ui.adsabs.harvard.edu/abs/2019NatAs...3..320C}
}

@ARTICLE{Skowron2019a,
       author = {{Skowron}, Dorota M. and {Skowron}, Jan and {Mr{\'o}z}, Przemek and {Udalski}, Andrzej and {Pietrukowicz}, Pawe{\l} and {Soszy{\'n}ski}, Igor and {Szyma{\'n}ski}, Micha{\l} K. and {Poleski}, Rados{\l}aw and {Koz{\l}owski}, Szymon and {Ulaczyk}, Krzysztof and {Rybicki}, Krzysztof and {Iwanek}, Patryk},
        title = "{A three-dimensional map of the Milky Way using classical Cepheid variable stars}",
      journal = {Science},
         year = 2019,
        month = aug,
       volume = {365},
       number = {6452},
        pages = {478-482},
          doi = {10.1126/science.aau3181},
archivePrefix = {arXiv},
       eprint = {1806.10653},
 primaryClass = {astro-ph.GA},
       adsurl = {https://ui.adsabs.harvard.edu/abs/2019Sci...365..478S}
}

@ARTICLE{Lemasle2022,
       author = {{Lemasle}, B. and {Lala}, H.~N. and {Kovtyukh}, V. and {Hanke}, M. and {Prudil}, Z. and {Bono}, G. and {Braga}, V.~F. and {da Silva}, R. and {Fabrizio}, M. and {Fiorentino}, G. and {Fran{\c{c}}ois}, P. and {Grebel}, E.~K. and {Kniazev}, A.},
        title = "{Tracing the Milky Way warp and spiral arms with classical Cepheids}",
      journal = {\aap},
         year = 2022,
        month = dec,
       volume = {668},
          eid = {A40},
        pages = {A40},
          doi = {10.1051/0004-6361/202243273},
archivePrefix = {arXiv},
       eprint = {2209.02731},
 primaryClass = {astro-ph.GA},
       adsurl = {https://ui.adsabs.harvard.edu/abs/2022A&A...668A..40L}
}

@ARTICLE{Drimmel2025,
       author = {{Drimmel}, R. and {Khanna}, S. and {Poggio}, E. and {Skowron}, D.~M.},
        title = "{The Milky Way as seen by classical Cepheids: II. Spiral structure}",
      journal = {\aap},
         year = 2025,
        month = jun,
       volume = {698},
          eid = {A230},
        pages = {A230},
          doi = {10.1051/0004-6361/202451100},
archivePrefix = {arXiv},
       eprint = {2406.09127},
 primaryClass = {astro-ph.GA},
       adsurl = {https://ui.adsabs.harvard.edu/abs/2025A&A...698A.230D}
}

@ARTICLE{Trabucchi2022,
       author = {{Trabucchi}, M. and {Mowlavi}, N.},
        title = "{The period-age relation of long-period variables}",
      journal = {\aap},
         year = 2022,
        month = feb,
       volume = {658},
          eid = {L1},
        pages = {L1},
          doi = {10.1051/0004-6361/202142853},
archivePrefix = {arXiv},
       eprint = {2201.00201},
 primaryClass = {astro-ph.SR},
       adsurl = {https://ui.adsabs.harvard.edu/abs/2022A&A...658L...1T}
}

@ARTICLE{mcmillan17,
       author = {{McMillan}, Paul J.},
        title = "{The mass distribution and gravitational potential of the Milky Way}",
      journal = {\mnras},
         year = 2017,
        month = feb,
       volume = {465},
       number = {1},
        pages = {76-94},
          doi = {10.1093/mnras/stw2759},
archivePrefix = {arXiv},
       eprint = {1608.00971},
 primaryClass = {astro-ph.GA},
       adsurl = {https://ui.adsabs.harvard.edu/abs/2017MNRAS.465...76M}
}

@ARTICLE{Anderson2024VELOCE,
       author = {{Anderson}, Richard I. and {Viviani}, Giordano and {Shetye}, Shreeya S. and {Mowlavi}, Nami and {Eyer}, Laurent and {Palaversa}, Lovro and {Holl}, Berry and {Blanco-Cuaresma}, Sergi and {Kravchenko}, Kateryna and {Pawlak}, Micha{\l} and {Cruz Reyes}, Mauricio and {Khan}, Saniya and {Netzel}, Henryka E. and {L{\"o}bling}, Lisa and {P{\'a}pics}, P{\'e}ter I. and {Postel}, Andreas and {Roelens}, Maroussia and {Spetsieri}, Zoi T. and {Thoul}, Anne and {{\v{Z}}{\'a}k}, Ji{\v{r}}{\'\i} and {Bonvin}, Vivien and {Martin}, David V. and {Millon}, Martin and {Saesen}, Sophie and {Wyttenbach}, Aur{\'e}lien and {Figueira}, Pedro and {Marmier}, Maxime and {Prins}, Saskia and {Raskin}, Gert and {van Winckel}, Hans},
        title = "{VELOcities of CEpheids (VELOCE). I. High-precision radial velocities of Cepheids}",
      journal = {\aap},
         year = {2024},
        month = jun,
       volume = {686},
          eid = {A177},
        pages = {A177},
          doi = {10.1051/0004-6361/202348400},
archivePrefix = {arXiv},
       eprint = {2404.12280},
 primaryClass = {astro-ph.SR},
       adsurl = {https://ui.adsabs.harvard.edu/abs/2024A&A...686A.177A}
}

@ARTICLE{Lengen2026calibration,
       author = {{Lengen}, Bastian and {Anderson}, Richard I. and {Cruz Reyes}, Mauricio and {Viviani}, Giordano},
        title = "{A joint 1\% calibration of the RR Lyrae and type-II Cepheid Leavitt laws yields homogeneous distances to 93 Galactic globular clusters}",
      journal = {\aap},
         year = 2026,
        month = feb,
       volume = {706},
          eid = {A87},
        pages = {A87},
          doi = {10.1051/0004-6361/202557192},
archivePrefix = {arXiv},
       eprint = {2509.16331},
 primaryClass = {astro-ph.SR},
       adsurl = {https://ui.adsabs.harvard.edu/abs/2026A&A...706A..87L}
}

@ARTICLE{VivianiVELOCEIII2025,
       author = {{Viviani}, Giordano and {Anderson}, Richard I.},
        title = "{VELOCE III. Reconstructing Radial Velocity Curves of Classical Cepheids}",
      journal = {arXiv e-prints},
         year = 2025,
        month = nov,
          eid = {arXiv:2511.10534},
        pages = {arXiv:2511.10534},
          doi = {10.48550/arXiv.2511.10534},
archivePrefix = {arXiv},
       eprint = {2511.10534},
 primaryClass = {astro-ph.SR},
       adsurl = {https://ui.adsabs.harvard.edu/abs/2025arXiv251110534V}
}

@ARTICLE{2024A&A...685A.153P,
       author = {{Prudil}, Z. and {Smolec}, R. and {Kunder}, A. and {Koch-Hansen}, A.~J. and {D{\'e}k{\'a}ny}, I.},
        title = "{The Galactic bulge exploration. II. Line-of-sight velocity templates for single-mode RR Lyrae stars}",
      journal = {\aap},
         year = 2024,
        month = may,
       volume = {685},
          eid = {A153},
        pages = {A153},
          doi = {10.1051/0004-6361/202347340},
archivePrefix = {arXiv},
       eprint = {2404.05279},
 primaryClass = {astro-ph.SR},
       adsurl = {https://ui.adsabs.harvard.edu/abs/2024A&A...685A.153P}
}

@ARTICLE{2024A&A...684A.173C,
       author = {{Cruz Reyes}, Mauricio and {Anderson}, Richard I. and {Johansson}, Lucas and {Netzel}, Henryka and {Medaric}, Zo{\'e}},
        title = "{Variable stars in galactic globular clusters. I. The population of RR Lyrae stars}",
      journal = {\aap},
         year = 2024,
        month = apr,
       volume = {684},
          eid = {A173},
        pages = {A173},
          doi = {10.1051/0004-6361/202348961},
archivePrefix = {arXiv},
       eprint = {2402.08843},
 primaryClass = {astro-ph.SR},
       adsurl = {https://ui.adsabs.harvard.edu/abs/2024A&A...684A.173C}
}

@INPROCEEDINGS{2013IAUS..289...52L,
       author = {{Lindegren}, Lennart},
        title = "{Direct distance determination using parallax: Techniques, promises and limitations}",
    booktitle = {Advancing the Physics of Cosmic Distances},
         year = 2013,
       editor = {{de Grijs}, Richard},
       series = {IAU Symposium},
       volume = {289},
        month = feb,
        pages = {52-59},
          doi = {10.1017/S1743921312021102},
       adsurl = {https://ui.adsabs.harvard.edu/abs/2013IAUS..289...52L}
}

@article{DR4-DPACP-207,
	author = {{Lindegren}, L. and {Torra}, F. and {Ramos-Lerate}, M. },
	title = "{Gaia Data Release 4: A tentative recipy for the parallax bias versus magnitude, colour, and position}",
	year = 2026,
	journal = {submitted}
}

@article{DR4-DPACP-258,
	author = {{Chornay}, N. and {Holl}, B. and {Rimoldini}, L.},
	title = "{Gaia Data Release 4: Supervised classification of variable sources}",
	year = 2026,
	journal = {in prep.}
}

@article{DR1-DPACP-23,
	Adsurl = {http://adsabs.harvard.edu/abs/2017A%26A...605A..79G},
	Archiveprefix = {arXiv},
	Author = {{Gaia Collaboration} and {Clementini}, G. and {Eyer}, L. and {Ripepi}, V. and {Marconi}, M. and {Muraveva}, T. and {Garofalo}, A. and {Sarro}, L.M. and {Palmer}, M. and {Luri}, X. and {Molinaro}, R. and {Rimoldini}, L. and {Szabados}, L. and {Musella}, I. and {Anderson}, R.I. and {Prusti}, T. and {de Bruijne}, J.H.J. and {Brown}, A.G.A. and {Vallenari}, A. and {Babusiaux}, C. and {Bailer-Jones}, C.A.L. and {Bastian}, U. and {Biermann}, M. and {Evans}, D.W. and {Jansen}, F. and {Jordi}, C. and {Klioner}, S.A. and {Lammers}, U. and {Lindegren}, L. and {Mignard}, F. and {Panem}, C. and {Pourbaix}, D. and {Randich}, S. and {Sartoretti}, P. and {Siddiqui}, H.I. and {Soubiran}, C. and {Valette}, V. and {van Leeuwen}, F. and {Walton}, N.A. and {Aerts}, C. and {Arenou}, F. and {Cropper}, M. and {Drimmel}, R. and {H{\o}g}, E. and {Katz}, D. and {Lattanzi}, M.G. and {O'Mullane}, W. and {Grebel}, E.K. and {Holland}, A.D. and {Huc}, C. and {Passot}, X. and {Perryman}, M. and {Bramante}, L. and {Cacciari}, C. and {Casta\~{n}eda}, J. and {Chaoul}, L. and {Cheek}, N. and {De Angeli}, F. and {Fabricius}, C. and {Guerra}, R. and {Hern\'{a}ndez}, J. and {Jean-Antoine-Piccolo}, A. and {Masana}, E. and {Messineo}, R. and {Mowlavi}, N. and {Nienartowicz}, K. and {Ord\'{o}\~{n}ez-Blanco}, D. and {Panuzzo}, P. and {Portell}, J. and {Richards}, P.J. and {Riello}, M. and {Seabroke}, G.M. and {Tanga}, P. and {Th\'{e}venin}, F. and {Torra}, J. and {Els}, S.G. and {Gracia-Abril}, G. and {Comoretto}, G. and {Garcia-Reinaldos}, M. and {Lock}, T. and {Mercier}, E. and {Altmann}, M. and {Andrae}, R. and {Astraatmadja}, T.L. and {Bellas-Velidis}, I. and {Benson}, K. and {Berthier}, J. and {Blomme}, R. and {Busso}, G. and {Carry}, B. and {Cellino}, A. and {Cowell}, S. and {Creevey}, O. and {Cuypers}, J. and {Davidson}, M. and {De Ridder}, J. and {de Torres}, A. and {Delchambre}, L. and {Dell'Oro}, A. and {Ducourant}, C. and {Fr\'{e}mat}, Y. and {Garc\'{i}a-Torres}, M. and {Gosset}, E. and {Halbwachs}, J.-L. and {Hambly}, N.C. and {Harrison}, D.L. and {Hauser}, M. and {Hestroffer}, D. and {Hodgkin}, S.T. and {Huckle}, H.E. and {Hutton}, A. and {Jasniewicz}, G. and {Jordan}, S. and {Kontizas}, M. and {Korn}, A.J. and {Lanzafame}, A.C. and {Manteiga}, M. and {Moitinho}, A. and {Muinonen}, K. and {Osinde}, J. and {Pancino}, E. and {Pauwels}, T. and {Petit}, J.-M. and {Recio-Blanco}, A. and {Robin}, A.C. and {Siopis}, C. and {Smith}, M. and {Smith}, K.W. and {Sozzetti}, A. and {Thuillot}, W. and {van Reeven}, W. and {Viala}, Y. and {Abbas}, U. and {Abreu Aramburu}, A. and {Accart}, S. and {Aguado}, J.J. and {Allan}, P.M. and {Allasia}, W. and {Altavilla}, G. and {\'{A}lvarez}, M.A. and {Alves}, J. and {Andrei}, A.H. and {Anglada Varela}, E. and {Antiche}, E. and {Antoja}, T. and {Ant\'{o}n}, S. and {Arcay}, B. and {Bach}, N. and {Baker}, S.G. and {Balaguer-N\'{u}\~{n}ez}, L. and {Barache}, C. and {Barata}, C. and {Barbier}, A. and {Barblan}, F. and {Barrado y Navascu\'{e}s}, D. and {Barros}, M. and {Barstow}, M.A. and {Becciani}, U. and {Bellazzini}, M. and {Bello Garc\'{i}a}, A. and {Belokurov}, V. and {Bendjoya}, P. and {Berihuete}, A. and {Bianchi}, L. and {Bienaym\'{e}}, O. and {Billebaud}, F. and {Blagorodnova}, N. and {Blanco-Cuaresma}, S. and {Boch}, T. and {Bombrun}, A. and {Borrachero}, R. and {Bouquillon}, S. and {Bourda}, G. and {Bouy}, H. and {Bragaglia}, A. and {Breddels}, M.A. and {Brouillet}, N. and {Br\"{u}semeister}, T. and {Bucciarelli}, B. and {Burgess}, P. and {Burgon}, R. and {Burlacu}, A. and {Busonero}, D. and {Buzzi}, R. and {Caffau}, E. and {Cambras}, J. and {Campbell}, H. and {Cancelliere}, R. and {Cantat-Gaudin}, T. and {Carlucci}, T. and {Carrasco}, J.M. and {Castellani}, M. and {Charlot}, P. and {Charnas}, J. and {Chiavassa}, A. and {Clotet}, M. and {Cocozza}, G. and {Collins}, R.S. and {Costigan}, G. and {Crifo}, F. and {Cross}, N.J.G. and {Crosta}, M. and {Crowley}, C. and {Dafonte}, C. and {Damerdji}, Y. and {Dapergolas}, A. and {David}, P. and {David}, M. and {De Cat}, P. and {de Felice}, F. and {de Laverny}, P. and {De Luise}, F. and {De March}, R. and {de Souza}, R. and {Debosscher}, J. and {del Pozo}, E. and {Delbo}, M. and {Delgado}, A. and {Delgado}, H.E. and {Di Matteo}, P. and {Diakite}, S. and {Distefano}, E. and {Dolding}, C. and {Dos Anjos}, S. and {Drazinos}, P. and {Dur\'{a}n}, J. and {Dzigan}, Y. and {Edvardsson}, B. and {Enke}, H. and {Evans}, N.W. and {Eynard Bontemps}, G. and {Fabre}, C. and {Fabrizio}, M. and {Faigler}, S. and {Falc\~{a}o}, A.J. and {Farr\`{a}s Casas}, M. and {Federici}, L. and {Fedorets}, G. and {Fern\'{a}ndez-Hern\'{a}ndez}, J. and {Fernique}, P. and {Fienga}, A. and {Figueras}, F. and {Filippi}, F. and {Findeisen}, K. and {Fonti}, A. and {Fouesneau}, M. and {Fraile}, E. and {Fraser}, M. and {Fuchs}, J. and {Gai}, M. and {Galleti}, S. and {Galluccio}, L. and {Garabato}, D. and {Garc\'{i}a-Sedano}, F. and {Garralda}, N. and {Gavras}, P. and {Gerssen}, J. and {Geyer}, R. and {Gilmore}, G. and {Girona}, S. and {Giuffrida}, G. and {Gomes}, M. and {Gonz\'{a}lez-Marcos}, A. and {Gonz\'{a}lez-N\'{u}\~{n}ez}, J. and {Gonz\'{a}lez-Vidal}, J.J. and {Granvik}, M. and {Guerrier}, A. and {Guillout}, P. and {Guiraud}, J. and {G\'{u}rpide}, A. and {Guti\'{e}rrez-S\'{a}nchez}, R. and {Guy}, L.P. and {Haigron}, R. and {Hatzidimitriou}, D. and {Haywood}, M. and {Heiter}, U. and {Helmi}, A. and {Hobbs}, D. and {Hofmann}, W. and {Holl}, B. and {Holland}, G. and {Hunt}, J.A.S. and {Hypki}, A. and {Icardi}, V. and {Irwin}, M. and {Jevardat de Fombelle}, G. and {Jofr\'{e}}, P. and {Jonker}, P.G. and {Jorissen}, A. and {Julbe}, F. and {Karampelas}, A. and {Kochoska}, A. and {Kohley}, R. and {Kolenberg}, K. and {Kontizas}, E. and {Koposov}, S.E. and {Kordopatis}, G. and {Koubsky}, P. and {Krone-Martins}, A. and {Kudryashova}, M. and {Kull}, I. and {Bachchan}, R.K. and {Lacoste-Seris}, F. and {Lanza}, A.F. and {Lavigne}, J.-B. and {Le Poncin-Lafitte}, C. and {Lebreton}, Y. and {Lebzelter}, T. and {Leccia}, S. and {Leclerc}, N. and {Lecoeur-Taibi}, I. and {Lemaitre}, V. and {Lenhardt}, H. and {Leroux}, F. and {Liao}, S. and {Licata}, E. and {Lindstr{\o}m}, H.E.P. and {Lister}, T.A. and {Livanou}, E. and {Lobel}, A. and {L\"{o}ffler}, W. and {L\'{o}pez}, M. and {Lorenz}, D. and {MacDonald}, I. and {Magalh\~{a}es Fernandes}, T. and {Managau}, S. and {Mann}, R.G. and {Mantelet}, G. and {Marchal}, O. and {Marchant}, J.M. and {Marinoni}, S. and {Marrese}, P.M. and {Marschalk\'{o}}, G. and {Marshall}, D.J. and {Mart\'{i}n-Fleitas}, J.M. and {Martino}, M. and {Mary}, N. and {Matijevi\v{c}}, G. and {Mazeh}, T. and {McMillan}, P.J. and {Messina}, S. and {Michalik}, D. and {Millar}, N.R. and {Miranda}, B.M.H. and {Molina}, D. and {Molinaro}, M. and {Moln\'{a}r}, L. and {Moniez}, M. and {Montegriffo}, P. and {Mor}, R. and {Mora}, A. and {Morbidelli}, R. and {Morel}, T. and {Morgenthaler}, S. and {Morris}, D. and {Mulone}, A.F. and {Narbonne}, J. and {Nelemans}, G. and {Nicastro}, L. and {Noval}, L. and {Ord\'{e}novic}, C. and {Ordieres-Mer\'{e}}, J. and {Osborne}, P. and {Pagani}, C. and {Pagano}, I. and {Pailler}, F. and {Palacin}, H. and {Palaversa}, L. and {Parsons}, P. and {Pecoraro}, M. and {Pedrosa}, R. and {Pentik\"{a}inen}, H. and {Pichon}, B. and {Piersimoni}, A.M. and {Pineau}, F.-X. and {Plachy}, E. and {Plum}, G. and {Poujoulet}, E. and {Pr\v{s}a}, A. and {Pulone}, L. and {Ragaini}, S. and {Rago}, S. and {Rambaux}, N. and {Ramos-Lerate}, M. and {Ranalli}, P. and {Rauw}, G. and {Read}, A. and {Regibo}, S. and {Reyl\'{e}}, C. and {Ribeiro}, R.A. and {Riva}, A. and {Rixon}, G. and {Roelens}, M. and {Romero-G\'{o}mez}, M. and {Rowell}, N. and {Royer}, F. and {Ruiz-Dern}, L. and {Sadowski}, G. and {Sagrist\`{a} Sell\'{e}s}, T. and {Sahlmann}, J. and {Salgado}, J. and {Salguero}, E. and {Sarasso}, M. and {Savietto}, H. and {Schultheis}, M. and {Sciacca}, E. and {Segol}, M. and {Segovia}, J.C. and {Segransan}, D. and {Shih}, I-C. and {Smareglia}, R. and {Smart}, R.L. and {Solano}, E. and {Solitro}, F. and {Sordo}, R. and {Soria Nieto}, S. and {Souchay}, J. and {Spagna}, A. and {Spoto}, F. and {Stampa}, U. and {Steele}, I.A. and {Steidelm\"{u}ller}, H. and {Stephenson}, C.A. and {Stoev}, H. and {Suess}, F.F. and {S\"{u}veges}, M. and {Surdej}, J. and {Szegedi-Elek}, E. and {Tapiador}, D. and {Taris}, F. and {Tauran}, G. and {Taylor}, M.B. and {Teixeira}, R. and {Terrett}, D. and {Tingley}, B. and {Trager}, S.C. and {Turon}, C. and {Ulla}, A. and {Utrilla}, E. and {Valentini}, G. and {van Elteren}, A. and {Van Hemelryck}, E. and {van Leeuwen}, M. and {Varadi}, M. and {Vecchiato}, A. and {Veljanoski}, J. and {Via}, T. and {Vicente}, D. and {Vogt}, S. and {Voss}, H. and {Votruba}, V. and {Voutsinas}, S. and {Walmsley}, G. and {Weiler}, M. and {Weingrill}, K. and {Wevers}, T. and {Wyrzykowski}, \L{}. and {Yoldas}, A. and {\v{Z}erjal}, M. and {Zucker}, S. and {Zurbach}, C. and {Zwitter}, T. and {Alecu}, A. and {Allen}, M. and {Allende Prieto}, C. and {Amorim}, A. and {Anglada-Escud\'{e}}, G. and {Arsenijevic}, V. and {Azaz}, S. and {Balm}, P. and {Beck}, M. and {Bernstein}, H.-H. and {Bigot}, L. and {Bijaoui}, A. and {Blasco}, C. and {Bonfigli}, M. and {Bono}, G. and {Boudreault}, S. and {Bressan}, A. and {Brown}, S. and {Brunet}, P.-M. and {Bunclark}, P. and {Buonanno}, R. and {Butkevich}, A.G. and {Carret}, C. and {Carrion}, C. and {Chemin}, L. and {Ch\'{e}reau}, F. and {Corcione}, L. and {Darmigny}, E. and {de Boer}, K.S. and {de Teodoro}, P. and {de Zeeuw}, P.T. and {Delle Luche}, C. and {Domingues}, C.D. and {Dubath}, P. and {Fodor}, F. and {Fr\'{e}zouls}, B. and {Fries}, A. and {Fustes}, D. and {Fyfe}, D. and {Gallardo}, E. and {Gallegos}, J. and {Gardiol}, D. and {Gebran}, M. and {Gomboc}, A. and {G\'{o}mez}, A. and {Grux}, E. and {Gueguen}, A. and {Heyrovsky}, A. and {Hoar}, J. and {Iannicola}, G. and {Isasi Parache}, Y. and {Janotto}, A.-M. and {Joliet}, E. and {Jonckheere}, A. and {Keil}, R. and {Kim}, D.-W. and {Klagyivik}, P. and {Klar}, J. and {Knude}, J. and {Kochukhov}, O. and {Kolka}, I. and {Kos}, J. and {Kutka}, A. and {Lainey}, V. and {LeBouquin}, D. and {Liu}, C. and {Loreggia}, D. and {Makarov}, V.V. and {Marseille}, M.G. and {Martayan}, C. and {Martinez-Rubi}, O. and {Massart}, B. and {Meynadier}, F. and {Mignot}, S. and {Munari}, U. and {Nguyen}, A.-T. and {Nordlander}, T. and {O'Flaherty}, K.S. and {Ocvirk}, P. and {Olias Sanz}, A. and {Ortiz}, P. and {Osorio}, J. and {Oszkiewicz}, D. and {Ouzounis}, A. and {Park}, P. and {Pasquato}, E. and {Peltzer}, C. and {Peralta}, J. and {P\'{e}turaud}, F. and {Pieniluoma}, T. and {Pigozzi}, E. and {Poels}, J. and {Prat}, G. and {Prod'homme}, T. and {Raison}, F. and {Rebordao}, J.M. and {Risquez}, D. and {Rocca-Volmerange}, B. and {Rosen}, S. and {Ruiz-Fuertes}, M.I. and {Russo}, F. and {Sembay}, S. and {Serraller Vizcaino}, I. and {Short}, A. and {Siebert}, A. and {Silva}, H. and {Sinachopoulos}, D. and {Slezak}, E. and {Soffel}, M. and {Sosnowska}, D. and {Strai\v{z}ys}, V. and {ter Linden}, M. and {Terrell}, D. and {Theil}, S. and {Tiede}, C. and {Troisi}, L. and {Tsalmantza}, P. and {Tur}, D. and {Vaccari}, M. and {Vachier}, F. and {Valles}, P. and {Van Hamme}, W. and {Veltz}, L. and {Virtanen}, J. and {Wallut}, J.-M. and {Wichmann}, R. and {Wilkinson}, M.I. and {Ziaeepour}, H. and {Zschocke}, S.},
	Doi = {10.1051/0004-6361/201629925},
	Eid = {A79},
	Eprint = {1705.00688},
	Journal = {\aap},
	Month = sep,
	Pages = {A79},
	Primaryclass = {astro-ph.SR},
	Title = {{Gaia Data Release 1. Testing parallaxes with local Cepheids and RR Lyrae stars}},
	Volume = 605,
	Year = 2017
}

@ARTICLE{2021A&A...649A...2L,
       author = {{Lindegren}, L. and {Klioner}, S.~A. and {Hern{\'a}ndez}, J. and {Bombrun}, A. and {Ramos-Lerate}, M. and {Steidelm{\"u}ller}, H. and {Bastian}, U. and {Biermann}, M. and {de Torres}, A. and {Gerlach}, E. and {Geyer}, R. and {Hilger}, T. and {Hobbs}, D. and {Lammers}, U. and {McMillan}, P.~J. and {Stephenson}, C.~A. and {Casta{\~n}eda}, J. and {Davidson}, M. and {Fabricius}, C. and {Gracia-Abril}, G. and {Portell}, J. and {Rowell}, N. and {Teyssier}, D. and {Torra}, F. and {Bartolom{\'e}}, S. and {Clotet}, M. and {Garralda}, N. and {Gonz{\'a}lez-Vidal}, J.~J. and {Torra}, J. and {Abbas}, U. and {Altmann}, M. and {Anglada Varela}, E. and {Balaguer-N{\'u}{\~n}ez}, L. and {Balog}, Z. and {Barache}, C. and {Becciani}, U. and {Bernet}, M. and {Bertone}, S. and {Bianchi}, L. and {Bouquillon}, S. and {Brown}, A.~G.~A. and {Bucciarelli}, B. and {Busonero}, D. and {Butkevich}, A.~G. and {Buzzi}, R. and {Cancelliere}, R. and {Carlucci}, T. and {Charlot}, P. and {Cioni}, M.-R.~L. and {Crosta}, M. and {Crowley}, C. and {del Peloso}, E.~F. and {del Pozo}, E. and {Drimmel}, R. and {Esquej}, P. and {Fienga}, A. and {Fraile}, E. and {Gai}, M. and {Garcia-Reinaldos}, M. and {Guerra}, R. and {Hambly}, N.~C. and {Hauser}, M. and {Jan{\ss}en}, K. and {Jordan}, S. and {Kostrzewa-Rutkowska}, Z. and {Lattanzi}, M.~G. and {Liao}, S. and {Licata}, E. and {Lister}, T.~A. and {L{\"o}ffler}, W. and {Marchant}, J.~M. and {Masip}, A. and {Mignard}, F. and {Mints}, A. and {Molina}, D. and {Mora}, A. and {Morbidelli}, R. and {Murphy}, C.~P. and {Pagani}, C. and {Panuzzo}, P. and {Pe{\~n}alosa Esteller}, X. and {Poggio}, E. and {Re Fiorentin}, P. and {Riva}, A. and {Sagrist{\`a} Sell{\'e}s}, A. and {Sanchez Gimenez}, V. and {Sarasso}, M. and {Sciacca}, E. and {Siddiqui}, H.~I. and {Smart}, R.~L. and {Souami}, D. and {Spagna}, A. and {Steele}, I.~A. and {Taris}, F. and {Utrilla}, E. and {van Reeven}, W. and {Vecchiato}, A.},
        title = "{Gaia Early Data Release 3. The astrometric solution}",
      journal = {\aap},
         year = 2021,
        month = may,
       volume = {649},
          eid = {A2},
        pages = {A2},
          doi = {10.1051/0004-6361/202039709},
archivePrefix = {arXiv},
       eprint = {2012.03380},
 primaryClass = {astro-ph.IM},
       adsurl = {https://ui.adsabs.harvard.edu/abs/2021A&A...649A...2L}
}

@ARTICLE{2023A&A...672A..85C,
       author = {{Cruz Reyes}, Mauricio and {Anderson}, Richard I.},
        title = "{A 0.9\% calibration of the Galactic Cepheid luminosity scale based on Gaia DR3 data of open clusters and Cepheids}",
      journal = {\aap},
         year = 2023,
        month = apr,
       volume = {672},
          eid = {A85},
        pages = {A85},
          doi = {10.1051/0004-6361/202244775},
archivePrefix = {arXiv},
       eprint = {2208.09403},
 primaryClass = {astro-ph.GA},
       adsurl = {https://ui.adsabs.harvard.edu/abs/2023A&A...672A..85C}
}

@ARTICLE{2022ApJ...938...36R,
       author = {{Riess}, Adam G. and {Breuval}, Louise and {Yuan}, Wenlong and {Casertano}, Stefano and {Macri}, Lucas M. and {Bowers}, J. Bradley and {Scolnic}, Dan and {Cantat-Gaudin}, Tristan and {Anderson}, Richard I. and {Cruz Reyes}, Mauricio},
        title = "{Cluster Cepheids with High Precision Gaia Parallaxes, Low Zero-point Uncertainties, and Hubble Space Telescope Photometry}",
      journal = {\apj},
         year = 2022,
        month = oct,
       volume = {938},
       number = {1},
          eid = {36},
        pages = {36},
          doi = {10.3847/1538-4357/ac8f24},
archivePrefix = {arXiv},
       eprint = {2208.01045},
 primaryClass = {astro-ph.CO},
       adsurl = {https://ui.adsabs.harvard.edu/abs/2022ApJ...938...36R}
}

@ARTICLE{2021MNRAS.505.5978V,
       author = {{Vasiliev}, Eugene and {Baumgardt}, Holger},
        title = "{Gaia EDR3 view on galactic globular clusters}",
      journal = {\mnras},
         year = 2021,
        month = aug,
       volume = {505},
       number = {4},
        pages = {5978-6002},
          doi = {10.1093/mnras/stab1475},
archivePrefix = {arXiv},
       eprint = {2102.09568},
 primaryClass = {astro-ph.GA},
       adsurl = {https://ui.adsabs.harvard.edu/abs/2021MNRAS.505.5978V}
}

@article{DR4-DPACP-238,
	author = {{Creevey}, Orlagh L. and {Casamiquela}, Laia and {Lebreton}, Yveline and {Ordenovic}, Christophe and {Thevenin}, Frederic and {Fouesneau}, Morgan and {Andrae}, Rene and {Bailer-Jones}, Coryn A.~L. and {Pailler}, Frederic and {Pichon}, Bernard and {Babusiaux}, Carine and {Barbier}, Angelique and {Baudeau}, Nicolas and {Brouillet}, Nathalie and {Cassisi}, Santi and {Edvardsson}, Bengt and {Kochukhov}, Oleg and {Kordopatis}, Georges and {Lanzafame}, Alessandro C. and {Korn}, Andreas and {Meszaros}, Szabolz and {Navarrete}, Camila and {Robin}, Clement and {Sordo}, Rosanna and {Soubiran}, Caroline and {Reese}, Daniel R.},
	title = "{Stellar masses and ages in Gaia Data Release 4 from the Final Luminosity Age Mass Estimator algorithm}",
	journal = {arXiv e-prints},
	year = 2026,
	month = jun,
	eid = {arXiv:2607.00264},
	pages = {arXiv:2607.00264},
	doi = {10.48550/arXiv.2607.00264},
	archivePrefix = {arXiv},
	eprint = {2607.00264},
	primaryClass = {astro-ph.SR},
	adsurl = {https://ui.adsabs.harvard.edu/abs/2026arXiv260700264C}
}

@article{DR4-DPACP-240, 
	author = {{Blomme}, R. and others},
	title = "{Gaia Data Release 4: Epoch RVS spectra and radial
velocities}",
	year = 2026,
	journal = {in prep.}
}

@article{DR4-DPACP-241, 
	author = {{Sartoretti}, P. and others},
	title = "{Gaia Data Release 4: Processing and publication of
RVS data}",
	year = 2026,
	journal = {in prep.}
}

@article{DR4-DPACP-245,
	author = {{Heiter}, U. },
	title = "{Gaia Data Release 4: Scientific validation of the astrophysical parameters}",
	year = 2026,
	journal = {in prep.}
}

@article{DR4-DPACP-249, 
	author = {{Katz et al.}},
	title = "{Gaia Data Release 4: Properties and validation of the
radial velocities}",
	year = 2026,
	journal = {in prep.}
}

@ARTICLE{DR3-DPACP-155,
	author = {{Sartoretti}, P. and {Marchal}, O. and {Babusiaux}, C. and {Jordi}, C. and {Guerrier}, A. and {et al.}},
	title = "{Gaia Data Release 3. G$_{RVS}$ photometry from the RVS spectra}",
	journal = {\aap},
	year = 2023,
	month = jun,
	volume = {674},
	eid = {A6},
	pages = {A6},
	doi = {10.1051/0004-6361/202243615},
	archivePrefix = {arXiv},
	eprint = {2206.05725},
	primaryClass = {astro-ph.GA},
	adsurl = {https://ui.adsabs.harvard.edu/abs/2023A&A...674A...6S}
}

@UNPUBLISHED{LL:GC-003,
	author = {G.~Clementini and A.~Garofalo and V.~Ripepi and others},
	title={{S}{O}{S} – {C}epheids and {R}{R} {L}yrae stars. {A}strophysical parameters of template spectra to measure {R}{V}{S} radial velocities of {R}{R} {L}yrae stars},
	institution={Osservatorio di Astrofisica e Scienza dello Spazio di Bologna (INAF), Italy},
	year={2023},
	month={September},
	url={https://dms.cosmos.esa.int/COSMOS/doc_fetch.php?id=1653338},
	note={GAIA-C6-TN-OAS-GC-003},
	type={Technical Note}
}

@UNPUBLISHED{LL:VR-002,
	author = {V.~Ripepi and G.~Clementini and P.~Sartoretti and others},
	title={{S}{O}{S} – {C}epheids and {R}{R} {L}yrae stars. {S}tellar parameters for template {R}{V}{S} radial velocities of {G}aia {D}{R}3 {C}epheids.},
	institution={Osservatorio Astronomico di Capodimonte, Naples},
	year={2023},
	month={October},
	url={https://dms.cosmos.esa.int/COSMOS/doc_fetch.php?id=1655591},
	note={GAIA-C6-TN-OACN-VR-002},
	type={Technical Note}
}

@ARTICLE{2019A&A...623A.110G,
       author = {{Gaia Collaboration} and {Eyer}, L. and {Rimoldini}, L. and {Audard}, M. and {Anderson}, R.~I. and {Nienartowicz}, K. and {Glass}, F. and {Marchal}, O. and {Grenon}, M. and {Mowlavi}, N. and {Holl}, B. and {Clementini}, G. and {Aerts}, C. and {Mazeh}, T. and {Evans}, D.~W. and {Szabados}, L. and {Brown}, A.~G.~A. and {Vallenari}, A. and {Prusti}, T. and {de Bruijne}, J.~H.~J. and {Babusiaux}, C. and {Bailer-Jones}, C.~A.~L. and {Biermann}, M. and {Jansen}, F. and {Jordi}, C. and {Klioner}, S.~A. and {Lammers}, U. and {Lindegren}, L. and {Luri}, X. and {Mignard}, F. and {Panem}, C. and {Pourbaix}, D. and {Randich}, S. and {Sartoretti}, P. and {Siddiqui}, H.~I. and {Soubiran}, C. and {van Leeuwen}, F. and {Walton}, N.~A. and {Arenou}, F. and {Bastian}, U. and {Cropper}, M. and {Drimmel}, R. and {Katz}, D. and {Lattanzi}, M.~G. and {Bakker}, J. and {Cacciari}, C. and {Casta{\~n}eda}, J. and {Chaoul}, L. and {Cheek}, N. and {De Angeli}, F. and {Fabricius}, C. and {Guerra}, R. and {Masana}, E. and {Messineo}, R. and {Panuzzo}, P. and {Portell}, J. and {Riello}, M. and {Seabroke}, G.~M. and {Tanga}, P. and {Th{\'e}venin}, F. and {Gracia-Abril}, G. and {Comoretto}, G. and {Garcia-Reinaldos}, M. and {Teyssier}, D. and {Altmann}, M. and {Andrae}, R. and {Bellas-Velidis}, I. and {Benson}, K. and {Berthier}, J. and {Blomme}, R. and {Burgess}, P. and {Busso}, G. and {Carry}, B. and {Cellino}, A. and {Clotet}, M. and {Creevey}, O. and {Davidson}, M. and {De Ridder}, J. and {Delchambre}, L. and {Dell'Oro}, A. and {Ducourant}, C. and {Fern{\'a}ndez-Hern{\'a}ndez}, J. and {Fouesneau}, M. and {Fr{\'e}mat}, Y. and {Galluccio}, L. and {Garc{\'\i}a-Torres}, M. and {Gonz{\'a}lez-N{\'u}{\~n}ez}, J. and {Gonz{\'a}lez-Vidal}, J.~J. and {Gosset}, E. and {Guy}, L.~P. and {Halbwachs}, J. -L. and {Hambly}, N.~C. and {Harrison}, D.~L. and {Hern{\'a}ndez}, J. and {Hestroffer}, D. and {Hodgkin}, S.~T. and {Hutton}, A. and {Jasniewicz}, G. and {Jean-Antoine-Piccolo}, A. and {Jordan}, S. and {Korn}, A.~J. and {Krone-Martins}, A. and {Lanzafame}, A.~C. and {Lebzelter}, T. and {L{\"o}ffler}, W. and {Manteiga}, M. and {Marrese}, P.~M. and {Mart{\'\i}n-Fleitas}, J.~M. and {Moitinho}, A. and {Mora}, A. and {Muinonen}, K. and {Osinde}, J. and {Pancino}, E. and {Pauwels}, T. and {Petit}, J. -M. and {Recio-Blanco}, A. and {Richards}, P.~J. and {Robin}, A.~C. and {Sarro}, L.~M. and {Siopis}, C. and {Smith}, M. and {Sozzetti}, A. and {S{\"u}veges}, M. and {Torra}, J. and {van Reeven}, W. and {Abbas}, U. and {Abreu Aramburu}, A. and {Accart}, S. and {Altavilla}, G. and {{\'A}lvarez}, M.~A. and {Alvarez}, R. and {Alves}, J. and {Andrei}, A.~H. and {Anglada Varela}, E. and {Antiche}, E. and {Antoja}, T. and {Arcay}, B. and {Astraatmadja}, T.~L. and {Bach}, N. and {Baker}, S.~G. and {Balaguer-N{\'u}{\~n}ez}, L. and {Balm}, P. and {Barache}, C. and {Barata}, C. and {Barbato}, D. and {Barblan}, F. and {Barklem}, P.~S. and {Barrado}, D. and {Barros}, M. and {Barstow}, M.~A. and {Bartholom{\'e} Mu{\~n}oz}, S. and {Bassilana}, J. -L. and {Becciani}, U. and {Bellazzini}, M. and {Berihuete}, A. and {Bertone}, S. and {Bianchi}, L. and {Bienaym{\'e}}, O. and {Blanco-Cuaresma}, S. and {Boch}, T. and {Boeche}, C. and {Bombrun}, A. and {Borrachero}, R. and {Bossini}, D. and {Bouquillon}, S. and {Bourda}, G. and {Bragaglia}, A. and {Bramante}, L. and {Breddels}, M.~A. and {Bressan}, A. and {Brouillet}, N. and {Br{\"u}semeister}, T. and {Brugaletta}, E. and {Bucciarelli}, B. and {Burlacu}, A. and {Busonero}, D. and {Butkevich}, A.~G. and {Buzzi}, R. and {Caffau}, E. and {Cancelliere}, R. and {Cannizzaro}, G. and {Cantat-Gaudin}, T. and {Carballo}, R. and {Carlucci}, T. and {Carrasco}, J.~M. and {Casamiquela}, L. and {Castellani}, M. and {Castro-Ginard}, A. and {Charlot}, P. and {Chemin}, L. and {Chiavassa}, A. and {Cocozza}, G. and {Costigan}, G. and {Cowell}, S. and {Crifo}, F. and {Crosta}, M. and {Crowley}, C. and {Cuypers}, J. and {Dafonte}, C. and {Damerdji}, Y. and {Dapergolas}, A. and {David}, P. and {David}, M. and {de Laverny}, P. and {De Luise}, F. and {De March}, R. and {de Martino}, D. and {de Souza}, R. and {de Torres}, A. and {Debosscher}, J. and {del Pozo}, E. and {Delbo}, M. and {Delgado}, A. and {Delgado}, H.~E. and {Diakite}, S. and {Diener}, C. and {Distefano}, E. and {Dolding}, C. and {Drazinos}, P. and {Dur{\'a}n}, J. and {Edvardsson}, B. and {Enke}, H. and {Eriksson}, K. and {Esquej}, P. and {Eynard Bontemps}, G. and {Fabre}, C. and {Fabrizio}, M. and {Faigler}, S. and {Falc{\~a}o}, A.~J. and {Farr{\`a}s Casas}, M. and {Federici}, L. and {Fedorets}, G. and {Fernique}, P. and {Figueras}, F. and {Filippi}, F. and {Findeisen}, K. and {Fonti}, A. and {Fraile}, E. and {Fraser}, M. and {Fr{\'e}zouls}, B. and {Gai}, M. and {Galleti}, S. and {Garabato}, D. and {Garc{\'\i}a-Sedano}, F. and {Garofalo}, A. and {Garralda}, N. and {Gavel}, A. and {Gavras}, P. and {Gerssen}, J. and {Geyer}, R. and {Giacobbe}, P. and {Gilmore}, G. and {Girona}, S. and {Giuffrida}, G. and {Gomes}, M. and {Granvik}, M. and {Gueguen}, A. and {Guerrier}, A. and {Guiraud}, J. and {Guti{\'e}rrez-S{\'a}nchez}, R. and {Haigron}, R. and {Hatzidimitriou}, D. and {Hauser}, M. and {Haywood}, M. and {Heiter}, U. and {Helmi}, A. and {Heu}, J. and {Hilger}, T. and {Hobbs}, D. and {Hofmann}, W. and {Holland}, G. and {Huckle}, H.~E. and {Hypki}, A. and {Icardi}, V. and {Jan{\ss}en}, K. and {Jevardat de Fombelle}, G. and {Jonker}, P.~G. and {Juh{\'a}sz}, {\'A}. L. and {Julbe}, F. and {Karampelas}, A. and {Kewley}, A. and {Klar}, J. and {Kochoska}, A. and {Kohley}, R. and {Kolenberg}, K. and {Kontizas}, M. and {Kontizas}, E. and {Koposov}, S.~E. and {Kordopatis}, G. and {Kostrzewa-Rutkowska}, Z. and {Koubsky}, P. and {Lambert}, S. and {Lanza}, A.~F. and {Lasne}, Y. and {Lavigne}, J. -B. and {Le Fustec}, Y. and {Le Poncin-Lafitte}, C. and {Lebreton}, Y. and {Leccia}, S. and {Leclerc}, N. and {Lecoeur-Taibi}, I. and {Lenhardt}, H. and {Leroux}, F. and {Liao}, S. and {Licata}, E. and {Lindstr{\o}m}, H.~E.~P. and {Lister}, T.~A. and {Livanou}, E. and {Lobel}, A. and {L{\'o}pez}, M. and {Lorenz}, D. and {Managau}, S. and {Mann}, R.~G. and {Mantelet}, G. and {Marchant}, J.~M. and {Marconi}, M. and {Marinoni}, S. and {Marschalk{\'o}}, G. and {Marshall}, D.~J. and {Martino}, M. and {Marton}, G. and {Mary}, N. and {Massari}, D. and {Matijevi{\v{c}}}, G. and {McMillan}, P.~J. and {Messina}, S. and {Michalik}, D. and {Millar}, N.~R. and {Molina}, D. and {Molinaro}, R. and {Moln{\'a}r}, L. and {Montegriffo}, P. and {Mor}, R. and {Morbidelli}, R. and {Morel}, T. and {Morgenthaler}, S. and {Morris}, D. and {Mulone}, A.~F. and {Muraveva}, T. and {Musella}, I. and {Nelemans}, G. and {Nicastro}, L. and {Noval}, L. and {O'Mullane}, W. and {Ord{\'e}novic}, C. and {Ord{\'o}{\~n}ez-Blanco}, D. and {Osborne}, P. and {Pagani}, C. and {Pagano}, I. and {Pailler}, F. and {Palacin}, H. and {Palaversa}, L. and {Panahi}, A. and {Pawlak}, M. and {Piersimoni}, A.~M. and {Pineau}, F. -X. and {Plachy}, E. and {Plum}, G. and {Poggio}, E. and {Poujoulet}, E. and {Pr{\v{s}}a}, A. and {Pulone}, L. and {Racero}, E. and {Ragaini}, S. and {Rambaux}, N. and {Ramos-Lerate}, M. and {Regibo}, S. and {Reyl{\'e}}, C. and {Riclet}, F. and {Ripepi}, V. and {Riva}, A. and {Rivard}, A. and {Rixon}, G. and {Roegiers}, T. and {Roelens}, M. and {Romero-G{\'o}mez}, M. and {Rowell}, N. and {Royer}, F. and {Ruiz-Dern}, L. and {Sadowski}, G. and {Sagrist{\`a} Sell{\'e}s}, T. and {Sahlmann}, J. and {Salgado}, J. and {Salguero}, E. and {Sanna}, N. and {Santana-Ros}, T. and {Sarasso}, M. and {Savietto}, H. and {Schultheis}, M. and {Sciacca}, E. and {Segol}, M. and {Segovia}, J.~C. and {S{\'e}gransan}, D. and {Shih}, I. -C. and {Siltala}, L. and {Silva}, A.~F. and {Smart}, R.~L. and {Smith}, K.~W. and {Solano}, E. and {Solitro}, F. and {Sordo}, R. and {Soria Nieto}, S. and {Souchay}, J. and {Spagna}, A. and {Spoto}, F. and {Stampa}, U. and {Steele}, I.~A. and {Steidelm{\"u}ller}, H. and {Stephenson}, C.~A. and {Stoev}, H. and {Suess}, F.~F. and {Surdej}, J. and {Szegedi-Elek}, E. and {Tapiador}, D. and {Taris}, F. and {Tauran}, G. and {Taylor}, M.~B. and {Teixeira}, R. and {Terrett}, D. and {Teyssandier}, P. and {Thuillot}, W. and {Titarenko}, A. and {Torra Clotet}, F. and {Turon}, C. and {Ulla}, A. and {Utrilla}, E. and {Uzzi}, S. and {Vaillant}, M. and {Valentini}, G. and {Valette}, V. and {van Elteren}, A. and {Van Hemelryck}, E. and {van Leeuwen}, M. and {Vaschetto}, M. and {Vecchiato}, A. and {Veljanoski}, J. and {Viala}, Y. and {Vicente}, D. and {Vogt}, S. and {von Essen}, C. and {Voss}, H. and {Votruba}, V. and {Voutsinas}, S. and {Walmsley}, G. and {Weiler}, M. and {Wertz}, O. and {Wevers}, T. and {Wyrzykowski}, {\L}. and {Yoldas}, A. and {{\v{Z}}erjal}, M. and {Ziaeepour}, H. and {Zorec}, J. and {Zschocke}, S. and {Zucker}, S. and {Zurbach}, C. and {Zwitter}, T.},
        title = "{Gaia Data Release 2. Variable stars in the colour-absolute magnitude diagram}",
      journal = {\aap},
         year = 2019,
        month = mar,
       volume = {623},
          eid = {A110},
        pages = {A110},
          doi = {10.1051/0004-6361/201833304},
archivePrefix = {arXiv},
       eprint = {1804.09382},
 primaryClass = {astro-ph.SR},
       adsurl = {https://ui.adsabs.harvard.edu/abs/2019A&A...623A.110G}
}

@ARTICLE{2021MNRAS.502.5686I,
       author = {{Iorio}, Giuliano and {Belokurov}, Vasily},
        title = "{Chemo-kinematics of the Gaia RR Lyrae: the halo and the disc}",
      journal = {\mnras},
         year = 2021,
        month = apr,
       volume = {502},
       number = {4},
        pages = {5686-5710},
          doi = {10.1093/mnras/stab005},
archivePrefix = {arXiv},
       eprint = {2008.02280},
 primaryClass = {astro-ph.GA},
       adsurl = {https://ui.adsabs.harvard.edu/abs/2021MNRAS.502.5686I}
}

@article{DR3-DPACP-156,
	   author = {{Andrae}, R. and {Fouesneau}, M. and {Sordo}, R. and {Bailer-Jones}, C.~A.~L. and {Dharmawardena}, T.~E. and {Rybizki}, J. and {De Angeli}, F. and {Lindstr{\o}m}, H.~E.~P. and {Marshall}, D.~J. and {Drimmel}, R. and {Korn}, A.~J. and {Soubiran}, C. and {Brouillet}, N. and {Casamiquela}, L. and {Rix}, H. -W. and {Abreu Aramburu}, A. and {{\'A}lvarez}, M.~A. and {Bakker}, J. and {Bellas-Velidis}, I. and {Bijaoui}, A. and {Brugaletta}, E. and {Burlacu}, A. and {Carballo}, R. and {Chaoul}, L. and {Chiavassa}, A. and {Contursi}, G. and {Cooper}, W.~J. and {Creevey}, O.~L. and {Dafonte}, C. and {Dapergolas}, A. and {de Laverny}, P. and {Delchambre}, L. and {Demouchy}, C. and {Edvardsson}, B. and {Fr{\'e}mat}, Y. and {Garabato}, D. and {Garc{\'\i}a-Lario}, P. and {Garc{\'\i}a-Torres}, M. and {Gavel}, A. and {Gomez}, A. and {Gonz{\'a}lez-Santamar{\'\i}a}, I. and {Hatzidimitriou}, D. and {Heiter}, U. and {Jean-Antoine Piccolo}, A. and {Kontizas}, M. and {Kordopatis}, G. and {Lanzafame}, A.~C. and {Lebreton}, Y. and {Licata}, E.~L. and {Livanou}, E. and {Lobel}, A. and {Lorca}, A. and {Magdaleno Romeo}, A. and {Manteiga}, M. and {Marocco}, F. and {Mary}, N. and {Nicolas}, C. and {Ordenovic}, C. and {Pailler}, F. and {Palicio}, P.~A. and {Pallas-Quintela}, L. and {Panem}, C. and {Pichon}, B. and {Poggio}, E. and {Recio-Blanco}, A. and {Riclet}, F. and {Robin}, C. and {Santove{\~n}a}, R. and {Sarro}, L.~M. and {Schultheis}, M.~S. and {Segol}, M. and {Silvelo}, A. and {Slezak}, I. and {Smart}, R.~L. and {S{\"u}veges}, M. and {Th{\'e}venin}, F. and {Torralba Elipe}, G. and {Ulla}, A. and {Utrilla}, E. and {Vallenari}, A. and {van Dillen}, E. and {Zhao}, H. and {Zorec}, J.},
        title = "{Gaia Data Release 3: Analysis of the Gaia BP/RP spectra using the General Stellar Parameterizer from Photometry}",
      journal = {arXiv e-prints},
         year = 2022,
        month = jun,
          eid = {arXiv:2206.06138},
        pages = {arXiv:2206.06138},
archivePrefix = {arXiv},
       eprint = {2206.06138},
 primaryClass = {astro-ph.SR},
       adsurl = {https://ui.adsabs.harvard.edu/abs/2022arXiv220606138A}
}

@INPROCEEDINGS{Arenou-1999,
       author = {{Arenou}, Fr{\'e}d{\'e}ric and {Luri}, Xavier},
        title = "{Distances and absolute magnitudes from trigonometric parallaxes}",
    booktitle = {Harmonizing Cosmic Distance Scales in a Post-HIPPARCOS Era},
         year = 1999,
       editor = {{Egret}, Daniel and {Heck}, Andre},
       series = {Astronomical Society of the Pacific Conference Series},
       volume = {167},
        month = jan,
        pages = {13-32},
          doi = {10.48550/arXiv.astro-ph/9812094},
archivePrefix = {arXiv},
       eprint = {astro-ph/9812094},
 primaryClass = {astro-ph},
       adsurl = {https://ui.adsabs.harvard.edu/abs/1999ASPC..167...13A}
}

@ARTICLE{Feast-1997,
       author = {{Feast}, M.~W. and {Catchpole}, R.~M.},
        title = "{The Cepheid period-luminosity zero-point from HIPPARCOS trigonometrical parallaxes}",
      journal = {\mnras},
         year = 1997,
        month = mar,
       volume = {286},
       number = {1},
        pages = {L1-L5},
          doi = {10.1093/mnras/286.1.L1},
       adsurl = {https://ui.adsabs.harvard.edu/abs/1997MNRAS.286L...1F}
}

@ARTICLE{Zgirski-2023,
       author = {{Zgirski}, Bart{\l}omiej and {Pietrzy{\'n}ski}, Grzegorz and {G{\'o}rski}, Marek and {Gieren}, Wolfgang and {Wielg{\'o}rski}, Piotr and {Karczmarek}, Paulina and {Hajdu}, Gergely and {Lewis}, Megan and {Chini}, Rolf and {Graczyk}, Dariusz and {Ka{\l}uszy{\'n}ski}, Miko{\l}aj and {Narloch}, Weronika and {Pilecki}, Bogumi{\l} and {Garc{\'\i}a}, Gonzalo Rojas and {Suchomska}, Ksenia and {Taormina}, M{\'o}nica},
        title = "{New Near-infrared Period-Luminosity-Metallicity Relations for Galactic RR Lyrae Stars Based on Gaia EDR3 Parallaxes}",
      journal = {\apj},
         year = 2023,
        month = jul,
       volume = {951},
       number = {2},
          eid = {114},
        pages = {114},
          doi = {10.3847/1538-4357/acd63a},
archivePrefix = {arXiv},
       eprint = {2305.09414},
 primaryClass = {astro-ph.SR},
       adsurl = {https://ui.adsabs.harvard.edu/abs/2023ApJ...951..114Z}
}

@article{DR4-DPACP-274,
	author = {{Clementini}, G. and {Ripepi}, V. and {Garofalo}, R. and {Molinaro}, S.},
	title = "{Gaia Data Release 4: Specific processing and validation of all-sky RR Lyrae and Cepheid stars - The RR Lyrae sample}",
	year = 2026,
	journal = {in prep.}
}

@ARTICLE{bellaz20,
   author  = {Bellazzini, M. and Ibata, R. and Malhan, K. and Martin, N. and Famaey, B. and Thomas, G.},
   year    = {2020},
   journal = {A\&A},
   volume  = {636},
   pages   = {A107}
}

@ARTICLE{belok14,
   author  = {Belokurov, V. and Koposov, S. E. and Evans, N. W. and Pe{\~n}arrubia, J. and Irwin, M. and Smith, M. C. and Lewis, G. F. and Gieles, M. and Wilkinson, M. I. and Gilmore, G. and Olszewski, E. W. and Niederste-Ostholt, M.},
   year    = {2014},
   journal = {MNRAS},
   volume  = {437},
   pages   = {116}
}

@ARTICLE{davies24,
   author  = {Davies, E. Y. and Belokurov, V. and Monty, S. and Evans, N. W.},
   year    = {2024},
   journal = {MNRAS},
   volume  = {529},
   pages   = {L73}
}

@ARTICLE{Gravity2018,
   author  = {{GRAVITY Collaboration} and Abuter, R. and Amorim, A.},
   year    = {2018},
   journal = {A\&A},
   volume  = {615},
   pages   = {L15},
   note    = {et al.}
}

@ARTICLE{Ibata2020,
   author  = {Ibata, R. and Bellazzini, M. and Thomas, G. and Malhan, K. and Martin, N. and Famaey, B. and Siebert, A.},
   year    = {2020},
   journal = {ApJL},
   volume  = {891},
   pages   = {L19}
}

@ARTICLE{Ibata1994,
   author  = {Ibata, R. A. and Gilmore, G. and Irwin, M. J.},
   year    = {1994},
   journal = {Nature},
   volume  = {370},
   pages   = {194}
}

@ARTICLE{gala,
   author  = {Price-Whelan, A. M.},
   year    = {2017},
   journal = {The Journal of Open Source Software},
   volume  = {2}
}

@ARTICLE{Sesar2017,
   author  = {Sesar, B. and Hernitschek, N. and Dierickx, M. I. P. and Fardal, M. A. and Rix, H.-W.},
   year    = {2017},
   journal = {ApJL},
   volume  = {844},
   pages   = {L4}
}

@ARTICLE{Vasiliev2021,
   author  = {Vasiliev, E. and Belokurov, V. and Erkal, D.},
   year    = {2021},
   journal = {MNRAS},
   volume  = {501},
   pages   = {2279}
}

@ARTICLE{Muraveva2025,
       author = {{Muraveva}, T. and {Bellazzini}, M. and {Garofalo}, A. and {Clementini}, G. and {Monti}, L. and {Valentini}, M.~L.},
        title = "{Exploring the Sagittarius stream with RR Lyrae stars from Gaia Data Release 3}",
      journal = {\aap},
         year = 2025,
        month = sep,
       volume = {701},
          eid = {A228},
        pages = {A228},
          doi = {10.1051/0004-6361/202555670},
archivePrefix = {arXiv},
       eprint = {2505.20165},
 primaryClass = {astro-ph.GA},
       adsurl = {https://ui.adsabs.harvard.edu/abs/2025A&A...701A.228M}
}

@ARTICLE{Ramos2022,
       author = {{Ramos}, P. and {Antoja}, T. and {Yuan}, Z. and {Arentsen}, A. and {Oria}, P.-A. and {Famaey}, B. and {Ibata}, R. and {Mateu}, C. and {Carballo-Bello}, J.~A.},
        title = "{The Sagittarius stream in Gaia Early Data Release 3 and the origin of the bifurcations}",
      journal = {\aap},
         year = 2022,
        month = oct,
       volume = {666},
          eid = {A64},
        pages = {A64},
          doi = {10.1051/0004-6361/202142830},
archivePrefix = {arXiv},
       eprint = {2112.02105},
 primaryClass = {astro-ph.GA},
       adsurl = {https://ui.adsabs.harvard.edu/abs/2022A&A...666A..64R}
}

@ARTICLE{Sun2025,
       author = {{Sun}, Shenglan and {Wang}, Fei and {Zhang}, Huawei and {Xue}, Xiang-Xiang and {Huang}, Yang and {Zhang}, Ruizhi and {Rix}, Hans-Walter and {Li}, Xinyi and {Liu}, Gaochao and {Zhang}, Lan and {Yang}, Chengqun and {Zhang}, Shuo},
        title = "{Identifying Galactic Substructures in 5D Space Using All-sky RR Lyrae Stars in Gaia DR3}",
      journal = {\apj},
         year = 2025,
        month = feb,
       volume = {979},
       number = {2},
          eid = {213},
        pages = {213},
          doi = {10.3847/1538-4357/ad9de0},
archivePrefix = {arXiv},
       eprint = {2411.13122},
 primaryClass = {astro-ph.GA},
       adsurl = {https://ui.adsabs.harvard.edu/abs/2025ApJ...979..213S}
}

@ARTICLE{bonaca2025,
       author = {{Bonaca}, Ana and {Price-Whelan}, Adrian M.},
        title = "{Stellar streams in the Gaia era}",
      journal = {\nar},
         year = 2025,
        month = jun,
       volume = {100},
          eid = {101713},
        pages = {101713},
          doi = {10.1016/j.newar.2024.101713},
archivePrefix = {arXiv},
       eprint = {2405.19410},
 primaryClass = {astro-ph.GA},
       adsurl = {https://ui.adsabs.harvard.edu/abs/2025NewAR.10001713B}
}

@ARTICLE{Conroy2021,
       author = {{Conroy}, Charlie and {Naidu}, Rohan P. and {Garavito-Camargo}, Nicol{\'a}s and {Besla}, Gurtina and {Zaritsky}, Dennis and {Bonaca}, Ana and {Johnson}, Benjamin D.},
        title = "{All-sky dynamical response of the Galactic halo to the Large Magellanic Cloud}",
      journal = {\nat},
         year = 2021,
        month = apr,
       volume = {592},
       number = {7855},
        pages = {534-536},
          doi = {10.1038/s41586-021-03385-7},
archivePrefix = {arXiv},
       eprint = {2104.09515},
 primaryClass = {astro-ph.GA},
       adsurl = {https://ui.adsabs.harvard.edu/abs/2021Natur.592..534C}
}

@ARTICLE{Pace25,
       author = {{Pace}, Andrew B},
        title = "{The Local Volume Database: a library of the observed properties of nearby dwarf galaxies and star clusters}",
      journal = {The Open Journal of Astrophysics},
         year = 2025,
        month = sep,
       volume = {8},
          eid = {142},
        pages = {142},
          doi = {10.33232/001c.144859},
archivePrefix = {arXiv},
       eprint = {2411.07424},
 primaryClass = {astro-ph.GA},
       adsurl = {https://ui.adsabs.harvard.edu/abs/2025OJAp....8E.142P}
}

@ARTICLE{Deason2018,
       author = {{Deason}, Alis J. and {Belokurov}, Vasily and {Koposov}, Sergey E. and {Lancaster}, Lachlan},
        title = "{Apocenter Pile-up: Origin of the Stellar Halo Density Break}",
      journal = {\apjl},
         year = 2018,
        month = jul,
       volume = {862},
       number = {1},
          eid = {L1},
        pages = {L1},
          doi = {10.3847/2041-8213/aad0ee},
archivePrefix = {arXiv},
       eprint = {1805.10288},
 primaryClass = {astro-ph.GA},
       adsurl = {https://ui.adsabs.harvard.edu/abs/2018ApJ...862L...1D}
}

@ARTICLE{2018A&A...615L..15G,
       author = {{GRAVITY Collaboration} and {Abuter}, R. and {Amorim}, A. and {Anugu}, N. and {Baub{\"o}ck}, M. and {Benisty}, M. and {Berger}, J.~P. and {Blind}, N. and {Bonnet}, H. and {Brandner}, W. and {Buron}, A. and {Collin}, C. and {Chapron}, F. and {Cl{\'e}net}, Y. and {Coud{\'e} Du Foresto}, V. and {de Zeeuw}, P.~T. and {Deen}, C. and {Delplancke-Str{\"o}bele}, F. and {Dembet}, R. and {Dexter}, J. and {Duvert}, G. and {Eckart}, A. and {Eisenhauer}, F. and {Finger}, G. and {F{\"o}rster Schreiber}, N.~M. and {F{\'e}dou}, P. and {Garcia}, P. and {Garcia Lopez}, R. and {Gao}, F. and {Gendron}, E. and {Genzel}, R. and {Gillessen}, S. and {Gordo}, P. and {Habibi}, M. and {Haubois}, X. and {Haug}, M. and {Hau{\ss}mann}, F. and {Henning}, Th. and {Hippler}, S. and {Horrobin}, M. and {Hubert}, Z. and {Hubin}, N. and {Jimenez Rosales}, A. and {Jochum}, L. and {Jocou}, K. and {Kaufer}, A. and {Kellner}, S. and {Kendrew}, S. and {Kervella}, P. and {Kok}, Y. and {Kulas}, M. and {Lacour}, S. and {Lapeyr{\`e}re}, V. and {Lazareff}, B. and {Le Bouquin}, J. -B. and {L{\'e}na}, P. and {Lippa}, M. and {Lenzen}, R. and {M{\'e}rand}, A. and {M{\"u}ler}, E. and {Neumann}, U. and {Ott}, T. and {Palanca}, L. and {Paumard}, T. and {Pasquini}, L. and {Perraut}, K. and {Perrin}, G. and {Pfuhl}, O. and {Plewa}, P.~M. and {Rabien}, S. and {Ram{\'\i}rez}, A. and {Ramos}, J. and {Rau}, C. and {Rodr{\'\i}guez-Coira}, G. and {Rohloff}, R. -R. and {Rousset}, G. and {Sanchez-Bermudez}, J. and {Scheithauer}, S. and {Sch{\"o}ller}, M. and {Schuler}, N. and {Spyromilio}, J. and {Straub}, O. and {Straubmeier}, C. and {Sturm}, E. and {Tacconi}, L.~J. and {Tristram}, K.~R.~W. and {Vincent}, F. and {von Fellenberg}, S. and {Wank}, I. and {Waisberg}, I. and {Widmann}, F. and {Wieprecht}, E. and {Wiest}, M. and {Wiezorrek}, E. and {Woillez}, J. and {Yazici}, S. and {Ziegler}, D. and {Zins}, G.},
        title = "{Detection of the gravitational redshift in the orbit of the star S2 near the Galactic centre massive black hole}",
      journal = {\aap},
         year = 2018,
        month = jul,
       volume = {615},
          eid = {L15},
        pages = {L15},
          doi = {10.1051/0004-6361/201833718},
archivePrefix = {arXiv},
       eprint = {1807.09409},
 primaryClass = {astro-ph.GA},
       adsurl = {https://ui.adsabs.harvard.edu/abs/2018A&A...615L..15G}
}

@ARTICLE{2019MNRAS.482.1417B,
       author = {{Bennett}, Morgan and {Bovy}, Jo},
        title = "{Vertical waves in the solar neighbourhood in Gaia DR2}",
      journal = {\mnras},
         year = 2019,
        month = jan,
       volume = {482},
       number = {1},
        pages = {1417-1425},
          doi = {10.1093/mnras/sty2813},
archivePrefix = {arXiv},
       eprint = {1809.03507},
 primaryClass = {astro-ph.GA},
       adsurl = {https://ui.adsabs.harvard.edu/abs/2019MNRAS.482.1417B}
}

@ARTICLE{2018RNAAS...2..210D,
       author = {{Drimmel}, Ronald and {Poggio}, Eloisa},
        title = "{On the Solar Velocity}",
      journal = {Research Notes of the American Astronomical Society},
         year = 2018,
        month = nov,
       volume = {2},
       number = {4},
          eid = {210},
        pages = {210},
          doi = {10.3847/2515-5172/aaef8b},
       adsurl = {https://ui.adsabs.harvard.edu/abs/2018RNAAS...2..210D}
}

@ARTICLE{2004ApJ...616..872R,
       author = {{Reid}, M.~J. and {Brunthaler}, A.},
        title = "{The Proper Motion of Sagittarius A*. II. The Mass of Sagittarius A*}",
      journal = {\apj},
         year = 2004,
        month = dec,
       volume = {616},
       number = {2},
        pages = {872-884},
          doi = {10.1086/424960},
archivePrefix = {arXiv},
       eprint = {astro-ph/0408107},
 primaryClass = {astro-ph},
       adsurl = {https://ui.adsabs.harvard.edu/abs/2004ApJ...616..872R}
}

@ARTICLE{astropy:2022,
       author = {{Astropy Collaboration} and {Price-Whelan}, Adrian M. and {Lim}, Pey Lian and {Earl}, Nicholas and {Starkman}, Nathaniel and {Bradley}, Larry and {Shupe}, David L. and {Patil}, Aarya A. and {Corrales}, Lia and {Brasseur}, C.~E. and {N{"o}the}, Maximilian and {Donath}, Axel and {Tollerud}, Erik and {Morris}, Brett M. and {Ginsburg}, Adam and {Vaher}, Eero and {Weaver}, Benjamin A. and {Tocknell}, James and {Jamieson}, William and {van Kerkwijk}, Marten H. and {Robitaille}, Thomas P. and {Merry}, Bruce and {Bachetti}, Matteo and {G{"u}nther}, H. Moritz and {Aldcroft}, Thomas L. and {Alvarado-Montes}, Jaime A. and {Archibald}, Anne M. and {B{'o}di}, Attila and {Bapat}, Shreyas and {Barentsen}, Geert and {Baz{'a}n}, Juanjo and {Biswas}, Manish and {Boquien}, M{'e}d{'e}ric and {Burke}, D.~J. and {Cara}, Daria and {Cara}, Mihai and {Conroy}, Kyle E. and {Conseil}, Simon and {Craig}, Matthew W. and {Cross}, Robert M. and {Cruz}, Kelle L. and {D'Eugenio}, Francesco and {Dencheva}, Nadia and {Devillepoix}, Hadrien A.~R. and {Dietrich}, J{"o}rg P. and {Eigenbrot}, Arthur Davis and {Erben}, Thomas and {Ferreira}, Leonardo and {Foreman-Mackey}, Daniel and {Fox}, Ryan and {Freij}, Nabil and {Garg}, Suyog and {Geda}, Robel and {Glattly}, Lauren and {Gondhalekar}, Yash and {Gordon}, Karl D. and {Grant}, David and {Greenfield}, Perry and {Groener}, Austen M. and {Guest}, Steve and {Gurovich}, Sebastian and {Handberg}, Rasmus and {Hart}, Akeem and {Hatfield-Dodds}, Zac and {Homeier}, Derek and {Hosseinzadeh}, Griffin and {Jenness}, Tim and {Jones}, Craig K. and {Joseph}, Prajwel and {Kalmbach}, J. Bryce and {Karamehmetoglu}, Emir and {Ka{l}uszy{'n}ski}, Miko{l}aj and {Kelley}, Michael S.~P. and {Kern}, Nicholas and {Kerzendorf}, Wolfgang E. and {Koch}, Eric W. and {Kulumani}, Shankar and {Lee}, Antony and {Ly}, Chun and {Ma}, Zhiyuan and {MacBride}, Conor and {Maljaars}, Jakob M. and {Muna}, Demitri and {Murphy}, N.~A. and {Norman}, Henrik and {O'Steen}, Richard and {Oman}, Kyle A. and {Pacifici}, Camilla and {Pascual}, Sergio and {Pascual-Granado}, J. and {Patil}, Rohit R. and {Perren}, Gabriel I. and {Pickering}, Timothy E. and {Rastogi}, Tanuj and {Roulston}, Benjamin R. and {Ryan}, Daniel F. and {Rykoff}, Eli S. and {Sabater}, Jose and {Sakurikar}, Parikshit and {Salgado}, Jes{'u}s and {Sanghi}, Aniket and {Saunders}, Nicholas and {Savchenko}, Volodymyr and {Schwardt}, Ludwig and {Seifert-Eckert}, Michael and {Shih}, Albert Y. and {Jain}, Anany Shrey and {Shukla}, Gyanendra and {Sick}, Jonathan and {Simpson}, Chris and {Singanamalla}, Sudheesh and {Singer}, Leo P. and {Singhal}, Jaladh and {Sinha}, Manodeep and {Sip{H{o}}cz}, Brigitta M. and {Spitler}, Lee R. and {Stansby}, David and {Streicher}, Ole and {{{S}}umak}, Jani and {Swinbank}, John D. and {Taranu}, Dan S. and {Tewary}, Nikita and {Tremblay}, Grant R. and {Val-Borro}, Miguel de and {Van Kooten}, Samuel J. and {Vasovi{'c}}, Zlatan and {Verma}, Shresth and {de Miranda Cardoso}, Jos{'e} Vin{'i}cius and {Williams}, Peter K.~G. and {Wilson}, Tom J. and {Winkel}, Benjamin and {Wood-Vasey}, W.~M. and {Xue}, Rui and {Yoachim}, Peter and {Zhang}, Chen and {Zonca}, Andrea and {Astropy Project Contributors}},
        title = "{The Astropy Project: Sustaining and Growing a Community-oriented Open-source Project and the Latest Major Release (v5.0) of the Core Package}",
      journal = {\apj},
         year = 2022,
        month = aug,
       volume = {935},
       number = {2},
          eid = {167},
        pages = {167},
          doi = {10.3847/1538-4357/ac7c74},
archivePrefix = {arXiv},
       eprint = {2206.14220},
 primaryClass = {astro-ph.IM},
       adsurl = {https://ui.adsabs.harvard.edu/abs/2022ApJ...935..167A}
}

@ARTICLE{2023MNRAS.518.6200B,
       author = {{Belokurov}, Vasily and {Vasiliev}, Eugene and {Deason}, Alis J. and {Koposov}, Sergey E. and {Fattahi}, Azadeh and {Dillamore}, Adam M. and {Davies}, Elliot Y. and {Grand}, Robert J.~J.},
        title = "{Energy wrinkles and phase-space folds of the last major merger}",
      journal = {\mnras},
         year = 2023,
        month = feb,
       volume = {518},
       number = {4},
        pages = {6200-6215},
          doi = {10.1093/mnras/stac3436},
archivePrefix = {arXiv},
       eprint = {2208.11135},
 primaryClass = {astro-ph.GA},
       adsurl = {https://ui.adsabs.harvard.edu/abs/2023MNRAS.518.6200B}
}

@ARTICLE{2024ApJ...964..104M,
       author = {{Malhan}, Khyati and {Rix}, Hans-Walter},
        title = "{Shiva and Shakti: Presumed Proto-Galactic Fragments in the Inner Milky Way}",
      journal = {\apj},
         year = 2024,
        month = apr,
       volume = {964},
       number = {2},
          eid = {104},
        pages = {104},
          doi = {10.3847/1538-4357/ad1885},
archivePrefix = {arXiv},
       eprint = {2403.13051},
 primaryClass = {astro-ph.GA},
       adsurl = {https://ui.adsabs.harvard.edu/abs/2024ApJ...964..104M}
}

@ARTICLE{2023A&A...674A..36G,
       author = {{Gaia Collaboration} and {De Ridder}, J. and {Ripepi}, V. and {Aerts}, C. and {Palaversa}, L. and {Eyer}, L. and {Holl}, B. and {Audard}, M. and {Rimoldini}, L. and {Brown}, A.~G.~A. and {Vallenari}, A. and {Prusti}, T. and {de Bruijne}, J.~H.~J. and {Arenou}, F. and {Babusiaux}, C. and {Biermann}, M. and {Creevey}, O.~L. and {Ducourant}, C. and {Evans}, D.~W. and {Guerra}, R. and {Hutton}, A. and {Jordi}, C. and {Klioner}, S.~A. and {Lammers}, U.~L. and {Lindegren}, L. and {Luri}, X. and {Mignard}, F. and {Panem}, C. and {Pourbaix}, D. and {Randich}, S. and {Sartoretti}, P. and {Soubiran}, C. and {Tanga}, P. and {Walton}, N.~A. and {Bailer-Jones}, C.~A.~L. and {Bastian}, U. and {Drimmel}, R. and {Jansen}, F. and {Katz}, D. and {Lattanzi}, M.~G. and {van Leeuwen}, F. and {Bakker}, J. and {Cacciari}, C. and {Casta{\~n}eda}, J. and {De Angeli}, F. and {Fabricius}, C. and {Fouesneau}, M. and {Fr{\'e}mat}, Y. and {Galluccio}, L. and {Guerrier}, A. and {Heiter}, U. and {Masana}, E. and {Messineo}, R. and {Mowlavi}, N. and {Nicolas}, C. and {Nienartowicz}, K. and {Pailler}, F. and {Panuzzo}, P. and {Riclet}, F. and {Roux}, W. and {Seabroke}, G.~M. and {Sordo}, R. and {Th{\'e}venin}, F. and {Gracia-Abril}, G. and {Portell}, J. and {Teyssier}, D. and {Altmann}, M. and {Andrae}, R. and {Bellas-Velidis}, I. and {Benson}, K. and {Berthier}, J. and {Blomme}, R. and {Burgess}, P.~W. and {Busonero}, D. and {Busso}, G. and {C{\'a}novas}, H. and {Carry}, B. and {Cellino}, A. and {Cheek}, N. and {Clementini}, G. and {Damerdji}, Y. and {Davidson}, M. and {de Teodoro}, P. and {Nu{\~n}ez Campos}, M. and {Delchambre}, L. and {Dell'Oro}, A. and {Esquej}, P. and {Fern{\'a}ndez-Hern{\'a}ndez}, J. and {Fraile}, E. and {Garabato}, D. and {Garc{\'\i}a-Lario}, P. and {Gosset}, E. and {Haigron}, R. and {Halbwachs}, J.-L. and {Hambly}, N.~C. and {Harrison}, D.~L. and {Hern{\'a}ndez}, J. and {Hestroffer}, D. and {Hilger}, T. and {Hodgkin}, S.~T. and {Jan{\ss}en}, K. and {Jevardat de Fombelle}, G. and {Jordan}, S. and {Krone-Martins}, A. and {Lanzafame}, A.~C. and {L{\"o}ffler}, W. and {Marchal}, O. and {Marrese}, P.~M. and {Moitinho}, A. and {Muinonen}, K. and {Osborne}, P. and {Pancino}, E. and {Pauwels}, T. and {Recio-Blanco}, A. and {Reyl{\'e}}, C. and {Riello}, M. and {Roegiers}, T. and {Rybizki}, J. and {Sarro}, L.~M. and {Siopis}, C. and {Smith}, M. and {Sozzetti}, A. and {Utrilla}, E. and {van Leeuwen}, M. and {Abbas}, U. and {{\'A}brah{\'a}m}, P. and {Abreu Aramburu}, A. and {Aguado}, J.~J. and {Ajaj}, M. and {Aldea-Montero}, F. and {Altavilla}, G. and {{\'A}lvarez}, M.~A. and {Alves}, J. and {Anders}, F. and {Anderson}, R.~I. and {Anglada Varela}, E. and {Antoja}, T. and {Baines}, D. and {Baker}, S.~G. and {Balaguer-N{\'u}{\~n}ez}, L. and {Balbinot}, E. and {Balog}, Z. and {Barache}, C. and {Barbato}, D. and {Barros}, M. and {Barstow}, M.~A. and {Bartolom{\'e}}, S. and {Bassilana}, J.-L. and {Bauchet}, N. and {Becciani}, U. and {Bellazzini}, M. and {Berihuete}, A. and {Bernet}, M. and {Bertone}, S. and {Bianchi}, L. and {Binnenfeld}, A. and {Blanco-Cuaresma}, S. and {Boch}, T. and {Bombrun}, A. and {Bossini}, D. and {Bouquillon}, S. and {Bragaglia}, A. and {Bramante}, L. and {Breedt}, E. and {Bressan}, A. and {Brouillet}, N. and {Brugaletta}, E. and {Bucciarelli}, B. and {Burlacu}, A. and {Butkevich}, A.~G. and {Buzzi}, R. and {Caffau}, E. and {Cancelliere}, R. and {Cantat-Gaudin}, T. and {Carballo}, R. and {Carlucci}, T. and {Carnerero}, M.~I. and {Carrasco}, J.~M. and {Casamiquela}, L. and {Castellani}, M. and {Castro-Ginard}, A. and {Chaoul}, L. and {Charlot}, P. and {Chemin}, L. and {Chiaramida}, V. and {Chiavassa}, A. and {Chornay}, N. and {Comoretto}, G. and {Contursi}, G. and {Cooper}, W.~J. and {Cornez}, T. and {Cowell}, S. and {Crifo}, F. and {Cropper}, M. and {Crosta}, M. and {Crowley}, C. and {Dafonte}, C. and {Dapergolas}, A. and {David}, P. and {de Laverny}, P.},
        title = "{Gaia Data Release 3. Pulsations in main sequence OBAF-type stars}",
      journal = {\aap},
         year = 2023,
        month = jun,
       volume = {674},
          eid = {A36},
        pages = {A36},
          doi = {10.1051/0004-6361/202243767},
archivePrefix = {arXiv},
       eprint = {2206.06075},
 primaryClass = {astro-ph.SR},
       adsurl = {https://ui.adsabs.harvard.edu/abs/2023A&A...674A..36G}
}

@ARTICLE{kinman_1966,
       author = {{Kinman}, T.~D. and {Wirtanen}, C.~A. and {Janes}, K.~A.},
        title = "{An RR LYR star survey with the Lick 20-inch. astrograph. IV. A surveyof 3 fields near North galactic pole.}",
      journal = {\apjs},
         year = 1966,
        month = jul,
       volume = {13},
        pages = {379},
          doi = {10.1086/190140},
       adsurl = {https://ui.adsabs.harvard.edu/abs/1966ApJS...13..379K}
}

@ARTICLE{feast_1967,
       author = {{Feast}, M.~W.},
        title = "{The radial velocities of distant cepheids and galactic models}",
      journal = {\mnras},
         year = 1967,
        month = jan,
       volume = {136},
        pages = {141},
          doi = {10.1093/mnras/136.2.141},
       adsurl = {https://ui.adsabs.harvard.edu/abs/1967MNRAS.136..141F}
}

@article{DR4-DPACP-298, 
	author = {{Huijse}, P. and others},
	title = "{Gaia Data Release 4: A neural network's view on organizing 100 million variable sources from photometry and spectroscopy}",
	year = 2026,
	journal = {in prep.}
}

@ARTICLE{Beraldo2020,
       author = {{Beraldo e Silva}, Leandro and {Debattista}, Victor P. and {Khachaturyants}, Tigran and {Nidever}, David},
        title = "{Geometric properties of galactic discs with clumpy episodes}",
      journal = {\mnras},
         year = 2020,
        month = mar,
       volume = {492},
       number = {4},
        pages = {4716-4726},
          doi = {10.1093/mnras/staa065},
archivePrefix = {arXiv},
       eprint = {1911.03717},
 primaryClass = {astro-ph.GA},
       adsurl = {https://ui.adsabs.harvard.edu/abs/2020MNRAS.492.4716B}
}

@ARTICLE{Grisoni2026,
       author = {{Grisoni}, V. and {Spitoni}, E. and {Matteucci}, F.},
        title = "{Co-evolution of the Milky Way high- and low-{\ensuremath{\alpha}} sequences with chemical evolution models}",
      journal = {\aap},
         year = 2026,
        month = jun,
       volume = {710},
          eid = {A395},
        pages = {A395},
          doi = {10.1051/0004-6361/202558744},
archivePrefix = {arXiv},
       eprint = {2605.10596},
 primaryClass = {astro-ph.GA},
       adsurl = {https://ui.adsabs.harvard.edu/abs/2026A&A...710A.395G}
}

@ARTICLE{Ripepi2026,
       author = {{Ripepi}, V. and {Trentin}, E. and {Catanzaro}, G. and {Marconi}, M. and {Bhardwaj}, A. and {Clementini}, G. and {Cusano}, F. and {De Somma}, G. and {Molinaro}, R. and {Sicignano}, T. and {Storm}, J.},
        title = "{Cepheid Metallicity in the Leavitt Law (C─MetaLL) survey: IX. Metallicity dependence of period-Wesenheit relations based on a homogeneous spectroscopic sample}",
      journal = {\aap},
         year = 2026,
        month = apr,
       volume = {708},
          eid = {A216},
        pages = {A216},
          doi = {10.1051/0004-6361/202556963},
archivePrefix = {arXiv},
       eprint = {2508.17447},
 primaryClass = {astro-ph.SR},
       adsurl = {https://ui.adsabs.harvard.edu/abs/2026A&A...708A.216R}
}

\begin{appendix} 

\section{Calibration of the DCEP PWZ relation in the $Gaia$ bands.}
\label{sect:calibrationPWZ_Cepheids}

\subsection{The calibrating sample}
\label{sect:sample}
We adopted a calibration sample consisting of 336 Galactic DCEPs characterized by precise intensity-averaged mean magnitudes in the {\it Gaia} bands --based on DR4 time series photometry and published, along with periods and classifications,  in
the DR4 \texttt{vari\_cepheid} table 
(\citealt{DR4-DPACP-275}). 
For this sample, homogeneous abundances  derived from high-resolution spectroscopy are available as part 
of the C-MetaLL project \citep[Cepheids-Metallicity in the Leavitt Law;][]{Ripepi2021a,Ripepi2026,Trentin2026}. The sample 
was specifically designed 
to cover the entire metallicity range of $+0.3<$[Fe/H]$<-1.2$ dex, with an approximately uniform 
number of objects. 

To ensure high astrometric fidelity of our sample, we evaluated the quality of the {\it Gaia} parallax measurements. 
 Since the standard Renormalised Unit Weight Error (RUWE) parameter was missing for 32 stars in our dataset, we replaced the conventional $\text{RUWE} < 1.4$ criterion for identifying reliable astrometry \citep[][]{Lindegren2018, Lindegren2021} with a threshold on the Astrometric Goodness of Fit in the Along-Scan direction ($\texttt{astrometric\_gof\_al}$), which is available for all sources. Comparing the two parameters where both were present revealed that $\texttt{astrometric\_gof\_al} \le 17.5$ perfectly replicates the $\text{RUWE} < 1.4$ cut. Applying this threshold removed 18 astrometric outliers, reducing our final useful sample to 318 objects.

As is common practice  
in the literature (see e.g. \citealt[][and references therein]{Ripepi2026}) the parallaxes of the calibrators were corrected using individual parallax bias corrections \citep[\texttt{tentative\_parallax\_bias\_correction},][]{DR4-DPACP-207} available in the general \texttt{gaia\_source} table. We note that, compared to DR3, the individual corrections cover a significantly narrower range and show a reduced dependence on both magnitude and ecliptic latitude \citep[see][for details]{DR4-DPACP-207}.   

\subsection{Dynamic Wesenheit definition}
The second step involved determining 
the Wesenheit magnitude in the $Gaia$ bands. \citet{Wang2026} identified a significant linear anti-correlation between the extinction coefficient in the $G$-band and the reddening for Galactic Cepheids. 
In this work, we therefore adopted a "dynamic" Wesenheit function defined as: $w_G = G - q(G_{BP} - G_{RP})$, 
where $q$ is the total-to-selective extinction ratio. 
Because the \textit{Gaia} $G$ passband is broad, the filter's effective wavelength shifts toward the red for heavily 
reddened stars. To account for this effect, we modelled $q$ dynamically as a linear function of the colour excess:  $q = q_0 + q_1 \times  E(BP-RP)$, 
where $q_0$ and $q_1$ are free parameters optimised using DR4 astrometric data \citep[note that][used DR3 data]{Wang2026}. 
Therefore, a key  
element of this procedure is the colour excess of the calibrating DCEPs. 
For this  purpose,  
we adopted 
the Period-Colour (PC) relation for fundamental mode DCEPs (DCEP\_F) derived by \citet{DR4-DPACP-275}:$(G_{BP}-G_{RP})_0^{MW} =  (0.881\pm0.003)+(0.318\pm0.009)(\log P_F -1.0)$ with a dispersion of 0.063 mag\footnote{The dispersion is significant because the PC relation is one of the projections of the more general Period-Luminosity-Colour (PLC) relation, which holds for each DCEP. Therefore, in the very same fashion of the PL relation, the PC is a statistical relation and its dispersion reflects the width of the instability strip for DCEPs.}.

To use the PC relation on the entire sample, all overtone and mixed-mode (e.g. 1O2O pulsators) DCEPs were fundamentalised using the procedure outlined in \citet{Ripepi2026}, by adopting the following relation from \citet{Pilecki2024b}: $P_F=P_{1O}(1.418+0.114 \log P_{1O}$). 

Although the PC relation provides relatively low-precision colour excesses, it offers the key advantage of being accurate. Regardless of their location in the Galaxy or the amount of local extinction, DCEPs inherently lie within the instability strip and thus follow the PC relation. Consequently, their intrinsic colours can be accurately predicted, subject only to the intrinsic scatter deriving from the statistical nature of the relation. Furthermore, since $q_1$ is of the order of 0.1, an error of 0.1 mag in $E(G_{\text{BP}} - G_{\text{RP}})$ introduces an uncertainty of merely 0.01 mag in $q$. 

\subsection{The astrometric model}
\label{sect:astrometricModel}

The absolute Wesenheit magnitude $W$  
was parameterised as a function of the pulsation period $P$ (in days) and the metallicity $\mathrm{[Fe/H]}$:
$ W = \alpha + \beta (\log P_F - 1.0) + \gamma \mathrm{[Fe/H]} $, where $\alpha$ is the zero-point, $\beta$ is the slope, and $\gamma$ is the metallicity coefficient. 
To calibrate these parameters 
against \textit{Gaia} DR4 astrometry without introducing biases from inverting parallaxes, we adopted the photometric parallax \citep[see e.g.][]{Riess2021,Ripepi2026}: $ \varpi_{phot} = 10^{-0.2(w - W - 10)} $. 
The astrometric residuals were then defined as: $ \Delta\varpi = \varpi_{Gaia} - \varpi_{phot} + \epsilon $, 
where $\varpi_{Gaia}$ is the catalogued parallax, corrected for the tabulated individual 
\texttt{tentative\_parallax\_bias\_correction} 
\citep[][]{DR4-DPACP-207} and $\epsilon$ is a global parallax counter-correction, introduced on based on experience with DR3, to correct the individual zero-point bias, if needed \citep[see e.g.][]{Riess2021,Ripepi2026}. 

\subsubsection{Iterative optimization scheme}

Simultaneously fitting all the parameters, 
namely $q_0, q_1, \alpha, \beta, \gamma$, $\epsilon$, and $\sigma_{int}$, with a relatively small sample of DCEPs forces the optimiser into a degenerate parameter space, artificially inflating, for example, the metallicity dependence to compensate for anomalous reddening. To circumvent this issue, we designed a two-step iterative solver that isolates the dynamic reddening parameters from the astrophysical PWZ parameters:

\begin{enumerate}
    \item Step A: We fixed the metallicity coefficient ($\gamma$) and the parallax offset ($\epsilon$). We then optimized the Wesenheit intercept $q_0$ and slope $q_1$, alongside $\alpha$, $\beta$, and the intrinsic scatter $\sigma_{int}$.
    \item Step B: Using the updated $q_0$ and $q_1$ values from Step A, we fixed the dynamic reddening law and optimised $\gamma$, $\epsilon$, $\alpha$, $\beta$, and $\sigma_{int}$.
\end{enumerate}
This cycle was repeated for $10$ iterations until convergence was strictly achieved. At each optimisation step, the photometric errors were dynamically re-propagated to match the current guess of $q$. 
To prevent astrometric outliers (e.g., unresolved binaries or stars with poor parallaxes or photometric quality) from skewing the calibration, the optimisation minimised a robust Cauchy loss function:

\begin{equation}
\mathcal{L} = \sum_{i} \left[ c^2 \ln \left( 1 + \left( \frac{\Delta\varpi_i}{c \cdot \sigma_{tot, i}} \right)^2 \right) + \ln(\sigma_{tot, i}^2) \right] 
\end{equation}
\noindent
where $c = 1.4826 \times \mathrm{MAD}(\Delta\varpi)$ dynamically scales the loss function based on the median absolute deviation of the parallax residuals, and $\sigma_{tot}$ incorporates the \textit{Gaia} astrometric uncertainty, the propagated photometric uncertainties, and the intrinsic dispersion of the PWZ relation $\sigma_{int}$.

\subsubsection{Total Error Propagation}
\label{sec:error_propagation}

To ensure that the robust optimisation and the Markov Chain Monte Carlo (MCMC, see Sect.~\ref{sect:MCMC}) sampling correctly weights each DCEP, we rigorously propagated the observational and intrinsic uncertainties into a total astrometric error for each star, $\sigma_{tot, i}$. The total variance is the quadrature sum of the observational \textit{Gaia} astrometric uncertainty and the propagated uncertainty from the photometric parallax model: $\sigma_{tot, i}^2 = \sigma_{\varpi, Gaia, i}^2 + \sigma_{\varpi, phot, i}^2$.
The astrometric variance $\sigma_{\varpi, Gaia, i}^2$ incorporates both the formal parallax error provided in the \textit{Gaia} DR4 catalog ($\sigma_{\varpi, catalog}$) and a conservative systematic uncertainty applied to the parallax zero-point bias correction \citep[$\sigma_{bias} = 5 \ \mu\mathrm{as}$, according to][]{DR4-DPACP-207}: $\sigma_{\varpi, Gaia, i}^2 = \sigma_{\varpi, catalog, i}^2 + \sigma_{bias}^2$. 
The photometric parallax variance, $\sigma_{\varpi, phot, i}^2$ is calculated based on the definition of photometric parallax: $\varpi_{phot} = 10^{-0.2(w - W - 10)}$. Using a standard first-order Taylor expansion for error propagation, the variance is:
\begin{equation}
    \sigma_{\varpi, phot, i}^2 = \left( \frac{\partial \varpi_{phot}}{\partial w} \right)^2 \sigma_{w, i}^2 + \left( \frac{\partial \varpi_{phot}}{\partial W} \right)^2 \sigma_{W, i}^2
\end{equation}
Evaluating the partial derivatives yields a scaling factor proportional to the modelled parallax: $\sigma_{\varpi, phot, i}^2 = \left( 0.2 \ln(10) \varpi_{phot, i} \right)^2 \left( \sigma_{w, i}^2 + \sigma_{W, i}^2 \right)$.
The two terms in parentheses represent the uncertainty in the apparent Wesenheit magnitude ($\sigma_{w, i}^2$) and the absolute Wesenheit magnitude ($\sigma_{W, i}^2$):

\begin{enumerate}
    \item {Apparent Wesenheit uncertainty ($\sigma_{w, i}^2$):} 
    Since $w_G = G - q(G_{BP} - G_{RP})$, the error depends on the \textit{Gaia} photometric errors ($\sigma_G, \sigma_{BP}, \sigma_{RP}$) and the dynamic reddening coefficient. Propagating the errors yields: $\sigma_{w, i}^2 = \sigma_{G, i}^2 + q_i^2 \left( \sigma_{BP, i}^2 + \sigma_{RP, i}^2 \right) + (G_{BP, i} - G_{RP, i})^2 \sigma_{q, i}^2$, 
    where the uncertainty in the dynamic coefficient itself ($\sigma_{q, i}$) is driven by the fixed $0.063$ mag assumed uncertainty in the intrinsic colour excess, such that $\sigma_{q, i} = |q_1| \cdot 0.063$.
    
    \item Absolute Wesenheit uncertainty ($\sigma_{W, i}^2$):
    Since $W = \alpha + \beta(\log P_F - 1.0) + \gamma\mathrm{[Fe/H]}$, the uncertainty is driven by the observational error in the spectroscopic metallicity ($\sigma_{\mathrm{[Fe/H]}, i}$) and the intrinsic astrophysical width of the instability strip ($\sigma_{int}$): $\sigma_{W, i}^2 = \sigma_{int}^2 + \gamma^2 \sigma_{\mathrm{[Fe/H]}, i}^2$.
    Crucially, $\sigma_{\text{int}}$ is not fixed a priori, but is instead treated as a free parameter that is optimized dynamically alongside the PWZ coefficients during both the iterative fit and the MCMC sampling.
\end{enumerate}

By evaluating these terms dynamically at every step of the optimisation, the loss function accurately down-weights stars with poor photometry (e.g., faint $G_{BP}$ magnitudes), highly uncertain metallicities, or large formal astrometric errors, allowing the model to converge securely on the underlying physical PWZ relation.

\subsubsection{Posterior Sampling}
\label{sect:MCMC}

Following the convergence of the iterative solver, the dynamic Wesenheit coefficients $q_0$ and $q_1$ were locked to their optimal physical values. To explore the parameter space and derive robust, asymmetric uncertainties for the remaining model, we performed a Bayesian sampling of the posterior distributions for $\Theta = \{\alpha, \beta, \gamma, \epsilon, \sigma_{int}\}$. 

The posterior was sampled using an MCMC ensemble sampler (Foreman-Mackey et al. 2013) initialised with $50$ walkers over $4000$ steps. The resulting multi-dimensional chains yielded the final calibrated PWZ parameters and explicitly captured the covariance between the metallicity coefficient and the global parallax zero-point offset.

As for the uncertainties on $\{q_0, q_1\}$, to obtain rigorous statistical uncertainties for these quantities without disrupting the convergence of the primary model, we performed an independent, localised Bayesian sampling. A secondary MCMC ensemble—utilising $20$ walkers—was executed exclusively over the $\{q_0, q_1\}$ parameter space while holding the global PWZ parameters fixed at their optimised values. The standard deviations of these localised chains were extracted to assign formal, statistically robust errors to $q_0$ and $q_1$.
Adopting this procedure, the derived uncertainties on $q_0$ and $q_1$ represent conditional errors rather than fully marginalised ones. This deliberate decoupling assumes orthogonality between the reddening law coefficients and the main parameters of the PWZ relation, acting to prevent the sampler from wandering into a non-physical degenerate parameter space.

\subsubsection{The PWZ relation}
\label{sect:PWZresult}
Applying the procedure described above, we finally obtained the coefficients of the PWZ and of the reddening relation. They are listed in Table~\ref{tab:pwz_coefficients}, while the posterior distribution for the coefficient of the PWZ relation is shown in Fig. ~\ref{fig:mcmc}. 

The comparison between the observed (corrected for the individual parallax bias) parallaxes and the photometric ones calculated on the basis of the coefficient in Table~\ref{tab:pwz_coefficients}, is displayed in Fig.~\ref{fig:residuals}. 
The raw parallax residuals yield a median offset of +14 $\mu$as ($\sigma$=19.1 $\mu$as), which perfectly recovers our fitted global zero-point parameter ($\epsilon$). The dispersion is slightly larger than that expected; indeed, our model yields a reduced chi-square of $\chi^2_{\nu} \approx 1.74$, meaning that our error bars are underestimated by about 30\%. However, this modest excess variance is expected, as the formal $Gaia$ DR4 astrometric uncertainties may be slightly underestimated (e.g. 10-20\%) for luminous variables as in DR3. In addition, our robust Cauchy likelihood function explicitly models the tightly constrained core of the instability strip rather than the non-Gaussian tails of the photometric error distribution.
Inspecting Table~\ref{tab:pwz_coefficients} we note that:
\begin{itemize}
    \item The coefficients $q_0$ and $q_1$ are close to those calculated by 
    \citet{Wang2026}, based on DR3. This agreement confirms the soundness of our iterative procedure. 
    \item 
    Compared with several investigations based on DR3, the absolute value of the $\gamma$ coefficient is significantly reduced.  
    For example, \citet{Ripepi2022a} and \citet{Ripepi2026} obtained $\gamma \sim -0.53$ mag dex$^{-1}$. The smaller absolue value of $\gamma$ found in the present work can be ascribed to both the adoption of the dynamic Wesenheit magnitude (whereas  the aforementioned studies adopted a fixed $R_G$=1.90) and the improved precision of the parallaxes along with  their individual bias corrections. If this reduction 
    is confirmed in other Wesenheit magnitudes, included the one adopted in the extragalactic distance scale \citep[][]{Riess2016,Riess2022a}, it will mark 
    the resolution of a puzzling discrepancy between the metallicity dependence of the PWZ relation based on DR3 parallaxes and 
    estimates derived from 
    different methods \citep[see][for a recent discussion on this topic]{Ripepi2026}.  
    \item 
    A global counter-correction to the parallaxes is still required and is of approximately the same magnitude as in DR3, namely $\epsilon \sim -14 ~\mu$as. 
    This is mainly because DCEPs reside in the Galactic disc, where QSOs, the primary 
    contributors to calculating  individual bias corrections, are difficult to observe. 
    Consequently, the astrometric solution is less constrained in the disc than, for example, in the Galactic halo.  
    \item 
    The value of $\sigma_{int} \sim 0.10$ mag is slightly larger than that 
    derive for the LMC \citep[$\sim 0.08$ mag][]{Ripepi2023}, where the stars are all located at approximately 
    the same distance. This 
    difference is expected, as  the LMC DCEP population is more homogeneous in terms of both age \citep[e.g.][]{Ripepi2022b} and metallicity \citep[][]{Romaniello2022}. In contrast, the MW DCEP population is more complex, 
    exhibiting a 
    strong radial metallicity gradient \citep[e.g.][and references therein]{Luck2018,daSilva2023,Trentin2026} and a 
    corresponding age gradient, with younger DCEPs residing closer to the Galactic centre and older ones toward the anti-centre 
    \citep[e.g.][]{Skowron2019,Desomma2020b}. 
\end{itemize}

\begin{table}[ht]
    \centering
    \caption{Calibrated PWZ coefficients and uncertainties}
    \begin{tabular}{l c c c}
        \hline
        \hline
        Quantity & Value & Upper Error & Lower Error \\
        \hline
        $q_0$ (mag)& 1.970 & 0.013 & 0.013 \\
        $q_1$ & -0.107 & 0.008 & 0.008 \\
        $\alpha$ (mag) & -5.969 & 0.024 & 0.023 \\
        $\beta$  (mag dex$^{-1}$) & -3.251 & 0.039 & 0.039 \\
        $\gamma$ (mag dex$^{-1}$) & -0.268 & 0.062 & 0.061 \\
        $\epsilon$ (mas) & -0.014 & 0.002 & 0.002 \\
        $\sigma_{int}$ (mag)& 0.101 & 0.013 & 0.012 \\
        \hline
    \end{tabular}
    \label{tab:pwz_coefficients}
\end{table}

   \begin{figure*}[!htbp]
   \includegraphics[width=15cm]{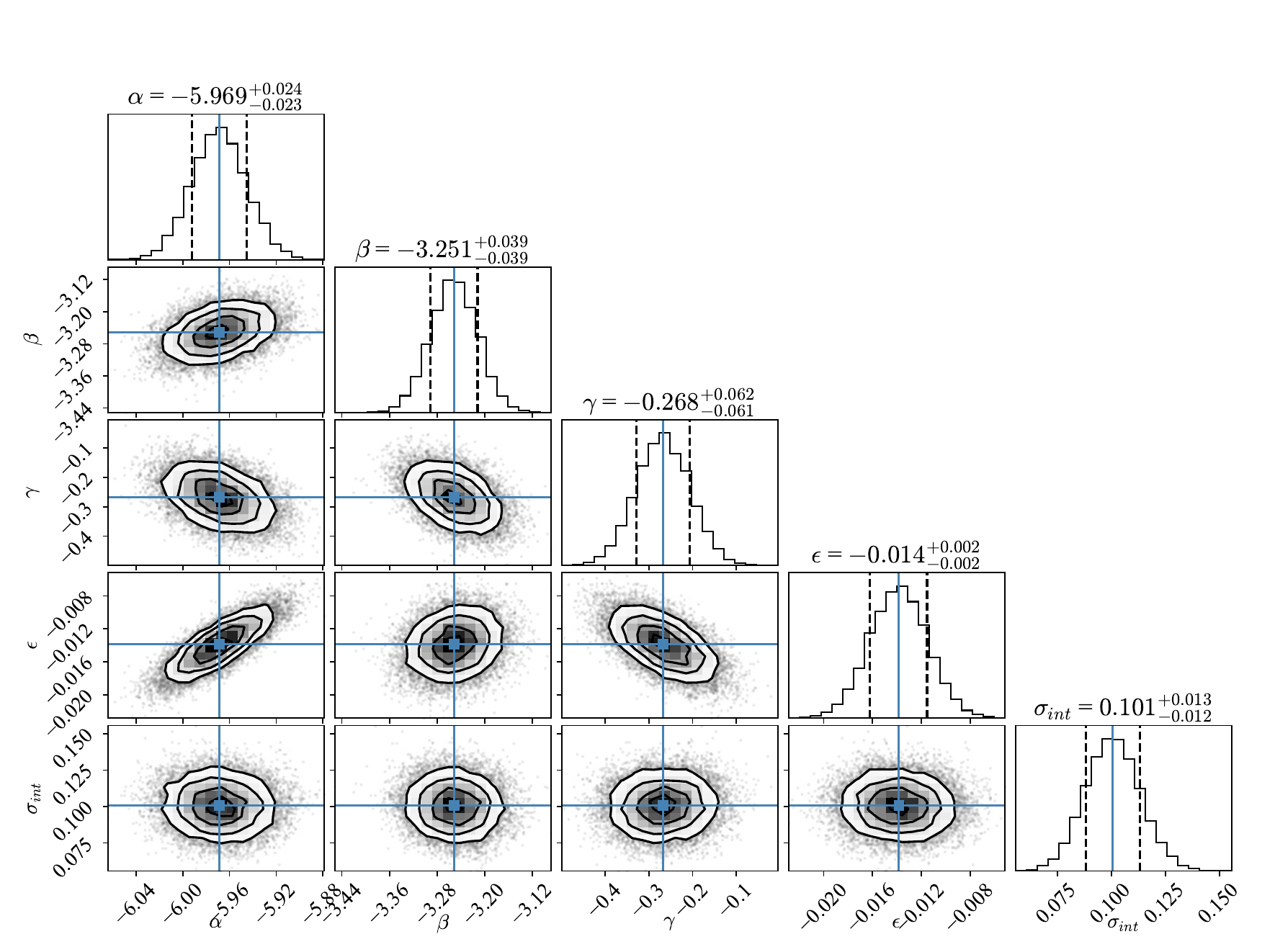}
   \caption{Corner plot with the posterior distributions for the output parameters and the best-fit solution obtained for the $Gaia$ PWZ. The units of $\alpha,\, \beta,\, \gamma,\,\epsilon$ $\sigma_{int}$ and their uncertainties are mag, mag/dex, mag/dex, mas and mag, respectively.}
              \label{fig:mcmc}
   \end{figure*}

   \begin{figure}[!htbp]
   \includegraphics[width=9cm]{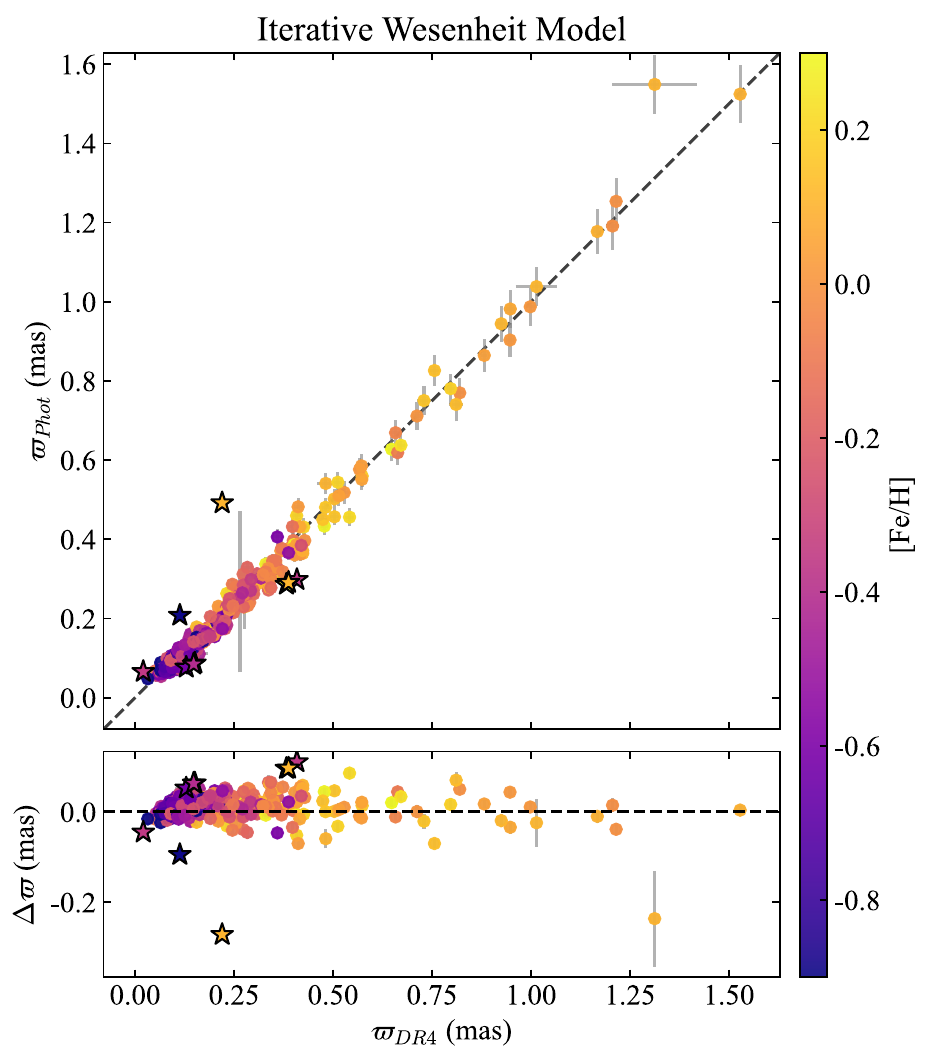}
   \caption{Comparison between final photometric parallax (i.e. the one calculated with the final result of the fitting procedure) and that from $Gaia$ DR4, corrected for the individual parallax bias for the calibrating sample. Filled stars are the objects identified as outliers by the Cauchy loss function (zero weight). All the data are colour-coded according to their [Fe/H] value.}
              \label{fig:residuals}
   \end{figure}

\subsection{Distance determination for the Galactic DCEP sample in DR4}
\label{sec:distance_determination}

Having fully calibrated the PWZ relation, we proceed to derive  individual distances for the 4154 Galactic DCEPs from {\it Gaia} DR4 analysed in this paper. 
Because a DCEP's intrinsic metallicity 
significantly 
impacts its absolute magnitude, and the distance itself depends on the \textit{Gaia} dynamic Wesenheit magnitude, we implemented an iterative, Monte Carlo-based framework to handle missing metallicities and rigorously propagate highly asymmetric, non-Gaussian uncertainties. 

\subsubsection{The Galactic DCEP sample}
The properties of the DCEPs in \textit{Gaia} DR4 are described in \citet{DR4-DPACP-275}, where  
the DCEPs have been divided into six regions: the Large and Small Magellanic Clouds, M31, M33, NGC\,6822, and All Sky. 
Galactic DCEPs constitute 
the vast majority of the All Sky sample,   
which nevertheless includes numerous extragalactic DCEPs belonging to galaxies in the Local Group and Local Volume. To restrict our sample to objects  
located within the MW disc, we applied a spatial 
cut to the All Sky dataset, retaining only pulsators with Galactic latitude $\lvert b \rvert \leq 20^0$.
In addition, since \citet{DR4-DPACP-275} divided the DCEPs in two groups according to the 
reliability of their  classification,  we retained  only the stars which have Classification Flag = "OK" in their table 5.
The final sample thus comprises 4154 DCEPs. Grouping all mixed-mode pulsators under the collective designation  DCEP\_MULTI, the sample is subdivided into 2387, 1317, and 450 DCEP\_F, DCEP\_1O and DCEP\_MULTI pulsators.  

\subsubsection{Dynamic Wesenheit calculation}

As with the calibrating sample, 
we first fundamentalised all overtone and mixed-mode (e.g. 1O2O) pulsators 
following the procedure in Sect.~\ref{sect:sample}.  
We then calculated 
the apparent Wesenheit magnitude $w$ for each star using the dynamic reddening law calibrated in Sect.~\ref{sect:PWZresult} and the reddening values calculated exactly as for the calibration sample. 
 
Uncertainties on the $w$ values were propagated in quadrature from the formal \textit{Gaia} photometric errors ($\sigma_G, \sigma_{G_{BP}}, \sigma_{G_{RP}}$) and a conservative intrinsic scatter of $\sigma_{E(G_{BP}-G_{RP})} = 0.063$ mag for the PC relation, reflecting 
the finite width of the instability strip as discussed above.

\subsubsection{Monte Carlo error propagation}

To rigorously capture the non-linear transformation between distance modulus $(w-W)$ in mag and linear distance (kpc), we performed $N = 1000$ Monte Carlo (MC) iterations per star. In each iteration $j$, the PWZ coefficients ($\alpha_j, \beta_j, \gamma_j$) were drawn from independent normal distributions defined by the MCMC posterior medians and $1\sigma$ uncertainties derived previously. We also drew a single intrinsic scatter offset, $W_{scatter, j} \sim \mathcal{N}(0, \sigma_{int})$, representing the star's physical displacement from the exact ridge-line of the instability strip.

\subsubsection{Handling missing metallicities}

A major challenge in mapping the Galactic disc is that high-resolution spectroscopic metallicities ($\mathrm{[Fe/H]}_{obs}$) are only available for a small fraction of the DCEP sample. 
We therefore 
adopted the photometric metallicities calculated by the 
SOS \texttt{Cep\&RRL} pipeline (see Sect.~\ref{sec:SOS-processing}) which are available for a quite large fraction of the DR4 DCEPs 
\citep[see][for details]{Ripepi2023, DR4-DPACP-275}. We then 
divided the distance calculations into two regimes based on data availability:

\begin{itemize}
    \item  \textbf{DECPs with metallicities from the SOS pipeline:} If the star possessed a measured photometric metallicity, we directly drew $\mathrm{[Fe/H]}_{obs, j}$ from the \texttt{vari\_cepheid} table. The value was then placed onto our standardised calibration scale for DCEP calibrators using the following relationship \citep[see][for its derivation]{DR4-DPACP-275}: $\mathrm{[Fe/H]}_{j} = 1.367 \times \mathrm{[Fe/H]}_{obs, j} + 0.025$ \textbf{($\sigma=0.29$ dex)}. 
The absolute magnitude was then computed as $W_j = \alpha_j + \beta_j(\log P_F - 1.0) + \gamma_j \mathrm{[Fe/H]}_j + W_{scatter, j}$, allowing the distance to be directly evaluated via $d_j = 10^{(w_j - W_j - 10)/5}$.

\item \textbf{Iterative procedure for the remaining stars:} 
For stars lacking SOS metallicity measurements, we relied on the MW radial metallicity gradient measured with the DCEPs by \citet{Trentin2024a} (the adoption of a different gradient from the literature would not change the results significantly): $\mathrm{[Fe/H]}(R_{GC}) = -0.064 \times R_{GC} + 0.530~~~(\sigma=0.11~{\rm dex})$.
However, the Galactocentric radius ($R_{GC}$)\footnote{To calculate the Galactocentric radius we assumed the distance of the Galactic Centre from the Sun to be 8.12 kpc, according to \citet{Gravity2018}.} depends on the heliocentric distance ($d$), and the heliocentric distance depends on the absolute magnitude, which in turn depends on the metallicity. To solve this dependency, we implemented a 15-step iterative convergence loop inside each Monte Carlo draw.

To ensure realistic physical dispersion in the final catalogue we synthesised a fixed ``birth anomaly" for the star before the loop: $\Delta\mathrm{[Fe/H]}_{anomaly} \sim \mathcal{N}(0, 0.11\ \mathrm{dex})$, reflecting the natural scatter of the MW gradient. 

The loop was started with an initial guess for the distance assuming $\mathrm{[Fe/H]} = 0.0$. At each step $k$, the 2D projected Galactocentric radius was updated using the solar distance ($R_{\odot, j} \sim \mathcal{N}(8.12, 0.01)$ kpc) and the Galactic coordinates $(l, b)$: $R_{GC, k} = \sqrt{R_{\odot, j}^2 + (d_{k-1} \cos b)^2 - 2 R_{\odot, j} d_{k-1} \cos b \cos l}$.
The absolute magnitude and distance were then iteratively refined using $\mathrm{[Fe/H]}_k = -0.064 R_{GC, k} + 0.530 + \Delta\mathrm{[Fe/H]}_{anomaly}$.

\end{itemize}

\subsubsection{Distance calculation.}\label{distance-to-DCEPs-calculation}

For each star, the final distance, Galactocentric radius, and adopted metallicity were defined as the median of the resulting 1,000 converged Monte Carlo draws. Asymmetric $1\sigma$ uncertainties were defined by the 16th and 84th percentiles of the distributions.

Finally, we flagged stars with potentially unreliable distances. To ensure the integrity of subsequent Galactic structure analyses, stars were flagged as "Unphysical" if the converged metallicity was extreme, namely outside the range covered by literature measurements ($-1.2  <\mathrm{[Fe/H]} < 1.0$ dex), or if their implied Galactocentric radius exceeded $30$ kpc. Furthermore, we explicitly flagged objects with \textit{Gaia} $G_{BP} > 21$ mag as "Poor\_Photometry", as the signal-to-noise ratio in the blue passband degrades rapidly at this limit, compromising the dynamic Wesenheit colour correction.
The distances calculated this way are reported in Table~\ref{table:distances-ceps}.

We caution the reader that the distances for objects with very high reddening values, i.e. $E(G_{\text{BP}} - G_{\text{RP}}) > 2.5\text{--}3.0\,\text{mag}$, may suffer from larger uncertainties than those reported in the table. This is due to two main factors: (i) the linear approximation adopted for the dynamic calculation of $R_G$ may loose accuracy, as non-linear effects can emerge at high extinction; and (ii) the calibration sample contains only a small number of objects with $E(G_{\text{BP}} - G_{\text{RP}}) > 2.5\text{--}3.0\,\text{mag}$. Despite these limitations, the independent distance validations presented in Sects.~\ref{sec:clusters} and~\ref{sec:distance_test}, as well as the Galactic spiral arm distribution discussed in Sect.~\ref{sect:spiralArms}, support the overall reliability of the derived distances. 

\color{black}

\section{Further details from the Galactic mapping} \label{app:more_mapping}

\begin{figure*}[!htbp]
   \centering
\includegraphics[width=16cm]{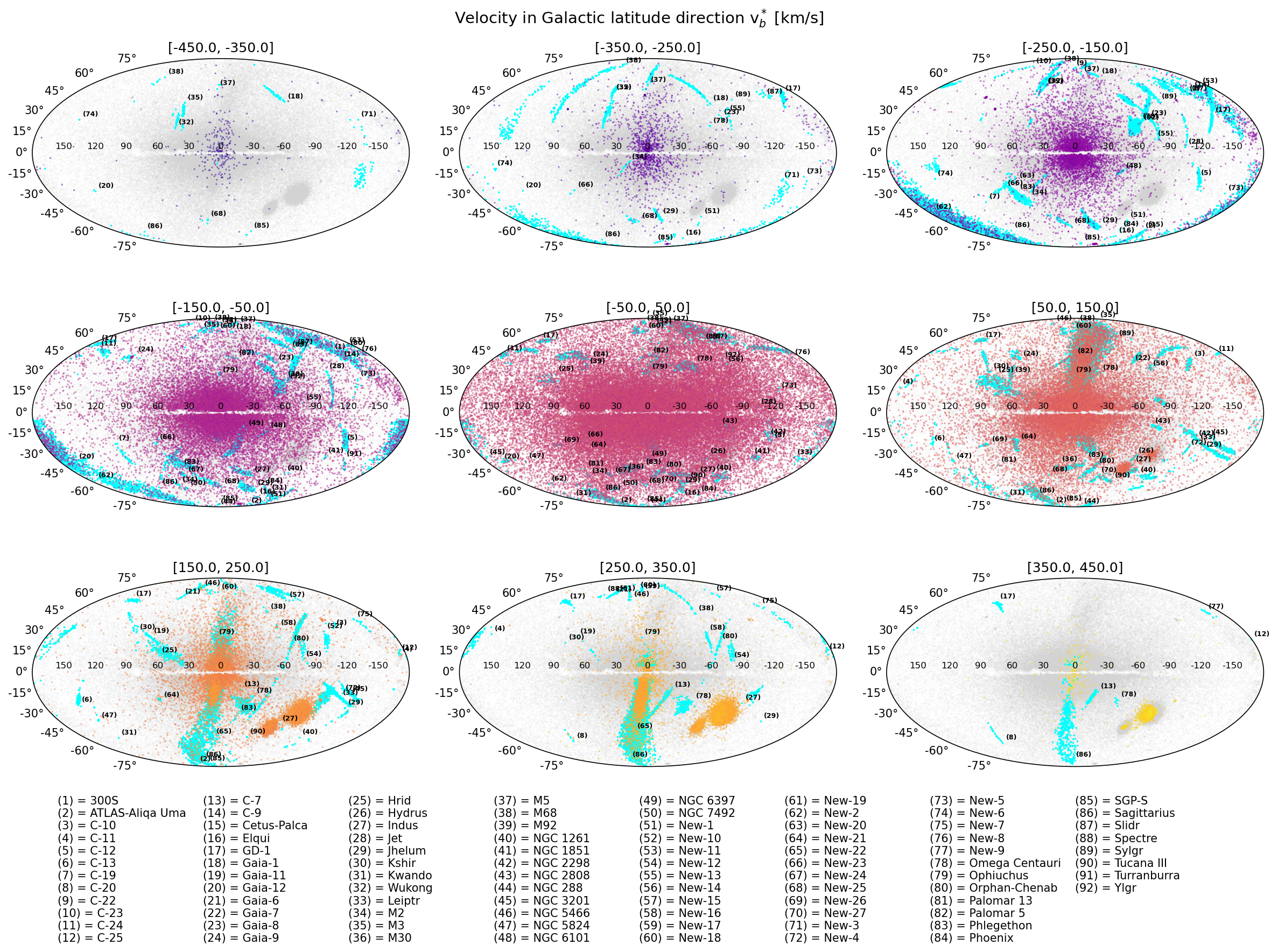}
      \caption{As in Fig.~\ref{fig:vlon}, we show the sky distribution of RRL, but now sliced according to velocity in latitude corrected for the solar reflex motion, $v_b^*$ (Online animation). The cyan coloured points correspond to streams from the compilation of \citet{bonaca2025}, as indicated by their labels. 
      }
         \label{fig:vlat}
\end{figure*}

Figure~\ref{fig:vlat} shows the distribution of RRL on the sky,  sliced according to their projected velocity in the direction of increasing Galactic latitude $v_b^*$, corrected for the reflex motion of the Sun as described in Sect.~\ref{sec:RRL_substructure}. To illustrate the visible structures, we also show and label the streams from the compilation of \citet{bonaca2025}.

\subsection{Spatial distribution of the RR Lyrae stars, including the satellite galaxies}\label{subsection:rrls_satellites}

\begin{figure}[htbp]
   \centering
\includegraphics[width=\columnwidth]{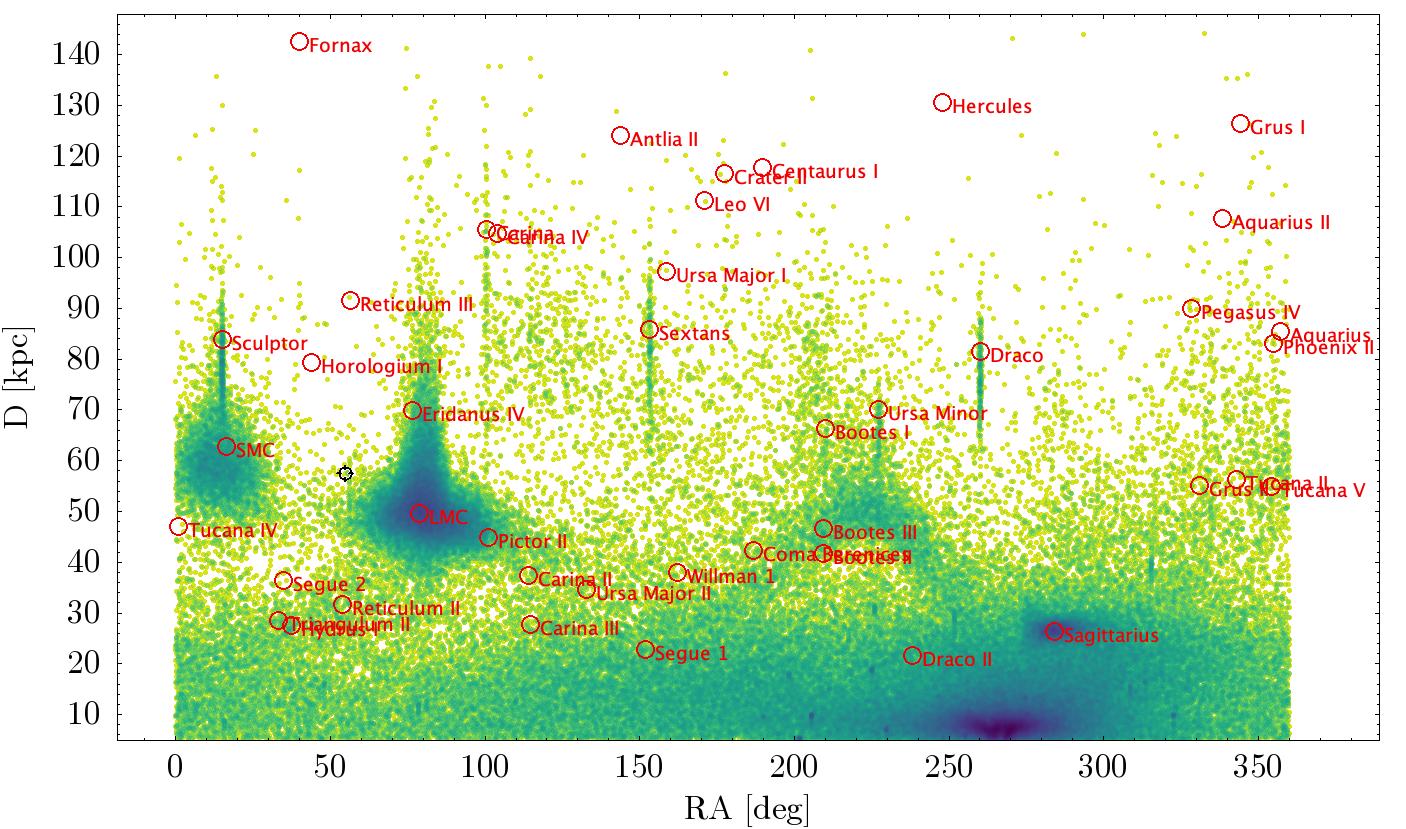}
      \caption{Distribution of RRLs as a function of right ascension and heliocentric distance. The positions of the MW's satellite dwarf galaxies, taken from P25, are indicated by open red circles and labelled with their names.
      }
         \label{fig_satellites}
   \end{figure}
   
\begin{figure}
   \centering
\includegraphics[width=8cm]{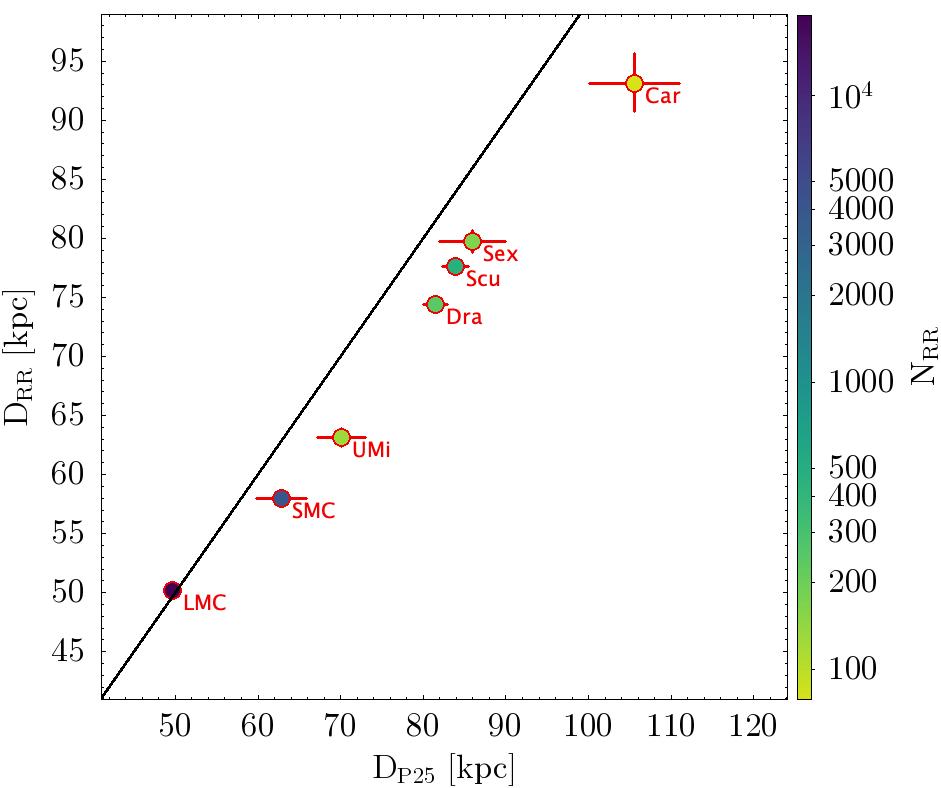}
      \caption{Distances derived for a subgroup of dwarf galaxies with large populations of RRLs, compared with those reported in the literature by P25. The deviation from the 1:1 relationship line can be attributed, at least in part, to the calibration used to estimate the distances, as it is independent of metallicity. 
      }
         \label{fig:distance-bias}
   \end{figure}

In Fig.~\ref{fig_satellites} we plot the distribution of RRLs in right ascension against distance. This figure shows numerous overdensities, most of which are associated with  known satellites of the MW, including both classical dSph and ultra-faint dwarf galaxies. In this and in the following figures of this subsection the data on dwarf satellites of the MW are taken from the version v1.1.0 of the Local Volume database\footnote{\url{https://github.com/apace7/local_volume_database}} by \citet[][P25 hereafter]{pace25}. 
Figure~\ref{fig_satellites} also shows the effect of the uncertainties on the distances as "fingers-of-god" features. The amplitude of the effect is broadly consistent with the quoted uncertainties on the individual distances, albeit crowding may also play a role. 

There is, however, a small systematic bias in the distances, as can be seen in Fig.~\ref{fig:distance-bias}. 
For the test shown in this figure, we selected a subsample of dwarf satellites known to host a significant population of RRLs (see also Fig.~\ref{fig_satellites}). Then we simply selected for each galaxy the RRLs lying within $2.0\degr$ of their centres ($5.0\degr$ and $8.0\degr$ for the SMC and LMC, respectively) and whose proper motion lie within 0.5~mas/yr from their systemic motion, as reported by P25. Then we performed a bayesian fit of a Gaussian model $G(\mu,\sigma)$ to each set of distances, taking into account individual uncertainties and adopting broad uniform priors. Then we took the median of the posterior distribution of $\mu$ as our distance estimate and the 16-th and 84-th percentiles as proxy for the $\pm 1\sigma$ uncertainty. All the posterior distributions are well-behaved, unimodal and bell-shaped. 

Beyond the LMC, there is a  tendency to infer a smaller distance (by $\sim 10\%$) using the RRL sample estimated distances rather than those reported by P25. This can be traced back to the PW-calibration used
to infer the distance to individual sources (see Section~\ref{subsec:rrl-distance}), which is independent of metallicity and is based on nearby halo stars, whose mean metallicity is $\sim -1.5$ dex. The RRL population in the dSphs typically has a lower metallicity (P25). Therefore, more metal-poor objects will have their distances underestimated by 5\%-10\%, depending on the mean metallicity of their population of RRLs. This could be improved by using a PWZ relation to infer the distances of individual sources as done by \cite{2022MNRAS.513..788G} using 
\gaia DR3 parallaxes. 
However, the observed effect may also be partially due to a manifestation of the Malmquist bias, as, especially for the most distant satellites, stars in the near side of the associated "finger-of-god" are more likely to be detected than those in the far side, leading to a bias toward lower mean distances. In general, Fig.~\ref{fig_satellites} and Fig.~\ref{fig:distance-bias} suggest great caution in inferring the distance of stellar systems farther than $\simeq 100$~kpc from this sample. 

\subsection{Selecting Sgr stream members}\label{subsec:appendix_sgr}

The sample of Sgr stream members discussed in Sect.~\ref{sec:Sgr_stream} is selected via a procedure introduced by \citet{Ibata2020}, and modified to represent the stream as well as possible.

First, we selected stars with heliocentric distances $15 < D_\odot < 150$~kpc, absolute distance errors $\sigma_{D_\odot} < 10$~kpc, and the Sgr coordinate $B$ within [$-20^\circ, 
20^\circ$]. To apply the criteria from \citet{Ibata2020}, we transformed the 
\citet{Vasiliev2021} coordinate ($\Lambda_{\rm V21}$) and proper motions  into the \citet{Ibata2020} frame via:
\begin{equation}
    \Lambda_{\rm I20} = -\Lambda_{\rm V21}, \quad 
    \mu_{\Lambda_{\rm I20}} = -\mu_{\Lambda_{\rm V21}}, \quad \text{and} \quad
    \mu_{B_{\rm I20}} = -\mu_{B_{\rm V21}}.
\end{equation}
We then filtered stars using the polynomial fit from \citet{Ibata2020}:
\begin{equation}\label{eq:lambda_fit}
\mu_{\Lambda_{\rm I20}, \rm fit}(\Lambda_{\rm I20}) = a_1\sin(a_2\Lambda_{\rm I20} + a_3) + a_4 + a_5\Lambda_{\rm I20} + a_6\Lambda_{\rm I20}^2,    
\end{equation}
adopting the coefficients optimised by \citet{Muraveva2025}: $a_1 = 1.1842$, 
$a_2 = -1.5639 \times \pi/180$, $a_3 = -0.2$, $a_4 = -2$, $a_5 = -8.0606 
\times 10^{-4}$, and $a_6 = 3.2441 \times 10^{-5}$. Requiring 
$|\mu_{\Lambda_{\rm I20}} -\mu_{\Lambda_{\rm I20}, \rm fit}| < 0.6$~mas~yr$^{-1}$ 
yielded 14\,898 stars. Next, we applied the same functional form 
(Eq.~\ref{eq:lambda_fit}) to $\mu_B$ using the original \citet{Ibata2020} 
coefficients: $a_1 = -1.2360$, $a_2 = 1.0910 \times \pi/180$, $a_3 = 0.3633$, 
$a_4 = -1.3412$, $a_5 = 7.3022 \times 10^{-3}$, and $a_6 = -4.3315 \times 
10^{-5}$. Enforcing $|\mu_{B_{\rm I20}} - \mu_{B_{\rm I20}, \rm fit}| < 
0.6$~mas~yr$^{-1}$ reduced the sample to 12\,637 RRLs.

This kinematic selection misses trailing-arm  stars near the apocentre in the vicinity of the globular cluster NGC~2419 \citep[e.g.,][]{belok14, Sesar2017, bellaz20, davies24}. To recover these, we introduced an additional "far-arm" selection isolating stars satisfying the conditions:
\begin{equation}\label{eq:far}
\begin{aligned}
130^\circ < \Lambda_{\rm V21} < 160^\circ, & \quad -20^\circ \leq B_{\rm V21} \leq 20^\circ, \\
60 < D_\odot < 150~\text{kpc}, & \quad \sigma_{D_\odot} < 10~\text{kpc}, \\ 
0 < \mu_{\Lambda_{\rm V21}} \leq 0.8~\text{mas~yr}^{-1}, & \quad 0.3 \leq \mu_{B_{\rm V21}} \leq 1~\text{mas~yr}^{-1}.
\end{aligned}
\end{equation}

\begin{figure}
\includegraphics[width=\columnwidth]{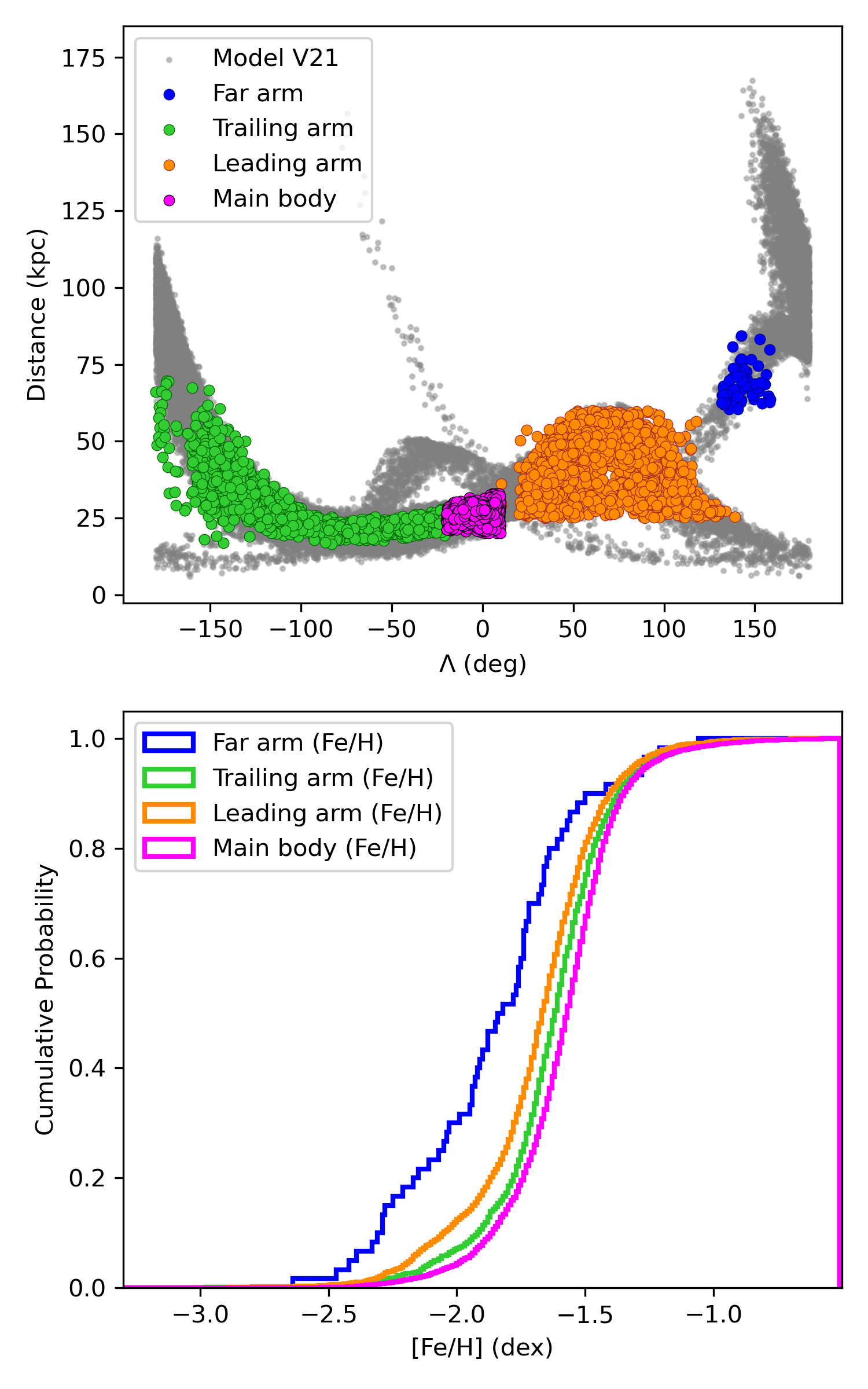}
\caption{{\it Top panel:} Distribution of RRLs from the different Sgr stream substructures in the distance vs.\ $\Lambda$ plane. {\it Bottom panel:} Cumulative distribution functions of metallicity for the RRLs within each substructure. 
}
\label{fig:arms_division}
\end{figure}
This targeted step identified 82 additional RRLs in the far arm bringing our total final sample of Sgr stream RRLs to 12\,719 stars.We then divided this sample into four subsets as follows:   
    \begin{itemize}
    \item Leading arm: $10^\circ \leq \Lambda_{\rm V21} \leq 180^\circ$, $25 \leq D_\odot \leq  60$ kpc;
    \item Trailing arm: $-180^\circ \leq \Lambda_{\rm V21} < -20^\circ$, $15 \leq D_\odot \leq  75$ kpc;
    \item Main body: $-20^\circ \leq \Lambda_{\rm V21} < 10^\circ$, $20 \leq D_\odot \leq  33$ kpc;
    \item Far arm: selected as in Eq.~\ref{eq:far}.
    \end{itemize}
The top panel of Fig.~\ref{fig:arms_division} shows the spatial distribution of the Sgr substructures in the distance vs.\ $\Lambda$ plane, while the bottom
panel presents the cumulative distribution functions of the RRL metallicities across these different components. 
Two-sample Kolmogorov–Smirnov (KS) tests confirm that the metallicity distributions across different substructures are statistically distinct ($p < 0.05$), with the highest significance observed in the comparisons between the far arm and main body components (magenta and blue histograms in Fig.~\ref{fig:arms_division}), as well as between the main body and leading arm (magenta and orange histograms). 

\begin{figure}
\includegraphics[width=\linewidth, trim=0 0 40 0]{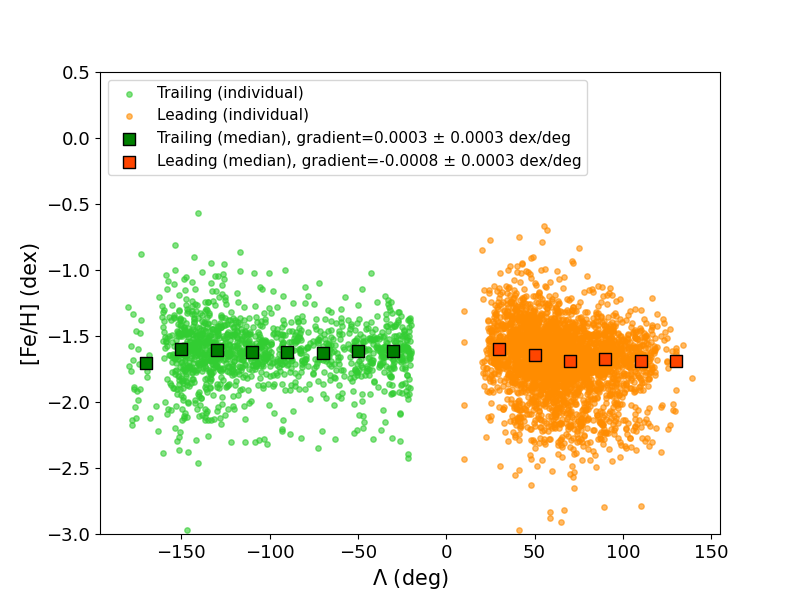}
\caption{Distribution of metallicity as a function of the Sgr $\Lambda$ coordinate for RRLs in the trailing (green points) and leading (orange points) arms. The dark green and red squares track the median metallicities computed within bins containing more than 15~RRL variables for the trailing and leading arms, respectively.}\label{fig:lambda_metallicity} 
\end{figure}
\begin{figure}
\includegraphics[width=\linewidth, trim=0 0 40 0]{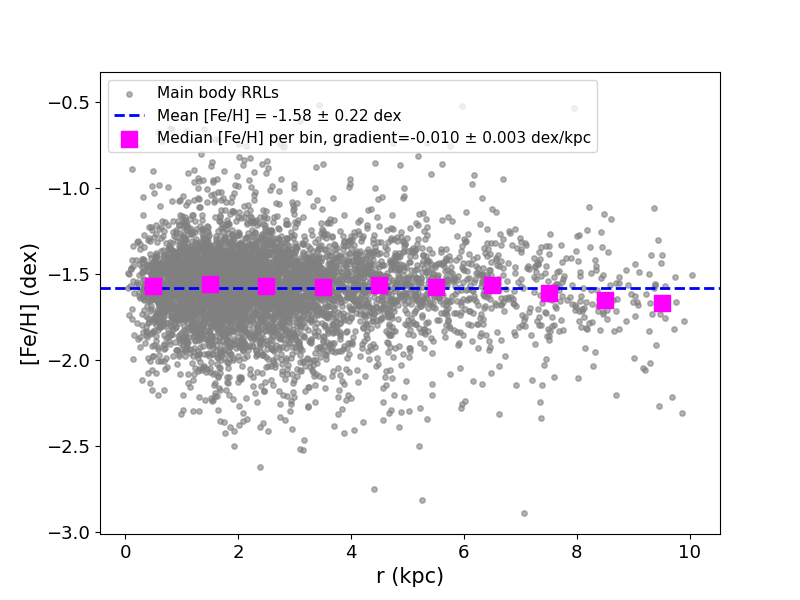}
\caption{Metallicity as a function of radial distance from the centre of the Sgr core for RRLs belonging to the main body. The dashed blue line represents the weighted mean metallicity of the main-body sample, while the magenta squares indicate the median metallicities computed within bins containing more than ten 
stars.}\label{fig:main_body} 
\end{figure}

In Fig.~\ref{fig:lambda_metallicity}, we present the metallicity distribution  as a function of the Sgr $\Lambda$ coordinate for both the trailing and leading 
arms. The green and red squares track the median metallicities of the trailing and leading arms, respectively, computed within bins containing more than 
15~RRLs. We find negligible metallicity gradients of $(0.3 \pm 0.3) \times 10^{-3}$~dex~deg$^{-1}$ in the trailing arm and 
$(-0.8 \pm 0.3) \times 10^{-3}$~dex~deg$^{-1}$ in the leading arm.

We identified 5794 RRLs belonging to the  main body of the Sgr stream. For each star in this sample, we calculated the radial distance from the centre of the Sgr core as the Euclidean distance between the Galactocentric Cartesian coordinates of the Sgr centre, $(X, Y, Z) 
= (17.9, 2.6, -6.6)$~kpc \citep{Vasiliev2021}, and the star's coordinates. Fig.~\ref{fig:main_body} shows the metallicity of the main-body RRLs as a function of radius. The dashed blue line represents the weighted mean metallicity of the sample (${\rm [Fe/H]} = -1.58 \pm 0.22$~dex), while the 
magenta squares indicate the median metallicities computed within bins containing more than ten RRLs. We find a radial metallicity gradient of 
$-0.010 \pm 0.005$~dex~kpc$^{-1}$, confirming that more metal-rich RRLs are concentrated closer to the centre of the Sgr progenitor, in agreement with 
previous studies \citep[e.g.,][]{Muraveva2025}.

\subsection{Galactic maps with velocity distributions} 
\begin{figure*}
\centering
\includegraphics[width=\textwidth]{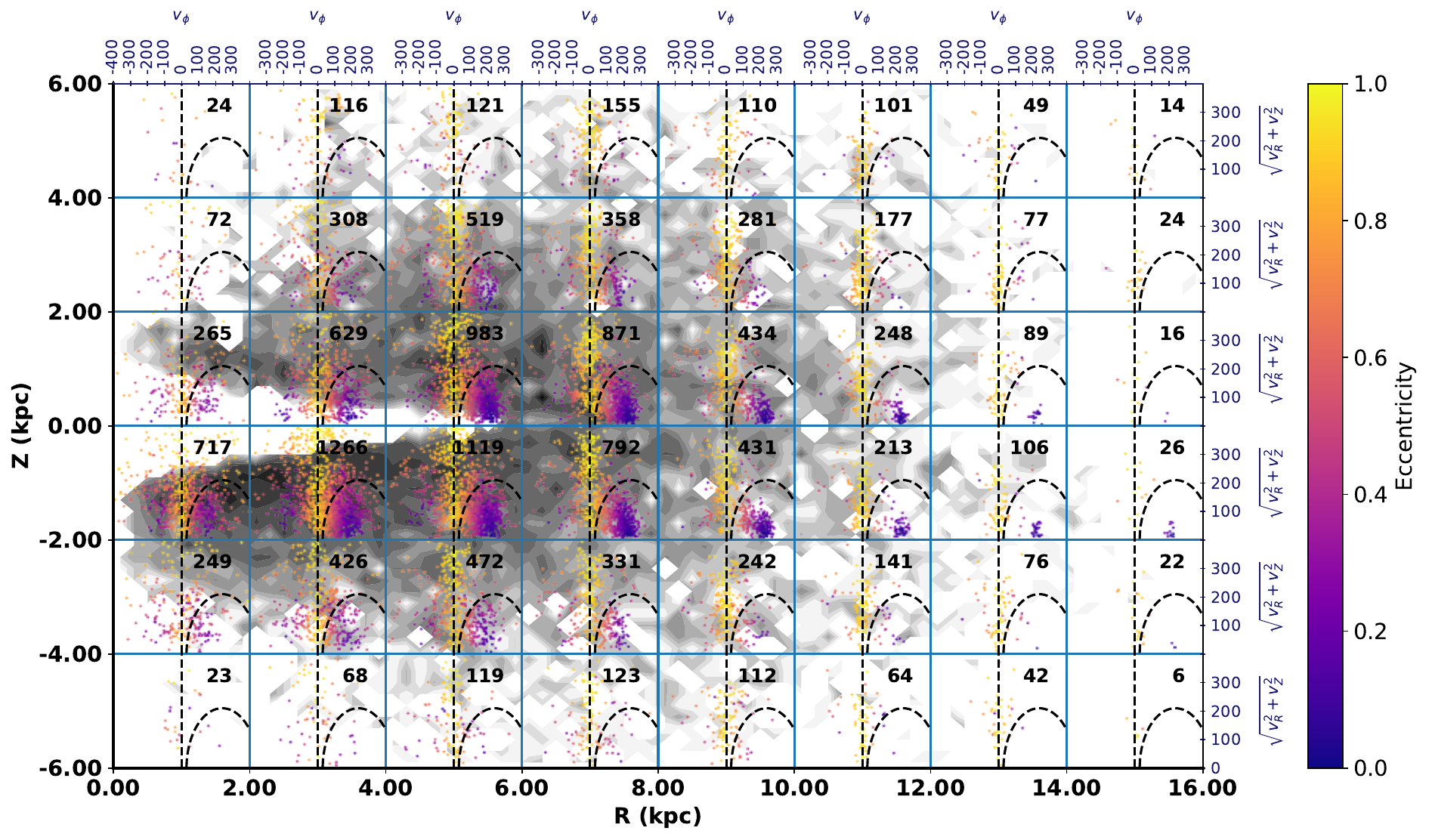}
\captionof{figure}{
Grid of Toomre diagrams ($\sqrt{v_R^2 + v_Z^2}$ vs. $v_\phi$) projected over the Galactocentric $R - Z$ plane for the sample of 14\,105 RRLs with high-quality parameters and clean metallicities, colour-coded by orbital eccentricity $e$. The total number of stars in each spatial bin is indicated in the top-right corner of each subplot. 
The circular dashed line delimits the regions where the thin- and thick-disc stars are dominant. The vertical dashed line, $v_\phi=0$, separates prograde and retrograde rotating stars.  This figure mirrors the spatial grid shown in Fig.~\ref{fig:toomre_met} (which is colour-coded by metallicity $\text{[Fe/H]}$).
}
\label{fig:toomre_ecc}
\end{figure*}

In Sect.~\ref{sec:RRL_6D}, we presented a spatial grid of Toomre diagrams projected over the $R - Z$ plane, colour-coded by photometric metallicity $\text{[Fe/H]}$ (Fig.~\ref{fig:toomre_met}). To complement that analysis, Fig.~\ref{fig:toomre_ecc} shows the Toomre diagrams of the same RRL sample colour-coded with orbital eccentricity.  Stars located near $v_\phi \sim 0 \text{ km s}^{-1}$ (indicated by the vertical dashed lines in each panel), such as the GSE population and other accreted halo stars  consistently exhibit high eccentricities ($e \gtrsim 0.7$), regardless of their spatial 
($R$, $Z$) location. 
Conversely, stars with strong prograde rotation ($v_\phi \sim 150 - 250 \text{ km s}^{-1}$), which dominate close to the Galactic plane ($\vert{}Z\vert{} < 2 \text{ kpc}$), lie on low-eccentricity orbits ($e \lesssim 0.3$). 

This grid clearly highlights how the high-eccentricity halo component extends across all spatial bins, while low-eccentricity orbits remain strictly confined to the disc regions near the plane. Actually, the panels with $|Z|< 2$ kpc clearly evidence the presence of RRL stars with both thin and thick disc kinematics that we discuss in more details in Sect.\ \ref{sec:disc-RRLs}.

\section{Figures}\label{Appendix-A}

\begin{strip}
    \centering
    \includegraphics[width=\textwidth]{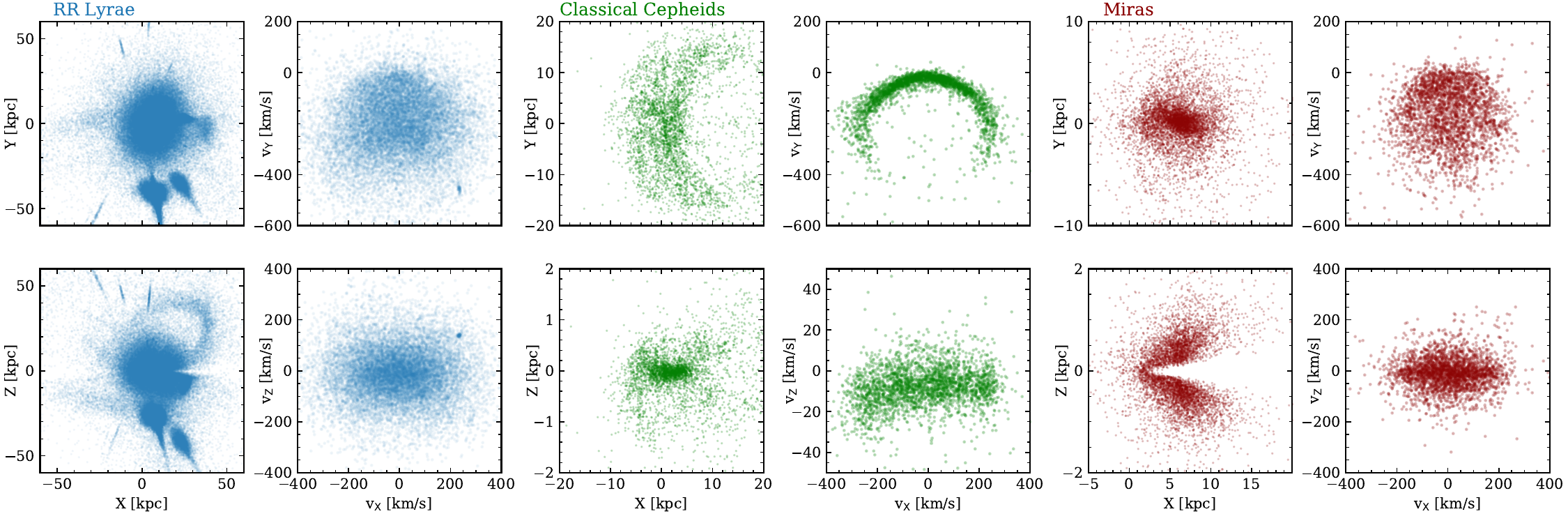}
    \captionof{figure}{Heliocentric positions and velocities (as indicated) for RRLs (left), 
    DCEPs (centre) and Miras (right). Velocities are only for those stars with radial velocities in the \texttt{gaia\_source} table. 
    }
    \label{fig:cartesian}
\end{strip}

\section{Tables}
\begin{table*}[h!]
\setlength\tabcolsep{3pt}
\arrayrulecolor{black}
\caption{RRL 
distances from the PW relation in Sect.~\ref{subsec:rrl-distance}}
\label{table:distances-RRLs}      
\centering 
\begin{tabular}{lcccccc}     
\hline\hline             
\noalign{\smallskip} 
  \gaia DR4 source\_id &$\mu$&$\sigma_\mu$&d&$\sigma_{\rm d}$&{\tt lc\_quality\_flag\_g}&{\tt uniformity\_index\_g}\\
                 &(mag)&(mag)&(kpc)&(kpc)&&\\
  \noalign{\smallskip} \hline \noalign{\smallskip}
1407379179248512&16.81&0.23&23.01&2.48&20.65&0.98\\
2964248989062912&17.62&0.23&33.40&3.57&4.98&0.99\\
7306392206014976&17.47&0.25&31.17&3.55&7.87&0.99\\
7981457985389696&17.31&0.25&28.96&3.38&7.63&0.98\\
9257720402851456&14.39&0.23&7.55&0.79&9.92&0.98\\
\noalign{\smallskip} \hline \noalign{\smallskip}
\end{tabular}
\tablefoot{
{\tt lc\_quality\_flag\_g} and {\tt uniformity\_index\_g} are flags that assess the photometric quality and uniform coverage of the source's light curve in the $G$-band  \citep[see][for details]{DR4-DPACP-274}. Only the first five lines are shown to guide the reader about the table content. The entire version of the table will be published at CDS (Centre de Données astronomiques de Strasbourg, https://cds.unistra.fr/).
}
\end{table*}
 \begin{table*}[h!]
 \footnotesize\setlength\tabcolsep{3pt} 
 \centering 
\caption{DCEP distances from the PWZ relation in Sect.~\ref{sec:distanceMW} and Appendix~\ref{sect:calibrationPWZ_Cepheids}}
\label{table:distances-ceps}
     \begin{tabular}{c c c c c c c c c c c c c}
     \toprule
     \toprule
      {\gaia} {DR4} {source\_id} &  {ra(J2017.5)} &  {dec(J2017.5)} &  {Class} &  {$G$} &  {$P_F$} &  {[Fe/H]} &  {[Fe/H]$_{\rm err}$} &  {[Fe/H]$_{\rm Flag}$} &  {d} &  {d$_{\rm err\_low}$} &  {d$_{\rm err\_up}$} &  {d$_{\rm Flag}$} \\
      & (deg) & (deg) & & (mag) & (days) & (dex) & (dex) & & (kpc) & (kpc) & (kpc) & \\
     \midrule
     429385923752386944 & 0.24679 & 60.95900 & DCEP\_F & 10.866 & 4.36548 & $-0.18$ & 0.29 & sos & 3.19 & 0.18 & 0.18 & High \\
     429945884408637696 & 0.44145 & 62.42426 & DCEP\_F & 13.133 & 3.87857 & $-0.32$ & 0.30 & sos & 5.45 & 0.32 & 0.34 & High \\
     432188922485600384 & 0.49345 & 65.24589 & DCEP\_F & 15.717 & 2.64893 & $-0.75$ & 0.30 & sos & 8.25 & 0.48 & 0.58 & High \\
     430052537038350976 & 0.60588 & 62.84717 & DCEP\_F & 14.424 & 2.81366 & $-0.78$ & 0.31 & sos & 10.60 & 0.70 & 0.69 & High \\
     432163221401882240 & 0.64576 & 65.08829 & DCEP\_F & 10.644 & 10.93147 & $-0.20$ & 0.27 & sos & 3.19 & 0.18 & 0.20 & High \\
 \noalign{\smallskip} \hline \noalign{\smallskip}
 \end{tabular}
     \tablefoot{{P$_F$} is the fundamentalised primary pulsation period; 
          {[Fe/H]} is the metallicity used to compute the distance; 
          {[Fe/H]$_{\rm Flag}$} is the source of the adopted metallicity, where `grad' indicates values obtained via an iterative Galactic metallicity gradient, and `sos' refers to the rescaled \textit{Gaia} SOS photometric metallicity (see text); 
          {d\_kpc}: Final derived distance in kpc. 
          {d\_err\_low\_kpc},  {d\_err\_up\_kpc} are the  lower and upper uncertainties on the distance in kpc; 
          {d$_{\rm Flag}$} is a quality assessment flag for the computed distance. 
Only the first five lines are shown to guide the reader about the table content. The entire version of the table will be published at CDS (Centre de Données astronomiques de Strasbourg, https://cds.unistra.fr/).
}
      \end{table*}

\begin{table}[h!]
\setlength\tabcolsep{3pt}
\arrayrulecolor{black}
\caption{Mira distances from the PW relation in Sect.~\ref{Miras-distances} with the corresponding asymmetric uncertainties determined from the 16th and 84th percentiles of the Monte Carlo distributions.}
\label{table:distances-miras}
\centering 
\begin{tabular}{rcccc}     
\hline\hline             
\noalign{\smallskip} 
  \gaia DR4 source\_id  & d   & $\sigma_d^-$  & $\sigma_d^+$  \\
                        & (kpc) & (kpc)         & (kpc)         \\
  \noalign{\smallskip} \hline \noalign{\smallskip}
1819904052814565376 & 8.758 & 1.057 & 1.210 \\
1823916862245809152 & 1.734 & 0.205 & 0.235 \\
2199266148852262016 & 8.192 & 0.973 & 1.123 \\
2047735167174393600 & 8.922 & 1.109 & 1.258 \\
2058858514000721152 & 8.042 & 1.061 & 1.197 \\
\noalign{\smallskip} \hline \noalign{\smallskip}
\end{tabular}
\tablefoot{Only the first five lines are shown to guide the reader about the table content. The entire version of the table will be published at CDS (Centre de Données astronomiques de Strasbourg, https://cds.unistra.fr/).
}
\end{table} 

\begin{table}[h!]
\tiny
\setlength\tabcolsep{3pt}
\arrayrulecolor{black}
\caption{Cartesian components of positions, and heliocentric velocity components of the RRLs analysed in the paper.
}
\label{table:coordinates-RRLs}      
\begin{tiny}
\begin{tabular}{crcrccc}     
\hline\hline             
\noalign{\smallskip} 
  \gaia DR4 source\_id &X~~~~&Y&Z~~~~&V\_X&V\_Y&V\_Z\\
                 &(kpc)&(kpc)&(kpc)&$(\mathrm{km\,s}^{-1})$&$(\mathrm{km\,s}^{-1})$&$(\mathrm{km\,s}^{-1})$\\  
  \noalign{\smallskip} \hline \noalign{\smallskip}
4235220006525184&$-$3.886&0.439&$-$3.666&$-$235.3&$-$255.0&$-$68.9\\
4320462222054528&$-$25.552&3.336&$-$24.348&&&\\
4373994694295168&$-$20.964&2.278&$-$19.188&&&\\
4413581407948800&$-$17.492&1.931&$-$15.764&&&\\
4475596440801280&$-$28.743&3.509&$-$26.131&&&\\
\noalign{\smallskip} \hline \noalign{\smallskip}
\end{tabular}
  \tablefoot{Only the first five lines are shown to guide the reader about the table content. The entire version of the table will be published at CDS (Centre de Données astronomiques de Strasbourg, https://cds.unistra.fr/).
}
\end{tiny}
\end{table}

\begin{table}[h!]
\tiny
\setlength\tabcolsep{3pt}
\arrayrulecolor{black}
\caption{Cartesian components of positions, and heliocentric velocity components of the DCEPs analysed in the paper.}
\label{table:coordinates-ceps}      
\begin{tiny}
\begin{tabular}{crcrrrr}     
\hline\hline             
\noalign{\smallskip} 
\gaia DR4 source\_id &X~~~~&Y&Z~~~~&V\_X&V\_Y&V\_Z\\
                 &(kpc)&(kpc)&(kpc)&$(\mathrm{km\,s}^{-1})$&$(\mathrm{km\,s}^{-1})$&$(\mathrm{km\,s}^{-1})$\\  
\noalign{\smallskip} \hline \noalign{\smallskip}
153236088001040384 & $-$11.110 & 0.773 & $-$2.296 & 32.9 & $-$36.5 & $-$12.3 \\
155075188702503424 & $-$90.195 & 9.942 & $-$14.781 & & & \\
174489098011145216 & $-$0.839 & 0.200 & $-$0.081 & $-$11.6 & $-$2.9 & $-$3.0 \\
175811260743708672 & $-$9.850 & 2.633 & $-$2.000 & 26.6 & $-$29.9 & $-$0.0 \\
180464393952709504 & $-$7.492 & 0.750 & $-$0.588 & 11.1 & $-$32.1 & 11.8 \\
\noalign{\smallskip} \hline \noalign{\smallskip}
\end{tabular}
  \tablefoot{Only the first five lines are shown to guide the reader about the table content. The entire version of the table will be published at CDS (Centre de Données astronomiques de Strasbourg, https://cds.unistra.fr/).
}
\end{tiny}
\end{table}

\begin{table}[h!]
\begin{tiny}
\setlength\tabcolsep{3pt}
\arrayrulecolor{black}
\caption{Cartesian components of positions, and heliocentric velocity components of the Miras analysed in the paper.}
\label{table:coordinates-miras}      
\begin{tabular}{rrcrrrr}     
\hline\hline             
\noalign{\smallskip} 
\gaia DR4 source\_id &X~~~~&Y&Z~~~~&V\_X&V\_Y&V\_Z\\  
                   &(kpc)&(kpc)&(kpc)&$(\mathrm{km\,s}^{-1})$&$(\mathrm{km\,s}^{-1})$&$(\mathrm{km\,s}^{-1})$\\  
  \noalign{\smallskip} \hline \noalign{\smallskip}
4253877344461568 &$-$16.235 & 1.949 & $-$15.407 &187.2 &$-$162.5 &$-$24.4 \\
25602162613059072 &$-$0.827 & 0.277 &$-$0.783 &$-$257.8 &$-$13.3 &$-$188.0 \\
70072739328917760 &$-$9.496 & 2.526 &$-$3.936 &$-$2.7 &$-$76.5 & 17.8 \\
156385944001706880 &$-$4.430 & 0.433 &$-$0.446 & & &  \\
166474895198058240 &$-$1.154 & 0.291 &$-$0.293 &$-$60.0 &$-$3.1 &$-$6.8 \\
\noalign{\smallskip} \hline \noalign{\smallskip}
\end{tabular}
  \tablefoot{Only the first five lines are shown to guide the reader about the table content. The entire version of the table will be published at CDS (Centre de Données astronomiques de Strasbourg, https://cds.unistra.fr/).
}
\end{tiny}
\end{table}

 \end{appendix}

\end{document}